\documentclass[12pt]{article}
\pdfoutput=1
\usepackage[utf8]{inputenc}
\usepackage{bm}
\usepackage{mathrsfs}
\usepackage{empheq}
\usepackage{verbatim}
\usepackage{bibentry}
\usepackage{jheppub}
\makeatletter
\gdef\@fpheader{}
\makeatother
\usepackage{hyperref}
\usepackage{slashed}
\usepackage{subcaption}
\usepackage{multirow}
\usepackage{color}
\usepackage{tikz}
\usepackage{array}
\usepackage{tablefootnote}
\usepackage{latexsym}
\usepackage{amssymb}
\usepackage{amsmath}
\usepackage{mathtools}
\usepackage{stackrel}
\usepackage{youngtab}
\usepackage{cancel}
\usepackage[nosort]{cite}
\usepackage{graphicx}
\usepackage{epsfig}
\usepackage{psfrag}
\usepackage{tensor}
\usepackage{ulem}
\usepackage{bm}
\usepackage{url}
\DeclareMathAlphabet{\pazocal}{OMS}{zplm}{m}{n}
\usepackage{braket}
\usepackage{amsmath}
\usepackage{amssymb}

\usepackage{cleveref}

\usepackage{tocloft} 
\usepackage{ulem}
\usepackage{soul,xcolor}
\setstcolor{red}

\newcommand{\bi}{\begin{itemize}}
	\newcommand{\ei}{\end{itemize}}
\newcommand{\bea}{\begin{eqnarray}}
	\newcommand{\eea}{\end{eqnarray}}

\numberwithin{equation}{section}

\title{
\resizebox{\linewidth}{!}{%
Singletons and the Flato--Fronsdal theorem for $so(d+1,1)$}
\\[0.5em]
{\large A group-theoretic basis for higher-spin de Sitter quantum gravity}
}

\author[1]{Vasileios A. Letsios}

\affiliation[1]{Faculty of Physics, University of Warsaw,\\
ul. Pasteura 5, 02-093 Warsaw, Poland}

\emailAdd{v.letsios@uw.edu.pl}

\abstract{ 

While the singleton modules of $so(d,2)$ and the Flato–Fronsdal theorem provide the representation-theoretic basis for higher-spin (HS) AdS/CFT, their counterparts in HS de Sitter (dS) holography have remained elusive. We identify the dS singletons, i.e. the scalar and spinor singleton modules of  the isometry algebra of $(d+1)$-dimensional dS spacetime (dS$_{d+1}$), $so(d+1,1)$, for $d\geq2$. These modules are infinite-dimensional, lowest-weight, and non-unitarisable. They are irreducible except for the scalar singleton in $d=2$ and the spinor singleton in even $d$, in which cases the corresponding modules split into two irreducible chiral modules. We construct them in terms of mode solutions of a conformally coupled scalar and a massless spinor on global dS$_d$.
We further establish a dS analogue of the Flato–Fronsdal theorem for the scalar singleton for all $d\geq3$ and for the spinor singleton for $d=3$, at the level of $so(d+1,1)$-characters. Remarkably, these character fusion identities relate non-unitarisable microscopic modules to unitarisable bulk modules. For all $d \geq 3$, the square of the scalar dS singleton character, supplemented by the character of off-shell conformal higher-spin (CHS) gravity in $d$ dimensions, reproduces the character of the linearised spectrum of non-minimal type-A HS gravity on dS$_{d+1}$. For $d=3$, an alternative form of this identity involves twice the square of the scalar dS singleton character, accompanied by the character entering the one-loop sphere path integral of CHS gravity. The latter character differs from the character conventionally associated with CHS gravity, and we explicitly construct the underlying $so(4,1)$-module. We generalise this alternative form of the identity to all even $d\geq4$, in which case the CHS  character corresponds to the familiar on-shell CHS gravity in $d$ dimensions. For $d=3$, we also establish character identities for non-minimal type-B and $\mathcal N=2$ supersymmetric HS gravity on $\mathrm{dS}_4$.
Our results  provide a representation-theoretic interpretation of the character identity underlying the recently proposed microscopic  description of the sphere path integral of dS HS gravity.}
\begin{document}
	\maketitle
	
	\section{Introduction}

   Trying to understand the properties of a theory of quantum gravity that can accommodate an approximately de Sitter spacetime seems unavoidable if one intends to describe the Universe we inhabit \citep{Anninos:2012qw, Witten:2001kn, Witten:2026whn, Muhlmann:2026oeh}. The physical motivation for pursuing a theory of de Sitter quantum gravity stems from cosmological observations indicating that our Universe is currently undergoing accelerated expansion and, within the standard $\Lambda$CDM model, is expected to approach de Sitter space asymptotically. At the same time, our Universe is believed to have undergone a period of rapid accelerated expansion (inflation) during its very early stages, which can be approximately described by a quasi-de Sitter spacetime. Various interesting approaches to de Sitter quantum gravity have been put forward over the past few decades, such as Euclidean methods \citep{Gibbons:1976ue, Anninos:2020hfj, Maldacena:2024spf}, the dS/CFT holographic proposal \citep{Strominger:2001pn, Maldacena:2002vr, Anninos:2011ui}, observer-centric methods emphasising the role of the observer's worldline \citep{Anninos:2011af, Chandrasekaran:2022cip}, static patch holography \citep{Goheer:2002vf, Banks:2003qds, Parikh:2004wh, Banks:2006rx, Susskind:2011ap} and the dS/dS correspondence \citep{Alishahiha:2004dsds}. Developing a theory of quantum gravity that admits a four-dimensional de Sitter vacuum is thus of particular importance. Two theoretical frameworks for addressing this problem are string theory, in which candidate de Sitter vacua have been constructed (see, e.g., \citep{Kachru:2003aw}), and de Sitter higher-spin gravity, which is the focus of the present paper.

The present paper can be read in two different ways and with two different intentions. From a physics viewpoint, the paper is concerned with an exotic theory of quantum gravity, namely higher-spin gravity (also known as Vasiliev gravity) \citep{Vasiliev1990, Didenko:2014dwa}, which serves as a useful theoretical laboratory for investigating a possible microscopic description of de Sitter space \citep{Iazeolla:2007wt,Anninos:2011ui, Anninos:2013rza, Anninos:2017eib, Lang:2026inn}. Our paper identifies the singleton representation of the de Sitter algebra $so(d+1,1)$, which may play a central role in understanding the microscopic degrees of freedom of the theory akin to the case of the singleton representation of $so(d,2)$  and its role in anti-de Sitter higher-spin gravity \citep{FlatoFronsdal1978,  Vasiliev2004, Bekaert:2011coa, Sezgin-Sundel-holography}. The second perspective from which the paper can be read is purely representation-theoretic, since, to the best of our knowledge, the singleton representation of $so(d+1,1)$ and the study of its associated tensor-product relations is initiated here.%
\footnote{One possible reason why the tensor product relations for the singleton representations of $so(d+1,1)$ have not been investigated in the representation theory literature is that, in addition to not having been explicitly identified, these singletons are infinite-dimensional, non-unitary irreducible representations of $so(d+1,1)$. By contrast, the tensor product decomposition of unitary irreducible representations of $so(d+1,1)$ has been investigated in numerous works, including \citep{Dobrev:1976clebsch, Dobrev:1977qv, Repka:1978tensor, Martin:1984tensor, VanDijk:1999tensor, Kumar:2010tensor, Zhang:2017tensor, AfentoulidisAlmpanis:2025tensor, Penedones:2023uqc, Schmieding:2021nod}.} %
Before proceeding to the study of the singleton representation of $so(d+1,1)$, let us give a short historical and mathematical background on the well-understood singleton representations of the anti-de Sitter algebra 
$so(d,2)$.

\paragraph{Background material on the AdS singleton.}	The anti-de Sitter singletons are interesting Unitary Irreducible Representations (UIRs) of the isometry algebra of anti-de Sitter  spacetime $so(d,2)$ -- as well as  of the group $Spin(d,2)$ -- that were discovered by Dirac for $d=3$ in 1963 \citep{Dirac1963}. 
    Dirac found two types of singletons, the scalar and the spinor singleton, and he termed them ``remarkable representations''.\footnote{As Dirac mentions in the abstract of \citep{Dirac1963}, among the generators of $so(3,2)$, ``there are four independent cyclic ones, one of which is separate from the other three. A representation is obtained for which this one has integral eigenvalues while the other three have half-odd-integral eigenvalues or vice versa. The representation is of a specially simple kind, with the wavefunctions involving only two variables''. A feature that manifests the simplicity of this representation -- and is also responsible for the name `singleton' -- is that, under the decomposition $so(3,2 )  \supset so(3)$, the spinor/scalar singleton UIR can be decomposed into  UIRs of $so(3)$ with each $so(3)$ representation appearing once.} 
    Although anti-de Sitter singletons are commonly referred to simply as singletons, in the present paper we will carefully distinguish between anti-de Sitter (AdS) and de Sitter (dS) singletons. 

	The  importance of the AdS singletons in Physics  started manifesting itself in 1978 through the seminal work of Flato and
	Fronsdal \citep{FlatoFronsdal1978}. Flato and Fronsdal, who coined the term `Rac' and `Di' for the  scalar and spinor AdS$_4$ singletons, respectively, showed that ``one massless particle (on AdS$_4$) equals two Dirac singletons'' \citep{FlatoFronsdal1978}. In particular,  they proved what is now known as the Flato-Fronsdal theorem for the AdS$_4$ singletons, which can be expressed in words as follows \citep{FlatoFronsdal1978}:
    \begin{align*}
        &\textit{Each of the tensor
	products $\text{Rac} \otimes \text{Rac}$, $\text{Di} \otimes \text{Di}$ and $\text{Di} \otimes \text{Rac}$  decomposes as an} \\
    &\textit{infinite direct sum of $so(3,2)$ UIRs corresponding to the single-particle Hilbert space} \\
    &\textit{of massless fields of all possible spins on AdS$_4$. }
    \end{align*}
{ Let us give some basic representation-theoretic definitions in order to state the Flato-Fronsdal theorem more precisely. To be specific, the Rac and Di singleton modules of $so(d,2)$, which we denote by $\mathcal{D}^{\text{Rac}}_{so(d,2)}$ and $\mathcal{D}^{\text{Di}}_{so(d,2)}$, respectively,  are defined as follows \citep{AngelopoulosLaoues1999, Vasiliev2004, Bekaert:2011js, Dirac1963, Dolan2006}:
\begin{align}\label{def: AdS singletons as UIRs}
  &  \mathcal{D}^{\text{Rac}}_{so(d,2)}  \equiv   \mathcal{D}_{so(d,2)}\left( \frac{d}{2}-1 ,0,....,0 \right) \nonumber , \\
  &  \mathcal{D}^{\text{Di}}_{so(d,2)}  \equiv  \mathcal{D}_{so(d,2)}\left( \frac{d-1}{2} ,\frac{1}{2},...,\frac{1}{2} \right),~\text{for}~d~\text{odd}, \nonumber \\
  &  \mathcal{D}^{\text{Di}\,{\pm}}_{so(d,2)}  \equiv  \mathcal{D}_{so(d,2)}\left( \frac{d-1}{2} ,\frac{1}{2},...,\frac{1}{2}, \pm \frac{1}{2} \right),~\text{for}~d~\text{even}, 
\end{align}
where we denote unitarisable irreducible modules of $so(d,2)$ by $\mathcal{D}_{so(d,2)}\Big( \Delta ,\vec{s} \Big)$. Here, $\Delta$ denotes the scaling dimension, while the $so(d)$ highest weight $\vec{s}$ encodes the spin of the representation and has $[d/2]$ components, where $[d/2]$ stands for the integer part of $d/2$ (see also appendix \ref{app:reps of so(d)}). Note that for $d$ even there are two unitarisable irreducible spinor singleton modules with opposite chirality: $\mathcal{D}^{\text{Di}{+}}_{so(d,2)}$ and $\mathcal{D}^{\text{Di}{-}}_{so(d,2)}$.
In this case, we denote the reducible spinor singleton $so(d,2)$-module by $\mathcal{D}^{\text{Di}}_{so(d,2)} = \mathcal{D}^{\text{Di}{+}}_{so(d,2)} \oplus \mathcal{D}^{\text{Di}{-}}_{so(d,2)}$.
 We denote the singleton UIR of $so(d,2)$ -- i.e. the pair of an irreducible singleton module with an $so(d,2)$-invariant, positive-definite inner product -- by Rac$_{so(d,2)}$ and Di$_{so(d,2)}$ (Di$_{so(d,2)}^{\pm}$) for the scalar and (chiral) spinor AdS singletons, respectively.
For $d$ even, there are two spinor singleton UIRs of $so(d,2)$ with opposite chirality, $\text{Di}^{+}_{so(d,2)}$ and $\text{Di}^{-}_{so(d,2)}$, and we denote the reducible spinor singleton representation (which contains both chiralities) by ${\text{Di}}_{so(d,2)} = \text{Di}^{+}_{so(d,2)} \oplus \text{Di}^{-}_{so(d,2)}$.

The $\text{Rac}_{so(d,2)}$ and  $\text{Di}_{so(d,2)}$ ($\text{Di}^{\pm}_{so(d,2)}$) UIRs of $so(d,2)$ are conveniently furnished by the single-particle Hilbert space of the free massless scalar and  (chiral) massless spinor fields, respectively, on $d$-dimensional Minkowski spacetime $\mathbb{R}^{d-1,1}$.%
\footnote{In the present paper, we will show that the $\text{Rac}_{so(d,2)}$ and  $\text{Di}_{so(d,2)}$ ($\text{Di}^{\pm}_{so(d,2)}$) UIRs of $so(d,2)$ are also furnished by the space of positive-frequency Bunch-Davies mode solutions of the free conformally coupled scalar and  (chiral) massless spinor fields, respectively, on $d$-dimensional global de Sitter spacetime, dS$_d$.} %
In fact, these fields on $\mathbb{R}^{d-1,1}$ correspond to UIRs of the Poincaré algebra $iso(d-1,1)$ that extend to the $\text{Rac}_{so(d,2)}$ and $\text{Di}_{so(d,2)}$ ($\text{Di}^{\pm}_{so(d,2)}$ ) UIRs, respectively, of the algebra of conformal isometries $so(d,2)$ \citep{AngelopoulosLaoues1999}. In the case of $d=3$, {the $\text{Rac}_{so(3,2)}$ and $\text{Di}_{so(3,2)}$ UIRs of $so(3,2)$ can be also realised in the Hilbert space of the 2-dimensional quantum harmonic oscillator \citep{Dirac1963}. 
In particular, $\text{Rac}_{so(3,2)}$ ($\text{Di}_{so(3,2)}$) is realised on the space of states created by an even (odd) number of creation operators acting on the vacuum -- for details see \citep{Dirac1963, Basile:2018dzi, Ponomarev:2022vjb}}.}
%

The Flato-Fronsdal theorem for the singletons of $so(3,2)$ states:
\\
\\
\noindent  \textbf{Theorem (Flato and Fronsdal, 1978) \citep{FlatoFronsdal1978}.} The tensor products of the singleton modules of $so(3,2)$ decompose as:
\begin{align}
    \mathcal{D}^{\text{Rac}}_{so(3,2)} \otimes \mathcal{D}^{\text{Rac}}_{so(3,2)}:~~\mathcal{D}_{so(3,2)}\big(\tfrac{1}{2},0  \big) \otimes\mathcal{D}_{so(3,2)}\big(\tfrac{1}{2},0  \big) &= \bigoplus_{s=0}^{\infty} \mathcal{D}_{so(3,2)}\big(s+1,s  \big),\label{AdS_4: Rac x Rac}    \\
     \mathcal{D}^{\text{Rac}}_{so(3,2)} \otimes \mathcal{D}^{\text{Di}}_{so(3,2)}:~~ \mathcal{D}_{so(3,2)}\big(\tfrac{1}{2},0  \big) \otimes \mathcal{D}_{so(3,2)}\big(1,\tfrac{1}{2}  \big) &= \bigoplus_{s=\frac{1}{2}}^{\infty} \mathcal{D}_{so(3,2)}\big(s+1,s  \big), \label{AdS_4: Di x Rac}  \\
       \mathcal{D}^{\text{Di}}_{so(3,2)} \otimes \mathcal{D}^{\text{Di}}_{so(3,2)}:~~\mathcal{D}_{so(3,2)}\big(1,\tfrac{1}{2}  \big) \otimes \mathcal{D}_{so(3,2)}\big(1,\tfrac{1}{2}  \big) &= \bigoplus_{s=1}^{\infty} \mathcal{D}_{so(3,2)}\big(s+1,s  \big)\nonumber\\
      &~~~~~~\bigoplus \mathcal{D}_{so(3,2)}\big(2,0  \big), \label{AdS_4: Di x Di}
\end{align}
where  $\mathcal{D}_{so(3,2)}\big(s+1,s  \big)$ (with $s=1, \frac{3}{2},2,...$) are the unitarisable irreducible $so(3,2)$-modules with minimum energy eigenvalue $\Delta=s+1$ and spin $s$. The corresponding UIRs are realised in the single-particle Hilbert spaces of massless spin-$s$ gauge fields on AdS$_4$ (photon for $s=1$, gravitino for $s = \tfrac{3}{2}$, graviton for $s=2$,...). The unitarisable module $\mathcal{D}_{so(3,2)}\big(\frac{3}{2},\frac{1}{2}  \big)$ corresponds to the massless spin-$\frac{1}{2}$ field on AdS$_{4}$, while $\mathcal{D}_{so(3,2)}\big(1,0  \big)$ and  $\mathcal{D}_{so(3,2)}\big(2,0  \big)$ correspond to conformally coupled scalar fields on AdS$_4$ with different choices of boundary conditions. The original proof of the Flato-Fronsdal theorem was given using characters of $so(3,2)$ \citep{FlatoFronsdal1978}. Also, for later convenience, note that symmetrised tensor product of two Rac $so(3,2)$-modules gives
\begin{align}
    \mathcal{D}^{\text{Rac}}_{so(3,2)} \odot \mathcal{D}^{\text{Rac}}_{so(3,2)}:~~\mathcal{D}_{so(3,2)}\big(\tfrac{1}{2},0  \big) \odot\mathcal{D}_{so(3,2)}\big(\tfrac{1}{2},0  \big) = \bigoplus_{s=0,2,4,...} \mathcal{D}_{so(3,2)}\big(s+1,s  \big). \label{AdS_4: sym(Rac x Rac)}
\end{align}
We will often conveniently refer to the left-hand side of the relations describing the Flato-Fronsdal theorem above as the ``microscopic side'' and the right-hand side as the ``bulk side''.

    The Flato-Fronsdal theorem paved the way for a remarkable physical and conceptual implication -- which later materialised in the  holographic duality of  higher-spin gravity with vector models in the context of AdS/CFT  -- namely \citep{FlatoFronsdal1978}: states of massless particles of any spin on AdS$_4$
	can be interpreted as two-particle states of free singletons%
    \footnote{After the discovery of the remarkable Flato-Fronsdal theorem \citep{FlatoFronsdal1978} for $so(3,2)$, the idea that massless quantum fields in the bulk of AdS$_4$ are composite objects built from singleton fields was pursued -- see, e.g. \citep{Flato:1999yp}. Although this approach is not very popular nowadays, as it has been replaced by the framework of AdS/CFT, it is worth noting that, in de Sitter spacetime, the microscopic proposal \citep{Anninos:2017eib} for the Hilbert space of Vasiliev's minimal higher-spin gravity in terms of the ``Q-model'' aligns well with the aforementioned idea that massless higher-spin fields in the bulk of dS$_4$ are composite objects.}.
    The Flato-Fronsdal theorem for AdS$_4$ singletons was later generalised to arbitrary number  of dimensions \citep{Vasiliev2004, AngelopoulosLaoues1999}, as well as to supersymmetric cases \citep{GunaydinMarcus1985a, GunaydinMarcus1985b,GunaydinVanNieuwenhuizenWarner1985}. It was also generalised to the case of  ``higher-order'' AdS singletons \citep{BekaertGrigoriev2013, BasileBekaertBoulanger2014} and to the case of AdS singletons with arbitrary spin \citep{Dolan2006}. It was also generalised to a ``twisted'' version of the Flato-Fronsdal theorem \citep{IazeollaSundell2008, Basile:2018dzi}.

  \paragraph{The role of singletons in higher-spin gravity and holography on AdS$_{d+1}$.}  Higher-spin gravity (or Vasiliev gravity) is an exotic theory of gravity formulated originally around AdS spacetime in the form of non-linear equations of motion \citep{Vasiliev1990, Vasiliev2003}, which can be also formulated in dS spacetime \citep{Iazeolla:2007wt, Gelfond:2026hrq}. The perturbative field spectrum of the theory contains an infinite tower of massless higher-spin (gauge) fields. The tower of fields contains a massless spin-2 field which may be identified with the graviton, while the fields of different spins transform among themselves under the action of the higher-spin algebra. The  singletons of $so(d,2)$  play a central role in the theory of higher-spin gravity around AdS$_{d+1}$ \citep{FradkinVasiliev1987, Vasiliev1990, Vasiliev2003, Vasiliev2004, IazeollaSundell2008, Iazeolla:2007wt, Vasiliev:2012vf, Sun:AdS}
\footnote{See also \citep{BekaertEtAl2004,Ponomarev:2022vjb, Didenko:2014dwa, Vasiliev:2012vf} for reviews concerning higher-spin gravity on AdS backgrounds.}.
 The Flato-Fronsdal theorem encodes the bulk particle spectrum of higher-spin gravity, i.e. the single-particle UIRs of $so(d,2)$ corresponding to the infinite  tower of higher-spin fields which propagate in the bulk of AdS$_{d+1}$ and participate in Vasiliev's non-linear equations \citep{Vasiliev2004, Vasiliev2003}, and establishes a relation with the singleton UIRs that naturally live in the boundary CFT Hilbert space. For example, in the case of AdS$_4$ higher-spin gravity, we have:
 \begin{itemize}
     \item  The tensor product $\mathcal{D}^{\text{Rac}}_{so(3,2)} \otimes \mathcal{D}^{\text{Rac}}_{so(3,2)}$ (\ref{AdS_4: Rac x Rac})  corresponds to the spectrum of type-A non-minimal higher-spin gravity on AdS$_4$ that is conjectured to be dual to the (singlet sector of the) free scalar $U(N)$ vector model on the 3-dimensional Minkowski boundary $\mathbb{R}^{2,1}$.

     \item The tensor product $\mathcal{D}^{\text{Di}}_{so(3,2)} \otimes \mathcal{D}^{\text{Di}}_{so(3,2)}$ (\ref{AdS_4: Di x Di})  corresponds to the spectrum of type-B non-minimal higher-spin gravity on AdS$_4$ that is  dual to the free spinor $U(N)$  vector model on the $\mathbb{R}^{2,1}$ boundary.

     \item The symmetric tensor products  $\mathcal{D}^{\text{Rac}}_{so(3,2)} \odot \mathcal{D}^{\text{Rac}}_{so(3,2)}$ (\ref{AdS_4: sym(Rac x Rac)}) and $\mathcal{D}^{\text{Di}}_{so(3,2)} \odot \mathcal{D}^{\text{Di}}_{so(3,2)}$ correspond to the type-A minimal  and type-B minimal  higher-spin theories, respectively, on AdS$_4$. These are dual to the free scalar and spinor $O(N)$  vector models, respectively, on $\mathbb{R}^{2,1}$.

     \item  The holographic dualities also extend to the supersymmetric case corresponding to $(\mathcal{D}^{\text{Di}}_{so(3,2)} \oplus \mathcal{D}^{\text{Rac}}_{so(3,2)}) \otimes (\mathcal{D}^{\text{Di}}_{so(3,2)} \oplus \mathcal{D}^{\text{Rac}}_{so(3,2)})$, which encodes the spectrum of the supersymmetric higher-spin theory originally written down by Vasiliev \citep{Vasiliev1990}. 
 \end{itemize}
  In each of the aforementioned cases, the AdS/CFT duality at the free level can be tested straightforwardly, as it is captured by the Flato-Fronsdal theorem. Moreover, from the dual $CFT_3$ viewpoint, the AdS Flato-Fronsdal theorem dictates how the $O(N)$ (or $U(N)$) invariant bilocal operator  given by the product of two boundary scalar or spinor field operators decomposes as a direct sum of conserved currents of spin $s$. For details see \citep{Petkou:2003zz, Giombi:3p-functions, Giombi:critical-oN, Giombi:twistorial--holography, Klebanov-oN, Witten:2001talk, Mikhailov:2002bp, Sezgin-Sundel-holography, Didenko:2012tv, Bekaert:2012ux, Pekar:2023nev}.  For more details on higher-spin AdS/CFT dualities in other numbers of dimensions see, e.g., \citep{Vasiliev:2012vf, Vasiliev2004}.

 From the bulk viewpoint, in the linearised version of Vasiliev's equations on AdS$_{d+1}$, the  (rigid) higher-spin algebra $\frak{hs}(so(d,2))$ acts on the free higher-spin fields by transforming them among themselves \citep{FradkinVasiliev1987, Vasiliev1990, Vasiliev2003}.  That is, the infinite tower of free higher-spin fields that appear in  the linearised Vasiliev equations on AdS$_{d+1}$ forms a representation of the rigid higher-spin algebra%
 \footnote{This is analogous to the statement that the free fields of linearised Supergravity  around an AdS background form a representation of the underlying rigid AdS superalgebra.}. %
 An isomorphic representation of the higher-spin algebra is furnished by the two-singleton Hilbert space. For instance, for the non-minimal type-A theory on AdS$_{d+1}$, the relevant two-singleton Hilbert space corresponds to  $\text{Rac}_{so(d,2)} \,\otimes \,\text{Rac}_{so(d,2)}$ \citep{Vasiliev2004}, where $\text{Rac}_{so(d,2)}$ is realised on the single-particle Hilbert space of the free  massless scalar field  on the boundary $\mathbb{R}^{d-1,1}$  \citep{Eastwood2005}. Moreover, this single-particle Hilbert  space furnishes a UIR of the rigid higher-spin algebra, where the higher-spin generators act on the massless scalar field in terms of (higher-order) differential operators ``generated'' by conformal Killing tensors of all ranks \citep{Eastwood2005}. Similarly, the two-singleton Hilbert space $\text{Rac}_{so(d,2)} \otimes \text{Rac}_{so(d,2)}$ furnishes a unitary (but reducible) representation  of $so(d,2)$, as well as of the rigid higher-spin algebra. Then, one concludes from the Flato-Fronsdal theorem \citep{Vasiliev2004, FlatoFronsdal1978} that the infinite tower of free higher-spin fields in the bulk of AdS$_{d+1}$ furnishes a unitary representation of the rigid higher-spin algebra \citep{Vasiliev2004}.

\subsection{Main results: dS singletons and a dS Flato-Fronsdal theorem} \label{sec: main results non-technical}

Whether the singleton representations of $so(d,2)$ admit a generalisation to the dS algebra $so(d+1,1)$, and, more importantly, whether a dS generalisation of  the Flato–Fronsdal theorem holds, are important open questions. In this paper, we give affirmative answers to both of these questions. Apart from their clear mathematical interest, affirmative answers to these questions point towards an intriguing physical—and perhaps philosophical—scenario that might extend beyond applications to dS higher-spin gravity: massless fields in de Sitter spacetime could be interpreted as composite, in the spirit of the original vision of Flato and Fronsdal for anti-de Sitter space \citep{Flato:1999yp}. Indeed, a construction where quantum massless higher-spin fields on dS$_4$ can be in a sense viewed as composite objects has been given in \citep{Anninos:2017eib} -- the relation of this work to dS singletons has not been established yet, but a preliminary discussion can be found in section \ref{subsec: intro relation to dS micro}.

\noindent \textbf{In the present paper,} we introduce the de Sitter singletons, i.e. the scalar and spinor singleton modules of $so(d+1,1)$ ($d+1 \geq 3$). These modules are of lowest-weight type, and we give an explicit construction of them.  Unlike the scalar and spinor singleton modules of $so(d,2)$, the singleton modules of $so(d+1,1)$ are non-unitarisable. We also establish a dS analogue of the Flato-Fronsdal theorem at the level of characters of the ``static-patch Cartan subalgebra'' of $so(d+1,1)$ for $d+1 \geq 4$. We term these $so(d+1,1)$-characters ``static-patch characters''. (See (\ref{def: group element expon Cartan}), (\ref{def: character}) for the definition of the ``static-patch Cartan subalgebra'' of $so(d+1,1)$.) In particular, we establish our dS version of the Flato-Fronsdal theorem for the scalar dS singleton for all $d+1 \geq 4$ and for the spinor dS singleton for $d+1=4$.
 The character fusion identities that encode the dS Flato-Fronsdal theorem are given in a compact form in eqs. (\ref{dS_4: 2Rac x Rac})-(\ref{dS_4: 2 Di x Rac}), (\ref{dS_d+1: 2Rac x Rac odd d+1}), (\ref{dS_d+1: Rac x Rac even d+1}) and (\ref{dS_d+1: Rac x Rac any d+1}), and more explicitly in section \ref{sec: dS Flato-Fronsdal theorem}. These identities are the  $so(d+1,1)$-versions of the $so(d,2)$ fusion character identities that correspond to the AdS Flato-Fronsdal theorem \citep{FlatoFronsdal1978, Vasiliev2004, AngelopoulosLaoues1999}. However, our $so(d+1,1)$  fusion character identities are more involved than their $so(d,2)$ counterparts: the left-hand side of each identity involves the square of the dS singleton character (which, in certain cases, is multiplied by an interesting factor of 2), as well as the $so(d+1,1)$-characters of conformal higher-spin gauge fields in $d$ dimensions.%
 \footnote{Among the main $so(d+1,1)$-character fusion identities established in the present paper [eqs. (\ref{dS_4: 2Rac x Rac})-(\ref{dS_4: 2 Di x Rac}), (\ref{dS_d+1: 2Rac x Rac odd d+1}), (\ref{dS_d+1: Rac x Rac even d+1}), (\ref{dS_d+1: Rac x Rac any d+1})] the characters of conformal higher-spin gauge fields do not appear on the left-hand side only in one case: in the character identity involving the product of  the scalar and spinor dS singleton characters of $so(4,1)$ (\ref{dS_4: 2 Di x Rac}).}
 The right-hand side of each identity resembles the familiar Flato-Fronsdal theorem of $so(d,2)$ \citep{FlatoFronsdal1978, AngelopoulosLaoues1999}. For example, in the case of the tensor square of the scalar dS singleton, the right-hand side of the dS Flato-Fronsdal theorem includes the sum of characters of unitarisable irreducible $so(d+1,1)$-modules that describe massless gauge fields of all spins $s=1,2,...$, as well as a massive scalar field with scaling dimension $\Delta= d-2$, on dS$_{d+1}$.

\paragraph{Interesting features of the dS Flato-Fronsdal theorem and open questions.} Interestingly, although the left-hand side of our dS Flato-Fronsdal theorem (i.e. the left-hand side in each of eqs.  (\ref{dS_4: 2Rac x Rac})-(\ref{dS_4: 2 Di x Rac}), (\ref{dS_d+1: 2Rac x Rac odd d+1}), (\ref{dS_d+1: Rac x Rac even d+1}) and (\ref{dS_d+1: Rac x Rac any d+1})) contains characters of non-unitarisable $so(d+1,1)$-modules -- namely the dS singleton modules and the module of conformal higher-spin gravity  in $d$ dimensions -- the characters on the  right-hand side are the ones of unitarisable irreducible $so(d+1,1)$-modules corresponding to an infinite tower of fields on dS$_{d+1}$.
However, contrary to the case of the standard AdS Flato-Fronsdal theorem \citep{AngelopoulosLaoues1999, FlatoFronsdal1978, Vasiliev2004, Dolan2006}, now the character method is not sufficient if one wants to deduce the fusion rules at the level of $so(d+1,1)$-modules. The apparent reason is that the singleton $so(d+1,1)$-modules on the left-hand side of the character identities [eqs.  (\ref{dS_4: 2Rac x Rac})-(\ref{dS_4: 2 Di x Rac}), (\ref{dS_d+1: 2Rac x Rac odd d+1}), (\ref{dS_d+1: Rac x Rac even d+1}) and (\ref{dS_d+1: Rac x Rac any d+1})] are non-unitarisable, while the individual modules on the right-hand side are unitarisable. A possible explanation for this would be that the individual unitarisable modules on the right-hand side are parts of larger non-unitarisable indecomposable modules (as in \citep{BasileBekaertBoulanger2014}). However, there are obstructions to this interpretation -- see remark 3 in section \ref{sec: main results technical}. 

Another possible explanation of our dS Flato-Fronsdal theorem at the level of $so(d+1,1)$-modules is that the right-hand side of each character fusion identity [eqs.  (\ref{dS_4: 2Rac x Rac})-(\ref{dS_4: 2 Di x Rac}), (\ref{dS_d+1: 2Rac x Rac odd d+1}), (\ref{dS_d+1: Rac x Rac even d+1}) and (\ref{dS_d+1: Rac x Rac any d+1})] corresponds to the direct sum of non-unitarisable lowest-weight modules furnished by quasinormal modes on dS$_{d+1}$ -- for a recent analysis of the $so(d+1,1)$-representation-theoretic properties of spin-$s \in \{0,1,2,.... \}$ quasinormal modes on dS$_{d+1}$ see \citep{Sun:2020sgn}. That is, the right-hand side of each character fusion identity corresponds to a field spectrum on dS$_{d+1}$ that can be associated either with unitarisable irreducible $so(d+1,1)$-modules or with non-unitarisable lowest-weight $so(d+1,1)$-modules furnished by quasinormal modes. This interpretation is supported by  \citep{Sun:2020sgn} which showed that the character of a spin-$s \in \{ 0,1,2,...\}$ unitarisable irreducible $so(d+1,1)$-module can be expressed as a sum of two characters corresponding to two spin-$s$ non-unitarisable lowest-weight $so(d+1,1)$-modules (the latter modules are furnished by spin-$s$ quasinormal modes which come in two towers).

Another interesting feature of our dS Flato-Fronsdal theorem --  when the right-hand side is interpreted in terms of unitarisable modules  -- concerns the notion of trace employed in the computation of the characters on the two sides. We have obtained the characters of the dS singletons using ordinary Hilbert-space traces in sections \ref{subsec: scalar dS singleton} and \ref{subsec: spinor dS singleton}. However, the characters that appear on the right-hand side [in each of eqs.  (\ref{dS_4: 2Rac x Rac})-(\ref{dS_4: 2 Di x Rac}), (\ref{dS_d+1: 2Rac x Rac odd d+1}), (\ref{dS_d+1: Rac x Rac even d+1}) and (\ref{dS_d+1: Rac x Rac any d+1})], are understood in the distributional sense (Harish-Chandra characters). In particular, although on the left-hand side the exponentiated boost generator acting on the dS singleton module is trace class, the same exponentiated generator is unitary (and thus, not trace class) in the case of the infinite-dimensional unitarisable modules.
This raises the question of whether the character identities point towards the existence of an underlying algebraic structure whose different realisations give rise to $so(d+1,1)$-modules with distinct unitarisability properties.

In order to find a precise ``translation'' of our dS Flato-Fronsdal theorem at the level of $so(d+1,1)$-modules, an explicit module construction (which can be used to study the tensor product decompositions of interest) is needed. This is something we leave for future work. In the present paper, our dS Flato-Fronsdal theorem is a theorem concerning ``static-patch characters'' of $so(d+1,1)$.

\noindent \textbf{Note} that in this paper we use characters of group elements $g \in SO(d+1,1)$%
\footnote{In the case of spinorial representations, we have $g \in Spin(d+1,1)$.} %
that correspond to exponentials of elements of the ``static-patch Cartan subalgebra'', $so(1,1) \oplus \frak{h}_{so(d)}$, where $\frak{h}_{so(d)}$ is the Cartan subalgebra of $so(d)$. These group elements have the following form:
\begin{align}\label{def: group element expon Cartan}
   g= e^{\mathcal{T} \mathcal{J}_{0\,\,d+1}}~\prod_{j=1}^{[{d}/{2}]}x_j^{~i\,\mathcal{J}_{2j-1\,\,\,2j}},~~~~~~~~\mathcal{T}\in \mathbb{R},~~x_j \in U(1) ,
\end{align}
where $\mathcal{J}_{2j-1\,\,\,2j} = -\mathcal{J}_{2j\,\,\,2j-1}$ are the Cartan generators of $so(d)$. The rank of $so(d)$ is $[d/2]$, with $[d/2]=d/2$ for $d$ even, and $[d/2]=(d-1)/2$ for $d$ odd.
 (Our conventions for the generators of $so(d+1,1)$ are given in eq. (\ref{abstract so(d+1,1) com relnts}).) The  character is formally given by the standard trace formula,
 \begin{align}\label{def: character}
   \chi^\mathcal{D}_{so(d+1,1)}(g)=  \text{Tr}_{\mathcal{D}} \left( g  \right),
 \end{align}
where the trace is taken over the $so(d+1,1)$ representation space associated with the $so(d+1,1)$-module $\mathcal{D}$. Strictly speaking, for the infinite-dimensional unitarisable modules considered in this paper, the operator representing $g$ is not trace class, and the character (\ref{def: character}) is understood in a distributional sense (Harish-Chandra character). For the non-unitarisable lowest-weight modules considered below (such as the Fradkin-Tseytlin $so(d+1,1)$-modules in section \ref{subsec:collection of characters so(d+1,1)} and the dS singleton modules in sections \ref{sec: scalar} and \ref{sec: spinor}), the trace is evaluated in its domain of convergence and, where necessary, the resulting expression is analytically continued. We will denote by $\hat{g}$ operators representing abstract group elements $g$ in field realisations.

We will conveniently refer to the $so(d+1,1)$-characters in (\ref{def: character}) as ``static-patch characters''. We choose this terminology because the group elements $g$ in (\ref{def: group element expon Cartan}) can be viewed as elements of the subgroup of the dS group $SO(d+1,1)$ that preserves the static patch of dS spacetime, where the dS boost generator $\mathcal{J}_{0\,\,\,d+1} = -\mathcal{J}_{d+1\,\,\,0}$ may be identified with the generator of time translations in the static patch (see, e.g., \citep{Anninos:2012qw}). 

As we mentioned earlier, in the present paper we will work with both non-unitarisable and unitarisable $so(d+1,1)$-modules $\mathcal{D}$, such as the dS singleton modules and the modules of massless higher-spin fields on dS$_{d+1}$, respectively. The characters of unitarisable irreducible $so(d+1,1)$-modules were first presented in \citep{hiraiI} and were later reviewed in \citep{Basile:2016aen, Penedones:2023uqc, Anninos:2020hfj}.

\subsection{Relation to microscopic properties of dS higher-spin gravity}  \label{subsec: intro relation to dS micro}

The de Sitter singleton representations, identified in the present paper, are expected to have important applications to the microscopic/holographic description of de Sitter higher-spin gravity, which serves as an interesting toy model for quantum gravity with a positive cosmological constant%
\footnote{Vasiliev's equations were originally written down for Lorentzian AdS$_4$ \citep{Vasiliev1990}. The equations with a positive cosmological constant were explicitly formulated in \citep{Iazeolla:2007wt}, where the appropriate reality conditions were identified. For more discussions on higher-spin gravity with a positive cosmological constant see \citep{Neiman:2015wma, Neiman:2023orj, Kozaki:2025jrj, David:2020ptn, Anninos:2013rza, Gelfond:2026hrq}.}. %
Indeed, as far as microscopic models for expanding spacetimes are concerned, higher-spin gravity on  Lorentzian dS$_4$ \citep{Iazeolla:2007wt, IazeollaSundell2008, Gelfond:2026hrq} is promising as there is strong evidence that it is dual to a microscopic CFT-like theory that resides on the late-time boundary \citep{Anninos:2011ui, Anninos:2012ft, Anninos:2017eib, De:2026shn, Lang:2026inn, David:2020ptn, Hertog:2017ymy, metamorphosis, Neiman:2023orj, Hertog:2019uhy, Strominger, Chang:2013afa, Anninos:2014hia}. Strong evidence that dS higher-spin gravity has a dual microscopic description (albeit not identical with the conventional dS/CFT approach) was also recently given by studying the Euclidean path integral of higher-spin gravity on $S^4$ \citep{metamorphosis}. An attractive feature of higher-spin gravity is that both the bulk and the microscopic theories are independently defined, which is not the case for other dS/CFT-like dualities in four dimensions. However, this duality currently lacks a representation-theoretic foundation that would elevate it to a status similar to that of the higher-spin AdS/CFT duality.
A de Sitterian generalisation of the Flato--Fronsdal theorem -- which we establish in the present paper -- is expected to provide the missing representation-theoretic foundation for the microscopic description of dS higher-spin gravity \citep{Anninos:2017eib}, analogously to the role played by the original Flato-Fronsdal theorem in higher-spin AdS/CFT.

Interestingly, although in the AdS context the singleton representation and the Flato-Fronsdal theorem were discovered before the formulation of the higher-spin AdS/CFT duality, the situation is different for dS higher-spin gravity. In particular, although much progress has been made in the microscopic description of dS higher-spin gravity \citep{Anninos:2011ui, Anninos:2013rza, Anninos:2017eib, metamorphosis, Neiman:2023orj, David:2020ptn, Hertog:2017ymy, Hertog:2019uhy, Strominger, Karch:2013higherspin}, the dS singleton representation, and as a consequence a dS generalisation of the Flato-Fronsdal theorem, have not been explicitly identified.%
\footnote{To the best of our knowledge, there are only a few instances in the literature where the question of the de Sitter singleton has been explicitly raised, despite the fact that higher-spin gravity, albeit exotic, appears to be the only currently known model   in de Sitter space  in which both sides of the holographic duality can be defined independently. In particular, evidence that a representation of $so(d+1,1)$ may exist, which is realised in terms of a scalar field on dS$_{d+1}$ with scaling dimension $\Delta=(d-2)/2$ that  ``localises on the boundary'' (a feature that makes it similar to the AdS singleton), was given in Appendix A of \citep{Basile:2016aen}. In \citep{Iazeolla:2007wt}, it was argued that if a singleton representation of $so(d+1,1)$ exists, then it will be non-unitary. Our results agree with both of these claims.} %
One of the possible reasons is the fact that, in most approaches to Lorentzian higher-spin dS holography, the microscopic theory is conventionally taken to reside on a spatial slice without any time dimension (the late-time boundary of dS$_4$)%
\footnote{A proposal for dS higher-spin gravity in which the holographic dual does not live on a late-time slice has been given in \citep{Karch:2013higherspin}. We discuss this proposal below.}%
, and this introduces complications in understanding the quantum properties of the microscopic theory.
In particular, in the original higher-spin dS/CFT proposal \citep{Anninos:2012ft}, we cannot use many conventional tools from QFT on the microscopic side,  in the sense that we are facing the task of quantising a theory on a three-dimensional Euclidean space that is not obtained from the Wick rotation of a Lorentzian theory. Below we briefly discuss some of the main approaches to describing the microscopic properties of dS higher-spin gravity, and how our dS singleton fits (or may fit) into these descriptions.

\textbf{Microscopic Hilbert space of dS higher-spin gravity.} In spite of the aforementioned obstacles, a proposal for the microscopic Hilbert space of minimal type-A higher-spin gravity on dS$_4$ was put forward in \citep{Anninos:2017eib} in terms of an algebra of $N$ microscopic bosonic quantum operators $Q^{a}(\vec{x})$, and their conjugate momenta $\Pi^{a}(\vec{x})$  ($a=1,...,N$),  living on the late-time boundary of dS$_4$ -- see also \citep{Strominger} for an alternative approach to defining the boundary Hilbert space, as well as \citep{Lang:2026inn} for the viewpoint that no such Hilbert space exists. It is natural to expect that the scalar dS singleton representation, identified in our present paper, plays a role in the microscopic proposal of \citep{Anninos:2017eib} (as well as in the boundary Hilbert space of \citep{Strominger}). It is also natural to expect that our dS generalisation of the Flato-Fronsdal theorem provides a representation-theoretic explanation for the fact that two-point functions of single-trace composite operators constructed from microscopic $Q^{a}(\vec{x})$ operators in \citep{Anninos:2017eib} reproduce the late-time limit of two-point functions of bulk massless higher-spin fields in dS$_4$. Moreover, our dS Flato–Fronsdal theorem is expected to have applications not only to the microscopic description of minimal type-A higher-spin gravity but also to the other three cases of higher-spin dS/CFT identified in \citep{Lang:2026inn}, namely, minimal type-B, non-minimal type-A and non-minimal type-B. (The detailed formulation of these three dualities along the lines of the ``$Q$-model'' that was used for minimal type-A higher-spin gravity on dS$_4$ \citep{Anninos:2017eib} is missing from the literature. The first steps have been carried out in the outlook of \citep{Anninos:2025mje}.)  A detailed analysis of the applications of the dS Flato–Fronsdal theorem to higher-spin dS holography will appear in future work.%

\paragraph{Relation to the higher-spin dS/dS correspondence.} Another interesting proposal for dS holography is the
so-called dS/dS correspondence
\citep{Karch:2003ds,Alishahiha:2004dsds,
Alishahiha:2005hologravity}. In this proposal, a quantum gravitational theory
on dS spacetime admits a holographic
description in terms of two CFTs
living on a dS spacetime of one lower dimension. The two CFTS are
coupled to each other, as well as to lower-dimensional gravity.
A concrete realisation of this correspondence in the
context of minimal type-A higher-spin gravity on dS$_4$ was proposed in \citep{Karch:2013higherspin}. It is interesting that our construction of the scalar dS singleton modules of $so(d+1,1)$ is given in terms of mode solutions of the conformally coupled scalar field on dS$_d$ (see section \ref{subsec: scalar dS singleton}), while the conformally coupled scalar field is the basic building block of the $Sp(N)$ vector model on dS$_d$. Moreover, it is interesting that the dS Flato-Fronsdal theorem for the scalar singleton module of $so(4,1)$ [eq. (\ref{dS_4: 2Rac x Rac})] includes \textbf{two times} the square of the character of the scalar dS singleton. It is tempting to speculate that this factor of two is associated with the doubling of the $Sp(N)$-model CFTs residing on dS$_3$ in the higher-spin dS/dS proposal of \citep{Karch:2013higherspin}.  In other words, it is natural to expect that our dS Flato-Fronsdal theorem provides the representation-theoretic explanation for the higher-spin dS/dS correspondence of \citep{Karch:2013higherspin}. We leave a careful analysis for future work.

\paragraph{Relation to the sphere path integral of higher-spin gravity on $S^4$ and its microscopic ``gluing'' description \citep{metamorphosis}.}
Understanding what is the precise role played by our dS Flato-Fronsdal theorem in the aforementioned proposals is left for future work. However, there is another approach to understanding the microscopic completion of dS higher-spin gravity in Euclidean signature, and in this approach, the role played by the dS Flato-Fronsdal theorem is clearer. In particular, the one-loop-corrected sphere path integral of higher-spin gravity on $S^4$ has been recently analysed in \citep{metamorphosis}, and it was expressed in terms of the ``gluing'' of two underlying Euclidean path integrals of the $Sp(N)$ model on $S^3$. Our dS Flato-Fronsdal theorem plays a central role there. See also remark \ref{remark 2} for more details.

\subsection{A list of main results accompanied by technical details} \label{sec: main results technical}

Here, we present the main results of the paper once again, but, unlike in section \ref{sec: main results non-technical}, we provide technical details concerning our methods and findings. We hope that this presentational choice will be useful to readers familiar with representation theory and higher-spin gravity, as it may allow them to understand our main results, as well as how we obtained them, without having to read the entire paper. In particular, given that our methods differ in certain respects from those employed in the literature on AdS singletons and that the existence of a de Sitter singleton has long remained an open question, we believe that a detailed account of our main results is warranted.

With this organisation in mind, we now state our main
results, accompanied by technical comments:
\begin{enumerate}
    \item We define the de Sitter singleton modules, i.e. the scalar and spinor singleton modules of  $so(d+1,1)$ ($d+1 \geq 3$), denoted by $\mathcal{D}^{\text{dS-Rac}}_{\,so(d+1,1)}$ and $\mathcal{D}^{\text{dS-Di}}_{\,so(d+1,1)}$, respectively. They are infinite-dimensional non-unitarisable lowest-weight modules of $so(d+1,1)$. 
    The scalar singleton $so(d+1,1)$-module is irreducible for $d \geq 3$ and reducible for $d=2$, in which case the corresponding module splits into a direct sum of two irreducible chiral modules $\mathcal{D}^{\text{dS-Rac}}_{\,so(3,1)} =\mathcal{D}^{\text{dS-Rac}\,+}_{\,so(3,1)} \oplus \mathcal{D}^{\text{dS-Rac}\,-}_{\,so(3,1)}$. The spinor singleton $so(d+1,1)$-module is irreducible for odd $d$ and reducible for even $d$, in which case it splits into a direct sum of two irreducible chiral modules $\mathcal{D}^{\text{dS-Di}}_{\,so(d+1,1)} =\mathcal{D}^{\text{dS-Di}\,+}_{\,so(d+1,1)} \oplus \mathcal{D}^{\text{dS-Di}\,-}_{\,so(d+1,1)}$.

    We term the corresponding ``inner-product representations'', i.e. $so(d+1,1)$-modules equipped with inner product, $\text{Rac}_{\,so(d+1,1)}$ and $\text{Di}_{\,so(d+1,1)}$ for the scalar and spinor dS singletons, respectively. These representations are infinite-dimensional and non-unitary -- they do \textbf{not} belong to the classification of UIRs of $so(d+1,1)$  \citep{ottoson, schwarz}.
    
    We give an explicit construction of the dS singleton representations of $so(d+1,1)$ in terms of mode solutions of the conformally coupled scalar and massless spinor on dS$_d$ (rather than dS$_{d+1}$). Using this construction, we compute the ``static-patch characters'' (\ref{def: character}) of the dS singleton modules, i.e. characters for dS group elements obtained by exponentiating elements of the ``static-patch Cartan subalgebra'', as in (\ref{def: group element expon Cartan}).  Although we provide only one of possibly many realisations of the dS singleton representations, our construction provides, in particular, an explicit proof that they exist.  The dS anti-singletons are discussed in appendix \ref{app:dS anti-singleton}.

    \item For $d
+1=4$, we  prove the \textit{dS Flato-Fronsdal theorem} for the scalar and spinor dS singletons, i.e. the fusion identity for the ``static-patch characters'' (\ref{def: character}) of the scalar ($\mathcal{D}^{\text{dS-Rac}}_{\,so(4,1)}$)  and spinor ($\mathcal{D}^{\text{dS-Di}}_{\,so(4,1)}$) singleton modules of $so(4,1)$. In the theorem, which is presented below, we also refer to Harish-Chandra characters of  known unitarisable $so(4,1)$-modules \citep{hiraiI} describing fields on dS$_4$  \citep{Higuchi_thesis, ottoson, schwarz, Penedones:2023uqc} with scaling dimension $\Delta$ and spin $s$. We denote these modules by $\mathcal{D}_{so(4,1)}(\Delta,s)$. Their characters, as well as the characters of other relevant modules, are reviewed in section \ref{subsec:collection of characters so(d+1,1)}. The $so(4,1)$-characters of the dS singleton modules are computed in sections \ref{subsec: scalar dS singleton} and \ref{subsec: spinor dS singleton}.

The \textit{dS Flato-Fronsdal theorem}  for the singleton modules of $so(4,1)$ states:

 \paragraph{Theorem (dS Flato-Fronsdal theorem for $so(4,1)$):} 
\begin{align}
 2\left(\mathcal{D}^{\text{dS-Rac}}_{so(4,1)} \otimes  \mathcal{D}^{\text{dS-Rac}}_{so(4,1)} \right)\oplus \mathcal{D}^{\text{CHS-path int}}_{so(4,1)}&\overset{\text{char}}{\cong}  \bigoplus_{s=0,1,2,...} \mathcal{D}_{so(4,1)}\big(s+1,s  \big)~,\label{dS_4: 2Rac x Rac}    \\
   2  \left(\mathcal{D}^{\text{dS-Di}}_{so(4,1)} \otimes  \mathcal{D}^{\text{dS-Di}}_{so(4,1)} \right)\oplus \widetilde{\mathcal{D}}^{\text{CHS-path int}}_{so(4,1)}&\overset{\text{char}}{\cong}   \bigoplus_{s=0,1,2,...} \mathcal{D}_{so(4,1)}\big(s+1,s  \big), \label{dS_4: 2Di x Di}  \\
      2  \left(\mathcal{D}^{\text{dS-Di}}_{so(4,1)} \otimes  \mathcal{D}^{\text{dS-Rac}}_{so(4,1)} \right)  &\overset{\text{char}}{\cong} \bigoplus_{s=\tfrac{1}{2}, \tfrac{3}{2},...} \mathcal{D}_{so(4,1)}\big(s+1,s  \big)~. \label{dS_4: 2 Di x Rac}
\end{align}
This is the dS Flato-Fronsdal theorem for $so(4,1)$ in a compact form. The explicit formulation of the theorem in terms of ``static-patch characters'', as well as the proof of the theorem, are given in section \ref{sec: dS Flato-Fronsdal theorem}.
Some details on our notation and the $so(4,1)$-modules involved in the theorem are in order. 

The symbol $\overset{\text{char}}{\cong}$ denotes equality at the level of ``static-patch characters'' of $so(4,1)$ (\ref{def: character}) (i.e. characters of dS group elements of the form (\ref{def: group element expon Cartan})) and will be adopted throughout the paper. 
The factor of 2 in (\ref{dS_4: 2Rac x Rac}) is understood in the following sense%
$$2\left(\mathcal{D}^{\text{dS-Rac}}_{so(4,1)} \otimes  \mathcal{D}^{\text{dS-Rac}}_{so(4,1)} \right) \equiv\left(\mathcal{D}^{\text{dS-Rac}}_{so(4,1)} \otimes  \mathcal{D}^{\text{dS-Rac}}_{so(4,1)} \right) \oplus \left(\mathcal{D}^{\text{dS-Rac}}_{so(4,1)} \otimes  \mathcal{D}^{\text{dS-Rac}}_{so(4,1)} \right)~,$$
and similarly in (\ref{dS_4: 2Di x Di}) and (\ref{dS_4: 2 Di x Rac}). This notational convention will also be adopted throughout the paper.

\noindent \textbf{Microscopic side.}
In relations (\ref{dS_4: 2Rac x Rac}) and (\ref{dS_4: 2Di x Di}), the ``microscopic'' side (i.e. the left-hand side)  includes two copies of the square of the dS singleton character accompanied by the ``path-integral character'' of the non-unitarisable $so(4,1)$-modules of linearised conformal higher-spin gravity, $\mathcal{D}^{\text{CHS-path int}}_{so(4,1)}$ and $\widetilde{\mathcal{D}}^{\text{CHS-path int}}_{so(4,1)}$, in three dimensions \citep{metamorphosis}.
 Details on how we define the ``path-integral characters'' of conformal higher-spin gravity (i.e. characters that appear in the one-loop Euclidean path integral of conformal higher-spin gravity on $S^3$ \citep{metamorphosis}), as well as the corresponding modules $\mathcal{D}^{\text{CHS-path int}}_{so(4,1)}$ and $\widetilde{\mathcal{D}}_{so(4,1)}^{\text{CHS-path int}}$, can be found in appendix \ref{app: character of CHS gravity in 3D}. In this appendix, we  also give an explicit realisation of each of the modules $\mathcal{D}^{\text{CHS-path int}}_{so(4,1)}$ and $\widetilde{\mathcal{D}}^{\text{CHS-path int}}_{so(4,1)}$ in terms of mode functions of an infinite tower of shift-symmetric scalar fields (with ascending values of the mass parameters) on dS$_3$.  Note that the modules $\mathcal{D}^{\text{CHS-path int}}_{so(4,1)}$ and $\widetilde{\mathcal{D}}^{\text{CHS-path int}}_{so(4,1)}$ are \textbf{not} the conventional off-shell Fradkin-Tseytlin modules. The off-shell Fradkin-Tseytlin modules are discussed briefly in the passages around eq. (\ref{def: spectrum of non-minimal CHS in odd d OFFSHELL}), and in detail in \citep{Basile:2018eac, Beccaria:2014jxa}.

\noindent  \textbf{Bulk side.} The ``bulk side'' (i.e. right-hand side) of eqs. (\ref{dS_4: 2Rac x Rac}) and (\ref{dS_4: 2Di x Di})  includes the characters of unitarisable $so(4,1)$-modules corresponding to an infinite tower of massless fields of all spins $s=1,2,...$ and a conformally coupled scalar on dS$_4$ (see section \ref{subsec:collection of characters so(d+1,1)}). These fields correspond to the linearised spectrum of (non-supersymmetric) non-minimal higher-spin gravity on dS$_{4}$ \citep{Vasiliev1990, Iazeolla:2007wt, IazeollaSundell2008, Gelfond:2026hrq, Lang:2026inn}. Eq. (\ref{dS_4: 2Rac x Rac}) corresponds to the so-called type-A non-minimal theory and eq. (\ref{dS_4: 2Di x Di}) to the type-B non-minimal theory.  The ``bulk side''  of eq. (\ref{dS_4: 2 Di x Rac})  includes the characters of unitarisable $so(4,1)$-modules corresponding to a tower of massless half-odd-integer-spin fields of all spins $s=\tfrac{1}{2},\tfrac{3}{2},...$ on dS$_4$.

 To be specific, on the right-hand sides of (\ref{dS_4: 2Rac x Rac})-(\ref{dS_4: 2 Di x Rac}) we have  the following  $so(4,1)$-modules $\mathcal{D}_{so(4,1)}(s+1,s)$ corresponding to fields with scaling dimension $\Delta$ and spin $s$ on dS$_4$%
 \footnote{Note that the $so(4,1)$ representation of the massless spinor on dS$_4$ ($\Delta=\tfrac{3}{2},s=\tfrac{1}{2}$) \citep{Letsios:2020twa} lies on the ``boundary'' between the principal and discrete series \citep{Letsios:partI, ottoson, schwarz, Hinterbichler:2026xqf}.} %
:
\begin{align}
&\bullet \mathcal{D}_{so(4,1)}(1,0),~\text{conformally coupled scalar on dS}_4,\nonumber\\
&~~\text{unitarisable irreducible module, complementary series}, \label{def: so(4,1)module (1,0)}\\
   &\bullet \mathcal{D}_{so(4,1)}\left(\tfrac{3}{2},\tfrac{1}{2}\right),~\text{massless spinor on dS}_4,\nonumber\\
   &~~\text{direct sum of two unitarisable irreducible modules, discrete series},\label{def: so(4,1)module (3/2,1/2)}\\
   &\bullet \mathcal{D}_{so(4,1)}(s+1,s),~\text{strictly massless gauge field on dS}_4,~\nonumber\\
   &~s=1,\frac{3}{2} , 2 ,...~\text{(photon, gravitino, graviton, ..., respectively)},\nonumber\\
   &~\text{direct sum of two unitarisable irreducible modules,}~\text{discrete series}.\label{def: so(4,1)module (s+1,s) gauge}
\end{align}
In the cases with $s \geq 1$ above, the modules $\mathcal{D}_{so(4,1)}(s+1,s)$ are furnished by the physical modes of the corresponding field equations on dS$_4$, i.e. the quotient of the field solution space with the corresponding gauge symmetry is understood, as discussed in \citep{Higuchi_thesis, Letsios:2023awz, Letsios:partI, Letsios:partII, Higuchi:1986wu, Higuchi:1991tn, RiosFukelman:2023mgq, Higuchi:2025pbc}. For more details on the integer-spin modules and their field-theoretic realisation see, e.g., \citep{Higuchi_thesis,  Penedones:2023uqc, ottoson, schwarz, Basile:2016aen, Hinterbichler:2026xqf, Sengor:2019mbz, Sengor:2022hfx, Sengor:2022kji, RiosFukelman:2023mgq, Botshekananfard:2026cez, Sun:2021thf, Higuchi:2025pbc}, while for the half-odd-integer-spin modules see \citep{Letsios:partI, Letsios:partII, Letsios:2023awz, Letsios:2020twa, ottoson, schwarz, Hinterbichler:2026xqf, Baracco:2026ljd, Higuchi:2025pbc}.
 Each of the discrete series modules $\mathcal{D}_{so(4,1)}(s+1,s)$ with $s =\tfrac{1}{2}, 1,\tfrac{3}{2}, 2,...$ splits into  a direct sum of two irreducible unitarisable discrete series modules, 
\begin{align}
    \mathcal{D}_{so(4,1)}(s+1,s)=  \mathcal{D}^{+}_{so(4,1)}(s+1,s) \oplus  \mathcal{D}^{-}_{so(4,1)}(s+1,s),
\end{align}
corresponding to particles of  helicity $+s$ and $-s$ on dS$_4$, respectively \citep{Higuchi_thesis, Letsios:partI, Letsios:partII, Letsios:2023awz, Letsios:2020twa, Penedones:2023uqc, Hinterbichler:2026xqf}.

\paragraph{Remark 1 (dS Flato-Fronsdal theorem and the spectrum of supersymmetric higher-spin gravity on dS$_4$).}  Due to the interesting fact that the character of the module ${\mathcal{D}}^{\text{CHS-path int}}_{so(4,1)}$ in (\ref{dS_4: 2Rac x Rac}) is the opposite of the character of the module $\widetilde{\mathcal{D}}^{\text{CHS-path int}}_{so(4,1)}$ in (\ref{dS_4: 2Di x Di}) (as we discuss in section \ref{subsec:collection of characters so(d+1,1)} and prove in appendix \ref{app: character of CHS gravity in 3D}), one also straightforwardly finds
\begin{align}
 \left(\mathcal{D}^{\text{dS-Rac}}_{so(4,1)} \otimes  \mathcal{D}^{\text{dS-Rac}}_{so(4,1)} \right)
   \oplus  \left(\mathcal{D}^{\text{dS-Di}}_{so(4,1)} \otimes  \mathcal{D}^{\text{dS-Di}}_{so(4,1)} \right)&\overset{\text{char}}{\cong}   \bigoplus_{s=0,1,2,...} \mathcal{D}_{so(4,1)}\big(s+1,s  \big), \label{dS_4: Di x Di + Rac x Rac}  \\
        \left(\mathcal{D}^{\text{dS-Rac}}_{so(4,1)} \oplus \mathcal{D}^{\text{dS-Di}}_{so(4,1)} \right)\otimes  \left(\mathcal{D}^{\text{dS-Rac}}_{so(4,1)} \oplus \mathcal{D}^{\text{dS-Di}}_{so(4,1)} \right)  &\overset{\text{char}}{\cong} \bigoplus_{s=0,\tfrac{1}{2},1, \tfrac{3}{2},2,...} \mathcal{D}_{so(4,1)}\big(s+1,s  \big)~. \label{dS_4:  (Di+Rac) x (Di+Rac)}
\end{align}
The right-hand side of (\ref{dS_4:  (Di+Rac) x (Di+Rac)}) includes the $so(4,1)$-modules of the linearised spectrum of supersymmetric $\mathcal{N}=2$ higher-spin gravity on dS$_4$ \citep{Lang:2026inn, Sezgin:2012ag, Gelfond:2026hrq, metamorphosis}, while the left-hand side includes $\mathcal{D}^{\text{dS-Rac}}_{so(4,1)} \oplus \mathcal{D}^{\text{dS-Di}}_{so(4,1)} $, i.e. the direct sum of the scalar and spinor dS singleton modules. The unitarity properties of the corresponding theory of supersymmetric higher-spin gravity in Lorentzian signature have not been settled -- according to recent works, they appear to be problematic \citep{Lang:2026inn} or unconventional \citep{Gelfond:2026hrq}, although older works indicate that there are no unitarity issues at all \citep{Hertog:2017ymy}. In any case, it is remarkable that the one-loop-corrected Euclidean path integral of supersymmetric $\mathcal{N}=2$ higher-spin gravity on $S^4$ has a leading contribution that is in agreement with a ``count of states'' interpretation of the sphere path integral \citep{metamorphosis}. Moreover, this sphere path integral is expressed in terms of a ``gluing formula'' involving two copies of a Euclidean path integral of a microscopic theory on $S^3$, thus providing new evidence for the existence of a microscopic dual \citep{metamorphosis}. 


\paragraph{Remark 2 (Symmetrised dS Flato-Fronsdal theorem and representation-theoretic interpretation of the ``gluing'' formula in \citep{metamorphosis}).} \label{remark 2} The symmetrised version of the dS Flato-Fronsdal theorem is found by replacing $\mathcal{D}^{\text{dS-Rac}}_{so(4,1)} \otimes \mathcal{D}^{\text{dS-Rac}}_{so(4,1)}$ with the symmetric tensor-product $\mathcal{D}^{\text{dS-Rac}}_{so(4,1)} \odot \mathcal{D}^{\text{dS-Rac}}_{so(4,1)}$ in eq. (\ref{dS_4: 2Rac x Rac}), which at the level of characters means that we replace the square of the dS singleton character, $  (\chi^{\text{dS-Rac}}_{so(4,1)}(g))^2$, with the expression $  \tfrac{1}{2} \Big((\chi^{\text{dS-Rac}}_{so(4,1)}(g))^2 +\chi^{\text{dS-Rac}}_{so(4,1)}(g^2) \Big) $. In this case, the character fusion rule (\ref{dS_4: 2Rac x Rac}) still holds provided that we keep only even spins $s=0,2,4,...$, i.e. the spectrum of minimal type-A higher-spin gravity on dS$_4$, on the right-hand side. The module of conformal higher-spin gravity $\mathcal{D}_{so(4,1)}^{\text{CHS-path int}}$ on the left-hand side contains only a scalar module in its spectrum and needs no modification (see also eq. (\ref{char so(d+1,1)module TOTAL CHS PATH-INT all d})).
Our symmetrised dS Flato-Fronsdal theorem for the scalar dS singleton can be viewed as a first group-theoretic explanation of the ``gluing'' formula of the $S^4$ path integral of minimal type-A higher-spin gravity in \citep{metamorphosis}, where the symmetrised version of the character identity (\ref{dS_4: 2Rac x Rac}) with $x_1 =1$ was used (letting $x_1=1$ means that we restrict to characters of boost elements $e^{ \mathcal{T} \mathcal{J}_{0\,4}} \in SO(4,1)$ -- see eq.  (\ref{def: group element expon Cartan}) with $d=3$, $x_1=1$). Note that the scalar dS singleton module, as well as the module of conformal higher-spin gravity in eq. (\ref{dS_4: 2Rac x Rac}), were not constructed in \citep{metamorphosis}. Nevertheless, the symmetrised version of the identity (\ref{dS_4: 2Rac x Rac}) (with $x_1 =1$) was crucial in obtaining the ``gluing'' expression for the $S^4$ path integral. Also, note that in the character fusion identity (\ref{dS_4: 2Rac x Rac}) there are two copies of the square of the dS singleton character on the left-hand side, which  agrees with the presence of two copies of the $Sp(N)$ model on $S^3$ in the gluing interpretation of \citep{metamorphosis}. Last, it is worth mentioning that, in the context of AdS/CFT, the $so(3,2)$ character formula associated with the AdS Flato-Fronsdal theorem \citep{FlatoFronsdal1978} provides a group-theoretic explanation of the exact one-loop cancellation in the Euclidean path integral, see \citep{Sun:AdS}.


\paragraph{Remark 3 (dS Flato-Fronsdal theorem at the level of $so(4,1)$-modules and different possibilities).} Note that relations (\ref{dS_4: 2Rac x Rac})-(\ref{dS_4: 2 Di x Rac}) are statements about equality of ``static-patch characters'' (\ref{def: character}); they do not refer to isomorphism of modules on the left-hand and right-hand sides. At the level of fusion of $so(4,1)$-modules, the  ``microscopic side'' (left-hand side) in each of eqs. (\ref{dS_4: 2Rac x Rac})-(\ref{dS_4: 2 Di x Rac}) is non-unitarisable, while the modules on the ``bulk side'' (right-hand side) are unitarisable. Clearly, the $so(4,1)$-modules appearing on the left-hand side cannot be isomorphic to the ones on the right-hand side. Some possible explanations are in order (see also  the discussions in section  \ref{sec: main results non-technical}):
\begin{itemize}
    \item  Although the individual characters displayed on the right-hand  side correspond to modules  that are irreducible and unitarisable,  the character method does not determine whether the modules occur as a direct sum or are linked through non-trivial indecomposable extensions.  Accordingly, one might be tempted to interpret the symbol \(\bigoplus_{s}\) in the weak sense of \citep{BasileBekaertBoulanger2014}, encompassing both direct sums and ``semi-direct sums''.
 However, it is not evident that the character identities (\ref{dS_4: 2Rac x Rac})-(\ref{dS_4: 2 Di x Rac})  admit such an interpretation. In particular, the non-compact generator entering the definition of the ``static-patch characters'' (\ref{def: character}) acts diagonally with real eigenvalues on the singleton tensor-product modules (see section \ref{subsec: scalar dS singleton}), whereas its eigenvalues in a unitary representation must be purely imaginary.

    \item As mentioned in section \ref{sec: main results non-technical}, another possible explanation of our dS Flato-Fronsdal theorem at the level of $so(4,1)$-modules is that the right-hand side of each character fusion identity corresponds to the direct sum of non-unitarisable lowest-weight modules furnished by quasinormal modes on dS$_{4}$. This explanation is consistent with the fact that the ``static-patch character'' of a spin-$s \in \{ 0,1,2,...\}$ unitarisable irreducible $so(4,1)$-module can be expressed as a sum of two characters, where each of these two characters corresponds to a spin-$s$ non-unitarisable lowest-weight $so(4,1)$-module associated with spin-$s$ quasinormal modes on dS$_4$ \citep{Sun:2020sgn}.%
\footnote{This relation between Harish-Chandra characters of unitarisable irreducible spin-$s \in \{ 0,1,2,...\}$ $so(d+1,1)$-modules and quasinormal characters has been shown for all $d+1 \geq 4$ in \citep{Sun:2020sgn}. However, this relation has been established only at the level of restricted boost characters , i.e. for ``static-patch characters'' [eqs. (\ref{def: group element expon Cartan}), (\ref{def: character})] with $x_1 = ...=x_{[d/2]}=1$. It is however conjectured in \citep{Sun:2020sgn} that the relation between Harish-Chandra characters and quasinormal characters holds also for the case where the $x_j$'s are not set to 1.}

\item  Another interesting feature of these identities -- when the right-hand side is interpreted in terms of unitarisable $so(4,1)$-modules -- concerns the notion of trace used in the computation of the characters on each side. On the singleton side, the characters are obtained from ordinary Hilbert-space traces within their respective domains of convergence (see sections \ref{subsec: scalar dS singleton} and \ref{subsec: spinor dS singleton}), whereas on the right-hand side the characters of the unitarisable modules are understood in the distributional sense. In particular, while the exponentiated boost generator is trace class in the appropriate convergence domain in the singleton case (see eq. (\ref{computing Rac character so(d+1,1) using KG})), it is unitary (and hence not trace class) in the case of the unitarisable $so(4,1)$-modules.
This raises the question of whether the character identities reflect a common underlying algebraic structure whose different realisations give rise to $so(4,1)$-modules with different properties of  unitarisability.
\end{itemize}
Given our current data (which consist of character fusion identities), we cannot state our dS Flato-Fronsdal theorem at the level of $so(4,1)$-modules. We leave the explicit study of the module tensor product decomposition for future work. Similar comments apply to the cases with $d+1 \geq 5$ below.

\item For odd $d+1 \in \{ 5,7, ... \}$, we  prove the \textit{dS Flato-Fronsdal theorem} for the scalar dS singleton, i.e. the fusion identity for the ``static-patch character'' (\ref{def: character}) of the scalar singleton module of $so(d+1,1)$ ($\mathcal{D}^{\text{dS-Rac}}_{\,so(d+1,1)}$).  As in the case with $d+1=4$, in the theorem below we refer to known unitarisable $so(d+1,1)$-modules describing fields on dS$_{d+1}$  \citep{Higuchi_thesis, ottoson, schwarz, Penedones:2023uqc}. For convenience, we label these modules using the scaling dimension $\Delta$ and spin $s$ (rather than the $so(d)$ highest weight $\vec{s}$) of the corresponding field on dS$_{d+1}$, as $\mathcal{D}_{so(d+1,1)}(\Delta, s)$. We review the characters of these modules, as well as the characters of other relevant modules, in section \ref{subsec:collection of characters so(d+1,1)}. The $so(d+1,1)$-character of the dS singleton module is computed in section \ref{subsec: scalar dS singleton}.

The \textit{dS Flato-Fronsdal theorem}  for the scalar singleton module of $so(d+1,1)$ with odd $d+1 \in \{ 5,7,...\} $ states:

 \paragraph{Theorem (Scalar dS Flato-Fronsdal theorem for $so(d+1,1)$ with odd $d+1 \in \{ 5,7,...\} $):} 
\begin{align}
 2\left(\mathcal{D}^{\text{dS-Rac}}_{so(d+1,1)} \otimes  \mathcal{D}^{\text{dS-Rac}}_{so(d+1,1)} \right)&\oplus \mathcal{D}^{\text{on-shell CHS}}_{so(d+1,1)}\overset{\text{char}}{\cong}  \bigoplus_{s=0,1,2,...} \mathcal{D}_{so(d+1,1)}\big(d+s-2,s  \big) .\label{dS_d+1: 2Rac x Rac odd d+1}    
\end{align}
This is the dS Flato-Fronsdal theorem for the scalar singleton module of $so(d+1,1)$ in a compact form, which holds for even $d \geq 4$. The formulation of the theorem in terms of ``static-patch characters'', as well as its proof, are given in section \ref{sec: dS Flato-Fronsdal theorem}. Some details concerning our notation and the modules appearing in (\ref{dS_d+1: 2Rac x Rac odd d+1}) are in order.

\noindent  \textbf{Microscopic side.} As in the case with $d+1=4$ above, the microscopic (i.e left-hand) side of (\ref{dS_d+1: 2Rac x Rac odd d+1}) includes two copies of the square of the dS singleton character. This is accompanied by the character of the non-unitarisable $so(d+1,1)$-module of linearised conformal higher-spin gravity \citep{Basile:2018eac, Fradkin:1985am}, $\mathcal{D}^{\text{on-shell CHS}}_{so(d+1,1)}$, in $d$ spacetime dimensions ($d\in \{4,6,...\}$). To be specific, the module $\mathcal{D}^{\text{on-shell CHS}}_{so(d+1,1)}$ is isomorphic to the direct sum of non-unitarisable  irreducible $so(d+1,1)$-modules corresponding to an infinite tower of  ``on-shell Fradkin-Tseytlin fields'' \citep{Basile:2018eac, Fradkin:1985am}
\begin{align}\label{def: spectrum of non-minimal CHS in even d}
    \mathcal{D}^{\text{on-shell CHS}}_{so(d+1,1)} = \bigoplus_{s=0,1,2,...} \mathcal{D}^{\text{on-shell FT}}_{so(d+1,1)}(2-s,s),~~~d =4,6,...~.
\end{align}
For $s=0$, the on-shell%
\footnote{By on-shell we mean that the field equations are satisfied. This is to be contrasted with the case of ``off-shell Fradkin-Tseytlin modules'' corresponding to Fradkin-Tseytlin fields that do not obey the corresponding equations of motion -- see, e.g., \citep{Basile:2018eac, Beccaria:2014jxa}} %
Fradkin-Tseytlin module $\mathcal{D}^{\text{on-shell FT}}_{so(d+1,1)}(2,0)$ is irreducible and corresponds to a conformal scalar with $d-4$ derivatives in its action functional. In the special case $d=4$, this scalar is auxiliary and is omitted from the spectrum in (\ref{def: spectrum of non-minimal CHS in even d}).
For $s \geq 1$, each of the on-shell Fradkin-Tseytlin modules $\mathcal{D}^{\text{on-shell FT}}_{so(d+1,1)}(\Delta=2-s,s)$ is irreducible%
\footnote{For $d =4$ and $s \geq 1$, the on-shell Fradkin-Tseytlin module $\mathcal{D}^{\text{on-shell FT}}_{so(5,1)}(\Delta=2-s,s)$ is understood as a direct sum of two chiral irreducible $so(5,1)$-modules of opposite chirality.} %
and corresponds to the solution space of a totally symmetric conformally invariant rank-$s$ tensor gauge field (quotiented with the corresponding gauge symmetry)  in $d \in \{ 4,6,...~\}$  dimensions. The modules $\mathcal{D}^{\text{on-shell FT}}_{so(d+1,1)}(\Delta=2-s,s)$ with $s \geq 1$ are also realised in the solution space of the generalised Weyl tensors (i.e. field strengths) of the Fradkin-Tseytlin gauge fields in even $d$  dimensions. For each spin $s=1,2,...~$, the corresponding generalised Weyl tensor has $\Delta=2$ and the associated $so(d)$ representation corresponds to the two-row Young diagram $\mathbb{Y}_{s,s}$ \citep{Beccaria:2014jxa, Basile:2018eac} -- see also appendices  \ref{app:reps of so(d)} and \ref{App: Fr-Ts modules as so(d+1,1)}.

\paragraph{Note.} There are also Fradkin-Tseytlin modules that describe conformal spin-$s$ fields in $d$ dimensions (quotiented with the corresponding gauge symmetry) that do \textbf{not} obey their field equations. These are conveniently called ``off-shell Fradkin-Tseytlin modules''  or ``shadow field'' modules \citep{Basile:2018eac, Beccaria:2014jxa}. We denote them by $\mathcal{D}^{\text{off-shell FT}}_{so(d+1,1)}(2-s,s)$. These modules are defined for both even and odd $d \geq 3$. However, for odd $d$, the modules $\mathcal{D}^{\text{off-shell FT}}_{so(d+1,1)}(2-s,s)$ are irreducible, while for even $d$ these modules are reducible (with the exception of the off-shell Fradkin–Tseytlin scalar module for $d=4$), and one can impose the local field equations, also known as spin-$s$ Bach equations, to obtain the irreducible modules $\mathcal{D}^{\text{on-shell FT}}_{so(d+1,1)}(2-s,s)$ -- see \citep{Basile:2018eac, Beccaria:2014jxa} for more details.
%

\noindent  \textbf{Bulk side.} The bulk side (i.e. the right-hand side) of (\ref{dS_d+1: 2Rac x Rac odd d+1}) includes the characters of the unitarisable irreducible modules $\mathcal{D}_{so(d+1,1)}( d+s-2, s)$ (furnished by the propagating modes) of strictly massless higher-spin gauge fields of all spins $s=1,2,...$, as well as the  unitarisable irreducible module $\mathcal{D}_{so(d+1,1)}(d-2, 0)$ of a massive $\Delta=d-2$ scalar on dS$_{d+1}$. These fields correspond to the linearised spectrum of (non-supersymmetric) non-minimal type-A higher-spin gravity on dS$_{d+1}$ \citep{Vasiliev1990, Iazeolla:2007wt, IazeollaSundell2008, Gelfond:2026hrq, Vasiliev2003, Vasiliev2004}.  To be specific, the associated $so(d+1,1)$ modules are%
\footnote{For $d+1=5$, the irreducible module $\mathcal{D}_{so(d+1,1)}(d-2,0) = \mathcal{D}_{so(5,1)}(2,0)$ corresponds to a massive scalar on dS$_5$ in the principal series \citep{ottoson, schwarz} (this corresponds to the case with $F_0=-2$ in \citep{Letsios:partI}). For odd $d+1 \geq 7$, as well as for even $d+1 \geq 6$, the irreducible module $\mathcal{D}_{so(d+1,1)}(d-2,0)$ corresponds to a massive scalar on dS$_{d+1}$ in the complementary series \citep{ottoson, schwarz} (this corresponds to the case with $F_0=-2$ and $\tilde{n}=0$ in \citep{Letsios:partI}). For $d+1=4$, the module $\mathcal{D}_{so(d+1,1)}(d-2,0) = \mathcal{D}_{so(4,1)}(1,0)$ corresponds to a conformally coupled scalar on dS$_4$ in the complementary series \citep{ottoson, schwarz}.}%
:
\begin{align}
   &\bullet \mathcal{D}_{so(d+1,1)}(d-2,0),~\text{massive scalar on dS}_{d+1}, \nonumber\\
   &~~\text{-- unitarisable irreducible module, principal series for}~d+1=5, \nonumber\\
   &~~\text{-- unitarisable irreducible module, complementary series for}~d+1 \geq 6~\label{def: so(odd,1)module (d-2,0)},\\
   &\nonumber\\
   &\bullet \mathcal{D}_{so(d+1,1)}(d+s-2,s),~\text{strictly massless bosonic gauge field on dS}_{d+1}, \nonumber\\
   &~~\text{--}~s=1,2,...~,~(\text{photon, graviton, ..., respectively}),\nonumber\\
   &~~\text{unitarisable irreducible module, type-II exceptional series for $d+1 \geq 5$}~\label{def: so(odd,1)module (d+s-2,s)}.
\end{align}
In the cases with $s \geq 1$ above, the modules $\mathcal{D}_{so(d+1,1)}(d+s-2,s)$ are furnished by the physical modes of the field equations on dS$_{d+1}$, i.e. the quotient of the field solution space with the corresponding gauge symmetry is understood, as discussed in \citep{Higuchi_thesis, Letsios:2023awz, Letsios:partI, Letsios:partII, Higuchi:1986wu, Higuchi:1991tn, RiosFukelman:2023mgq, Higuchi:2025pbc}.
Note that the scalar module $\mathcal{D}_{so(d+1,1)}(d-2,0)$ (\ref{def: so(odd,1)module (d-2,0)}) is in the principal series for $d+1=5$, while it is in the complementary series for both odd and even values of $d+1$ with $d+1 \geq 6$, according to the classifications in \citep{ottoson, schwarz}. Also, note that the spinning type-II exceptional series modules $\mathcal{D}_{so(d+1,1)}(d+s-2,s)$ ($s=1,2,...$) (\ref{def: so(odd,1)module (d+s-2,s)}) are defined for both odd and even values of $d+1$ with $d+1 \geq 5$. 
For details on these modules and their field-theoretic realisation on dS$_{d+1}$ see \citep{Higuchi_thesis, Letsios:partI, Letsios:partII, Letsios:2023awz, Letsios:2020twa, Penedones:2023uqc, ottoson, schwarz, Basile:2016aen}.

\item  For even $d+1 \in \{ 6,8, ... \}$, we prove the \textit{dS Flato-Fronsdal theorem} for the  scalar dS singleton, i.e. the fusion identity for the ``static-patch character'' (\ref{def: character}) of the scalar singleton module of $so(d+1,1)$ ($\mathcal{D}^{\text{dS-Rac}}_{\,so(d+1,1)}$). As in the case with $d+1 \in \{ 5,7,...\}$, in the theorem below we refer to known unitarisable $so(d+1,1)$-modules of fields with scaling dimension $\Delta$ and spin $s$  on dS$_{d+1}$, denoted by $\mathcal{D}_{so(d+1,1)}(\Delta,s)$. We review the characters of these modules, as well as the characters of other relevant modules, in section \ref{subsec:collection of characters so(d+1,1)}. The character of the dS singleton module is computed in section \ref{subsec: scalar dS singleton}.

The \textit{dS Flato-Fronsdal theorem}  for the scalar singleton module of $so(d+1,1)$ with even $d+1 \in \{ 6,8,...\} $ states:

 \paragraph{Theorem (Scalar dS Flato-Fronsdal theorem for $so(d+1,1)$ with even $d+1 \in \{ 6,8,...\} $):} 
\begin{align}
 \left(\mathcal{D}^{\text{dS-Rac}}_{so(d+1,1)} \otimes  \mathcal{D}^{\text{dS-Rac}}_{so(d+1,1)} \right)&\oplus \mathcal{D}^{\text{off-shell CHS}}_{so(d+1,1)}\overset{\text{char}}{\cong}  \bigoplus_{s=0,1,2,...} \mathcal{D}_{so(d+1,1)}\big(d+s-2,s  \big) .\label{dS_d+1: Rac x Rac even d+1}    
\end{align}
This is the dS Flato-Fronsdal theorem for the scalar singleton module of $so(d+1,1)$  in a compact form, which holds for odd $d \geq 5$. We formulate the theorem in terms of ``static-patch characters'', as well as give its proof, in section \ref{sec: dS Flato-Fronsdal theorem}.
Below we give some details concerning our notation and the modules appearing in (\ref{dS_d+1: Rac x Rac even d+1}).

\noindent  \textbf{Microscopic side.} The microscopic side (i.e. the left-hand side) of (\ref{dS_d+1: Rac x Rac even d+1}) has a different structure from the respective microscopic sides in eqs. (\ref{dS_4: 2Rac x Rac}) ($d+1=4$) and (\ref{dS_d+1: 2Rac x Rac odd d+1}) ($d+1 \in \{5,7,... \}$). In particular, the microscopic side of (\ref{dS_d+1: Rac x Rac even d+1}) includes only one copy of the square of the dS singleton character, which is accompanied by the $so(d+1,1)$-character of off-shell linearised conformal higher-spin gravity \citep{Basile:2018eac, Fradkin:1985am}, $\mathcal{D}^{\text{off-shell CHS}}_{so(d+1,1)}$, in odd $d$ dimensions. In particular, the module $\mathcal{D}^{\text{off-shell CHS}}_{so(d+1,1)}$  is given by the direct sum of irreducible $so(d+1,1)$-modules of off-shell Fradkin-Tseytlin fields (also known as ``shadow fields'') \citep{Basile:2018eac, Fradkin:1985am}
\begin{align}\label{def: spectrum of non-minimal CHS in odd d OFFSHELL}
    \mathcal{D}^{\text{off-shell CHS}}_{so(d+1,1)} = \bigoplus_{s=0,1,2,...} \mathcal{D}^{\text{off-shell FT}}_{so(d+1,1)}(2-s,s)~.
\end{align}
The off-shell Fradkin-Tseytlin modules $\mathcal{D}^{\text{off-shell FT}}_{so(d+1,1)}(2-s,s)$ with $s \geq 1$ describe the modules of rank-$s$ totally symmetric tensor gauge fields (quotiented with the corresponding gauge symmetry) that do not obey their field equations in $d$ dimensions. The module $\mathcal{D}^{\text{off-shell FT}}_{so(d+1,1)}(2,0)$ corresponds to a conformal scalar field in $d$ dimensions that does not obey its field equation. The off-shell Fradkin-Tseytlin fields with $s\geq 0$ transform under $so(d+1,1)$ with scaling dimension $\Delta=2-s$, and are defined for both odd and even $d$. However, $\mathcal{D}^{\text{off-shell FT}}_{so(d+1,1)}(2-s,s)$ is irreducible for odd $d$ and reducible for even $d$ (with the exception of $\mathcal{D}^{\text{off-shell FT}}_{so(5,1)}(2,0)$ for $d=4$); see also the discussion in the passage below eq. (\ref{def: spectrum of non-minimal CHS in even d}).
%

\noindent  \textbf{Bulk side.} The bulk side (i.e. the right-hand side) of (\ref{dS_d+1: Rac x Rac even d+1}) has the same structure with the bulk sides in the cases with $d+1 =4$ (\ref{dS_4: 2Rac x Rac})  and $d+1 \in \{5,7,... \}$ (\ref{dS_d+1: 2Rac x Rac odd d+1}). In particular, the bulk side of (\ref{dS_d+1: Rac x Rac even d+1}) includes the characters of the $so(d+1,1)$-modules (\ref{def: so(odd,1)module (d+s-2,s)}) of strictly massless higher-spin gauge fields of all spins $s=1,2,...$  on dS$_{d+1}$, as well as the character of a massive $\Delta=d-2$ scalar field (\ref{def: so(odd,1)module (d-2,0)}) on dS$_{d+1}$. Again, these fields correspond to the linearised spectrum of (non-supersymmetric) non-minimal type-A higher-spin gravity on dS$_{d+1}$ \citep{Vasiliev1990, Iazeolla:2007wt, IazeollaSundell2008, Gelfond:2026hrq, Vasiliev2003, Vasiliev2004}. 

\item For all $d+1 \geq 4$, we show that the \textit{dS Flato-Fronsdal theorem} for the  scalar singleton module of $so(d+1,1)$ can be expressed as:
\begin{align}\label{dS_d+1: Rac x Rac any d+1}
 \left(\mathcal{D}^{\text{dS-Rac}}_{so(d+1,1)} \otimes  \mathcal{D}^{\text{dS-Rac}}_{so(d+1,1)} \right)&\oplus \mathcal{D}^{\text{off-shell CHS}}_{so(d+1,1)}\overset{\text{char}}{\cong}  \bigoplus_{s=0,1,2,...} \mathcal{D}_{so(d+1,1)}\big(d+s-2,s  \big) .  
\end{align}
This is a version of the dS Flato-Fronsdal theorem for the scalar singleton module of $so(d+1,1)$ in a compact form, which holds for all $d \geq 3$.
We formulate the theorem in terms of ``static-patch characters'', as well as give its proof, in section \ref{sec: dS Flato-Fronsdal theorem}. 

The microscopic side (i.e. the left-hand side) of (\ref{dS_d+1: Rac x Rac any d+1}) includes only one copy of the square of the dS singleton character, which is accompanied by the $so(d+1,1)$-character of off-shell linearised conformal higher-spin gravity \citep{Basile:2018eac, Fradkin:1985am}, $\mathcal{D}^{\text{off-shell CHS}}_{so(d+1,1)}$, in $d \geq 3$ dimensions.

\textbf{Note.} The module $\mathcal{D}^{\text{off-shell CHS}}_{so(d+1,1)}$ can be defined for all $d+1 \geq 4$ as shown in eq. (\ref{def: spectrum of non-minimal CHS in odd d OFFSHELL}). For even $d \geq 4$, each of the off-shell Fradkin-Tseytlin modules on the right-hand side of (\ref{def: spectrum of non-minimal CHS in odd d OFFSHELL}) is reducible (except for the off-shell Fradkin–Tseytlin scalar module for $d=4$) \citep{Beccaria:2014jxa, Basile:2018eac}, and one can instead work with the irreducible on-shell Fradkin-Tseytlin modules, as in (\ref{def: spectrum of non-minimal CHS in even d}).%
\footnote{For $d=4$, the spin-0 on-shell Fradkin-Tseytlin module is trivial -- the scalar field in the spectrum (\ref{def: spectrum of non-minimal CHS in even d})  is auxiliary. In this case, the spectrum (\ref{def: spectrum of non-minimal CHS in even d}) starts from $s=1$.} %
 Thus, for even $d\geq 4$, the version (\ref{dS_d+1: 2Rac x Rac odd d+1}) of the dS Flato-Fronsdal theorem seems more natural to use relative to (\ref{dS_d+1: Rac x Rac any d+1}). However, for odd $d \geq 3$, each of the off-shell Fradkin-Tseytlin modules on the right-hand side of (\ref{def: spectrum of non-minimal CHS in odd d OFFSHELL}) is irreducible, which makes version (\ref{dS_d+1: Rac x Rac any d+1})  of the dS Flato-Fronsdal theorem natural to use. Moreover, for $d=3$, another version of the dS Flato-Fronsdal theorem that is natural to use (since it is directly applicable to the sphere path integral analysis of \citep{metamorphosis}) is the one in (\ref{dS_4: 2Rac x Rac}) where the microscopic side contains the ``path-integral character'' of conformal higher-spin gravity in 3 dimensions. See also the note below eq. (\ref{char so(d+1,1)module TOTAL CHS PATH-INT all d}), as well as remark \ref{remark 2}.
\end{enumerate}


\paragraph{Remark 4 (dS anti-singletons and their possible role in the dS Flato-Fronsdal theorem).} In the present paper, we focus on the singleton modules of $so(d+1,1)$, $\mathcal{D}^{\text{dS-Rac}}_{so(d+1,1)}$ and $\mathcal{D}^{\text{dS-Di}}_{so(d+1,1)}$, in the main text. However, as in the case of $so(d,2)$, in addition to the singleton modules of $so(d+1,1)$, we can also define the anti-singleton modules of $so(d+1,1)$, $\mathcal{D}^{\text{dS-}\overline{\text{Rac}}}_{so(d+1,1)}$ and $\mathcal{D}^{\text{dS-}\overline{\text{Di}}}_{so(d+1,1)}$. Details on the dS anti-singletons are given in appendix \ref{app:dS anti-singleton}. Currently, our understanding of the dS Flato-Fronsdal theorem relies on character fusion identities [eqs. (\ref{dS_4: 2Rac x Rac})-(\ref{dS_4: 2 Di x Rac}), (\ref{dS_d+1: 2Rac x Rac odd d+1}), (\ref{dS_d+1: Rac x Rac even d+1}), (\ref{dS_d+1: Rac x Rac any d+1})]; as mentioned earlier, we do not have a full understanding concerning the decomposition of the tensor square of dS singletons at the level of $so(d+1,1)$-modules.  In particular, the relation (\ref{dS rac character related to dS anti-Rac}) between the characters of the scalar dS singleton and  scalar dS anti-singleton makes it possible for the dS anti-singleton to appear in the dS Flato-Fronsdal theorem at the level of $so(d+1,1)$-modules. To be specific, the character of the scalar dS anti-singleton is equal to $(-1)^{d+1}$ times the character of the scalar dS singleton. Thus, for odd $d \geq 3$, we have the following equality at the level of ``static-patch characters'':
$$\mathcal{D}^{\text{dS-Rac}}_{so(d+1,1)} \otimes \mathcal{D}^{\text{dS-Rac}}_{so(d+1,1)}  \overset{\text{char}}{\cong}  \mathcal{D}^{\text{dS-Rac}}_{so(d+1,1)} \otimes \mathcal{D}^{\text{dS-}\overline{\text{Rac}}}_{so(d+1,1)}\overset{\text{char}}{\cong}  \mathcal{D}^{\text{dS-}\overline{\text{Rac}}}_{so(d+1,1)} \otimes \mathcal{D}^{\text{dS-}\overline{\text{Rac}}}_{so(d+1,1)}.$$
For all $d \geq 3$, we have the following equality at the level of ``static-patch characters'':
$$\mathcal{D}^{\text{dS-Rac}}_{so(d+1,1)} \otimes \mathcal{D}^{\text{dS-Rac}}_{so(d+1,1)}  \overset{\text{char}}{\cong}  \mathcal{D}^{\text{dS-}\overline{\text{Rac}}}_{so(d+1,1)} \otimes \mathcal{D}^{\text{dS-}\overline{\text{Rac}}}_{so(d+1,1)}~.$$
Here, the products of dS singleton and dS anti-singleton characters are understood as products of the analytically continued character expressions.

\paragraph{What is not addressed in this paper.} In the case of the scalar singleton module of $so(d+1,1)$, we do not discuss the dS Flato-Fronsdal theorem for $d+1 \leq 3$.
In the case of the spinor singleton module of ${so(d+1,1)}$, we do not discuss the dS Flato-Fronsdal theorem for $d+1 \leq3$ and $d+1 \geq 5$. Also, the dS Flato-Fronsdal theorem presented in this paper is established only at the level of ``static-patch characters'' (\ref{def: character}) of $so(d+1,1)$, not at the level of $so(d+1,1)$-modules. An extension of the theorem at the level of $so(d+1,1)$-modules is hoped to be relevant to proposals for the microscopic Hilbert space of higher-spin gravity on dS$_{d+1}$, such as the one put forward for $d=3$ in \citep{Anninos:2017eib}.   We leave the task of addressing these open problems for future work.

\subsection{Structure of the paper}

The rest of the paper is structured as follows.

\paragraph{In section \ref{sec: background on geom and kill vecs},} we present the relevant background material, including the characters of $so(d,2)$- and $so(d+1,1)$-modules and their analytic continuation relations. 

\paragraph{In sections \ref{sec: scalar} and \ref{sec: spinor},} we construct the scalar and spinor singleton modules of $so(d+1,1)$, respectively, in terms of field modes on {dS}$_d$ and compute their characters.

\paragraph{In section \ref{sec: dS Flato-Fronsdal theorem},} we prove the various character fusion identities that constitute our dS Flato–Fronsdal theorem. 

\paragraph{In section \ref{sec: outlook},} we discuss open questions and future research directions and reflect on the interplay between quantum de Sitter space and mathematics.

The paper contains five appendices. 

\paragraph{In appendix \ref{Appendix: spinor conventions},} we collect our notation and conventions. 

 \paragraph{In appendix \ref{app: character of CHS gravity in 3D},} we identify the $so(4,1)$-modules underlying the “path-integral characters” of conformal higher-spin gravity in three dimensions. We construct these modules explicitly in terms of mode solutions of towers of scalar fields on {dS}$_3$ and derive their characters directly from our mode construction.
We also present a version of the dS Flato-Fronsdal theorem involving the “path-integral characters” for all $d\geq3$.

\paragraph{In appendix \ref{App: Fr-Ts modules as so(d+1,1)},} we explain how the on-shell Fradkin-Tseytlin modules can be viewed as \(so(d+1,1)\)-modules rather than $so(d,2)$-modules.

\paragraph{In appendix \ref{app:reps of so(d)},} we review some useful properties of $so(d)$-representations and introduce the relevant Young diagram notation. 

\paragraph{In appendix \ref{app:dS anti-singleton},} we construct the scalar dS anti-singleton module.

\section{Background material}\label{sec: background on geom and kill vecs}





	\subsection{Conformal Killing vectors of de Sitter spacetime}

    The $d$-dimensional de Sitter spacetime (dS$_{d}$) has $d(d+1)/2$ Killing vectors, $\xi^{\mu}$,   satisfying the Killing equation
	\begin{align}   \label{Killing equation dSD}
		\nabla_{\mu}  \xi_{\nu}   + \nabla_{\nu}   \xi_{\mu}  =  0.
	\end{align}
	These generate the isometry  algebra of dS$_{d}$, $so(d,1)$, with Lie bracket given by the Lie derivative. Also, dS$_{d}$ has $d+1$ ``genuine'' conformal Killing vectors (i.e. non-isometric conformal Killing vectors), $V^{\mu}$, satisfying 
	\begin{align}\label{CKV equation dSD}
		\nabla_{\mu}  V_{\nu} + \nabla_{\nu}  V_{\mu}= g^{(\text{dS})}_{\mu \nu}~\frac{2\,\nabla^{\alpha}    V_{\alpha}}{d}
	\end{align}
	with $\nabla^{\alpha}    V_{\alpha} \neq 0$. The  Lie algebra of dimension $(d+1)(d+2)/2$ generated by the conformal Killing vectors (i.e. Killing vectors and genuine conformal Killing vectors) of dS$_{d}$ is isomorphic to the conformal algebra $so(d,2)$.%
    \footnote{For $d=2$, the conformal Killing algebra is infinite-dimensional. In this case, throughout the paper we restrict attention to its finite-dimensional $so(2,2)$ subalgebra.} %
    The $so(d,2)$ commutation relations are expressed in terms of conformal Killing vectors as 
	\begin{align} \label{algebra of CKVs}
		& [\xi, \xi'  ]^{\mu} = \pounds_{\xi} \xi^{'\mu},~~~~ [\xi, V  ]^{\mu} = \pounds_{\xi} V^{\mu}, ~~~~ [V, V'  ]^{\mu} = \pounds_{V} V^{'\mu}, 
	\end{align}
	where $\pounds$ is the Lie derivative, the vectors $\xi^{\mu}$ and $\xi^{'\mu}$ are any two Killing vectors, while $V^{\mu}$ and $V^{'\mu}$ are any two genuine conformal Killing vectors. The vector $\pounds_{\xi}V^{\mu}$ is a genuine conformal Killing vector, while $\pounds_{V}V^{'\mu}$ is a Killing vector. We will refer to the $d+1$ independent conformal Killing vectors (which can be expressed as gradients (\ref{V=nabla phi}))  that complement the Killing vectors in the conformal algebra $so(d,2)$, as the “genuine” conformal Killing vectors.

	It is known that each  genuine conformal Killing vector of dS$_{d}$ can be expressed as the gradient of a scalar function 
	\begin{align}\label{V=nabla phi}
		V_{\mu}= \nabla_{\mu} K_{V},
	\end{align}
	with 
	{\begin{align}
			& \nabla_{\mu} \nabla_{\nu}K_{V} =  - g^{(\text{dS})}_{\mu \nu}~K_{V}.\label{properties of phi 1} 
	\end{align}}
	There are $d+1$ such independent functions $K_{V_{(0)}}, ...,K_{V_{(d)}}$, and thus, $d+1$ independent genuine conformal Killing vectors $V_{(0)}^\mu,~...,~V_{(d)}^\mu$. The scalar functions satisfy $$-(K_{V_{(0)}})^{2}+ \sum_{A=1}^{d} (K_{V_{(A)}})^{2}=1.$$ 
     (We use units in which the de Sitter radius is equal to 1.)
	The explicit expressions for these scalar functions coincide with the expressions for the embedding space coordinates for dS$_{d}$ realised as a hyperboloid in $(d+1)$-dimensional Minkowski space -- see, e.g., \citep{Letsios:2023awz, Farnsworth:2024iwc}.

\subsection{From $so(d,2)$ to  $so(d+1,1)$ and more on conformal Killing vectors} \label{subsec: anal cont so(d,2) --> so(d+1,1)}

Our construction of the scalar singleton (section \ref{sec: scalar}) and spinor singleton (section \ref{sec: spinor}) modules of $so(d+1,1)$  makes use of complex mode solutions of the conformally coupled scalar and massless spinor, respectively, on dS$_d$. The corresponding field equations naturally enjoy invariance under infinitesimal dS isometries, $so(d,1)$, as well as conformal isometries $so(d,2)$. However, the same equations also enjoy invariance under $so(d+1,1)$. For later convenience, let us give some details on how the generators of $so(d,2)$ can be ``analytically continued'' to generators of $so(d+1,1)$, which will be central to our definition of the dS singleton modules.

\paragraph{  $\bm{so(d,2)}$ and its $\bm{so(d,1)}$ subalgebra.} The Lie algebra $so(d,2)$ has $(d+2)(d+1)/2$ generators
    \begin{align} \label{def: abstract so(d,2) generators}
       J_{A'\,B'}= -J_{B'\,A'},~ \text{where}~~ A',B' = -1,0,1,...,d .
    \end{align}
     The $so(d,2)$ commutation relations are
	\begin{align}\label{abstract so(d,2) com relnts}
		[J_{A'\,B'}~,~J_{C'\,D'} ] = (H_{B'C'} ~J_{A'\,D'} +H_{A'
			D'}~J_{B'\,C'})- (A'\leftrightarrow B') ,
	\end{align}
	where we have introduced the metric
    \begin{align}
H_{A'B'}=diag(-1,-1,\underset{d~\text{times}}{~~1,1,...,1})  ~,
    \end{align}
    with $H_{-1\,\,-1}=H_{0\,\,0}=-1$, and $H_{1\,\,1}=H_{2\,\,2}=...=H_{d~d}=+1$. Primed indices run from $-1$ to $d$. We let unprimed indices ($A,B,...$) run from $0$ to $d$, and thus, the $d(d+1)/2$ generators $J_{A\,B}=-J_{B\,A}$ form the algebra $so(d,1)$. For later convenience, we can express the $so(d,2)$ commutation relations as
    \begin{align}
		&[{J}_{-1\,\,B},{J}_{C\,\,D} ] = {H}_{B\,C} ~{J}_{-1\,\,D} - {H}_{B\,
			D}~{J}_{-1\,\,C} ,\nonumber \\
		&[{J}_{-1\,\,B},{J}_{-1\,\,D} ] = - H_{-1\,\,-1} ~{J}_{B\,\,D} , \nonumber
		\\
		&[{J}_{A\,\,B},{J}_{C\,\,D} ] = ({H}_{BC} {J}_{A\,\,D} +{H}_{A
			D} {J}_{B\,\,C})- (A \leftrightarrow B),~~~A,B,C,D=0,1,...,d~.
	\end{align}

    \paragraph{(Conformal) Killing vectors on dS$_d$ and $so(d,2)$ generators.}
    The  generators of $so(d,1)$, $J_{AB}$, are identified with the  Killing vectors $\xi^\mu$ (\ref{Killing equation dSD}) of dS$_{d}$. 
    In order to make clear which generator  $J_{A\,B}$ corresponds to each Killing vector $\xi^\mu$, we will often denote Killing vectors by $\xi^{\mu}_{(AB)} \equiv   -\xi^{\mu}_{(BA)} $. The other $d+1$ generators  of $so(d,2)$, $J_{-1\,A}$ ($A=0,...,d$), are identified with the $d+1$ genuine conformal Killing vectors $V^{\mu}$ (\ref{V=nabla phi}) of dS$_{d}$. Again, for reasons of clarity,  we will often denote by $V_{(A)}^{\mu}$ the genuine conformal Killing vector that corresponds to the generator $J_{-1\,A}$ ($A=0,...,d$).

The $so(d,2)$ commutation relations of conformal Killing vectors $\xi,\xi',V$ and $V'$  (\ref{algebra of CKVs}) on dS$_d$ can be brought into the canonical form (\ref{abstract so(d,2) com relnts}). In particular, let us denote all conformal Killing  vectors of dS$_d$ (i.e. Killing vectors (\ref{Killing equation dSD}) and genuine conformal Killing vectors (\ref{V=nabla phi})) by $K^{\mu}_{(A'B')} \equiv -K^{\mu}_{(B'A')}$, labelled by $A',B'=-1,0,1,...,d$. Making the identifications $K_{(-1A)}^{\mu}= V^{\mu}_{(A)}$  and $K_{(BC)}^{\mu}= \xi^{\mu}_{(BC)}$ ($A,B,C=0,1,...,d$), we express the commutation relations (\ref{algebra of CKVs})  as
\begin{align}
    [K_{(A'B')},~K_{(C'D')} ]^{\mu} = \pounds_{K_{(A'B')}} K_{(C'D')}^{\mu} = (H_{B'C'} ~K_{(A'D')}^{\mu} +H_{A'
			D'}~K_{(B'C')}^{\mu})- (A'\leftrightarrow B'),
\end{align}
in agreement with (\ref{abstract so(d,2) com relnts}).
	\paragraph{Analytically continuing $\bm{so(d,2)}$ to $\bm{so(d+1,1)}$.} The   generators of $so(d,2)$, $J_{-1\,A}$ and $J_{B\,C}$ ($A,B,C =0,...,d$), can be ``analytically continued'' to  the generators of $so(d+1,1)$, which we denote by $\mathcal{J}_{d+1\,\,A}$ and $\mathcal{J}_{B\,C}$ ($A,B,C =0,...,d$). The analytic continuation is achieved by making the following replacements%
    \footnote{This is similar to the well-known ``analytic continuation'' of $so(D+1)$ to $so(D,1)$, see e.g. \citep{schwarz, Higuchi_thesis, Higuchi:1986wu}.}
	%
	\begin{align}\label{def: anal con so(d,2) -> so(d+1,1)}
		&J_{-1\,\,A} \rightarrow~ -i \mathcal{J}_{d+1\,\,A}, \nonumber\\
		&J_{B\,C} \rightarrow \mathcal{J}_{B\,C},~~~~~~~~~~A,B,C=0,1,...,d\,.
	\end{align}
	That is, the generators $J_{-1\,\,A}$ are replaced by $-i \mathcal{J}_{d+1\,\,A}$, while  
	the generators of $so(d,1)$, ${J}_{B\,C}$, are replaced by $\mathcal{J}_{B\,C}$.%
    \footnote{In practice, the generators of $so(d,1)$ remain the same, but for convenience we denote them by $\mathcal{J}_{B\,C}$ instead of ${J}_{B\,C}$ to indicate that $so(d,1)$ is viewed as a subalgebra of $so(d+1,1)$ (rather than a subalgebra of $so(d,2))$.} %
    Note that one is free to choose $+i \mathcal{J}_{d+1\,\,A}$ as a sign convention instead of $-i \mathcal{J}_{d+1\,\,A}$  in eq. (\ref{def: anal con so(d,2) -> so(d+1,1)}). The analytically continued generators in (\ref{def: anal con so(d,2) -> so(d+1,1)}) satisfy the $so(d+1,1)$ commutation relations 
	\begin{align}\label{abstract so(d+1,1) com relnts}
		&[\mathcal{J}_{d+1\,\,B},~\mathcal{J}_{C\,E} ] = \mathcal{H}_{B\,\,C} ~\mathcal{J}_{d+1\,\,E} - \mathcal{H}_{B\,\,
			E} ~\mathcal{J}_{d+1\,\,C}, \nonumber \\
		&[\mathcal{J}_{d+1\,\,B},~\mathcal{J}_{d+1\,\,E} ] = - \mathcal{H}_{d+1\,\,d+1} ~\mathcal{J}_{B\,\,E} , \nonumber
		\\
		&[\mathcal{J}_{A\,\,B},~\mathcal{J}_{C\,\,E} ] = (\mathcal{H}_{B\,\,C}~ \mathcal{J}_{A\,\,E} +\mathcal{H}_{A\,\,
			E} ~\mathcal{J}_{B\,\,C})- (A \leftrightarrow B) ,
	\end{align}
	($A,B,C,E = 0,...,d$), where we have introduced the metric of ($d+2$)-dimensional Minkowski spacetime with 
$\mathcal{H}_{1\,1}=...=\mathcal{H}_{d+1\,\,d+1}=1$ and $\mathcal{H}_{0\,0}=-1$.


	\subsection{Global coordinates on dS$_{d}$ }
    
    Our construction of the scalar and spinor dS singleton modules (sections \ref{subsec: scalar dS singleton} and \ref{subsec: spinor dS singleton}, respectively) will be given in terms of mode solutions on global dS$_d$. 
    Thus, for later convenience, let us introduce the global coordinates for dS$_{d}$. The  line element in these coordinates is given by
	\begin{equation} \label{global dSd_metric}
		ds^{2}=g^{(\text{dS})}_{\mu \nu}~dx^\mu dx^{\nu}=-dt^{2}+\cosh^{2}{t} \,d\Omega^{2}_{(d-1)},~~~ t \in \mathbb{R},
	\end{equation}
	where $ds^2$ and $g^{(\text{dS})}_{\mu \nu}$ are dimensionless, and so is $dx^\mu$ (the de Sitter radius has been set to one) , while $d\Omega^{2}_{(d-1)}$ is the line element of the unit $S^{d-1}$. This can be parametrised as
	\begin{align}\label{S^(d-1)_metric}
		&d\Omega^{2}_{(d-1)} = d\theta_{d-1}^2 + \sin^{2}\theta_{d-1}  ~d\Omega^{2}_{(d-2)} ,~~~0 \leq \theta_{d-1} \leq \pi,~~~(d=3,4,...) \nonumber \\
	& d\Omega_{(1)}^2 \equiv d \varphi^2,~~0 \leq \varphi \leq 2 \pi.
	\end{align}
	We use the following notation for a point on $S^{d-1}$: $\bm{\theta_{d-1}} \equiv (\theta_{d-1},...,\theta_2, \varphi)$. We also have
    \begin{align}
        \sqrt{-g^{(\text{dS})}} = \cosh^{d-1}{t}~\sqrt{\tilde{g}}~,
    \end{align}
    where $g^{(\text{dS})}$ is the determinant of the dS$_d$ metric and $\tilde{g}$ is the determinant of the $S^{d-1}$ metric.
    
    For later convenience, let us also give the explicit expression for the boost Killing vector $\xi^{\mu}_{(0d)}$ and the genuine conformal Killing vector $V^{\mu}_{(0)}$ on global dS$_{d}$:
	\begin{align}\label{dS boost}
		\xi_{(0\,d)}\equiv \xi^{\mu}_{(0\,d)} \partial_{\mu} = \cos{\theta}_{d-1}\, \frac{\partial}{\partial t} - \tanh{t} ~\sin{\theta}_{d-1}\, \frac{\partial}{\partial {\theta_{d-1}}},
	\end{align}
	\begin{align}\label{dS dilation conf}
		V_{(0)}^{\mu} = \partial^{\mu}\sinh{t} ~~~~~(\text{i.e.}~~~~V^{t}_{(0)}=-\cosh{t},~~~V^{\theta_{d-1}}_{(0)}=....=V^{\theta_{2}}_{(0)}=V^{\varphi}_{(0)}=0).
	\end{align}
	Moreover, the $S^1$ in (\ref{S^(d-1)_metric}) has a unique Killing vector (this is also a Killing vector of dS$_d$), which generates a $so(2)$ subalgebra of $so(d,1)$,
	\begin{align}\label{so(2) rotation Kil vec}
		\xi_{(2\,1)}\equiv \xi_{(2\,1)}^\mu \partial_\mu = \frac{\partial}{\partial \varphi}.
	\end{align}

From the perspective of the algebra of conformal isometries of dS$_d$, $so(d,2)$ (\ref{abstract so(d,2) com relnts}), the vectors $\xi_{(0d)}^\mu$ (\ref{dS boost}) and $V_{(0)}^\mu$ (\ref{dS dilation conf}) correspond to the $so(d,1) \subset so(d,2)$ generator  $J_{0\,d}$ and to the  ``conformal energy'' generator $J_{-1\,0}$, respectively.  The Killing vector  $\xi_{(2\,1)}$ (\ref{so(2) rotation Kil vec}) corresponds to the $so(2) \subset so(d,2) $ generator $J_{2\,1}$.

From the perspective of the ``analytically continued'' algebra of conformal isometries of dS$_d$, $so(d+1,1)$ (\ref{abstract so(d+1,1) com relnts}), the real Killing vector $\xi_{(0\,d)}^\mu$  and the imaginary genuine conformal Killing vector $i V_{(0)}^\mu$  correspond to the generators  $\mathcal{J}_{0\,\,d}$ and  $\mathcal{J}_{d+1\,\,0} = -\mathcal{J}_{0\,\,d+1}$, respectively (see (\ref{def: anal con so(d,2) -> so(d+1,1)})  and (\ref{abstract so(d+1,1) com relnts})). The Killing vector (\ref{so(2) rotation Kil vec}) corresponds to the $so(2) \subset so(d+1,1) $ generator $\mathcal{J}_{2\,1}$.

	%
	%
	%
	
	\subsection{Useful characters of $so(d+1,1)$-modules and $so(d,2)$-modules}\label{subsec:collection of characters so(d+1,1)}

    \paragraph{Preliminaries for $so(d+1,1)$-characters (\ref{def: character}).} Here we present  characters of $so(d+1,1)$-modules ($d+1 \geq 4$) that will be useful in proving the de Sitter Flato-Fronsdal theorem. The characters we are interested in are ``static-patch characters'' (\ref{def: character}), i.e. they refer to group elements $g$ of the form (\ref{def: group element expon Cartan}) which are obtained by exponentiating the ``static-patch Cartan subalgebra'' of $so(d+1,1)$.
     We will often make explicit the dependence of the character $\chi^{\mathcal{D}}_{so(d+1,1)}(g ) $ (\ref{def: character}) on $e^{\mathcal{T}},x_1,...,x_{[d/2]}$ by writing
\begin{align}
\chi^{\mathcal{D}}_{so(d+1,1)}(g ) \equiv \chi^{\mathcal{D}}_{so(d+1,1)}(e^{ \mathcal{T}},x_1,...,x_{[d/2]} ). 
 \end{align}
Unless otherwise stated, the characters (\ref{def: character}) of the \textbf{unitarisable} $so(d+1,1)$-modules \textbf{of interest} in this paper are invariant under the replacement $\mathcal{T}\to-\mathcal{T}$ (these characters are given below in this subsection). In particular, for odd $d$, this follows directly from the invariance of the characters under group conjugation. To be specific, conjugating the group element $g$ (\ref{def: group element expon Cartan}) as
$$e^{\pi~\mathcal{J}_{d\,\,d+1}}~g~e^{-\pi~\mathcal{J}_{d\,\,d+1}},$$ 
we find that the sign of $\mathcal{T}$ is reversed, while all  angular variables $x_j$ remain unchanged (for odd $d$). For even $d$, conjugation by the same rotation not only reverses the sign of $\mathcal{T}$ but also sends $x_{d/2}$ to $x_{d/2}^{-1}$. However, the characters of the unitarisable $so(d+1,1)$-modules  under consideration in the present paper are invariant under $x_{d/2} \to x_{d/2}^{-1}$. Thus, for both even and odd $d$, the dependence of these characters on $e^{\mathcal{T}}$ can equivalently be expressed as a dependence on \(e^{-|\mathcal{T}|}\) (or on \(e^{+|\mathcal{T}|}\)).

     For later convenience, let us also define the following function of $z,x_1,...,x_{[d/2]}$:
\begin{align}\label{def: useful function P_d so(d+1,1)}
   \mathcal{P}_{d}(z,x_1,...,x_{[d/2]})= \frac{1}{(1-z)^{d-2 \left[{d}/{2} \right]}} \prod_{k=1}^{[d/2]} \frac{1}{(1-z\,x_{k})(1 - z \,x^{-1}_k)}~,
\end{align}
where $z \in \{ e^{\mathcal{T}}, e^{-\mathcal{T}}, e^{|\mathcal{T}|}, e^{-|\mathcal{T}|} \}$. When the function $\mathcal{P}_d$ is used in this paper we will specify the form of $z$ explicitly (whenever the expression is well-defined, $z$ may also be taken to be a complex variable). Note also that
\begin{align}\label{INVERSION of useful function P_d}
    \mathcal{P}_{d}(z^{-1},x_1,...,x_{[d/2]}) =~(-z)^d~\mathcal{P}_{d}(z,x_1,...,x_{[d/2]}).
\end{align}

  \paragraph{Preliminaries for $so(d,2)$-characters.} We will also make use of characters of $so(d,2)$-modules which we will analytically continue to $so(d+1,1)$ when necessary. In particular, we are interested in characters of group elements $g' \in SO(d,2)$%
\footnote{In the case of spinorial representations we have $g' \in Spin(d,2)$.} %
of the form 
\begin{align}\label{def: group element expon Cartan SO(d,2)}
   g'= e^{ {J}_{-1\,0}~T}~\prod_{j=1}^{[{d}/{2}]}x_j^{~i\,{J}_{2j-1\,\,\,2j}},~~T\in \mathbb{R},~x_j \in U(1) ,
\end{align}
where ${J}_{2j-1\,\,\,2j}$ are the Cartan generators of $so(d)$,
 akin to the $SO(d+1,1)$ group elements in eq. (\ref{def: group element expon Cartan}).
 For a given $so(d,2)$-module $\mathcal{D}'$, the associated  character $\chi^{\mathcal{D}'}_{so(d,2)}$ is formally given by the trace
 \begin{align}\label{def: character SO(d,2)}
\chi^{\mathcal{D}'}_{so(d,2)}(g' ) =  \text{Tr}_{\mathcal{D}'} ( g'  ).
 \end{align}
As in the case of $so(d+1,1)$-characters (\ref{def: character}) of infinite-dimensional unitarisable modules discussed above, the characters of the infinite-dimensional unitarisable modules of $so(d,2)$ are understood in a distributional sense (Harish-Chandra characters). With our conventions for the generators, the characters of lowest-weight $so(d,2)$-modules are expressed in terms of $e^{i\,T}$.%
\footnote{According to our conventions, the characters of highest-weight $so(d,2)$-modules are expressed in terms of $e^{-i\,T}$.} %
These characters can be obtained by first evaluating the trace (\ref{def: character SO(d,2)}) for $T+ i\epsilon$ (with $\epsilon>0$), for which the trace converges absolutely, and then taking the limit $\epsilon\to0^+$ in a distributional sense.

We will often make explicit the dependence of the character (\ref{def: character SO(d,2)}) on $e^{i\,T},x_1,...,x_{[d/2]}$ by writing
\begin{align}
\chi^{\mathcal{D}'}_{so(d,2)}(g' ) \equiv \chi^{\mathcal{D}'}_{so(d,2)}(e^{i \,T},x_1,...,x_{[d/2]} ). 
 \end{align}
Akin to eq. (\ref{def: useful function P_d so(d+1,1)}), it is useful to define the following function of $e^{ i\,T},x_1,...,x_{[d/2]}$:
\begin{align}\label{def: useful function P'_d so(d,2)}
   P_{d}(e^{ i\,T},x_1,...,x_{[d/2]})= \frac{1}{(1-e^{ i\,T})^{d-2 \left[{d}/{2} \right]}} \prod_{k=1}^{[d/2]} \frac{1}{(1-e^{ i\,T}\,x_{k})(1 - e^{ i\,T} \,x^{-1}_k)}~.
\end{align}
For later convenience, we also note that
\begin{align}\label{relating P_d and P_d'}
   P_d(e^{i\,T}, x_1,...,x_{[d/2]})\Big|_{T \to \, i \,|\mathcal{T}|}  = \mathcal{P}_d(e^{-|\mathcal{T}|},x_1,...,x_{[d/2]}) ~,
\end{align}
 where $\Big|_{T \to \, i\, |\mathcal{T}|}$ denotes the replacement of $T$ by $ i\, \,|\mathcal{T}|$.


    \subsubsection{Characters for $\bm{d=3}$}

    $$\bm{so(4,1)}$$
  \paragraph{Characters of massless fields in the linearised higher-spin gravity spectrum on dS$_4$.} The $so(4,1)$-modules in the linearised spectrum of non-minimal (non-supersymmetric) higher-spin gravity on dS$_4$ correspond to  a conformally coupled scalar and a strictly massless spin-$s$  gauge field of each spin $s =1,2,...~$ \citep{IazeollaSundell2008, Iazeolla:2007wt, Gelfond:2026hrq, Lang:2026inn}.
  {This spectrum of fields refers to both type-A and type-B non-minimal higher-spin gravity  on dS$_4$. This is not the case for the spectrum of type-A vs type-B higher-spin gravity on AdS$_4$; although the $s \geq 1$ fields are the same for both type-A and type-B theories on AdS$_4$, the conformally coupled scalar has $\Delta=1$ in the former and $\Delta=2$ in the latter. These two scalar fields on AdS$_4$ correspond to inequivalent $so(3,2)$-modules. However, in the dS case, the $so(4,1)$-module of the conformally coupled scalar on dS$_4$ with $\Delta=1$ is isomorphic to the one with $\Delta=2$ \citep{Higuchi_thesis, Higuchi:1986wu}.} %
  The linearised spectrum of the supersymmetric version of higher-spin gravity on dS$_4$ \citep{Gelfond:2026hrq, Sezgin:2012ag, metamorphosis, Lang:2026inn} contains the aforementioned integer-spin $so(4,1)$-modules of the non-supersymmetric theory, as well as the $so(4,1)$-modules  of a massless spinor and a strictly massless spin-$s$  fermionic gauge field of each spin $s =\tfrac{3}{2}, \tfrac{5}{2},...~$ on dS$_4$.

  The characters $\chi_{so(4,1)}^{(\Delta, s)}(e^{-|\mathcal{T}|},x_1)$ of the unitarisable $so(4,1)$-modules corresponding to the: conformally coupled scalar $\mathcal{D}_{so(4,1)}(1,0)$ (\ref{def: so(4,1)module (1,0)}), massless spinor $\mathcal{D}_{so(4,1)}(\tfrac{3}{2},\tfrac{1}{2})$ (\ref{def: so(4,1)module (3/2,1/2)}), and strictly massless spin-$s$ ($s \in \{1, \tfrac{3}{2},2, \tfrac{5}{2},... \}$) gauge field $\mathcal{D}_{so(4,1)}(s+1,s)$ (\ref{def: so(4,1)module (s+1,s) gauge}) on dS$_4$ are given by \citep{hiraiI}
    \begin{align}
& \chi_{so(4,1)}^{(1,0)}(e^{ - |\mathcal{T}|}, x_1)=~ \Big(e^{-|\mathcal{T}|} + (e^{-|\mathcal{T}|})^2\Big)\, \mathcal{P}_{3}(e^{ - |\mathcal{T}|},x_1), \label{char so(4,1)module (1,0)}\\
   & \chi_{so(4,1)}^{(\tfrac{3}{2},\tfrac{1}{2})}(e^{ - |\mathcal{T}|}, x_1) =  2~ (e^{-|\mathcal{T}|})^{{3}/{2}}~\chi_{so(3)}^{\mathbb{Y}_{{1}/{2}}}(x_1)~~ \mathcal{P}_{3}(e^{ - |\mathcal{T}|},x_1)~,\label{char so(4,1)module (3/2,1/2)}\\
   & \chi_{so(4,1)}^{(s+1,s)}(e^{ - |\mathcal{T}|}, x_1) = 2~\Bigg( ~(e^{-|\mathcal{T}|})^{s+1}~\chi_{so(3)}^{\mathbb{Y}_s}(x_1)~-(e^{-|\mathcal{T}|})^{s+2}~\chi_{so(3)}^{\mathbb{Y}_{s-1}}(x_1)~ \Bigg)~\mathcal{P}_{3}(e^{ - |\mathcal{T}|},x_1)~,\label{char so(4,1)module (s+1,s) gauge}
\end{align}
respectively --    see also \citep{Penedones:2023uqc, Anninos:2020hfj, Basile:2016aen}. In the equations above, 
\begin{align}\label{char so(3) spin-j}
    \chi_{so(3)}^{\mathbb{Y}_{j}}(x_1) = \frac{x_1^{~j+1/2} - x_1^{-j-1/2}}{x_1^{1/2} - x_{1}^{-1/2}}
\end{align}
 is the character of the spin-$j$ ($j=0,\tfrac{1}{2},1,\tfrac{3}{2},2,...$) representation of $so(3)$ -- see appendix \ref{app:reps of so(d)}. Note that each of the characters in eqs. (\ref{char so(4,1)module (3/2,1/2)}) and (\ref{char so(4,1)module (s+1,s) gauge}) is equal to the sum of two characters of chiral irreducible discrete series modules (this explains the overall factor of 2 in (\ref{char so(4,1)module (3/2,1/2)}) and (\ref{char so(4,1)module (s+1,s) gauge})).

\paragraph{Characters of off-shell Fradkin-Tseytlin fields in 3 dimensions.}
The characters $\chi_{so(4,1)}^{\text{off-shell FT}\,|\,(\Delta,s)}(e^{-\mathcal{T}},x_1)$ (with $\Delta=2-s$ and $s \in \{ 0,1,2,...\}$) of the non-unitarisable $so(4,1)$-modules $\mathcal{D}^{\text{off-shell FT}}_{so(4,1)}(2-s,s)$ of off-shell Fradkin-Tseytlin fields in 3 dimensions (see right-hand side of (\ref{def: spectrum of non-minimal CHS in odd d OFFSHELL})) are given by \citep{Beccaria:2014jxa, Bekaert:2015talk}
 \begin{align}
& \chi_{so(4,1)}^{\text{off-shell FT}\,|\,(2,0)}(e^{-\mathcal{T}}, x_1)=~ (e^{-\mathcal{T}})^2 ~ \mathcal{P}_{3}(e^{-\mathcal{T}},x_1), \label{char so(4,1)module offshell FT scalar}\\
   & \chi_{so(4,1)}^{\text{off-shell FT}\,|\,(2-s,s)}(e^{-\mathcal{T}}, x_1) = \Big( (e^{-\mathcal{T}})^{s+1}~\chi_{so(3)}^{\mathbb{Y}_s}(x_1)~~~-~(e^{-\mathcal{T}})^{s+2}~\chi_{so(3)}^{\mathbb{Y}_{s-1}}(x_1) \Big)~\nonumber\\
&~~~~~~~~~~~~~~~~~~~~~~~~~~~~~~~~~~~~~~~~~~~\times \mathcal{P}_{3}(e^{-\mathcal{T}},x_1),~~s=1,2,...~.\label{char so(4,1)module offshell FT spin s}
\end{align}
We observe an interesting relation between the $so(4,1)$-characters of massless higher-spin fields on dS$_4$ and off-shell Fradkin-Tseytlin gauge fields in 3 dimensions
 \begin{align}
   & \chi_{so(4,1)}^{(s+1,s)}(e^{-|\mathcal{T}|}, x_1)=2\,\chi_{so(4,1)}^{\text{off-shell FT}\,|\,(2-s,s)}(e^{-|\mathcal{T}|}, x_1),~~s=1,2,...~.
\end{align}
On the right-hand side of this equation, the off-shell Fradkin–Tseytlin characters $\chi_{so(4,1)}^{\text{off-shell FT}\,|\,(2-s,s)}$ (\ref{char so(4,1)module offshell FT spin s}) are evaluated at $e^{-|\mathcal T|}$, rather than at $e^{-\mathcal T}$. However, this does not imply that the individual Fradkin–Tseytlin characters are invariant under $\mathcal T\to-\mathcal T$.
Interestingly, the total character of off-shell conformal higher-spin gravity in 3 dimensions,
\begin{align}\label{char so(4,1)module offshell CHS total}
\chi_{so(4,1)}^{\text{off-shell CHS}}(e^{-\mathcal{T}},x_{1})=\sum_{s=0}^{\infty}\chi^{\text{off-shell FT}\,|\,(2-s,s)}_{so(4,1)}(e^{-\mathcal{T}},x_1)~,
\end{align}
obtained by first performing the sum over $s$ for $\mathcal{T}>0$, and then analytically continuing the resulting expression to $\mathcal{T}<0$, is invariant under $\mathcal{T}\to-\mathcal{T}$. This property is also consistent with eq. (2.41) of \citep{Basile:2018eac}. In fact, we can find a closed-form expression for $\chi_{so(4,1)}^{\text{off-shell CHS}}(e^{-\mathcal{T}},x_{1})$, which will make the invariance under $\mathcal{T} \to - \mathcal{T}$ manifest. The summation in (\ref{char so(4,1)module offshell CHS total}) converges for $\mathcal{T} > 0$, and we find
\begin{align}\label{char so(4,1)module offshell CHS total CLOSED-FORM}
\chi^{\text{off-shell CHS}}_{so(4,1)}(z,x_1)
=\frac{z^2(2+x_1+x_1^{-1})}
{(1-zx_1)^2(1-zx_1^{-1})^2},
\qquad z=e^{-\mathcal{T}},
\end{align}
which is manifestly invariant under $z\to z^{-1}$.%
\footnote{Interestingly, the closed-form expression (\ref{char so(4,1)module offshell CHS total CLOSED-FORM}) for $\chi^{\text{off-shell CHS}}_{so(4,1)}(z,x_1)$ is equal to the square of the character of the spinor dS singleton (\ref{Di character so(4,1)}).} %
We conclude that upon analytic continuation to $\mathcal{T}<0$, the total character (\ref{char so(4,1)module offshell CHS total}) is invariant under $\mathcal{T}\to-\mathcal{T}$, even though the individual off-shell Fradkin–Tseytlin characters are not.
Thus, we have
\begin{align}\label{char so(4,1)module offshell CHS total INVERSION}
\chi_{so(4,1)}^{\text{off-shell CHS}}(e^{-\mathcal{T}},x_{1})=\chi_{so(4,1)}^{\text{off-shell CHS}}(e^{-|\mathcal{T}|},x_{1})~.
\end{align}

 \paragraph{``Path-integral characters'' of linearised conformal higher-spin gravity in 3 dimensions.}
The ``path-integral characters'' of linearised conformal higher-spin gravity in 3 dimensions were recently found in the one-loop Euclidean path integral of conformal higher-spin gravity on $S^3$ \citep{metamorphosis}. They do \textbf{not} coincide with the characters of the off-shell Fradkin-Tseytlin gauge fields in 3 dimensions \citep{Basile:2018eac, Beccaria:2014jxa} -- see also the discussion in the passages above and below eq. (\ref{def: spectrum of non-minimal CHS in odd d OFFSHELL}), as well as appendix \ref{App: Fr-Ts modules as so(d+1,1)}. In appendix \ref{app: character of CHS gravity in 3D}, we identify the non-unitarisable $so(4,1)$-modules $\mathcal{D}^{\text{CHS-path int}}_{so(4,1)}$ and $\widetilde{\mathcal{D}}^{\text{CHS-path int}}_{so(4,1)}$ [see (\ref{dS_4: 2Rac x Rac}) and (\ref{dS_4: 2Di x Di}), respectively], which give rise to the ``path-integral characters'' of conformal higher-spin gravity in 3 dimensions. In particular, the characters are given by%
\footnote{These characters with $x_1=1$ were previously found in the study of sphere path integrals in \citep{metamorphosis, Anninos:2020hfj}. See also appendix \ref{app: character of CHS gravity in 3D}.} %
\begin{align}
    \chi_{so(4,1)}^{\text{CHS-path int}}(e^{-\mathcal{T}},x_1) =~e^{-\mathcal{T}}~ \Big(-1 + e^{-\mathcal{T}}\Big)\, \mathcal{P}_{3}(e^{ - \mathcal{T}},x_1) =&- e^{-\mathcal{T}}~  \mathcal{P}_{2}(e^{ - \mathcal{T}},x_1)~\nonumber\\
    &=\chi_{so(4,1)}^{\text{CHS-path int}}(e^{-|\mathcal{T}|},x_1),~\label{char so(4,1)module CHS PATH-INT Delta=1}  
  \end{align}
  and
  \begin{align}
 \widetilde{\chi}_{so(4,1)}^{\text{CHS-path int}}(e^{ - \mathcal{T}},x_1) = e^{-\mathcal{T}}~\Big(1 - e^{-\mathcal{T}}\Big)\, \mathcal{P}_{3}(e^{ - \mathcal{T}},x_1)=&+ e^{-\mathcal{T}}~  \mathcal{P}_{2}(e^{ - \mathcal{T}},x_1)~\nonumber\\
 =&~\widetilde{\chi}_{so(4,1)}^{\text{CHS-path int}}(e^{ -| \mathcal{T}|},x_1) ,~\label{char so(4,1)module CHS PATH-INT Delta=2}  
\end{align}
respectively.
To be specific, these characters are associated with non-unitarisable irreducible scalar $so(4,1)$-modules with scaling dimensions $\Delta=1$ and $\Delta=2$, respectively. These are \textbf{not} lowest-weight modules.
[The two modules have the same quadratic Casimir eigenvalue, and our assignment of the labels $\Delta=1$ and $\Delta=2$ follows the conventions of  \citep{metamorphosis}.] 
Details on the computation of these characters using the underlying modules $\mathcal{D}^{\text{CHS-path int}}_{so(4,1)}$ and $\widetilde{\mathcal{D}}^{\text{CHS-path int}}_{so(4,1)}$, as well as details on how these characters appear in the one-loop Euclidean path integral of conformal higher-spin gravity on $S^3$ (which justifies the name ``path-integral characters''), are given in appendix \ref{app: character of CHS gravity in 3D}.

    $$\bm{so(3,2)}$$
    
     \paragraph{Characters of fields in the linearised higher-spin gravity spectrum on AdS$_4$.} The linearised field spectrum of higher-spin gravity on AdS$_4$ is well-known \citep{Vasiliev1990}. For our purposes, it is sufficient to note that the linearised spectrum contains the same fields as in the dS case discussed above.
     
    The characters $\chi_{so(3,2)}^{(\Delta, s)}(e^{i\,T},x_1)$ of the lowest-weight unitarisable irreducible $so(3,2)$-modules corresponding to the: two conformally coupled scalars (with scaling dimensions $\Delta=1$ and $\Delta=2$), massless spinor, and strictly massless spin-$s$ ($s \in \{1, \tfrac{3}{2},2, \tfrac{5}{2},... \}$) gauge field  on AdS$_4$ are given by 
    \begin{align}
& \chi_{so(3,2)}^{(1,0)}(e^{i\,T}, x_1)=~ e^{i\,T} \, {P}_{3}(e^{i\,T},x_1), \label{char so(3,2)module (1,0)}\\
& \chi_{so(3,2)}^{(2,0)}(e^{i\,T}, x_1)=~  (e^{i{T}})^2\, {P}_{3}(e^{i\,T},x_1), \label{char so(3,2)module (2,0)}\\
   & \chi_{so(3,2)}^{(\tfrac{3}{2},\tfrac{1}{2})}(e^{i\,T}, x_1) =  ~ ~(e^{i\,T})^{{3}/{2}}~ \chi_{so(3)}^{\mathbb{Y}_{{1}/{2}}}(x_1)~P_{3}(e^{i\,T},x_1)~,\label{char so(3,2)module (3/2,1/2)}\\
   & \chi_{so(3,2)}^{(s+1,s)}(e^{i\,T}, x_1) = \Big( ~(e^{i\,T})^{s+1}~\chi_{so(3)}^{\mathbb{Y}_s}(x_1)- ~(e^{i\,{T}})^{s+2} ~\chi_{so(3)}^{\mathbb{Y}_{s-1}}(x_1)\Big)~P_{3}(e^{i\,T},x_1)~,\label{char so(3,2)module (s+1,s) gauge}
\end{align}
respectively --    see, e.g. \citep{Basile:2018eac, Beccaria:2014jxa, FlatoFronsdal1978, Sun:AdS} and appendix B of \citep{Basile:2016aen}.

\paragraph{Analytic continuation relations.} We note that the $so(3,2)$-characters in (\ref{char so(3,2)module (1,0)})-(\ref{char so(3,2)module (s+1,s) gauge}) are related to the respective $so(4,1)$-characters (\ref{char so(4,1)module (1,0)})-(\ref{char so(4,1)module (s+1,s) gauge}) through analytic continuation, as 
  \begin{align}
& 2~ \chi_{so(3,2)}^{(1,0)}(e^{i\,T}, x_1)\Big|_{T \to \, i |\mathcal{T}|}=~ \chi_{so(4,1)}^{(1,0)}(e^{ - |\mathcal{T}|}, x_1)-\chi_{so(4,1)}^{\text{CHS-path int}}(e^{ - |\mathcal{T}|}, x_1), \label{anal cont of TWO TIMES so(3,2) char (1,0)}\\
& 2~ \chi_{so(3,2)}^{(2,0)}(e^{i\,T}, x_1)\Big|_{T \to \, i |\mathcal{T}|}=~ \chi_{so(4,1)}^{(1,0)}(e^{ - |\mathcal{T}|}, x_1)-\widetilde{\chi}_{so(4,1)}^{\text{CHS-path int}}(e^{ - |\mathcal{T}|}, x_1)~, \label{anal cont of TWO TIMES so(3,2) char (2,0)}\\
   &2~ \chi_{so(3,2)}^{(s+1,s)}(e^{i\,T}, x_1)\Big|_{T \to \, i |\mathcal{T}|} = \,\chi_{so(4,1)}^{(s+1,s)}(e^{ - |\mathcal{T}|}, x_1),~~~~s=\tfrac{1}{2},1,\tfrac{3}{2},2,...~,\label{anal cont of TWO TIMES so(3,2) char (s+1,s) gauge}
\end{align}
where we observe the appearance of  the ``path-integral characters'' of conformal higher-spin gravity in 3 dimensions [eqs. (\ref{char so(4,1)module CHS PATH-INT Delta=1}), (\ref{char so(4,1)module CHS PATH-INT Delta=2})].
Here, $\Big|_{T \to \, i |\mathcal{T}|}$ denotes the replacement of $T$ by $ i\, |\mathcal{T}|$. These analytic continuation relations were observed for $x_1=1$ in \citep{Anninos:2020hfj}. Last, note the following analytic continuation relation between the characters of off-shell Fradkin-Tseytlin modules and the characters of the modules of higher-spin gravity on dS$_4$ and AdS$_4$:
  \begin{align}
    \chi_{so(3,2)}^{(s+1,s)}(e^{i\,T}, x_1)\Big|_{T \to \, i \,|\mathcal{T}|} = \,\chi_{so(4,1)}^{(s+1,s)}(e^{ - |\mathcal{T}|}, x_1)-\,\chi_{so(4,1)}^{\text{off-shell FT}\,|\,(2-s,s)}(e^{-|\mathcal{T}|}, x_1),~~s=0,1,...~.\label{anal cont of so(3,2) char (s+1,s) gauge + off-shell FT}
\end{align}
Although the off-shell Fradkin–Tseytlin characters (\ref{char so(4,1)module offshell FT scalar}), (\ref{char so(4,1)module offshell FT spin s}) in this analytic continuation relation are evaluated at $e^{-|\mathcal{T}|}$ (rather than at $e^{-\mathcal{T}}$), this does not imply that the individual off-shell Fradkin–Tseytlin characters are invariant under $\mathcal{T}\to-\mathcal{T}$.  However, recall that the total character of off-shell conformal higher-spin gravity in 3 dimensions is invariant under $\mathcal{T}\to-\mathcal{T}$ [see eqs. (\ref{char so(4,1)module offshell CHS total}) and (\ref{char so(4,1)module offshell CHS total CLOSED-FORM})].


\subsubsection{Characters for $\bm{d\geq 4}$}

 $$\bm{so(d+1,1)~~(\textbf{with}~~d \geq 4)}$$ 
   \paragraph{Characters of fields in the linearised spectrum  of (non-supersymmetric) non-minimal type-A higher-spin gravity on dS$_{d+1}$.}  The linearised spectrum of  higher-spin gravity on dS$_{d+1}$ contains the dS counterparts of the fields of higher-spin gravity on AdS$_{d+1}$ \citep{Vasiliev2003}. For example, non-minimal (non-supersymmetric) type-A higher-spin gravity on dS$_{d+1}$ contains a massive $\Delta= d-2$ scalar field and a strictly massless totally symmetric spin-$s$ gauge field of each spin $s=0,1,...~$. 
   Note that, in the present paper, we consider only integer-spin fields on dS$_{d+1}$ with $d+1 \geq 5$. We discuss both integer-spin and half-odd-integer-spin fields only for $d=3$.%
   \footnote{We discuss half-odd-integer spins only for $d=3$. The reason is that the $so(d+1,1)$-modules describing symmetric tensor-spinor gauge fields on dS$_{d+1}$ are unitary only for $d=3$ -- see \citep{Letsios:partII, Letsios:2023awz, Letsios:partI}.} %

   The characters $\chi_{so(d+1,1)}^{(\Delta, s)}$ of the unitarisable $so(d+1,1)$-modules corresponding to the: $\Delta=d-2$ massive scalar (\ref{def: so(odd,1)module (d-2,0)}) and strictly massless spin-$s$ ($s \in \{1,2,... \}$) gauge field (\ref{def: so(odd,1)module (d+s-2,s)}) on dS$_{d+1}$ are given by \citep{hiraiI}
    \begin{align}
& \chi_{so(d+1,1)}^{(d-2,0)}(e^{ - |\mathcal{T}|}, x_1,...,x_{[d/2]})=~ \Big((e^{-|\mathcal{T}|})^{d-2} + (e^{-|\mathcal{T}|})^2\Big)\, \mathcal{P}_{d}(e^{ - |\mathcal{T}|},x_1,...,x_{[d/2]}), \label{char so(d+1,1)module (d-2,0)}\end{align}
and
\begin{align}
   & \chi_{so(d+1,1)}^{(d+s-2,s)}(e^{ - |\mathcal{T}|}, x_1,...,x_{[d/2]}) \nonumber\\
   &=~ ~\Big((e^{-|\mathcal{T}|})^{2-s} +(e^{-|\mathcal{T}|})^{d+s-2}  \Big)~\chi_{so(d)}^{\mathbb{Y}_s}(x_1,...,x_{[d/2]})~\mathcal{P}_{d}(e^{-|\mathcal{T}|},x_1,...,x_{[d/2]})\nonumber\\
   &~~~~~-~\Big((e^{-|\mathcal{T}|})^{1-s} +(e^{-|\mathcal{T}|})^{d+s-1}  \Big)~\chi_{so(d)}^{\mathbb{Y}_{s-1}}(x_1,...,x_{[d/2]})~\mathcal{P}_{d}(e^{-|\mathcal{T}|},x_1,...,x_{[d/2]})\nonumber\\
   &~~~~~~~+\chi_{so(d+2)}^{\mathbb{Y}_{s-1,s-1}}(e^{-|\mathcal{T}|},x_1,...,x_{[d/2]})~,~~~~~~s=1,2,...~,\label{char so(d+1,1)module (d+s-2,s)}
\end{align}
respectively --    see also \citep{Penedones:2023uqc, Anninos:2020hfj, Basile:2016aen, Sun:2021thf}. In eq. (\ref{char so(d+1,1)module (d+s-2,s)}), $\chi_{so(d)}^{\mathbb{Y}_{j}}(x_1,...,x_{[d/2]})$  is the character of the spin-$j$ (with $j=s,s-1$)  representation of $so(d)$ corresponding to the one-row Young diagram  $\mathbb{Y}_{j}$, while $\chi_{so(d+2)}^{\mathbb{Y}_{s-1,s-1}}(e^{- |\mathcal{T}|},x_1,...)$ is the character of the $so(d+2)$-representation corresponding to the two-row Young diagram  $\mathbb{Y}_{s-1,s-1}$. (For more details on representations of $so(d)$ see appendix \ref{app:reps of so(d)}.) In particular, the character $\chi_{so(d+2)}^{\mathbb{Y}_{s-1,s-1}}$ corresponds to the finite-dimensional $so(d+2)$-module furnished by totally symmetric rank-$(s-1)$ traceless Killing tensors on $S^{d+1}$. These Killing tensors coincide with the symmetric tensor spherical harmonics $K_{\nu_1 \nu_2...\nu_{s-1}}$ on $S^{d+1}$, i.e. divergence-free and traceless symmetric tensor eigenfunctions of the Laplace-Beltrami operator on $S^{d+1}$ \citep{Higuchi:1986wu},
\begin{align*}
   \Box_{S^{d+1}} K_{\nu_1 \nu_2...\nu_{s-1}} = \left( - L(L+d) +s-1\right)K_{\nu_1 \nu_2...\nu_{s-1}}~,
\end{align*}
with the lowest allowed value of the quantum number $L$, i.e. $L= s-1$.  For the $so(d+2)$-characters (which are invariant under the replacement $\mathcal{T} \to -\mathcal{T}$), we have
\begin{align}
 \underline{\text{even}~~d \geq 4}:~~&\chi_{so(d+2)}^{\mathbb{Y}_{s-1,s-1}}(e^{-|\mathcal{T}|}, x_1,...,x_{d/2})= ~\nonumber\\
   &~~~~~\Bigg[-~\Big( (e^{-|\mathcal{T}|})^{d+s-2} + (e^{-|\mathcal{T}|})^{2-s}\Big)~\chi_{so(d)}^{\mathbb{Y}_s}(x_1,...,x_{d/2})\nonumber\\
   &~~~~~~+~ \Big((e^{-|\mathcal{T}|})^{d+s-1}+(e^{-|\mathcal{T}|})^{1-s}\Big)\chi_{so(d)}^{\mathbb{Y}_{s-1}}(x_1,...,x_{d/2}) \nonumber\\
   &~~~~~~+\sum_{p=0}^{\tfrac{d}{2}-3}(-1)^p\,\Big((e^{-|\mathcal{T}|})^{2+p}+(e^{-|\mathcal{T}|})^{d-2-p}\Big)~\chi_{so(d)}^{\mathbb{Y}_{s,s,1^p}}(x_1,...,x_{d/2})\nonumber\\
    &~~~~~~~+(-e^{-|\mathcal{T}|})^{d/2}~\chi_{so(d)}^{\mathbb{Y}_{s,s,\,1^{{d}/{2}-2}}}\,(x_1,...,x_{d/2})\Bigg]\nonumber \\
   &~~~~~~~~~~\times\,\mathcal{P}_{d}(e^{-|\mathcal{T}|},x_1,...,x_{d/2})~,\label{char so(d+2)module CKT even d}
\end{align}
\begin{align}
 \underline{\text{odd}~~d \geq 5}:~~&\chi_{so(d+2)}^{\mathbb{Y}_{s-1,s-1}}(e^{-|\mathcal{T}|}, x_1,...,x_{(d-1)/2})= ~\nonumber\\
   &~~~~~\Bigg[-~\Big( -(e^{-|\mathcal{T}|})^{d+s-2} + (e^{-|\mathcal{T}|})^{2-s}\Big)~\chi_{so(d)}^{\mathbb{Y}_s}(x_1,...,x_{(d-1)/2})\nonumber\\
   &~~~~~~+~ \Big(-(e^{-|\mathcal{T}|})^{d+s-1}+(e^{-|\mathcal{T}|})^{1-s}\Big)\chi_{so(d)}^{\mathbb{Y}_{s-1}}(x_1,...,x_{(d-1)/2}) \nonumber\\
   &~~~~~~+\sum_{p=0}^{\tfrac{d-5}{2}}(-1)^p\,\Big((e^{-|\mathcal{T}|})^{2+p}~-~(e^{-|\mathcal{T}|})^{d-2-p}\Big)~\chi_{so(d)}^{\mathbb{Y}_{s,s,1^p}}(x_1,...,x_{(d-1)/2})\Bigg]\nonumber\\
   &~~~~~~~~~~\times\,\mathcal{P}_{d}(e^{-|\mathcal{T}|},x_1,...,x_{(d-1)/2})~.\label{char so(d+2)module CKT odd d}
\end{align}
(For odd $d \geq 5$, the expression of the character (\ref{char so(d+2)module CKT odd d}) disagrees with that in eq. (F.11) of \citep{Beccaria:2014jxa}; however, the expression (\ref{char so(d+2)module CKT odd d}) agrees with eq. (A.21) of \citep{Basile:2018eac}.)
The character $\chi_{so(d)}^{\mathbb{Y}_{s,s,1^{p}}}$ corresponds to the $so(d)$-representation associated with the $(p+2)$-row Young diagram $\mathbb{Y}_{s,s,1^{p}}$. This diagram has two rows of length $s$ and each of the rest $p$ rows has length 1. Note that, for even $d$ and $p=d/2-2$, the $so(d)$ representation associated with $\mathbb{Y}_{s,s,1^{d/2-2}}$ decomposes into two chiral irreducible $so(d)$-modules, whose highest weights differ by the sign of their last entry -- see appendix \ref{app:reps of so(d)}.


\paragraph{Characters of off-shell Fradkin-Tseytlin fields in $d \geq 4$ dimensions.}
The characters $\chi_{so(d+1,1)}^{\text{off-shell FT}\,|\,(\Delta,s)}$ (with $\Delta=2-s$ and $s \in \{ 0,1,2,...\}$) of the non-unitarisable $so(d+1,1)$-modules $\mathcal{D}^{\text{off-shell FT}}_{so(d+1,1)}(2-s,s)$ of off-shell Fradkin-Tseytlin fields in $d \geq 4$ dimensions [see right-hand side of (\ref{def: spectrum of non-minimal CHS in odd d OFFSHELL})] are given by \citep{Beccaria:2014jxa, Basile:2018eac}
\begin{align} 
&\chi_{so(d+1,1)}^{\text{off-shell FT}\,|\,(2-s,s)}(e^{-\mathcal{T}}, x_1,...,x_{[d/2]})   \nonumber\\
&~~~= \chi_{so(d+2)}^{\mathbb{Y}_{s-1,s-1}}(e^{-\mathcal{T}}, x_1,...,x_{[d/2]})\nonumber\\
&~~~~~~~~+ \Bigg[(e^{-\mathcal{T}})^{2-s} ~\chi_{so(d)}^{\mathbb{Y}_s}(x_1,...,x_{[d/2]})-(e^{-\mathcal{T}})^{1-s} ~\chi_{so(d)}^{\mathbb{Y}_{s-1}}(x_1,...,x_{[d/2]})\Bigg] \nonumber\\
&~~~~~~~~~~~~\times\,\mathcal{P}_{d}(e^{-\mathcal{T}},x_1,...,x_{[d/2]}),~~~~~~~~~~~~~~s=1,2,...~, \label{char so(d+1,1)module offshell FT spin s ANY d}
\end{align}
where $\chi_{so(d+2)}^{\mathbb{Y}_{s-1,s-1}}(e^{-\mathcal{T}}, x_1,...,x_{[d/2]})$ are the $so(d+2)$-characters (\ref{char so(d+2)module CKT even d}), (\ref{char so(d+2)module CKT odd d}) of symmetric rank-$(s-1)$ Killing tensors on $S^{d+1}$. Note that, for $s=0$, we simply have
\begin{align} 
&\chi_{so(d+1,1)}^{\text{off-shell FT}\,|\,(2,0)}(e^{-\mathcal{T}}, x_1,...,x_{[d/2]})   =  (e^{-\mathcal{T}})^{2} ~\mathcal{P}_{d}(e^{-\mathcal{T}},x_1,...,x_{[d/2]}).\label{char so(d+1,1)module offshell FT SCALAR ANY d}
\end{align}

The characters (\ref{char so(d+1,1)module offshell FT spin s ANY d}), (\ref{char so(d+1,1)module offshell FT SCALAR ANY d}) are not, in general, invariant under $\mathcal{T} \to - \mathcal{T}$. However, the total character of the $so(d+1,1)$-module (\ref{def: spectrum of non-minimal CHS in odd d OFFSHELL}) of off-shell conformal higher-spin gravity in $d$ dimensions is invariant under $\mathcal{T} \to - \mathcal{T}$. In particular, this total character is given by the sum
\begin{align}\label{char so(d+1,1)module offshell CHS total}
\chi_{so(d+1,1)}^{\text{off-shell CHS}}(e^{-\mathcal{T}},x_{1},...,x_{[d/2]})=\sum_{s=0}^{\infty}\chi^{\text{off-shell FT}\,|\,(2-s,s)}_{so(d+1,1)}(e^{-\mathcal{T}},x_1,...,x_{[d/2]})~.
\end{align}
It is understood that we first perform the sum over $s$ for $\mathcal{T}>0$, and then we analytically continue the resulting expression to  $\mathcal{T}<0$. Let us be more specific. As discussed earlier, for $d=3$ and $\mathcal{T}>0$, the summation converges without the need of regularisation, and the resulting closed-form expression can be analytically continued to $\mathcal{T} <0$ and is also invariant under $\mathcal{T} \to - \mathcal{T}$ (see (\ref{char so(4,1)module offshell CHS total}) and (\ref{char so(4,1)module offshell CHS total CLOSED-FORM})). On the other hand, for $d \geq 4$, we may replace the sum in (\ref{char so(d+1,1)module offshell CHS total}) with the  following regularised, convergent expression
\begin{align}
&\chi_{so(d+1,1)}^{(\epsilon)~\text{off-shell CHS}}(e^{-\mathcal{T}},x_{1},...,x_{[d/2]})\nonumber\\
&=\sum_{s=0}^{\infty}~e^{- \epsilon~s}~\chi^{\text{off-shell FT}\,|\,(2-s,s)}_{so(d+1,1)}(e^{-\mathcal{T}},x_1,...,x_{[d/2]}),~~\epsilon>0 ,~\mathcal{T}>0.
\end{align}
We then take the limit $\epsilon \to 0^+$ once the sum has been computed, as
\begin{align}\label{char so(d+1,1)module offshell CHS total REGULRISED}
\chi_{so(d+1,1)}^{\text{off-shell CHS}}(e^{-\mathcal{T}},x_{1},...,x_{[d/2]})=\lim_{\epsilon \to 0^+}~\chi_{so(d+1,1)}^{(\epsilon)~\text{off-shell CHS}}(e^{-\mathcal{T}},x_{1},...,x_{[d/2]}).
\end{align}
In taking the limit $\epsilon\to0^+$ in (\ref{char so(d+1,1)module offshell CHS total REGULRISED}), we keep the angular variables $x_j$ generic. This limit is singular when $x_1=\cdots=x_{[d/2]}=1$, in which case an additional regularisation prescription is required (see section 4 of \citep{Basile:2018eac}). The resulting expression for generic $x_j$ can be analytically continued to $\mathcal{T}<0$ and is invariant under $\mathcal{T}\to-\mathcal{T}$.

Let us elaborate on the invariance of the total character (\ref{char so(d+1,1)module offshell CHS total REGULRISED}) under $\mathcal{T} \to - \mathcal{T}$ further.
The invariance property under $\mathcal{T} \to - \mathcal{T}$ follows from eq. (2.41) of \citep{Basile:2018eac}, since both the regularised sum of the characters of Killing tensors on $S^{d+1}$ and the square of the character of the scalar AdS singleton (both of them appear on the right-hand side in eq. (2.41) of \citep{Basile:2018eac}) are invariant under inversion of their first argument. To be specific, here we understand the character identity (2.41) of \citep{Basile:2018eac}
in a regularised sense (see also the discussion in section 4 of \citep{Basile:2018eac}). To establish its compatibility with our regularisation prescription (\ref{char so(d+1,1)module offshell CHS total REGULRISED}), one can first introduce the damping factor $e^{-\epsilon s}$ into the spin sums arising from eq. (2.30) of \citep{Basile:2018eac}, which we conveniently re-write as
\begin{align*}
 & \sum_{s=0}^{\infty} e^{-\epsilon s}\chi_{so(d,2)}^{\text{off-shell FT}\,|\,(2-s,s)}(e^{-\mathcal{T}}, x_1,...)\\
 &= \sum_{s=0}^{\infty}e^{-\epsilon s}\chi_{so(d+1,1)}^{\text{off-shell FT}\,|\,(2-s,s)}(e^{-\mathcal{T}}, x_1,...)  \\
 &= \sum_{s=1}^{\infty} e^{-\epsilon s}\chi_{so(d+2)}^{\mathbb{Y}_{s-1,s-1}}(e^{-\mathcal{T}}, x_1,...)+(-1)^d~\sum_{s=0}^{\infty}~e^{-\epsilon s}~\chi_{so(d,2)}^{(d+s-2,s)}((e^{-\mathcal{T}})^{-1}, x_1,...),
\end{align*}
with $\mathcal{T}>0$
 -- the character expressions for $\chi_{so(d,2)}^{(d+s-2,s)}$ are given in eqs. (\ref{char so(d,2)module (d-2,0)}), (\ref{char so(d,2)module (d+s-2,s) gauge}), while the characters $\chi_{so(d+2)}^{\mathbb{Y}_{s-1,s-1}}$ are given in eqs. (\ref{char so(d+2)module CKT even d}), (\ref{char so(d+2)module CKT odd d}). For $\epsilon>\mathcal{T}>0$ both spin sums on the right-hand side converge absolutely, as can be readily seen from eqs. (\ref{char so(d,2)module (d-2,0)}), (\ref{char so(d,2)module (d+s-2,s) gauge}) and (\ref{char so(d+2)module CKT even d}), (\ref{char so(d+2)module CKT odd d}). Once these sums have been evaluated, we analytically continue the resulting expressions to a neighbourhood of  $\epsilon=0$. The analytically continued (in $\epsilon$) expression for $\sum_{s=1}^{\infty} e^{-\epsilon s}\chi_{so(d+2)}^{\mathbb{Y}_{s-1,s-1}}(e^{-\mathcal{T}}, x_1,...)$ is regular at $\epsilon=0$ for generic $x_j$'s, as can be established by explicitly summing the regulated Killing-tensor characters using eq. (3.17) of \citep{Basile:2018dzi}. The analytically continued expression for $\sum_{s=0}^{\infty}~e^{-\epsilon s}~\chi_{so(d,2)}^{(d+s-2,s)}((e^{-\mathcal{T}})^{-1}, x_1,...)$  is also regular at $\epsilon=0$ for generic $x_j$'s, as can be shown by summing the regulated AdS characters in eqs. (\ref{char so(d,2)module (d-2,0)}) and (\ref{char so(d,2)module (d+s-2,s) gauge}).
 The spin sum of off-shell Fradkin-Tseytlin characters on the left-hand side converges absolutely for any $\epsilon>0$.  Taking the limit $\epsilon\to 0^+$, we recover eq. (2.41) of \citep{Basile:2018eac}, where the equality of the two sides is ensured by the uniqueness of analytic continuation. We thus conclude that the total character (\ref{char so(d+1,1)module offshell CHS total REGULRISED}) (initially evaluated for $\mathcal T>0$ and subsequently analytically continued to $\mathcal T<0$) is invariant under $\mathcal{T} \to -\mathcal{T}$.

Having justified the invariance under $\mathcal{T} \to - \mathcal{T}$, we have 
\begin{align}\label{char so(d+1,1)module offshell CHS total INVERSION}
\chi_{so(d+1,1)}^{\text{off-shell CHS}}(e^{-\mathcal{T}},x_{1},...,x_{[d/2]})=\chi_{so(d+1,1)}^{\text{off-shell CHS}}(e^{-|\mathcal{T}|},x_{1},...,x_{[d/2]}),
\end{align}
for all $d \geq 4$ (as well as for $d=3$ (\ref{char so(4,1)module offshell CHS total CLOSED-FORM})).


A direct consequence of property (\ref{char so(d+1,1)module offshell CHS total INVERSION}) is that, when computing the total character of off-shell conformal higher-spin gravity, we may replace the argument $e^{-\mathcal{T}}$ of each individual off-shell Fradkin–Tseytlin character in the spin sum (\ref{char so(d+1,1)module offshell CHS total}) with $e^{-|\mathcal{T}|}$. That is,
\begin{align}\label{superman off-shell}
\sum_{s=0}^{\infty}\chi^{\text{off-shell FT}\,|\,(2-s,s)}_{so(d+1,1)}(e^{-\mathcal{T}},x_1,...,x_{[d/2]}) = \sum_{s=0}^{\infty}\chi^{\text{off-shell FT}\,|\,(2-s,s)}_{so(d+1,1)}(e^{-|\mathcal{T}|},x_1,...,x_{[d/2]})~,
\end{align}
which holds for all $d \geq 4$, as well as for $d=3$. In this equation, both sums are understood according to the prescription described above. We emphasise that this equality holds at the level of the total character. It does not imply the invariance of individual off-shell Fradkin–Tseytlin characters under $\mathcal{T}\to-\mathcal{T}$.


The off-shell Fradkin-Tseytlin modules $\mathcal{D}^{\text{off-shell FT}}_{so(d+1,1)}(2-s,s)$ (with $s=0,1,...$) are irreducible for odd $d$ \citep{Beccaria:2014jxa, Basile:2018eac}.
However, the modules are reducible for even $d$ (with the exception of the off-shell Fradkin-Tseytlin scalar module for $d=4$), and the corresponding modules found by applying the conformal field equations are the on-shell Fradkin-Tseytlin modules discussed below \citep{Beccaria:2014jxa, Basile:2018eac}.


\paragraph{Characters of on-shell Fradkin-Tseytlin fields in even $d \geq 4$ dimensions.}
The characters $\chi_{so(d+1,1)}^{\text{on-shell FT}\,|\,(2-s,s)}(e^{-\mathcal{T}},x_1,...,x_{d/2})$  of the non-unitarisable $so(d+1,1)$-modules $\mathcal{D}^{\text{on-shell FT}}_{so(d+1,1)}(2-s,s)$ of on-shell Fradkin-Tseytlin fields in even $d \geq 4$ dimensions (see right-hand side of (\ref{def: spectrum of non-minimal CHS in even d})) are given by \citep{Beccaria:2014jxa, Bekaert:2015talk}
 \begin{align}
& ~\chi_{so(d+1,1)}^{\text{on-shell FT}\,|\,(2-s,s)}(e^{-\mathcal{T}}, x_1,...,x_{d/2})= ~\nonumber\\
   &-\Bigg[ (e^{-\mathcal{T}})^{d+s-2} ~\chi_{so(d)}^{\mathbb{Y}_s}(x_1,...,x_{d/2})-~ (e^{-\mathcal{T}})^{d+s-1}~\chi_{so(d)}^{\mathbb{Y}_{s-1}}(x_1,...,x_{d/2}) \Bigg]\,\mathcal{P}_{d}(e^{-\mathcal{T}},x_1,...,x_{d/2})\nonumber\\
   &~~~+\chi_{so(d+1,1)}^{\text{off-shell FT}\,|\,(2-s,s)}(e^{-\mathcal{T}}, x_1,...,x_{d/2}),~~~~~~d=4,6,...~~\text{and}~~s=0,1,...~,\label{char so(d+1,1)module ONshell FT spin s even d}
\end{align}
where we define $\chi_{so(d)}^{\mathbb{Y}_{-1}} \equiv 0$.%
\footnote{For $d=4$ and $s=0$ we find $\chi_{so(5,1)}^{\text{on-shell FT}\,|\,(2,0)}(e^{-\mathcal{T}}, x_1,x_{2})=0$, in agreement with the fact that the Fradkin-Tseytlin conformal scalar field in 4 dimensions is auxiliary -- see, e.g., \citep{Basile:2018eac}.} %

The characters (\ref{char so(d+1,1)module ONshell FT spin s even d}) are not, in general, invariant under the replacement $\mathcal{T} \to - \mathcal{T}$. However, as in the case of off-shell Fradkin-Tseytlin modules discussed above, the total character of the $so(d+1,1)$-module (\ref{def: spectrum of non-minimal CHS in even d}) of on-shell conformal higher-spin gravity in  even $d \geq 4$ dimensions,
\begin{align}\label{char so(d+1,1)module ON-shell CHS total}
\chi_{so(d+1,1)}^{\text{on-shell CHS}}(e^{-\mathcal{T}},x_{1},...,x_{d/2})=\sum_{s=0}^{\infty}\chi^{\text{on-shell FT}\,|\,(2-s,s)}_{so(d+1,1)}(e^{-\mathcal{T}},x_1,...,x_{d/2})~,
\end{align}
is invariant under $\mathcal{T} \to - \mathcal{T}$. 
The sum over $s$ in (\ref{char so(d+1,1)module ON-shell CHS total}) can be regularised in the same manner as in the off-shell case (\ref{char so(d+1,1)module offshell CHS total REGULRISED}) discussed above,
%
\begin{align}\label{char so(d+1,1)module ON-SHELL CHS total REGULRISED}
&\chi_{so(d+1,1)}^{\text{on-shell CHS}}(e^{-\mathcal{T}},x_{1},...,x_{d/2})\nonumber\\
&=\lim_{\epsilon \to 0^+}\sum_{s=0}^{\infty}~e^{- \epsilon~s}~\chi^{\text{on-shell FT}\,|\,(2-s,s)}_{so(d+1,1)}(e^{-\mathcal{T}},x_1,...,x_{d/2}),~~~~\epsilon>0 ,~\mathcal{T}>0.  
\end{align}
The resulting expression (\ref{char so(d+1,1)module ON-SHELL CHS total REGULRISED}) can be analytically continued to $\mathcal{T}<0$ and is invariant under $\mathcal{T} \to - \mathcal{T}$.
The invariance of the resulting total character under $\mathcal{T}\to-\mathcal{T}$ follows from eq. (2.36) of \citep{Basile:2018eac}, which relates the total on-shell conformal higher-spin character (\ref{char so(d+1,1)module ON-shell CHS total}) to the sum of the characters of Killing tensors on $S^{d+1}$ through the following identity (understood in a suitably regularised sense):
\begin{align}
\sum_{s=1}^{\infty}\chi_{so(d+2)}^{\mathbb{Y}_{s-1,s-1}}(e^{-\mathcal{T}}, x_1,...,x_{d/2}) = \sum_{s=0}^{\infty}\chi^{\text{on-shell FT}\,|\,(2-s,s)}_{so(d+1,1)}(e^{-\mathcal{T}},x_1,...,x_{d/2}).
\end{align}
Since the individual Killing tensor characters $\chi_{so(d+2)}^{\mathbb{Y}_{s-1,s-1}}$ are invariant under $\mathcal{T}\to-\mathcal{T}$, so is their sum, provided that the regularisation preserves this symmetry.
We thus have
\begin{align}\label{char so(d+1,1)module ON-SHELL CHS total INVERSION}
\chi_{so(d+1,1)}^{\text{on-shell CHS}}(e^{-\mathcal{T}},x_{1},...,x_{d/2})=\chi_{so(d+1,1)}^{\text{on-shell CHS}}(e^{-|\mathcal{T}|},x_{1},...,x_{d/2}).
\end{align}

Akin to the off-shell Fradkin-Tseytlin case discussed above, property (\ref{char so(d+1,1)module ON-SHELL CHS total INVERSION}) implies that the following equality holds:
\begin{align}\label{superman on-shell}
\sum_{s=0}^{\infty}\chi^{\text{on-shell FT}\,|\,(2-s,s)}_{so(d+1,1)}(e^{-\mathcal{T}},x_1,...,x_{d/2}) = \sum_{s=0}^{\infty}\chi^{\text{on-shell FT}\,|\,(2-s,s)}_{so(d+1,1)}(e^{-|\mathcal{T}|},x_1,...,x_{d/2})~,
\end{align}
 for all  even $d \geq 4$. In this equality, the two sums are understood according to the prescription described above. As in the  case of off-shell Fradkin-Tseytlin modules, this equality holds at the level of the total character. Individual on-shell Fradkin–Tseytlin characters are not, in general, invariant under $\mathcal{T}\to-\mathcal{T}$.

 \paragraph{``Path-integral characters'' of linearised conformal higher-spin gravity in $d \geq 3$ dimensions.} For all $d \geq 3$, based on a one-loop sphere path integral analysis, ref. \citep{Anninos:2020hfj} has determined the  ``path-integral characters'' of spin-$s$ conformal gauge fields in $d$ dimensions (from the Euclidean path integral perspective, the conformal gauge fields are fields on $S^d$). The characters determined using the sphere path integral analysis of \citep{Anninos:2020hfj} are restricted $so(d+1,1)$-characters in the sense that they depend only on the variable $e^{-\mathcal{T}}$, while it is understood that $x_1 = ...=x_{[d/2]}=1$. Below we present expressions for the ``path-integral characters'' where the full $x_k$-dependence is given explicitly. We denote these characters by $\chi^{\text{CHS-path int} \,|\, (2-s,s)}_{so(d+1,1)}(e^{-\mathcal{T}}, x_1,...,x_{[d/2]})$ -- i.e., these are the ``angular refinements'' of the character expressions found in \citep{Anninos:2020hfj}. Upon letting $x_1 =...=x_{[d/2]}=1$ in our expressions we recover the restricted ``path-integral characters'' of \citep{Anninos:2020hfj}. The cases of odd $d$ and even $d$ must be discussed separately.
 \begin{itemize}
     \item 
 \textbf{For even $\bm{d \geq 4}$:} the ``path-integral characters'' of spin-$s$ conformal gauge fields in $d$ dimensions coincide with the $so(d+1,1)$-characters (\ref{char so(d+1,1)module ONshell FT spin s even d}) of on-shell Fradkin-Tseytlin modules 
 \begin{align}
& ~\chi^{\text{CHS-path int} \,|\, (2-s,s)}_{so(d+1,1)}(e^{-\mathcal{T}}, x_1,...,x_{d/2})=\chi_{so(d+1,1)}^{\text{on-shell FT}\,|\,(2-s,s)}(e^{-\mathcal{T}}, x_1,...,x_{d/2}),\nonumber\\
&\text{for}~~d=4,6,...~~\text{and}~~s=0,1,...~.\label{char so(d+1,1)module spin-s CHS PATH-INT even d}
\end{align}
Thus, it is natural to identify the $so(d+1,1)$-modules associated with these ``path-integral characters'' with the on-shell Fradkin-Tseytlin modules $\mathcal{D}^{\text{on-shell FT}}_{so(d+1,1)}(2-s,s)$ (with $d=4,6,...$) \citep{Beccaria:2014jxa, Basile:2018eac}.

\item 
 \textbf{For odd $\bm{d \geq 3}$:} the ``path-integral characters'' of \citep{Anninos:2020hfj} do \textbf{not} coincide with $so(d+1,1)$-characters that are conventionally associated with conformal  fields in $d$ dimensions.%
\footnote{The $d=3$ case has been already discussed in (\ref{char so(4,1)module CHS PATH-INT Delta=1}), where the underlying $so(4,1)$-module has been explicitly identified -- see also appendix \ref{app: character of CHS gravity in 3D}.} %
In particular, one would expect that the ``path-integral character'' of a conformal spin-$s$ gauge field in odd $d \geq 3$ dimensions should coincide with the respective $so(d+1,1)$-character of the  off-shell spin-$s$ Fradkin-Tseytlin module [eqs. (\ref{char so(4,1)module offshell FT scalar}), (\ref{char so(4,1)module offshell FT spin s}), (\ref{char so(d+1,1)module offshell FT spin s ANY d})], but this is not the case. To be specific, the ``path-integral characters'' for spin-$s$ conformal gauge fields in odd $d \geq 3$ dimensions are given by \citep{Anninos:2020hfj}
 \begin{align}
& \chi^{\text{CHS-path int} \,|\, (2-s,s)}_{so(d+1,1)}(e^{-\mathcal{T}}, x_1,...,x_{(d-1)/2})= ~\nonumber\\
   -&\Bigg[ (e^{-\mathcal{T}})^{d+s-2} ~\chi_{so(d)}^{\mathbb{Y}_s}(x_1,...,x_{(d-1)/2})-~ (e^{-\mathcal{T}})^{d+s-1}~\chi_{so(d)}^{\mathbb{Y}_{s-1}}(x_1,...,x_{(d-1)/2}) \Bigg]\,\mathcal{P}_{d}(e^{-\mathcal{T}},x_1,...)\nonumber\\
   &~~~+\chi_{so(d+1,1)}^{\text{off-shell FT}\,|\,(2-s,s)}(e^{-\mathcal{T}}, x_1,...,x_{(d-1)/2]}),~~~\text{for}~~~d=3,5,7,...~~\text{and}~~s=0,1,...~.\label{char so(d+1,1)module spin-s CHS PATH-INT odd d}
\end{align}
Note that for $d=3$, the ``path-integral characters'' (\ref{char so(d+1,1)module spin-s CHS PATH-INT odd d}) with $s \geq 1$ vanish due to eq. (\ref{char so(4,1)module offshell FT spin s}), while the $s=0$ character coincides with (\ref{char so(4,1)module CHS PATH-INT Delta=1}) -- see also \citep{metamorphosis}.
Interestingly, expression (\ref{char so(d+1,1)module spin-s CHS PATH-INT odd d}) appears to be an analytic continuation of the respective expression for the on-shell Fradkin-Tseytlin character (\ref{char so(d+1,1)module ONshell FT spin s even d}) to odd values of $d$. 
However, since the on-shell Fradkin-Tseytlin modules are not defined for odd $d \geq 3$, there is an important open question: what are the  $so(d+1,1)$-modules associated with the ``path-integral characters'' (\ref{char so(d+1,1)module spin-s CHS PATH-INT odd d})? In the present paper, we give an answer only for the $d=3$ case -- see appendix \ref{app: character of CHS gravity in 3D} and the discussions around eq. (\ref{char so(4,1)module CHS PATH-INT Delta=1}). It is natural that the construction presented in appendix \ref{app: character of CHS gravity in 3D} can be generalised for all odd $d \geq 3$.  We leave such a generalisation for future work.

 \end{itemize}
For all $d \geq 3$, the ``path-integral character'' of conformal higher-spin gravity on $S^d$ is given by summing over the individual spin-$s$ characters \citep{Anninos:2020hfj}, as
 \begin{align}
& ~\chi^{\text{CHS-path int}}_{so(d+1,1)}(e^{-\mathcal{T}}, x_1,...,x_{[d/2]})=\sum_{s=0,1,...}\chi^{\text{CHS-path int} \,|\, (2-s,s)}_{so(d+1,1)}(e^{-\mathcal{T}}, x_1,...,x_{[d/2]}),~\nonumber\\
&~~~~~\text{with}~~d=3,4,5,...~.\label{char so(d+1,1)module TOTAL CHS PATH-INT all d}
\end{align}
The spin sum on the right-hand side may be computed for $\mathcal{T}>0$ by adopting the regularisation prescription used in the cases of the total character of off-shell and on-shell conformal higher-spin gravity [eqs. (\ref{char so(d+1,1)module offshell CHS total REGULRISED}) and (\ref{char so(d+1,1)module ON-SHELL CHS total REGULRISED}), respectively].%
\footnote{In fact, for even $d \geq 4$, the total ``path-integral character'' (\ref{char so(d+1,1)module TOTAL CHS PATH-INT all d}) of conformal higher-spin gravity in $d$ dimensions coincides with the total character (\ref{char so(d+1,1)module ON-shell CHS total}) of on-shell conformal higher-spin gravity in $d$ dimensions.} %
The resulting expression can then be analytically continued to $\mathcal{T}<0$. Also, using similar arguments to the ones we used to obtain the invariance properties (\ref{char so(d+1,1)module offshell CHS total INVERSION}), (\ref{char so(d+1,1)module ON-SHELL CHS total INVERSION}), we find
\begin{align}\label{char so(d+1,1)module PATH-INT CHS total INVERSION}
& ~\chi^{\text{CHS-path int}}_{so(d+1,1)}(e^{-\mathcal{T}}, x_1,...,x_{[d/2]})=~\chi^{\text{CHS-path int}}_{so(d+1,1)}(e^{-|\mathcal{T}|}, x_1,...,x_{[d/2]}),~~~~~d \geq 3~.
\end{align}

As mentioned earlier, for even $d \geq 4$, the individual characters $\chi^{\text{CHS-path int} \,|\, (2-s,s)}_{so(d+1,1)}$ on the right-hand side of (\ref{char so(d+1,1)module TOTAL CHS PATH-INT all d}) are given by (\ref{char so(d+1,1)module spin-s CHS PATH-INT even d}), i.e. they coincide with characters of on-shell Fradkin-Tseytlin modules.
However, for odd $d \geq 3$, the individual characters $\chi^{\text{CHS-path int} \,|\, (2-s,s)}_{so(d+1,1)}$ are given by (\ref{char so(d+1,1)module spin-s CHS PATH-INT odd d}), and they do not correspond to $so(d+1,1)$-characters of  modules that are conventionally associated with conformal gauge fields in $d$ dimensions \citep{Basile:2018eac, Beccaria:2014jxa}.
 Also, note that for $d=3$, eq. (\ref{char so(d+1,1)module TOTAL CHS PATH-INT all d}) coincides with eq. (\ref{char so(4,1)module CHS PATH-INT Delta=1}) because $\chi^{\text{CHS-path int} \,|\, (2-s,s)}_{so(4,1)}=0$ for $s \geq 1$, while the only non-vanishing character is $\chi^{\text{CHS-path int} \,|\, (2,0)}_{so(4,1)} = \chi^{\text{CHS-path int}}_{so(4,1)}$. As mentioned earlier, the $so(4,1)$-module associated with the character $\chi^{\text{CHS-path int} \,|\, (2,0)}_{so(4,1)}$ is constructed in the present paper for the first time -- see appendix \ref{app: character of CHS gravity in 3D}.



%

    $$\bm{so(d,2)~~(\text{with}~~d \geq 4)}$$
     \paragraph{Characters of fields in the linearised spectrum of (non-supersymmetric) non-minimal type-A higher-spin gravity  on AdS$_{d+1}$.} The characters $\chi_{so(d,2)}^{(\Delta, s)}$ of the unitarisable irreducible $so(d,2)$-modules corresponding to the: massive $\Delta=d-2$ scalar and strictly massless spin-$s$ ($s \in \{1, 2,3 ,... \}$) gauge field  on AdS$_{d+1}$ are given by 
    \begin{align}
& \chi_{so(d,2)}^{(d-2,0)}(e^{i\,T}, x_1,...,x_{[d/2]})=~ (e^{i\,T})^{d-2} \, {P}_{d}(e^{i\,T},x_1,...,x_{[d/2]})~, \label{char so(d,2)module (d-2,0)}\end{align}
\begin{align}
   & \chi_{so(d,2)}^{(d+s-2,s)}(e^{i\,T}, x_1,...,x_{[d/2]})\nonumber\\
   &= ~(e^{i\,{T}})^{d+s-2} ~\chi_{so(d)}^{\mathbb{Y}_s}(x_1,...,x_{[d/2]}) ~P_{d}(e^{i\,T},x_1,...,x_{[d/2]})\nonumber\\
&~~~~~~-~(e^{i\,{T}})^{d+s-1} ~\chi_{so(d)}^{\mathbb{Y}_{s-1}}(x_1,...,x_{[d/2]}) ~P_{d}(e^{i\,T},x_1,...,x_{[d/2]})~,\label{char so(d,2)module (d+s-2,s) gauge}
\end{align}
respectively. Note that these expressions hold for all $d \geq 3$. For more details, see e.g. \citep{Basile:2018eac, Beccaria:2014jxa, Sun:AdS} and Appendix B of \citep{Basile:2016aen}.

\paragraph{Analytic continuation relations.} As in the $d=3$ case (\ref{anal cont of so(3,2) char (s+1,s) gauge + off-shell FT}), the $so(d,2)$-characters (\ref{char so(d,2)module (d-2,0)}), (\ref{char so(d,2)module (d+s-2,s) gauge}) of the fields that belong to the linearised spectrum of (non-supersymmetric) non-minimal type-A higher-spin gravity on AdS$_{d+1}$  are related to the  $so(d+1,1)$-characters of the fields in the linearised spectrum of non-minimal type-A higher-spin gravity on dS$_{d+1}$ through analytic continuation. In particular,
 %
 \begin{align}
   & \chi_{so(d,2)}^{(d+s-2,s)}(e^{i\,T}, x_1,...,x_{[d/2]})\Big|_{T \to \, i\, |\mathcal{T}|} \nonumber\\
   &= \,\chi_{so(d+1,1)}^{(d+s-2,s)}(e^{ - |\mathcal{T}|}, x_1,...,x_{[d/2]})-\,\chi_{so(d+1,1)}^{\text{off-shell FT}\,|\,(2-s,s)}(e^{-|\mathcal{T}|}, x_1,...,x_{[d/2]}),\label{anal cont of so(d,2) char (d+s-2,s) gauge + off-shell FT any d}
\end{align}
for $s=0,1,2,...$ and for all $d \geq 3$.
The $so(d+1,1)$-characters $\chi_{so(d+1,1)}^{(d+s-2,s)}(e^{ - |\mathcal{T}|}, x_1,...)$ of the linearised spectrum of higher-spin gravity on dS$_{d+1}$ are given in eqs. (\ref{char so(4,1)module (1,0)}), (\ref{char so(4,1)module (s+1,s) gauge}), (\ref{char so(d+1,1)module (d-2,0)}) and (\ref{char so(d+1,1)module (d+s-2,s)}). The $so(d+1,1)$-characters $\chi_{so(d+1,1)}^{\text{off-shell FT}\,|\,(2-s,s)}(e^{-|\mathcal{T}|}, x_1,...)$ of the off-shell Fradkin-Tseytlin fields in $d$ dimensions are given by eqs. (\ref{char so(4,1)module offshell FT scalar}), (\ref{char so(4,1)module offshell FT spin s}), (\ref{char so(d+1,1)module offshell FT SCALAR ANY d}) and (\ref{char so(d+1,1)module offshell FT spin s ANY d}). 

    In the case of even $d \geq 4$, we can re-express (\ref{anal cont of so(d,2) char (d+s-2,s) gauge + off-shell FT any d}) in a form where the characters of the on-shell (rather than the off-shell) Fradkin-Tseytlin modules appear. In particular, using (\ref{char so(d+1,1)module ONshell FT spin s even d}) we find the useful analytic continuation relation:
    \begin{align}
   & 2\,\chi_{so(d,2)}^{(d+s-2,s)}(e^{i\,T}, x_1,...,x_{d/2})\Big|_{T \to \, i \,|\mathcal{T}|} \nonumber\\
   &= \,\chi_{so(d+1,1)}^{(d+s-2,s)}(e^{ - |\mathcal{T}|}, x_1,...,x_{d/2})-\,\chi_{so(d+1,1)}^{\text{on-shell FT}\,|\,(2-s,s)}(e^{-|\mathcal{T}|}, x_1,...,x_{d/2}),\label{anal cont of TWO TIMES so(d,2) char (d+s-2,s) gauge + ON-shell FT EVEN d}
\end{align}
which holds  for even $d \geq 4$ and for all $s=0,1,...~$.%
\footnote{Eq. (\ref{anal cont of TWO TIMES so(d,2) char (d+s-2,s) gauge + ON-shell FT EVEN d}) was first observed at the level of restricted characters (i.e. characters with $x_1 = ... = x_{d/2}=1$) in \citep{Anninos:2020hfj}. } %
Another useful analytic continuation relation is found by combining eqs. (\ref{anal cont of so(d,2) char (d+s-2,s) gauge + off-shell FT any d}) and (\ref{anal cont of TWO TIMES so(d,2) char (d+s-2,s) gauge + ON-shell FT EVEN d}),
as
\begin{align}
   & \chi_{so(d+1,1)}^{\text{off-shell FT}\,|\,(2-s,s)}(e^{-|\mathcal{T}|}, x_1,...,x_{d/2})\nonumber\\
&=\chi_{so(d+1,1)}^{\text{on-shell FT}\,|\,(2-s,s)}(e^{-|\mathcal{T}|}, x_1,...,x_{d/2}) +\,\chi_{so(d,2)}^{(d+s-2,s)}(e^{i\,T}, x_1,...,x_{d/2})\Big|_{T \to \, i \,|\mathcal{T}|} 
~~,\label{anal cont: off-shell = on-shell + AdS}
\end{align}
which holds for even   $d \geq 4$ and for all $ s=0,1,...~$.
Summing over $s$, and adopting the same regularisation as in eqs.  (\ref{char so(d+1,1)module offshell CHS total REGULRISED}) and (\ref{char so(d+1,1)module ON-SHELL CHS total REGULRISED}), we find
\begin{align}
   & \sum_{s=0,1,...}e^{-\epsilon \, s}\chi_{so(d+1,1)}^{\text{off-shell FT}\,|\,(2-s,s)}(e^{-|\mathcal{T}|}, x_1,...,x_{d/2})\nonumber\\
=&\sum_{s=0,1,...}e^{-\epsilon \, s}\chi_{so(d+1,1)}^{\text{on-shell FT}\,|\,(2-s,s)}(e^{-|\mathcal{T}|}, x_1,...,x_{d/2}) +\sum_{s=0,1,...}e^{-\epsilon \, s}\,\chi_{so(d,2)}^{(d+s-2,s)}(e^{-|\mathcal{T}|}, x_1,...,x_{d/2})~ ,
\end{align}
where the splitting into two individual sums on the right-hand side is justified by their absolute convergence for $\epsilon>0$. Taking the limit $\epsilon \to 0^+$, we find
\begin{align}\label{tsi mourlis}
  & \chi_{so(d+1,1)}^{\text{off-shell CHS}}(e^{-|\mathcal{T}|}, x_1,...,x_{d/2})\nonumber\\
  &= \chi_{so(d+1,1)}^{\text{on-shell CHS}}(e^{-|\mathcal{T}|}, x_1,...,x_{d/2}) +\sum_{s=0,1,...}\,\chi_{so(d,2)}^{(d+s-2,s)}(e^{-\,|\mathcal{T}|}, x_1,...,x_{d/2}) .
\end{align}
For the sum of off-shell Fradkin-Tseytlin characters  we used eqs.  (\ref{char so(d+1,1)module offshell CHS total})-(\ref{superman off-shell}), while for the sum of on-shell Fradkin-Tseytlin characters we used  and (\ref{char so(d+1,1)module ON-shell CHS total})-(\ref{superman on-shell}). As far as the sum of the characters $\chi_{so(d,2)}^{(d+s-2,s)}(e^{-\,|\mathcal{T}|}, x_1,...,x_{d/2})$ is concerned, we used
\begin{align}
\lim_{\epsilon \to 0^+}\sum_{s=0,1,...}e^{-\epsilon \, s}\,\chi_{so(d,2)}^{(d+s-2,s)}(e^{-|\mathcal{T}|}, x_1,...,x_{d/2}) &= \sum_{s=0,1,...}\lim_{\epsilon \to 0^+}e^{-\epsilon \, s}\,\chi_{so(d,2)}^{(d+s-2,s)}(e^{-|\mathcal{T}|}, x_1,...,x_{d/2}) \\
&= \sum_{s=0,1,...}\chi_{so(d,2)}^{(d+s-2,s)}(e^{-|\mathcal{T}|}, x_1,...,x_{d/2}),
\end{align}
due to the dominated convergence theorem, since  $\sum_{s=0,1,...}\chi_{so(d,2)}^{(d+s-2,s)}(e^{-|\mathcal{T}|}, x_1,...,x_{d/2})$ converges absolutely, even in the absence of a regulator, and $0 < e^{- \epsilon \, s} \leq 1$. (The closed-form expression for this sum is known from the standard AdS Flato-Fronsdal theorem in terms of $so(d,2)$-characters \citep{Dolan2006} -- see also (\ref{AdS_d+1: CHAR Rac x Rac})).

\paragraph{Note.} Although the off-shell Fradkin–Tseytlin characters in the analytic continuation relation (\ref{anal cont of so(d,2) char (d+s-2,s) gauge + off-shell FT any d}) are evaluated at $e^{-|\mathcal{T}|}$ (rather than at $e^{-\mathcal{T}}$), this does not imply that the individual off-shell Fradkin–Tseytlin characters are invariant under $\mathcal{T}\to-\mathcal{T}$.  Similarly, although the on-shell Fradkin–Tseytlin characters in the analytic continuation relation (\ref{anal cont of TWO TIMES so(d,2) char (d+s-2,s) gauge + ON-shell FT EVEN d}) are evaluated at $e^{-|\mathcal{T}|}$, this does not imply that the individual on-shell Fradkin–Tseytlin characters are invariant under $\mathcal{T}\to-\mathcal{T}$.
However, as mentioned earlier, the total character of off-shell conformal higher-spin gravity in $d$ dimensions is invariant under $\mathcal{T}\to-\mathcal{T}$ for all $d \geq 3$ (see eqs. (\ref{char so(d+1,1)module offshell CHS total}) and (\ref{char so(d+1,1)module offshell CHS total INVERSION})). Similarly, the total character of on-shell conformal higher-spin gravity in even $d$ dimensions is invariant under $\mathcal{T}\to-\mathcal{T}$ for all even $d \geq 4$ (see eqs. (\ref{char so(d+1,1)module ON-shell CHS total}) and (\ref{char so(d+1,1)module ON-SHELL CHS total INVERSION})).
	\section{The conformally coupled scalar field on dS$_d$ as the scalar singleton of $so(d+1,1)$ }\label{sec: scalar}
	
	Consider the conformally coupled scalar field on dS$_{d}$ with $d \geq 2$ (see, e.g. \citep{Birrell:1982ix}). It satisfies the following field equation
	\begin{align} \label{EOM conf coup scalar 3D}
		\Box \Phi = \frac{d(d-2)}{4}\Phi,
	\end{align}
	where $\Box = \nabla_{\mu} \nabla^{\mu}$ is the Laplace-Beltrami operator on dS$_{d}$. Recall that we have set the dS radius to 1.

     \paragraph{Outline of the section.} (The following outline applies to $d\geq3$. The special case $d=2$ is discussed separately in section \ref{subsec: scalar the d=2 case}.) In this section, we first review how the set of positive-frequency Bunch-Davies mode solutions of eq. (\ref{EOM conf coup scalar 3D}) forms an irreducible module of the dS isometry algebra $so(d,1)$. This  module is promoted to a UIR of $so(d,1)$ in the complementary series by equipping it with the Klein-Gordon inner product $\braket{\cdot | \cdot}_{KG}$ (\ref{KG inner product on dSd}) \citep{Higuchi_thesis, Higuchi:1986wu, Penedones:2023uqc}.
    We also show that the same set of Bunch-Davies modes furnishes a UIR of the conformal algebra $so(d,2)$, which corresponds to the standard AdS scalar singleton representation (Rac) of $so(d,2)$ \citep{AngelopoulosLaoues1999, FlatoFronsdal1978}.
    
    We then explain how one can identify appropriate $so(d+1,1)$ generators preserving the field equation (\ref{EOM conf coup scalar 3D}) by analytically continuing the aforementioned $so(d,2)$ generators. This is achieved with the use of the techniques discussed in section \ref{subsec: anal cont so(d,2) --> so(d+1,1)}. Although the $so(d,2)$ symmetry can act on either a complex or a real conformally coupled scalar field on dS$_d$, the $so(d+1,1)$ symmetry can act only on a complex conformally coupled scalar field on dS$_d$ (or equivalently on a pair of real conformally coupled scalars). Note that the analytic continuation techniques used here are convenient tools; our dS singleton module can be defined without referring to analytic continuation from $so(d,2)$ to $so(d+1,1)$ by realising the $so(d+1,1)$-symmetry on a pair of real conformally coupled scalars. However, the action of $so(d+1,1)$ on a complex field is convenient because we would like to study the transformation properties of the Bunch-Davies modes under $so(d+1,1)$ and these modes are complex. 
     In particular, we show that the set of positive-frequency Bunch-Davies modes furnishes an {infinite-dimensional irreducible lowest weight module} of  $so(d+1,1)$, which we term ``\textit{scalar singleton module of $so(d+1,1)$}'' or ``\textit{scalar dS singleton}'', and we denote it by $\mathcal{D}^{\text{dS-Rac}}_{so(d+1,1)}$. This is a non-unitarisable $so(d+1,1)$-module; it does not correspond to any of the unitarisable $so(d+1,1)$-modules in the known classifications \citep{ottoson, schwarz, Higuchi_thesis, Higuchi:1986wu}.  Equipping this module with the Klein-Gordon inner product (\ref{KG inner product on dSd}) (which is $so(d,1)$-invariant, but fails to be $so(d+1,1)$-invariant), we construct the non-unitary irreducible  representation of $so(d+1,1)$ that we call  $\text{Rac}_{\,so(d+1,1)}=(\mathcal{D}_{so(d+1,1)}^{\text{dS-Rac}},\braket{\cdot | \cdot}_{KG})$. We then compute the character of $\mathcal{D}_{so(d+1,1)}^{\text{dS-Rac}}$ using our mode construction. 
    
    The discussion in this section concerns mainly the cases with $d \geq 3$, while the $d=2$ case is separately discussed in section \ref{subsec: scalar the d=2 case}. 
	\subsection{Conformally coupled scalar Bunch-Davies modes}
    
	Let us review some well-known facts concerning the mode solutions of eq. (\ref{EOM conf coup scalar 3D}) on global dS$_{d}$ ($d \geq 3$) (\ref{global dSd_metric}). We are interested in the mode solutions that can be obtained through analytic continuation of the scalar spherical harmonics on $S^{d}$, as explained in \citep{Higuchi:1986wu}. These mode solutions are also known as Bunch-Davies modes, and they are given by \citep{Higuchi:1986wu}:
	\begin{align}\label{conf scalar modes 3D}
		\Phi_{L\vec{M}}(t, \bm{\theta_{d-1}}) = \frac{1}{\sqrt{2L+d-2}}~(\cosh{t})^{-(d-2)/2}~\left(  \frac{1- i \sinh{t}}{1+i \sinh{t}} \right)^{\frac{L+(d-2)/2}{2}}~Y_{L\vec{M}}(\bm{\theta_{d-1}}).
	\end{align}
	The  angular momentum quantum number on $S^{d-1}$, $L$, takes the values: $L=0,1,\dots~$. The label $\vec{M}$ represents collectively  lower angular momentum quantum numbers,
\begin{align}\label{collective quant numbers scalar}
   \vec{M} \equiv (M_{d-2},M_{d-3},...,M_{1})~,
\end{align}
     on $S^{d-2}, S^{d-3},...,$ $S^{1}$, respectively, with
     \begin{align}
         L \geq M_{d-2} \geq M_{d-3}\geq... \geq  M_{2} \geq |M_{1}| \geq 0~,
     \end{align}
     where $M_1$ can be negative.
     The complex conjugates, $ \Phi_{L\vec{M}}(t, \bm{\theta_{d-1}})^{*}$, of the modes (\ref{conf scalar modes 3D}) are also solutions of eq. (\ref{EOM conf coup scalar 3D}). The functions $Y_{L\vec{M}}(\bm{\theta_{d-1}})$ are the scalar spherical harmonics on $S^{d-1}$,
     {i.e. eigenfunctions of the Laplace-Beltrami operator $\widetilde{\Box}$ on $S^{d-1}$ \citep{Higuchi:1986wu}, 
\begin{align}
    \widetilde{\Box}\, Y_{L\vec{M}}(\bm{\theta_{d-1}}) = -L(L+d-2)Y_{L\vec{M}}(\bm{\theta_{d-1}})~.
\end{align}
 They are normalised with respect to the standard inner product on $S^{d-1}$,
	\begin{align}\label{normlzn_S2 harmonics scalar}
		\int_{S^{d-1}} \sqrt{\tilde{g}}&\,d\bm{\theta_{d-1}}     ~{Y}_{L\vec{M}}(\bm{\theta_{d-1}})^{*}
		~{Y}_{L'\vec{M}'}(\bm{\theta_{d-1}}) =  \delta_{L L'} \,\delta_{\vec{M}\,   \vec{M}'},
	\end{align}
    where ${\tilde{g}}$ is the determinant of the $S^{d-1}$ metric (\ref{S^(d-1)_metric}), while $d\bm{\theta_{d-1}} \equiv d\theta_{d-1} d\theta_{d-2}...d\theta_{2} d\varphi $.
	For each value of $L \in \{0,1,...   \}$, the set of spherical harmonics $\{{Y}_{L\vec{M}}(\bm{\theta_{d-1}}) \}$ on $S^{d-1}$ with all possible values of $\vec{M}$ forms a UIR of $so(d)$  with highest weight $(L,0,...,0)$ \citep{Camporesi:1990wm, Higuchi:1986wu}.

	Let us introduce the Klein-Gordon scalar product between any two solutions $\Phi^{(1)}, \Phi^{(2)}$ of eq. (\ref{EOM conf coup scalar 3D}):
	\begin{align}\label{KG inner product on dSd}
		&\braket{\Phi^{(1)} |   \Phi^{(2)} }_{KG} = i~ ~\cosh^{d-1}{t}\nonumber\\
        &\times~\int_{S^{d-1}}\sqrt{\tilde{g}}~ d\bm{\theta_{d-1}} ~\left( \Phi^{(1)}(t, \bm{\theta_{d-1}})^*~  \frac{\partial}{\partial t}\Phi^{(2)}(t, \bm{\theta_{d-1}}) -\Phi^{(2)}(t, \bm{\theta_{d-1}})~\frac{\partial}{\partial t}\Phi^{(1)}(t, \bm{\theta_{d-1}})^*      \right)~.
	\end{align}
	This scalar product is time-independent and $so(d,1)-$invariant \citep{Higuchi:1986wu}.
	The mode functions (\ref{conf scalar modes 3D}) are normalised with respect to the Klein-Gordon inner product, as
	\begin{align}\label{KG norms dS3}
		& \braket{\Phi_{L \vec{M}} |   \Phi_{L'\vec{M}'} }_{KG} = \delta_{LL'}  \delta_{\vec{M} \vec{M}'},~~~\braket{\Phi_{L \vec{M}}^{*} |   \Phi_{L' \vec{M}'}^{*} }_{KG} = -\delta_{LL'}  \delta_{\vec{M} \vec{M}'} \nonumber \\
		&\braket{\Phi_{L\vec{M}} |   \Phi_{L'\vec{M}'}^{*} }_{KG} = 0~.
	\end{align}

\paragraph{{Positive and negative frequency conditions.}} The modes $\Phi_{L\vec{M}}(t, \bm{\theta_{d-1}})$ are the analogues of positive-frequency modes. In particular, in the short wavelength limit ($L \gg 1$), they behave as flat-space positive-frequency modes, in the sense that
	\begin{align} \label{pos free behaviour}
		\frac{\partial}{ \partial t} \Phi_{L\vec{M}} \sim - i \frac{L}{\cosh{t}} \Phi_{L\vec{M}},~~~~L \gg1~.
	\end{align}
	 Although we will not discuss the quantisation of the theory, we note that such  a generalised positive frequency condition can be used to define a dS-invariant vacuum for the corresponding free QFT, which is none other than the Bunch-Davies vacuum\footnote{See \citep{Higuchi:1991tn, Higuchi:1991tk, Higuchi:1991tm} for a nice exposition of the massless spin-2 case on global dS$_{4}$, where such a generalised positive frequency condition is also used.}. Similarly, the modes $\Phi^{*}_{L\vec{M}}$ are the analogues of negative-frequency modes and they do not mix with the positive-frequency modes under any isometry and conformal isometry transformation.  
\subsection{UIRs of $so(d,1)$ formed by the modes ($d \geq 3$)}

The Bunch-Davies modes of eq. (\ref{EOM conf coup scalar 3D}) on dS$_d$ are known to furnish a UIR of $so(d,1)$ \citep{Higuchi:1986wu}. Here we review the basic $so(d,1)$ representation theoretic properties of the Bunch-Davies modes for $d \geq 3$. The $d=2$ case is briefly discussed in section \ref{subsec: scalar the d=2 case}.

  \paragraph{$\bm{so(d,1)}$  symmetry transformations ($\bm{d \geq 3}$).} The Lie derivative $\pounds_{\xi}$ with respect to any dS Killing vector maps  positive (negative) frequency Bunch-Davies modes, $\Phi_{L\vec{M}}$, to linear combinations of other  positive (negative) frequency Bunch-Davies modes, see e.g.  \citep{Higuchi:1986wu}. 
	For example, the transformation rules for the action of the infinitesimal dS boost $\xi_{(0d)}$ (\ref{dS boost}) on the modes (\ref{conf scalar modes 3D}) are \citep{Higuchi:1986wu}%
      \footnote{We use a hat $\hat{}$ above the generators to denote that they act on a field. We remove the hat when we refer to the abstract generators.}:
	\begin{align}\label{J_(0d) acting on modes}
		\hat{J}_{0 \,d} \,\Phi_{L \vec{M}} \equiv  \pounds_{\xi_{(0\,d)}}  \Phi_{L\vec{M}}=&-\frac{i}{2} \sqrt{{(L+M_{d-2}+d-2)}{(L-M_{d-2}+1) }} ~\Phi_{L+1,\vec{M}}\nonumber\\
        &-\frac{i}{2} \sqrt{{(L+M_{d-2}+d-3)}{(L-M_{d-2}) }} ~ ~\Phi_{L-1,\vec{M}}~.
	\end{align}
	Similarly, the transformation rules for the action of the infinitesimal rotation $J_{2\,1}$, corresponding to the Killing vector $\xi_{(21)}^\mu \partial_\mu = \partial/ \partial \varphi$ (\ref{so(2) rotation Kil vec}), are \citep{Higuchi:1986wu}
	\begin{align}\label{so(2) rotation acting on modes}
		\hat{J}_{2\,1} \Phi_{L\vec{M}} \equiv \frac{\partial}{\partial \varphi}\Phi_{L\vec{M}} = iM_{1}~\Phi_{L\vec{M}}~.
	\end{align}
    The transformation rules of the modes under $so(d)$ are determined from the well-known representation-theoretic properties of the scalar spherical harmonics on $S^{d-1}$ \citep{Higuchi:1986wu}. In addition to $\hat{J}_{0\,\,d}$ (\ref{J_(0d) acting on modes}), the transformation rules under any boost $\hat{J}_{0\, \tilde{A}}$ ($\tilde{A}=1,...,d-1$) of $so(d,1)$ can be found using the commutator $[\hat{J}_{0\,\,d}~,~ \hat{J}_{d\,\,\tilde{A}}] = \hat{J}_{0\,\, \tilde{A}}$.

 \paragraph{{UIR of $\bm{so(d,1)}$ formed by the modes ($\bm{d \geq 3}$).}} The $so(d,1)$ Lie brackets between Killing vectors are preserved by the Lie derivatives, $[\pounds_{\xi} , \pounds_{\xi'}] \Phi_{L\vec{M}} = \pounds_{[\xi,\xi' ]} \Phi_{L\vec{M}}$. Thus, the  space of positive-frequency modes $ \{ \Phi_{L\vec{M}} \}$ (with all allowed values of $L$ and $\vec{M}$) forms an (irreducible) infinite-dimensional $so(d,1)$-module. 
        This module is promoted to a UIR of $so(d,1)$ by equipping it with the Klein-Gordon inner product. The reason is that this inner product is positive-definite for positive-frequency modes (\ref{KG norms dS3}), and moreover, the $so(d,1)$ generators, $\pounds_{\xi}$, are anti-hermitian \citep{Higuchi:1986wu} 
	\begin{align}
		\braket{\pounds_{\xi}\Phi^{(1)}|\Phi^{(2)}}_{KG}+ \braket{\Phi^{(1)}|\pounds_{\xi}\Phi^{(2)}}_{KG}=0~.
	\end{align}
	This representation is identified with the $so(d,1)$ UIR in the complementary series with labels $\Delta_{so(d,1)}=(d-2)/2$ and $s=0$ \citep{Higuchi_thesis, Higuchi:1986wu} (see \citep{Letsios:partI} for the translation of the representation-theoretic labels of \citep{Higuchi_thesis, Higuchi:1986wu} in modern notation). The negative-frequency modes $ \{ \Phi_{L\vec{M}}^{*} \}$ form an equivalent UIR \citep{Higuchi:1986wu}, where the negative of the Klein-Gordon inner product is the appropriate choice of the positive definite inner product [see (\ref{KG norms dS3})].

	
	   \subsection{A realisation of the Rac singleton of $so(d,2)$ on dS$_d$ ($d \geq 3$)}\label{subsec: AdS Rac singleton using scalars on dS_d}
       
       It is well-known that the field equation (\ref{EOM conf coup scalar 3D}) of the conformally coupled scalar on dS$_d$ enjoys invariance not only under $so(d,1)$ but also under the conformal algebra $so(d,2)$ for all $d \geq 2$. Here, we briefly discuss the $so(d,2)$-invariance of eq. (\ref{EOM conf coup scalar 3D}), and we show that the module furnished by the positive-frequency Bunch-Davies modes (\ref{conf scalar modes 3D}) on dS$_d$ gives a realisation of the Rac singleton UIR of $so(d,2)$ (\ref{def: AdS singletons as UIRs}).

       \paragraph{$\bm{so(d,2)}$ symmetry transformations  ($\bm{d \geq 3}$).} The generators of $so(d,2)$, and the way they act on the conformally coupled scalar field on dS$_d$, are given below:
	\begin{itemize}
		\item   Lie derivatives with respect to the Killing vectors (\ref{Killing equation dSD})  (these generate  the isometry algebra $so(d,1)$)
		\begin{align}\label{def: so(d,1)<so(d,2) transformation on scalar}
			\hat{J}_{A\,B} \Phi \equiv \pounds_{\xi_{(AB)}}\Phi = \xi_{(AB)}^{\rho}\partial_{\rho}\Phi,~~~~A,B=0,1,...,d,
		\end{align}
		\item Infinitesimal conformal transformations generated by genuine conformal Killing vectors (\ref{V=nabla phi})
		\begin{align}\label{def: genuine conf <so(d,2) transformation on scalar}
			\hat{J}_{-1\,\,A} \,\Phi \equiv V^{\rho}_{(A)} \partial_{\rho}\Phi + \frac{d-2}{2} \frac{\nabla_{\rho}V^{\rho}_{(A)}}{d} \Phi,~~~~A=0,1,...,d.
		\end{align}
	\end{itemize}
    These symmetry transformations obey the $so(d,2)$ commutation relations (\ref{abstract so(d,2) com relnts}).  Thus, the set of positive-frequency modes $ \{ \Phi_{L\vec{M}} \}$ (\ref{conf scalar modes 3D}) furnishes an (irreducible) infinite-dimensional $so(d,2)$-module. The $so(d,2)$ transformations in eqs. (\ref{def: so(d,1)<so(d,2) transformation on scalar}) and (\ref{def: genuine conf <so(d,2) transformation on scalar}), acting on the full field $\Phi$ (which is expanded in terms of positive- and negative-frequency Bunch-Davies modes), allow for $\Phi$  to be either complex or real. However, in the case of $so(d+1,1)$ transformations, which will be discussed in section \ref{subsec: scalar dS singleton}, the field $\Phi$ must be complex.

\paragraph{{Rac$_{so(d,2)}$ UIR  formed by the modes for $\bm{d \geq 3}$ (scalar singleton of $\bm{so(d,2)}$).}}  In order to study the $so(d,2)$-module furnished by the set of positive-frequency modes (\ref{conf scalar modes 3D}), we need to understand the transformation properties of the modes under $so(d,2)$. These transformation properties can be determined by studying the action of the generators $\hat{J}_{A\,B}$ (\ref{def: so(d,1)<so(d,2) transformation on scalar}) on the modes (this is known from the previous subsection), and the action of $\hat{J}_{-1\,\,0}$ on the modes. Expressions for the action of the generators $\hat{J}_{-1\,\, \tilde{A}}$ ($\tilde{A}=1,...,d$) can then be found  from the commutators $[\hat{J}_{-1\,\,0},\hat{J}_{0\,\,\tilde{A}}] = -\hat{J}_{-1\, \tilde{A}}$  (see (\ref{abstract so(d,2) com relnts})).

	After a simple calculation, we find that the generator $\hat{J}_{-1\,0}$, corresponding to the genuine conformal Killing vector $V^{\mu}_{(0)}$ (\ref{dS dilation conf}), acts on the modes $\Phi_{L\vec{M}}$ diagonally, as follows:
	\begin{align}\label{J_(-10) acting on modes}
		\hat{J}_{-1\,\,0} \,\Phi_{L\vec{M}} =~ i \left(L+\frac{d-2}{2} \right)~ \Phi_{L\vec{M}}.
	\end{align}
It is easy to show that we have a lowest-weight $so(d,2)$-module, where the lowest-weight state corresponds to the mode with $L=M_{d-2}=...=M_1=0$ in (\ref{collective quant numbers scalar}).

    We now equip the $so(d,2)$-module furnished by positive-frequency modes with the Klein-Gordon inner product (\ref{KG inner product on dSd}).
	Each of the $(d+2)(d+1)/2$ generators  of $so(d,2)$, $\hat{J}_{AB}$ and $\hat{J}_{-1A}$, is anti-hermitian with respect to the Klein-Gordon inner product (\ref{KG inner product on dSd}). Also, since the Klein-Gordon norm is positive definite for positive-frequency modes, the set $\{\Phi_{L \vec{M}}\}$ furnishes a UIR of $so(d,2)$. This UIR of  $so(d,2)$ has spin 0 and $\Delta_{so(d,2)} = (d-2)/2$,  and moreover, it remains unitary and irreducible when restricted to $so(d,1)$. Thus, the set of Bunch-Davies modes  $\{\Phi_{L \vec{M}}\}$ furnishes the Rac UIR of $so(d,2)$ (see the passage below eq. (\ref{def: AdS singletons as UIRs})) \citep{AngelopoulosLaoues1999, FlatoFronsdal1978}.


	\paragraph{Character of the Rac module of $\bm{so(d,2)}$ ($ \bm{d \geq 3}$).}  In view of our discussion of the scalar singleton $so(d+1,1)$-module in section \ref{subsec: scalar dS singleton}, let us introduce the character of the Rac module of $so(d,2)$, as it will be useful in our analysis in section \ref{subsec: scalar dS singleton}. 
 
The character of the Rac module of $so(d,2)$  is known \citep{Dolan2006, FlatoFronsdal1978}: 
\begin{align}\label{Rac character so(d,2)}
    \chi_{so(d,2)}^{\text{Rac}}(e^{i\,T},x_1,...,x_{[d/2]}) =& \Big( (e^{i\,T})^{(d-2)/2 } - (e^{i\,T})^{(d+2)/2 }  \Big) ~ P_{d}(e^{i\,T},x_1,...,x_{[d/2]})  \nonumber \\
    =& ~  \Big( (e^{i\,T})^{(d-2)/2 } +(e^{i\,T})^{d/2 }  \Big)~  P_{d}(e^{i\,T},x_1,...,x_{[d/2]})~( 1 - e^{i\,T})~,
\end{align}
where $P_{d}$ is given in eq. (\ref{def: useful function P'_d so(d,2)}). Note also that if we flip the sign of $T$ we have \citep{Basile:2018eac}
\begin{align}
    \chi_{so(d,2)}^{\text{Rac}}(e^{-i\,T},x_1,...,x_{[d/2]}) =&
     ~  (-1)^{d+1} ~\chi_{so(d,2)}^{\text{Rac}}(e^{+i\,T},x_1,...,x_{[d/2]}).
\end{align}
For later convenience, we note that this inversion property of the first argument also holds when the character expression is analytically continued to a  real argument $Z$ with $0<Z<1$, namely
\begin{align}\label{Rac character so(d,2) with T--> -T}
    \chi_{so(d,2)}^{\text{Rac}}(Z^{-1},x_1,...,x_{[d/2]}) =&
     ~  (-1)^{d+1} ~\chi_{so(d,2)}^{\text{Rac}}(Z,x_1,...,x_{[d/2]}).
\end{align}
Here, the character evaluated at $Z^{-1}$ is understood through analytic continuation of the closed-form character expression (\ref{Rac character so(d,2)}) beyond the domain of convergence of the trace (\ref{def: character SO(d,2)}).

The Rac character (\ref{Rac character so(d,2)}) can be also expressed in terms of the positive-frequency Bunch-Davies modes on dS$_d$. To be specific, using the Klein-Gordon inner product (\ref{KG inner product on dSd}) to compute the trace in (\ref{def: character SO(d,2)}), we have
\begin{align}\label{computing Rac character so(d,2) using KG}
		\chi_{so(d,2)}^{\text{Rac}}(e^{i\,T},x_1,...,x_{[d/2]}) &=\sum_{L=0}^{\infty}\sum_{{M}_{d-2,...,M_1}} \braket{\Phi_{L \vec{M}} |  \hat{g}'  ~ \Phi_{L\vec{M}} }_{KG}~ \nonumber\\     &=\sum_{L=0}^{\infty}\sum_{{M}_{d-2,...,M_1}} ~~ e^{ i\left(L + \tfrac{d-2}{2} \right)\,T}~\langle{\Phi_{L \vec{M}} | ~\prod_{j=1}^{[{d}/{2}]}x_j^{~i\,\hat{J}_{2j-1\,\,\,2j}} ~ \Phi_{L\vec{M}}} \rangle_{KG}~ .
	\end{align}
In order for the series in (\ref{computing Rac character so(d,2) using KG}) to converge, we replace $T$  with $T+ i \epsilon $ ($\epsilon >0$) so that $\big|e^{ i\left(L + \tfrac{d-2}{2} \right)\,(T+ i \epsilon)}\big|<1$. We let $\epsilon \to 0^+$ once the sum has been computed.
As a consistency check, for $d=3$ we readily find in this manner
	\begin{align}
		\chi_{so(3,2)}^{\text{Rac}}(e^{i\,T},x_1) & =\sum_{L=0}^{\infty}\sum_{M_1=-L}^{L} \braket{\Phi_{LM_1} |  e^{ \hat{J}_{-1\,\,0}~T}~e^{-\hat{J}_{1\,\,2}~ w} ~ \Phi_{LM_1} }_{KG}\nonumber\\
		&= \sum_{L=0}^{\infty} e^{i  (L+1/2)\,T} ~~\frac{e^{i (L+1)w } - e^{-i\,L\,w}}{e^{iw}-1} \nonumber \\
		&=\frac{(e^{iT})^{1/2}+(e^{i T})^{3/2}}{(1-e^{i T}\,x_1^{-1})(1-e^{ i T}\,x_1)},~~\text{where}~~x_1 \equiv e^{i w}~, \label{Rac character so(3,2)}
	\end{align}
    in agreement with (\ref{Rac character so(d,2)}).

\subsection{Conformally coupled scalar on dS$_2$ and its \texorpdfstring{$so(2,1),~so(2,2)$ and $so(3,1)$ modules}{.}} \label{subsec: scalar the d=2 case}

For $d=2$, the conformally coupled scalar field (\ref{EOM conf coup scalar 3D}) on dS$_2$ coincides with the massless minimally coupled scalar. Its modes have only one angular momentum quantum number $M_1$ which takes values in $\mathbb{Z}$. To find explicit expressions for the positive-frequency modes on global dS$_2$, we let $L \equiv |M_1|$ in (\ref{conf scalar modes 3D}), while the spherical harmonics on the spatial $S^1$ (\ref{S^(d-1)_metric}) are $Y_{M_1}(\varphi)= (2 \pi)^{-1/2}~e^{i \,M_1\, \varphi}$. To be specific, we have
\begin{align*}
		\Phi_{M_1}(t, \varphi) = \frac{1}{\sqrt{2|M_1|}}~\left(  \frac{1- i \sinh{t}}{1+i \sinh{t}} \right)^{|M_1|/2}~(2 \pi)^{-1/2}~e^{i \,M_1\, \varphi} ,~~~~M_1 \in \mathbb{Z}_{\neq 0},
\end{align*}
while we also have the constant zero-mode $\Phi_{0}= (2 \pi)^{-1/2}$.
The physical positive-frequency solution space, i.e. the quotient of the space spanned by the modes $\{\Phi_{M_1}\}$ (${M_1 =0,~\pm 1, \pm2,...}$) with the subspace spanned by the constant mode, furnishes a direct sum of two (chiral) discrete series UIRs of $so(2,1)$ with $\Delta_{so(2,1)}=1$, where the positive-definite inner product is the Klein-Gordon one (\ref{KG inner product on dSd}) -- see, e.g., \citep{Anninos:2023lin, Farnsworth:2024yeh}. In particular, one of the two UIRs is furnished by the modes with $M_1 =1,2,...~$, $\{ \Phi_{M_1}\}_{M_1 \geq 1}$, and the other by modes with $M_1=-1,-2,....~$, $\{ \Phi_{M_1}\}_{M_1 \leq -1}$. The $M_1=0$ mode has zero Klein-Gordon norm and is identified with zero in the physical solution space. The action of $\hat{J}_{02}$ on the modes with $ M_1 \geq 2$ and $M_1 \leq -2$ can be found by letting $M_{d-2}=0$ and $d=2$ in (\ref{J_(0d) acting on modes}), while care must be taken when writing down $\hat{J}_{0\,2} \Phi_{M_1=\pm 1}$ because of the appearance of the $M_1=0$ mode on the right-hand side which has zero Klein-Gordon norm -- see, e.g., \citep{Letsios:2026ypo}. Eq. (\ref{so(2) rotation acting on modes}) holds as it is.

Also, each of the two aforementioned chiral $so(2,1)$ UIRs extends to a UIR of the conformal algebra $so(2,2)$ -- note that the conformal energy generator $\hat{J}_{-1\,0}$ acts on the modes as in   (\ref{J_(-10) acting on modes})  upon replacing $L$ with $|M_1|$ (see also \citep{Farnsworth:2024yeh}). The two sets of chiral modes on dS$_2$ give a realisation of the direct sum of two chiral scalar AdS singleton UIRs (scalar singleton modules of $so(2,2)$). Moreover, working as in section \ref{subsec: scalar dS singleton}, one can show that the same set of modes forms a direct sum of two chiral, non-unitarisable, irreducible, lowest-weight $so(3,1)$-modules that we call ``scalar singleton modules of $so(3,1)$'' (we write $\mathcal{D}^{\text{dS-Rac}}_{\,so(3,1)} =\mathcal{D}^{\text{dS-Rac}\,+}_{\,so(3,1)} \oplus \mathcal{D}^{\text{dS-Rac}\,-}_{\,so(3,1)}$). Details on the scalar singleton modules of $so(d+1,1)$ with $d+1 \geq 4$ can be found in section \ref{subsec: scalar dS singleton}.

	\subsection{The scalar dS singleton} \label{subsec: scalar dS singleton}
Before defining the scalar dS singleton  (i.e. the scalar singleton module of $so(d+1,1)$), let us explain how the generators of $so(d+1,1)$ act on the solution space of eq. (\ref{EOM conf coup scalar 3D}) on dS$_d$.
    
    \paragraph{$\bm{so(d+1,1)}$ symmetry transformations  ($\bm{d +1\geq 4}$).}
	Applying the analytic continuation techniques discussed in section \ref{subsec: anal cont so(d,2) --> so(d+1,1)} (relating $so(d,2)$ to $so(d+1,1)$), we find that the field equation (\ref{EOM conf coup scalar 3D}) of the conformally coupled scalar on dS$_d$ enjoys invariance under not only $so(d,1)$ but also $so(d+1,1)$. The   generators of $so(d+1,1)$ and the way they act on the conformally coupled scalar field are given below:
	\begin{itemize}
		\item   Lie derivatives with respect to the Killing vectors (\ref{Killing equation dSD}) of dS$_{d}$
		\begin{align} \label{def: so(d,1)<so(d+1,1) transformation on scalar}
\hat{\mathcal{J}}_{A\,\,B}~ \Phi \equiv \pounds_{\xi_{(AB)}}\Phi = \xi_{(AB)}^{\rho}\partial_{\rho}\Phi,~~~~A,B=0,1,...,d~,
		\end{align}
        generating the dS isometry algebra $so(d,1)$. These transformations are identical with the ones generated by $\hat{J}_{A\,\,B}$ in (\ref{def: so(d,1)<so(d,2) transformation on scalar}).
		
		\item Analytically continued  conformal transformations generated by genuine conformal Killing vectors (\ref{V=nabla phi}) 
\begin{align}\label{def: genuine conf <so(d+1,1) transformation on scalar}
			\hat{\mathcal{J}}_{d+1\,\, A}~ \Phi \equiv i\,\Big(V^{\rho}_{(A)} \partial_{\rho}\Phi + \frac{d-2}{2} \frac{\nabla_{\rho}V^{\rho}_{(A)}}{d} \Phi \Big),~~~~A=0,1,...,d.
		\end{align}
	\end{itemize}
The $so(d+1,1)$ transformations in eqs. (\ref{def: so(d,1)<so(d+1,1) transformation on scalar}) and (\ref{def: genuine conf <so(d+1,1) transformation on scalar}), acting on the full field $\Phi$ (which is expanded in terms of positive- and negative-frequency Bunch-Davies modes), require that $\Phi$ is complex. This is due to the factor of $i$ in eq. (\ref{def: genuine conf <so(d+1,1) transformation on scalar}). Alternatively, one can readily realise these $so(d+1,1)$ transformations in terms of two real scalar fields $\Phi_{1}$ and $\Phi_{2}$ with $\Phi = \Phi_1 + i\, \Phi_2$. In this case, one finds that the analytically continued genuine conformal transformation (\ref{def: genuine conf <so(d+1,1) transformation on scalar}) mixes the two real fields $\Phi_{1}$ and $\Phi_{2}$. Here, we use the realisation involving one complex scalar field since we are interested in the action of $so(d+1,1)$ on the Bunch-Davies modes which are complex.

 The generators $\hat{\mathcal{J}}_{A\,B}$ (\ref{def: so(d,1)<so(d+1,1) transformation on scalar}) and  $ \hat{\mathcal{J}}_{d+1\,\, C}$ (\ref{def: genuine conf <so(d+1,1) transformation on scalar}) ($A,B,C=0,1,...,d$)  obey the $so(d+1,1)$ commutation relations (\ref{abstract so(d+1,1) com relnts}), and the set of positive-frequency modes $ \{ \Phi_{L\vec{M}} \}$ (\ref{conf scalar modes 3D}) (which are naturally complex) furnishes an irreducible infinite-dimensional $so(d+1,1)$-module. Below we identify this module with the scalar dS singleton, i.e. the scalar singleton module of $so(d+1,1)$, which we denote by $\mathcal{D}^{\text{dS-Rac}}_{so(d+1,1)}$.

    \paragraph{{Defining the scalar singleton module of $\bm{so(d+1,1)}$, $\bm{\mathcal{D}^{\text{dS-Rac}}_{so(d+1,1)}}$ ($\bm{d+1 \geq 4}$).}} The structure of the $so(d+1,1)$-module furnished by the set of modes $\{ \Phi_{L \vec{M}} \}$ (\ref{conf scalar modes 3D}) (i.e. modes with all allowed values of $L$ and $\vec{M}$) can be determined by the action of the $so(d+1,1)$-generators on the modes, as follows.
	 The explicit expressions for the action of the $so(d,1) \subset so(d+1,1)$ generators $\hat{\mathcal{J}}_{A\,B}$ (\ref{def: so(d,1)<so(d+1,1) transformation on scalar}) on $\Phi_{L \vec{M}}$ coincide with the expressions for the action of $\hat{J}_{A\,B}$ (\ref{def: so(d,1)<so(d,2) transformation on scalar}) discussed in the previous subsection. Also, the explicit expressions for  $\hat{\mathcal{J}}_{d+1\,\,A} \Phi_{L \vec{M}}$ (\ref{def: genuine conf <so(d+1,1) transformation on scalar}) are given by $i \times \hat{J}_{-1\,\,A}\Phi_{L \vec{M}}$ [see eq. (\ref{def: genuine conf <so(d,2) transformation on scalar})]. 
     Let us present some useful transformation formulae
    \begin{align}\label{calligraphic J_(0d) acting on modes}
		\hat{\mathcal{J}}_{0 \,d} \,\Phi_{L \vec{M}}=\hat{{J}}_{0 \,d} \,\Phi_{L \vec{M}} =&-\frac{i}{2} \sqrt{{(L+M_{d-2}+d-2)}{(L-M_{d-2}+1) }} ~\Phi_{L+1,\vec{M}}\nonumber\\
        &-\frac{i}{2} \sqrt{{(L+M_{d-2}+d-3)}{(L-M_{d-2}) }} ~ ~\Phi_{L-1,\vec{M}}~,
	\end{align}
	\begin{align}\label{calligraphic so(2) rotation acting on modes}
		\hat{\mathcal{J}}_{2\,1} \Phi_{L\vec{M}} \equiv \frac{\partial}{\partial \varphi}\Phi_{L\vec{M}} = iM_{1}~\Phi_{L\vec{M}}~,
	\end{align}
\begin{align}\label{calligraphic J_(d+1,d) acting on modes}
		\hat{\mathcal{J}}_{d+1\, \,d} \,\Phi_{L \vec{M}} =&-\frac{i}{2} \sqrt{{(L+M_{d-2}+d-2)}{(L-M_{d-2}+1) }} ~\Phi_{L+1,\vec{M}}\nonumber\\
        &+\frac{i}{2} \sqrt{{(L+M_{d-2}+d-3)}{(L-M_{d-2}) }} ~ ~\Phi_{L-1,\vec{M}}~,
	\end{align}
	\begin{align}\label{calligr J_(0,d+1) acting on modes}
		&\hat{\mathcal{J}}_{0\,\,d+1} \Phi_{L \vec{M}} = -i\, \hat{J}_{-1\,\,0} \Phi_{L\vec{M}} = \left(L+\frac{d-2}{2} \right)~ \Phi_{L\vec{M}}, ~~~~(\text{where}~~L=0,1,...)~.
	\end{align}
Although these expressions were obtained through analytic continuation from the action of the $so(d,2)$ generators, they can also be readily verified though direct calculation.
The action of the $so(d+1,1)$ generators on the positive-frequency Bunch-Davies modes $\{\Phi_{L\vec{M}}\}$ determines the structure of the module. 
    We call this (irreducible) infinite-dimensional $so(d+1,1)$-module ``\textit{scalar singleton module of} $so(d+1,1)$'' or ``\textit{scalar dS singleton}''. We denote it by $\mathcal{D}^{\text{dS-Rac}}_{so(d+1,1)}$. This module is not unitarisable; it is easy to check that it does not correspond to any of the known unitarisable irreducible $so(d+1,1)$-modules \citep{ottoson, schwarz, Higuchi_thesis, Higuchi:1986wu}. (Non-unitarisability also follows directly from eq. (\ref{calligr J_(0,d+1) acting on modes}), since the generator $\hat{\mathcal J}_{0\,d+1}$ possesses non-zero real eigenvalues and thus cannot be anti-Hermitian with respect to any positive-definite inner product on the module.) 
    
    The module $\mathcal{D}^{\text{dS-Rac}}_{so(d+1,1)}$ shares similarities with the Rac module of $so(d,2)$ \citep{AngelopoulosLaoues1999, FlatoFronsdal1978}. For example,  $\mathcal{D}^{\text{dS-Rac}}_{so(d+1,1)}$ remains irreducible when restricted to $so(d,1)$. However, interestingly, the resulting irreducible $so(d,1)$-module is unitarisable (as discussed earlier). Moreover, under the decomposition $so(d+1,1) \supset so(d)$, each $so(d)$-module occurring in the decomposition appears with multiplicity one akin to the decomposition $so(d,2) \supset so(d)$ in the case of the Rac module of $so(d,2)$. These features are evident from our construction. {The $d=2$ case is briefly discussed in section \ref{subsec: scalar the d=2 case}}.

\paragraph{Lowest weight.} Let us show that $\mathcal{D}^{\text{dS-Rac}}_{so(d+1,1)}$ is a lowest weight $so(d+1,1)$-module. The lowest weight state corresponds to the mode solution (\ref{conf scalar modes 3D}) with $L=0$ (this also implies $\vec{M} = \vec{0}$, i.e. $M_{d-2}=...=M_2 = M_1 =0$ in (\ref{collective quant numbers scalar})). This mode is given by 
\begin{align}\label{conf scalar modes L=0}
		\Phi_{0 \, \vec{0}}(t) =~\frac{1}{\sqrt{\text{vol}(S^{d-1})}} \frac{1}{\sqrt{d-2}}~(\cosh{t})^{-(d-2)/2}~\left(  \frac{1- i \sinh{t}}{1+i \sinh{t}} \right)^{\frac{d-2}{4}}~,
	\end{align}
    and has no dependence on $\bm{\theta_{d-1}}$. We used the fact that the scalar spherical harmonic $Y_{0 \vec{0}}$ on $S^{d-1}$ is constant and equal to $1/ \sqrt{\text{vol}(S^{d-1})}$.
The mode $\Phi_{0~\vec{0}}(t)$, being independent of $\bm{\theta_{d-1}}$, is annihilated by all $so(d)$ generators, $\hat{\mathcal{J}}_{\tilde{A} \,\tilde{B}}$ ($\tilde{A},\tilde{B},=1,...,d$), i.e. Lie derivatives with respect to Killing vectors of $S^{d-1}$,
\begin{align}
    \hat{\mathcal{J}}_{\tilde{A}\, \tilde{B}}\Phi_{0~\vec{0}}(t)  \equiv \pounds_{\xi_{(\tilde{A}  \tilde{B})}} \Phi_{0~\vec{0}}(t)=0~.
\end{align}
To verify that $\Phi_{0 \,\vec{0}}$ corresponds to a lowest weight state, consider the lowering operators
\begin{align}\label{def: lower op so(d+1,1) scalar}
    \hat{\mathcal{K}}_{\tilde{A}} \equiv \hat{\mathcal{J}}_{0\,\tilde{A}} -\hat{\mathcal{J}}_{d+1\,\,\tilde{A}},~~~~\tilde{A}=1,...,d~.
\end{align}
From eqs. (\ref{calligraphic J_(0d) acting on modes}) and (\ref{calligraphic J_(d+1,d) acting on modes}) we obtain an explicit expression for the action of one of them on the modes
\begin{align}
    \hat{\mathcal{K}}_d \Phi_{L \vec{M}}=-i~\sqrt{{(L+M_{d-2}+d-3)}{(L-M_{d-2}) }} ~ ~\Phi_{L-1,\vec{M}},
\end{align}
  and, clearly, $\Phi_{0 \,\vec{0}}$ is annihilated
\begin{align}
    \hat{\mathcal{K}}_d \Phi_{0 \,\vec{0}}=0.
\end{align}
Then, using the commutation relation,
\begin{align}
    [\hat{\mathcal{J}}_{\tilde{A}\,\,\,d}~,~\hat{\mathcal{K}}_d ] = \hat{\mathcal{K}}_{\tilde{A}},~~~\text{with}~~\tilde{A}=1,...,d-1~,
\end{align}
we find that $\Phi_{0 \,\vec{0}}$ is annihilated by all lowering operators $\hat{K}_{\tilde{A}}$.

	\paragraph{Equipping $\mathcal{D}^{\text{dS-Rac}}_{so(d+1,1)}$ with the Klein-Gordon inner product (\ref{KG inner product on dSd}).} Although the Klein-Gordon norm is positive definite for the modes $\{\Phi_{L \vec{M}}\}$ (\ref{conf scalar modes 3D}), the $so(d+1,1)$ representation furnished by them is non-unitary. The reason is that the Klein-Gordon inner product is not preserved by all generators of $so(d+1,1)$; although
	the $so(d,1)$ generators $\hat{\mathcal{J}}_{AB}$ ($A,B=0,1,...,d$) are anti-hermitian, the generators $\hat{\mathcal{J}}_{d+1\,\,A}$ are hermitian with respect to the Klein-Gordon inner product (\ref{KG inner product on dSd}). Thus, the set of positive-frequency Bunch-Davies modes  $\{\Phi_{L \vec{M}}\}$ on global dS$_d$ forms an infinite-dimensional lowest weight non-unitary irreducible representation of $so(d+1,1)$, which restricts to a UIR of $so(d,1)$. This non-unitary $so(d+1,1)$-representation is the scalar singleton of $so(d+1,1)$, $\text{Rac}_{\,so(d+1,1)}$, and it corresponds to the following pair
\begin{align}\label{def: dS rac (module, KG)}
    \text{Rac}_{\,so(d+1,1)}=(\mathcal{D}_{so(d+1,1)}^{\text{dS-Rac}},\braket{\cdot | \cdot}_{KG}). 
\end{align}
	

	\subsubsection{The \texorpdfstring{$so(d+1,1)$}{.}-character of the scalar dS singleton  }

    We will compute the character of $\mathcal{D}^{\text{dS-Rac}}_{so(d+1,1)}$ ($ d \geq 3$) using our mode construction and the Klein-Gordon inner product (\ref{KG inner product on dSd}). We are interested in the characters of group elements of the form (\ref{def: group element expon Cartan}). Using (\ref{def: character}), (\ref{KG inner product on dSd}) and (\ref{calligr J_(0,d+1) acting on modes}), we express the character as a sum
\begin{align}\label{computing Rac character so(d+1,1) using KG}
		\chi_{so(d+1,1)}^{\text{dS-Rac}}(e^{\mathcal{T}},x_1 , ..., x_{[d/2]})
       &=\sum_{L=0}^{\infty}\sum_{{M}_{d-2,...,M_1}} e^{ \left(L + \tfrac{d-2}{2} \right)\,\mathcal{T}}\langle{\Phi_{L \vec{M}} | ~~\prod_{j=1}^{[{d}/{2}]}x_j^{~i\,\hat{\mathcal{J}}_{2j-1~\,2j}} ~ \Phi_{L\vec{M}}} \rangle_{KG}~ ,
	\end{align}
    where we let $\mathcal{T} <0$ for the $L$-sum to converge. Note that, although the Klein–Gordon inner product (\ref{KG inner product on dSd}) is not invariant under the full dS algebra, ${so}(d+1,1)$, the operator $e^{\mathcal{T}~\hat{\mathcal{J}}_{0~d+1}}~\prod_j~x_j^{~i\,\hat{\mathcal{J}}_{2j-1~\,2j}}$  appearing in the trace in eq. (\ref{computing Rac character so(d+1,1) using KG}) is trace class for $\mathcal{T}<0$. Indeed, it is straightforward to check that the trace norm of the operator,
    \begin{align}\sum_{L=0}^\infty &\sum_{M_{d-2},...,M_1}  ~\langle\Phi_{L\vec{M}}\Big|\Bigg(\Big(e^{\mathcal{T}~\hat{\mathcal{J}}_{0~d+1}}~\prod_j~x_j^{~i\,\hat{\mathcal{J}}_{2j-1~\,2j}}  \Big)^\dagger~\times \Big(e^{\mathcal{T}~\hat{\mathcal{J}}_{0~d+1}}~\prod_k~x_k^{~i\,\hat{\mathcal{J}}_{2k-1~2k}}\Big)\Bigg)^{1/2}~\Phi_{L\vec{M}} \rangle_{KG} \nonumber\\
    &= \sum_{L=0}^\infty \sum_{M_{d-2},...,M_1}  ~e^{\left(   L+ \tfrac{d-2}{2}\right)~\mathcal{T}~}  
    \end{align}
    is finite for $\mathcal{T} <0$. The reason is that for each fixed value of $L$, the sum $\sum_{M_{d-2},...,M_1} $ is equal to the dimension of the $so(d)$-representation with highest weight $(L,0,...,0)$, and this dimension grows only polynomially with $L$.
    However, for $\mathcal{T}>0$, the character expression in (\ref{computing Rac character so(d+1,1) using KG}), as well as the closed-form expressions that we give below, are understood in the sense of analytic continuation rather than as convergent Hilbert-space traces.

 \paragraph{$\bm{d}=3$.}   The summations in (\ref{computing Rac character so(d+1,1) using KG}) can be readily computed  for $d=3$ (using (\ref{calligr J_(0,d+1) acting on modes}), (\ref{calligraphic so(2) rotation acting on modes}))
  \begin{align}
		\chi_{so(4,1)}^{\text{dS-Rac}} (e^{\mathcal{T}} , x_1) 
		&=\frac{(e^{\mathcal{T}})^{1/2}+(e^{\mathcal{T}})^{3/2}}{(1-e^{\mathcal{T}}\,x_1^{-1})(1-e^{\mathcal{T}}\,x_1)}~.
	\end{align}
 Although the summation was performed for $\mathcal{T}<0$,  we can analytically continue the character to $\mathcal{T} >0$. Indeed, the closed-form expression for the character
    is well-defined for all $\mathcal{T} \in \mathbb{R}$ (except for the singular combination of values $\mathcal{T}=0$ and $x_1=1$).
The dS scalar singleton character remains unchanged if we replace $\mathcal{T}$ by $-\mathcal{T}$, and thus,
        \begin{align}\label{Rac character so(4,1)}
	\chi_{so(4,1)}^{\text{dS-Rac}}(e^{-\mathcal{T}},x_1)  =	\chi_{so(4,1)}^{\text{dS-Rac}}(e^{-|\mathcal{T}|},x_1)  
		&=\frac{(e^{-|\mathcal{T}|})^{1/2}+(e^{-|\mathcal{T}|})^{3/2}}{(1-e^{-|\mathcal{T}|}\,x_1^{-1})(1-e^{-|\mathcal{T}|}\,x_1)}~.
    \end{align}
    We also observe that the dS scalar singleton character  is related to the Rac character of $so(3,2)$ (\ref{Rac character so(3,2)}) as
    \begin{align}
        \chi_{so(4,1)}^{\text{dS-Rac}}(e^{-|\mathcal{T}|},x_1) = \chi_{so(3,2)}^{\text{Rac}}(e^{i\,T},x_1)\Big|_{T \to\,  i \,|\mathcal{T}|}~.
    \end{align}
    \\
    \\
    \paragraph{$\bm{d} \geq 3$.}   The computation of the sum in (\ref{computing Rac character so(d+1,1) using KG}) for $d \geq 4$ is more tedious. Instead let us use a quick way to determine the final result for all $d \geq 3$ by exploiting the known expression for the character of the Rac module of $so(d,2)$ [see eqs. (\ref{Rac character so(d,2)}) and (\ref{computing Rac character so(d,2) using KG})]. Recalling the discussion of section \ref{subsec: anal cont so(d,2) --> so(d+1,1)} concerning the analytic continuation from $so(d,2)$ to $so(d+1,1)$, we observe that $  \chi_{so(d,2)}^{\text{Rac}}(e^{i\,T},x_1,...,x_{[d/2]})$ in eq. (\ref{computing Rac character so(d,2) using KG}) can be analytically continued to   $\chi_{so(d+1,1)}^{\text{dS-Rac}}(e^{\mathcal{T}},x_1,...,x_{[d/2]})$ in eq. (\ref{computing Rac character so(d+1,1) using KG}) by making the following replacements:
    \begin{align}
    & T \to i \,|\mathcal{T}|=- i\, \mathcal{T},~~~\hat{J}_{2j-1\,\,\,2j} \to\hat{\mathcal{J}}_{2j-1\,\,\,2j} ~~\text{with}~j=1,...,[d/2]~\text{and}~~\mathcal{T}<0, 
    \end{align}
    where we choose $\mathcal{T} <0$ for the sum in (\ref{computing Rac character so(d+1,1) using KG})  to converge. [The replacement $ T \to - i\, \mathcal{T}$ ($\mathcal{T} <0$) makes the summation in (\ref{computing Rac character so(d,2) using KG}) convergent, as it plays a role similar to that of the replacement $T \to T + i \epsilon$ ($\epsilon >0$) discussed below eq. (\ref{computing Rac character so(d,2) using KG}).] Using these analytic continuation techniques, we find an expression for the desired character
   \begin{align}\label{Rac character so(d+1,1) zero-th try}
    \chi_{so(d+1,1)}^{\text{dS-Rac}}(e^\mathcal{T},x_1,...,x_{[d/2]}) 
    =&  ~\chi_{so(d,2)}^{\text{Rac}}(e^{i\,T},x_1,...,x_{[d/2]})\Big|_{T \to -i \,\mathcal{T}}~,~~~~\mathcal{T}<0,
\end{align}
for all $d \geq 3$. Although the $L$-sum in the initial expression (\ref{computing Rac character so(d+1,1) using KG}) converges for $\mathcal{T} <0$, the final expression (\ref{Rac character so(d+1,1) zero-th try}) for the character is well-defined for all $\mathcal{T} \in \mathbb{R}$ (except for the singular combination of values $\mathcal{T}=0$ and $x_{j}=1$). We thus analytically continue the character so that $\mathcal{T} \in \mathbb{R}$. We also have the following property for the character with flipped sign of $\mathcal{T}$,
\begin{align}\label{Rac character so(d+1,1) with tau--> -tau}
    \chi_{so(d+1,1)}^{\text{dS-Rac}}(e^{\mathcal{T}},x_1,...,x_{[d/2]}) 
    =& ~  (-1)^{d+1} ~\chi_{so(d+1,1)}^{\text{dS-Rac}}(e^{-\mathcal{T}},x_1,...,x_{[d/2]}),~
\end{align}
which follows from (\ref{Rac character so(d,2) with T--> -T}), and thus,
\begin{align}\label{Rac character so(d+1,1) first try}
    \chi_{so(d+1,1)}^{\text{dS-Rac}}(e^{-\mathcal{T}},x_1,...,x_{[d/2]}) 
    =&  ~\chi_{so(d,2)}^{\text{Rac}}(e^{\,i\,T},x_1,...,x_{[d/2]})\Big|_{T \to \,i \,\mathcal{T}}~,~~~\text{for}~~~\mathcal{T} \in \mathbb{R},
\end{align}
except for the singular combination $\mathcal{T}=0$ and $x_j=1$.

We can express the dS Rac character (\ref{Rac character so(d+1,1) first try}) more explicitly by using (\ref{Rac character so(d,2)}), as
\begin{align}
    \chi_{so(d+1,1)}^{\text{dS-Rac}}(e^{-\mathcal{T}},x_1,...,x_{[d/2]}) =& \Big( (e^{-\mathcal{T}})^{(d-2)/2 } - (e^{-\mathcal{T}})^{(d+2)/2 }  \Big) ~ P_{d}(e^{ -\mathcal{T}},x_1,...,x_{[d/2]}) \nonumber \\
    =& ~  \Big( (e^{- \mathcal{T}})^{(d-2)/2 } +(e^{-\mathcal{T}})^{d/2 }  \Big)~  P_{d}( e^{-\mathcal{T}},x_1,...,x_{[d/2]})~( 1 - e^{-\mathcal{T}})~,
\end{align}
where $P_{d}$ is defined in (\ref{def: useful function P'_d so(d,2)}).
Finally, by expressing all $\mathcal{T}$-dependence in terms of $|\mathcal{T}|$ with the use of (\ref{Rac character so(d+1,1) with tau--> -tau}), and applying eq. (\ref{relating P_d and P_d'}), we find 
\begin{align}
   d~\text{odd}:~\chi_{so(d+1,1)}^{\text{dS-Rac}}(e^{-\mathcal{T}},x_1,...,x_{(d-1)/2}) &=\chi_{so(d+1,1)}^{\text{dS-Rac}}(e^{-|\mathcal{T}|},x_1,...,x_{(d-1)/2}) \nonumber \\ &=  \Big( (e^{- |\mathcal{T}|})^{(d-2)/2 } +(e^{-|\mathcal{T}|})^{d/2 }  \Big)~  \mathcal{P}_{d}( e^{-|\mathcal{T}|},x_1,...)\nonumber\\
   &~~~~~\times ( 1 - e^{-|\mathcal{T}|})~  , \label{FINAL Rac character so(d+1,1) odd d} \\ 
   &\nonumber \\
  d~\text{even}:  ~ \chi_{so(d+1,1)}^{\text{dS-Rac}}(e^{-\mathcal{T}},x_1,...,x_{d/2}) & =\text{sgn}(\mathcal{T})~\chi_{so(d+1,1)}^{\text{dS-Rac}}(e^{-|\mathcal{T}|},x_1,...,x_{d/2}) \nonumber  \\
  &= ~\text{sgn}(\mathcal{T})~\Big( (e^{- |\mathcal{T}|})^{(d-2)/2 } +(e^{-|\mathcal{T}|})^{d/2 }  \Big)~  \mathcal{P}_{d}( e^{-|\mathcal{T}|},x_1,...)\nonumber\\
  &~~~~~\times( 1 - e^{-|\mathcal{T}|})~\label{FINAL Rac character so(d+1,1) even d},
\end{align}
for all $d \geq 3$, where $\mathcal{T} \in \mathbb{R}$, $x_1,...,x_{[d/2]} \in U(1)$, and $\mathcal{P}_{d}(e^{-|\mathcal{T}|},x_1,...,x_{[d/2]})$ is given in (\ref{def: useful function P_d so(d+1,1)}). We observe that the square of the scalar dS singleton character, 
$$\Big(\chi_{so(d+1,1)}^{\text{dS-Rac}}(e^{-\mathcal{T}},x_1,...,x_{[d/2]}) \Big)^2,$$
is invariant under $\mathcal{T} \to - \mathcal{T}$ for all $d \geq 3$. We can hence express it as a function of $e^{-|\mathcal{T}|}$ (rather than $e^{\pm \mathcal{T}}$) without loss of generality,
\begin{align}\label{inversion property of dS Rac^2}
    \Big(\chi_{so(d+1,1)}^{\text{dS-Rac}}(e^{-\mathcal{T}},x_1,...,x_{[d/2]}) \Big)^2 = \Big(\chi_{so(d+1,1)}^{\text{dS-Rac}}(e^{-|\mathcal{T}|},x_1,...,x_{[d/2]}) \Big)^2.
\end{align}
 For later convenience, we observe that (\ref{inversion property of dS Rac^2}
    ) can be re-expressed in terms of an analytic continuation relation:
\begin{align}\label{anal cont (AdS Rac)^2 so(d,2) -> so(d+1,1)}
    \Big(\chi_{so(d+1,1)}^{\text{dS-Rac}}(e^{-\mathcal{T}},x_1,...,x_{[d/2]}) \Big)^2=&\Big(\chi_{so(d+1,1)}^{\text{dS-Rac}}(e^{-|\mathcal{T}|},x_1,...,x_{[d/2]}) \Big)^2
    \nonumber\\
    =&  ~\Big(\chi_{so(d,2)}^{\text{Rac}}(e^{\,i\,T},x_1,...,x_{[d/2]})\Big)^2~\Big|_{T \to i \,\mathcal{T}} \nonumber \\
    =&  ~\Big(\chi_{so(d,2)}^{\text{Rac}}(e^{\,i\,T},x_1,...,x_{[d/2]})\Big)^2~\Big|_{T \to i \,|\mathcal{T}|}~,
\end{align}
(see also eqs. (\ref{Rac character so(d,2) with T--> -T}) and (\ref{Rac character so(d+1,1) first try})).
	
	
	\subsection{Scalar dS singleton: summary of main results}
    
	We showed that the scalar dS singleton module, $\mathcal{D}_{so(d+1,1)}^{\text{dS-Rac}}$, is realised on the space of positive-frequency Bunch-Davies mode solutions of the conformally coupled scalar field on dS$_{d}$ (\ref{EOM conf coup scalar 3D}) (the main discussion of the section focused on the cases with $d \geq 3$, while the $d=2$ case was briefly discussed in \ref{subsec: scalar the d=2 case}). We  also determined the action of the $so(d+1,1)$ generators on the modes. $\mathcal{D}_{so(d+1,1)}^{\text{dS-Rac}}$ is a lowest-weight module and it is non-unitarisable. It is irreducible for $d \geq  3$ and reducible for $d=2$ (for $d=2$ it splits into a direct sum of two chiral irreducible $so(3,1)$-modules -- see section \ref{subsec: scalar the d=2 case}).
%
Under the decomposition $so(d+1,1) \supset so(d)$, each $so(d)$ UIR occurring in this decomposition appears with multiplicity one. This  is similar to the  case of the AdS singletons, where under the decomposition $so(d,2) \supset so(d)$, each $so(d)$ UIR also appears with multiplicity one.

We also equipped the module $\mathcal{D}_{so(d+1,1)}^{\text{dS-Rac}}$ with the standard Klein-Gordon inner product $\braket{\cdot | \cdot}_{KG}$ (\ref{KG inner product on dSd}), and we defined the non-unitary scalar singleton representation $\text{Rac}_{\,so(d+1,1)}$ (\ref{def: dS rac (module, KG)}). In this construction, the non-unitarity of  $\text{Rac}_{\,so(d+1,1)}$ stems from the fact that not all $so(d+1,1)$ generators preserve the inner product. In particular, although the Klein-Gordon inner product is positive definite on $\mathcal{D}_{so(d+1,1)}^{\text{dS-Rac}}$, and the generators of the dS$_d$ isometry algebra  $so(d,1) \subset so(d+1,1)$ are anti-hermitian, the $d+1$ generators that enlarge $so(d,1)$ to $so(d+1,1)$ are hermitian, i.e. they do not preserve the inner product.
    Interestingly, for $d \geq 3$, when one restricts $so(d+1,1)$ to  $so(d,1)$, the non-unitary representation $\text{Rac}_{\,so(d+1,1)}$ restricts to the  UIR of $so(d,1)$ with $\Delta_{so(d,1)}=\frac{d-2}{2}$  and spin $s=0$, which is the well-known $so(d,1)$ complementary series UIR corresponding to the conformally coupled scalar field on dS$_d$ \citep{Higuchi_thesis, Higuchi:1986wu, Penedones:2023uqc,Letsios:partI, schwarz, ottoson, Basile:2016aen}. For $d=2$, when one restricts $so(3,1)$ to  $so(2,1)$, the non-unitary representation $\text{Rac}_{\,so(3,1)}^{\pm}$ restricts to the discrete series UIR of $so(2,1)$ with chirality $\pm$ and scaling dimension $\Delta_{so(2,1)}=1$ -- see section \ref{subsec: scalar the d=2 case}.
    
    We also determined the ``static-patch character'' $\chi_{so(d+1,1)}^{\text{dS-Rac}}$ (\ref{FINAL Rac character so(d+1,1) odd d}), (\ref{FINAL Rac character so(d+1,1) even d}) of $\mathcal{D}_{so(d+1,1)}^{\text{dS-Rac}}$ (i.e. the character for $SO(d+1,1)$ group elements of the form (\ref{def: group element expon Cartan})), where we computed the trace in our mode realisation using the Klein-Gordon inner product.
	\section{The massless Dirac field on dS$_d$ as the spinor singleton of $so(d+1,1)$ } \label{sec: spinor}

	Consider the massless spinor field on dS$_{d}$ with $d \geq 2$ (see, e.g. \citep{Birrell:1982ix, Letsios:2020twa}). The field satisfies the massless Dirac equation
	\begin{align} \label{EOM massless spinor dS_d}
		\slashed{\nabla} \Psi = 0,
	\end{align}
	where $\slashed{\nabla}= \gamma^\nu \nabla_\nu$ is the  Dirac operator and $\nabla_\nu$ is the spinor covariant derivative on dS$_{d}$ \citep{Letsios:2020twa}.   We suppress spinor indices. Some details on our spinorial conventions can be found in appendix \ref{Appendix: spinor conventions}, while more details can be found in \citep{Letsios:2023awz, Letsios:partI}.

    \paragraph{Outline of the section.} In this section, we first review how the set of positive-frequency   Bunch-Davies modes of the massless Dirac equation (\ref{EOM massless spinor dS_d}) furnishes a module of the dS isometry algebra $so(d,1)$ with scaling dimension $\Delta_{so(d,1)} = \tfrac{d-1}{2}$ and spin $s= \tfrac{1}{2}$ -- for more details see \citep{Letsios:2020twa, Letsios:partI, Letsios:2025pqo}. This  module is promoted to a unitary representation of $so(d,1)$ by equipping it with the standard Dirac inner product $\braket{\cdot | \cdot}_{Dirac}$ (\ref{Dirac inner product on dSd}). To be specific, we have a UIR of $so(d,1)$ in the principal series for odd $d=3,5,...$ and a direct sum of two discrete series UIRs with opposite chirality for even $d=2,4,6,...$%
    \footnote{To be precise, for even $d\geq 2$, the two chiral $so(d,1)$-UIRs furnished by the massless spinor modes on dS$_d$ are limits of discrete series. Their direct sum corresponds to the reducible principal-series representation with scaling dimension $\Delta_{so(d,1)}=(d-1)/2$.}%
    --  see \citep{Letsios:2020twa, Letsios:partI, Hinterbichler:2026xqf, Lindsay:2025chz}.
    We also show that the same set of spin-$\tfrac{1}{2}$  modes furnishes a unitary representation of the conformal algebra $so(d,2)$, which corresponds to the standard AdS spinor singleton representation (Di) of $so(d,2)$ (\ref{def: AdS singletons as UIRs}) \citep{AngelopoulosLaoues1999, FlatoFronsdal1978}.
    
    As in the scalar dS singleton case discussed in section \ref{subsec: scalar dS singleton}, we explain how one can identify a $so(d+1,1)$ symmetry algebra of the field equation by taking advantage of the analytic continuation techniques of section \ref{subsec: anal cont so(d,2) --> so(d+1,1)}. In particular:
    \begin{itemize}
        \item  For odd $d=3,5,...~$, we show that the set of positive-frequency Bunch-Davies mode solutions of eq. (\ref{EOM massless spinor dS_d}) furnishes an irreducible lowest-weight module of  $so(d+1,1)$, which we term ``\textit{spinor singleton module of $so(d+1,1)$}'' or ``\textit{spinor dS singleton}'', denoted by $\mathcal{D}^{\text{dS-Di}}_{so(d+1,1)}$.

        \item   For even $d=2,4,...$~, we show that the two sets of positive-frequency Bunch-Davies mode solutions with fixed chirality, $+$ and $-$, of eq. (\ref{EOM massless spinor dS_d}) furnish a direct sum of two irreducible lowest-weight modules of  $so(d+1,1)$. For such a fixed-chirality spinor module, we use the term ``\textit{positive/negative-chirality spinor singleton module of $so(d+1,1)$}'' or ``\textit{positive/negative-chirality spinor dS singleton}'', and we denote it by $\mathcal{D}^{\text{dS-Di} \,\pm}_{so(d+1,1)}$ ($d=2,4,...$). For even $d$ we also define the reducible spinor dS singleton module $\mathcal{D}^{\text{dS-Di} }_{so(d+1,1)} = \mathcal{D}^{\text{dS-Di} +}_{so(d+1,1)} \oplus \mathcal{D}^{\text{dS-Di} \,-}_{so(d+1,1)}$.
    \end{itemize}

    Akin to the case of the scalar dS singleton,  the module $\mathcal{D}^{\text{dS-Di}}_{so(d+1,1)}$  ($d$ odd) is non-unitarisable, and so is $\mathcal{D}^{\text{dS-Di}\, \pm}_{so(d+1,1)}$  ($d$ even). Indeed, these spin-$\tfrac{1}{2}$ modules do not correspond to any of the  unitarisable $so(d+1,1)$-modules with half-odd-integer spin \citep{ottoson, schwarz, Letsios:partI, Hinterbichler:2026xqf}.  Then, for both $d$ odd and $d$ even, we equip the dS spinor singleton module with the Dirac inner product $\braket{\cdot | \cdot}_{Dirac}$ (\ref{Dirac inner product on dSd}), which is $so(d,1)$-invariant but fails to be $so(d+1,1)$-invariant.  We thus construct the non-unitary irreducible  representation of $so(d+1,1)$ that we call  $\text{Di}_{\,so(d+1,1)}=(\mathcal{D}_{so(d+1,1)}^{\text{dS-Di}},\braket{\cdot | \cdot}_{Dirac})$ when $d$ is odd, and $\text{Di}^{\pm}_{\,so(d+1,1)}=(\mathcal{D}_{so(d+1,1)}^{\text{dS-Di}\, \pm},\braket{\cdot | \cdot}_{Dirac})$ when $d$ is even. Also, we compute the character of $\mathcal{D}_{so(d+1,1)}^{\text{dS-Di}}$  using our mode construction. 


    \subsection{Massless spinor Bunch-Davies modes}
    
	Here we review the results of \citep{Letsios:2020twa} concerning the mode solutions of the massless Dirac equation (\ref{EOM massless spinor dS_d}) on global dS$_{d}$ (\ref{global dSd_metric}) that are obtained through analytic continuation of spinor spherical harmonics on $S^{d}$ ($d \geq 2$). As in the scalar case in section \ref{sec: scalar}, we will call these modes  ``Bunch-Davies modes''.  We will discuss the two cases with $d$ even and $d$ odd separately.

    \paragraph{$\bm{d}$ even.} The massless spinor Bunch-Davies modes on dS$_d$ are $2^{{d}/{2}}$-dimensional spinors, and they come in two chiralities: $-$ and $+$ \citep{Letsios:2020twa}. In global coordinates (\ref{global dSd_metric}), the massless spinor Bunch-Davies modes are given by \citep{Letsios:2020twa}
\begin{align}\label{massless spinor modes dS_d even negative}
   \Psi_{-\ell,\vec{m}}(t, \bm{\theta_{d-1}}) =\frac{2 ^{(2-d)/2}} {\sqrt{2}} ~\frac{\left(\tan{(\frac{x(t)}{2})} \right)^{\ell}}{\left(\cos (\frac{x(t)}{2}) \right)^{d-1}}~\begin{pmatrix} \tilde{\psi}_{-\ell, \vec{m}}(\bm{\theta_{d-1}})
 \\ 0\end{pmatrix},
 \end{align}
 \begin{align}\label{massless spinor modes dS_d even positive}
   \Psi_{+\ell,\vec{m}}(t, \bm{\theta_{d-1}}) =\frac{2 ^{(2-d)/2}} {\sqrt{2}} ~\frac{\left(\tan{(\frac{x(t)}{2})}\right)^{\ell}}{\left(\cos(\frac{x(t)}{2}) \right)^{d-1}}~\begin{pmatrix} 0
 \\  \tilde{\psi}_{+\ell, \vec{m}}(\bm{\theta_{d-1}})\end{pmatrix},
 \end{align}
%
where we have expressed the modes in their ``upper'' and ``lower'' components, while $0$ stands for the $\tfrac{2^{d/2}}{2}$-dimensional column matrix  with all of its elements being zero. The functions describing the time dependence are%
\footnote{ The charge conjugates of the modes (\ref{massless spinor modes dS_d even negative}), (\ref{massless spinor modes dS_d even positive}) are also solutions  of eq. (\ref{EOM massless spinor dS_d}) \citep{Letsios:2020twa}, but we do not need them for our analysis.}
%
%
\begin{align}
   &\cos{\left(\frac{x(t)}{2} \right)}=\frac{\sqrt{2}}{2}~\Big(\cosh{\frac{t}{2}} + i \sinh{\frac{t}{2}} \Big)  ~,  \label{cosx/2}\\
   & \tan{\left(\frac{x(t)}{2} \right)}=\frac{1-i \sinh{t}}{\cosh{t}}~,
\end{align}
\begin{align}
    x(t)=\frac{\pi}{2}-i\,t~.
\end{align}
	The  angular momentum quantum number on $S^{d-1}$, $\ell$, takes the values: $\ell=0,1,\dots~$. The label $\vec{m}$ represents collectively angular momentum quantum numbers and chirality labels on lower-dimensional spherical slices, i.e. $S^{d-2},...,S^2, S^1$, of $S^{d-1}$ (see (\ref{S^(d-1)_metric})). In particular,
    \begin{align}\label{collective quant numbers spinor EVEN d}
 &  \vec{m} \equiv \Big(m_{d-2},~(\sigma_{d-3},\, m_{d-3}),~m_{d-4},...,~(\sigma_3,\, m_3),~m_2,~m_{1}\Big), \nonumber\\
 &\ell + \tfrac{1}{2} \geq m_{d-2}+\tfrac{1}{2} \geq m_{d-3} + \tfrac{1}{2}\geq... \geq  m_{2} + \tfrac{1}{2} \geq |m_{1} + \tfrac{1}{2}| \geq 0~.
\end{align}
The angular momentum quantum numbers $\ell, m_{d-2},m_{d-3},...,m_1$ are integers, while $m_1+\tfrac{1}{2}$ can be negative.
The chirality labels $\sigma, \sigma_{d-3}, \sigma_{d-5},...,\sigma_3$ on $S^{d-1}, S^{d-3},S^{d-5},...,S^3$, respectively, are relevant only for odd-dimensional spheres and each of them takes the values $+$ or $-$. On $S^1$ the chirality label is encoded in the value of $m_1$ because $m_1 + \tfrac{1}{2}$ can be negative -- for more details see \citep{Letsios:2020twa}. For later convenience, we also note that the dependence of the modes (\ref{massless spinor modes dS_d even negative}), (\ref{massless spinor modes dS_d even positive}) on the coordinate $\varphi$  (\ref{S^(d-1)_metric}) is of the form $e^{i \,(m_1 + \tfrac{1}{2}) \, \varphi}$ \citep{Letsios:2020twa}.

     The spinors $\tilde{\psi}_{\sigma\ell,\vec{m}}(\bm{\theta_{d-1}})$ ($\sigma \in \{ +, -\}$) have dimension $\tfrac{2^{d/2}}{2}$, i.e. half the dimension of $\Psi_{\sigma\ell,\vec{m}}$, and they are spinor spherical harmonics on $S^{d-1}$ \citep{Camporesi:1995fb}. That is, they are  spinor eigenfunctions of the Dirac operator $\widetilde{\slashed{\nabla}}$ on $S^{d-1}$ \citep{Camporesi:1995fb}, 
     %
\begin{align}\label{spinor sphr harm on S^(d-1)}
  & \widetilde{\slashed{\nabla}} \tilde{\psi}_{+\ell,\vec{m}}(\bm{\theta_{d-1}}) = + i \left(\ell + \frac{d-1}{2}  \right)~\tilde{\psi}_{+\ell,\vec{m}}(\bm{\theta_{d-1}})~, \nonumber\\
  &\widetilde{\slashed{\nabla}} \tilde{\psi}_{-\ell,\vec{m}}(\bm{\theta_{d-1}}) = - i \left(\ell + \frac{d-1}{2}  \right)~\tilde{\psi}_{-\ell,\vec{m}}(\bm{\theta_{d-1}}),~~~\ell =0,1,...~.
\end{align}
Explicit expressions for the spinor spherical harmonics on $S^{d-1}$ in the coordinate system (\ref{S^(d-1)_metric}) (in terms of spinor spherical harmonics on lower-dimensional spheres) have been given in \citep{Camporesi:1995fb}.

 The spinor spherical harmonics on $S^{d-1}$ are normalised with  respect to the standard $so(d)$-invariant, positive-definite inner product on $S^{d-1}$, as follows:
\begin{align}\label{normlzn_S(d-1) harmonics spinor}
		\int_{S^{d-1}} \sqrt{\tilde{g}}&\,d\bm{\theta_{d-1}}     ~\tilde{\psi}_{\sigma \ell,\vec{m}}(\bm{\theta_{d-1}})^{\dagger}
		~\tilde{\psi}_{\sigma' \ell',\vec{m}'}(\bm{\theta_{d-1}}) =  \delta_{\sigma  \sigma '}~\delta_{\ell \ell'} \,\delta_{\vec{m}\,   \vec{m}'},~~~\sigma, \sigma ' \in \{ +, -\}.
	\end{align}
	For each value of $\ell \in \{0,1,...   \}$, the set of spinor spherical harmonics forms a representation of $so(d)$ \citep{Camporesi:1995fb, Homma:2020has}.  To be specific, for each fixed value of $\ell$, the two sets  $\{\tilde{\psi}_{+\ell, \vec{m}}(\bm{\theta_{d-1}}) \}$  and $\{\tilde{\psi}_{-\ell, \vec{m}}(\bm{\theta_{d-1}}) \}$ (with all allowed values of $\vec{m}$) form  two $so(d)$ UIRs with highest weights $(\ell+\tfrac{1}{2},\tfrac{1}{2},...,\tfrac{1}{2})$ and $(\ell+\tfrac{1}{2},\tfrac{1}{2},...,\tfrac{1}{2},-\tfrac{1}{2})$, respectively
     \citep{Camporesi:1995fb}.

The Bunch-Davies modes $\Psi_{\pm \ell, \vec{m}}(t, \bm{\theta_{d-1}})$ (\ref{massless spinor modes dS_d even negative}), (\ref{massless spinor modes dS_d even positive}) have fixed chirality $\pm$ as can be seen from the fact that they are eigenfunctions of the chiral gamma matrix (\ref{chiral gamma}), 
\begin{align}
    \gamma_*   \, \Psi_{\pm \ell, \vec{m}}(t, \bm{\theta_{d-1}})= \mp~ \Psi_{\pm \ell, \vec{m}}(t, \bm{\theta_{d-1}}).
\end{align}
Also, the Bunch-Davies modes  (\ref{massless spinor modes dS_d even negative}), (\ref{massless spinor modes dS_d even positive}) are the analogues of positive-frequency modes. In particular, as in the scalar case in section \ref{sec: scalar}, in the short wavelength limit ($\ell \gg 1$) they behave as flat-space positive-frequency modes \citep{Letsios:2020twa}, 
\begin{align} \label{pos free behaviour spinor}
		\frac{\partial}{ \partial t} \Psi_{\pm \ell, \vec{m}} \sim -~ i\, \frac{\ell}{\cosh{t}} \Psi_{\pm \ell,\vec{m}},~~~~\ell \gg1~.
	\end{align}

	 Now let us introduce an inner product for the modes. Let $\Psi^{(1)}$ and $\Psi^{(2)}$ be any two solutions of eq. (\ref{EOM massless spinor dS_d}). The Dirac inner product between these two solutions is defined as
	\begin{align}\label{Dirac inner product on dSd}
		\braket{\Psi^{(1)} |   \Psi^{(2)} }_{Dirac} = ~ ~\cosh^{d-1}{t}~\int_{S^{d-1}}\sqrt{\tilde{g}}~ d\bm{\theta_{d-1}}  \Psi^{(1)}(t,\bm{\theta_{d-1}})^\dagger ~\Psi^{(2)}(t,\bm{\theta_{d-1}}) .
	\end{align}
	This inner product is time-independent and $so(d,1)-$invariant for any two solutions $\Psi^{(1)}$ and $\Psi^{(2)}$ \citep{Letsios:2020twa}.
	The Bunch-Davies modes  (\ref{massless spinor modes dS_d even negative}), (\ref{massless spinor modes dS_d even positive}) are normalised with respect to the Dirac inner product as \citep{Letsios:2020twa}
	\begin{align}\label{Dirac norms dS_d}
		& \braket{\Psi_{\sigma \ell, \vec{m}} |   \Psi_{\sigma' \ell', \vec{m}'} }_{Dirac} = \delta_{\sigma \sigma '}\delta_{\ell \ell'}  \delta_{\vec{m} \vec{m}'},~~\sigma,\sigma' \in \{+ ,-\}.
	\end{align}

    \paragraph{$\bm{d}$ odd.} The Bunch-Davies modes are $2^{[{d}/{2}]}=2^{(d-1)/2}$-dimensional spinors, and  their explicit expression in global coordinates (\ref{global dSd_metric}) is given by \citep{Letsios:2020twa}:
	 \begin{align}\label{massless spinor modes dS_d odd}
			\Psi_{\ell,\vec{m}}(t, \bm{\theta_{d-1}}) = \frac{2 ^{(2-d)/2}} {{2}} \,  \frac{\left(\tan{(\frac{x(t)}{2})}\right)^{\ell}}{\left(\cos(\frac{x(t)}{2}) \right)^{d-1}}\, \Big(\tilde{\psi}_{- \ell,\vec{m}}(\bm{\theta_{d-1}})+\,i~ \tilde{\psi}_{+ \ell,\vec{m}}(\bm{\theta_{d-1}})\Big)~.
	\end{align}
    Note that there is no chirality label $\sigma$ for the mode $\Psi_{\ell,\vec{m}}(t, \bm{\theta_{d-1}})$, contrary to the case with $d$ even [eqs. (\ref{massless spinor modes dS_d even negative}), (\ref{massless spinor modes dS_d even positive})], because the spatial $S^{d-1}$ is an even-dimensional sphere. However, as in the case with $d$ even, the angular momentum quantum number on $S^{d-1}$, $\ell$, takes the values $0,1,...~$. Also, the label  $\vec{m}$ denotes collectively lower-dimensional angular momentum quantum numbers and lower-dimensional chirality labels. In particular,
    \begin{align}\label{collective quant numbers spinor ODD d}
 &  \vec{m} \equiv \Big((\sigma_{d-2},\,m_{d-2}),~m_{d-3},~(\sigma_{d-4},\,m_{d-4}),...,~(\sigma_3,\, m_3),~m_2,~m_{1}\Big), \nonumber\\
 &\ell + \tfrac{1}{2} \geq m_{d-2}+\tfrac{1}{2} \geq m_{d-3} + \tfrac{1}{2}\geq... \geq  m_{2} + \tfrac{1}{2} \geq |m_{1} + \tfrac{1}{2}| \geq 0~,
\end{align}
where, again, the chirality labels $\sigma_{d-2}, \sigma_{d-4},...,\sigma_3$ appear only for odd-dimensional spheres and their values are $+$ or $-$ \citep{Letsios:2020twa}. Also, as in the case with $d$ even, the dependence of the modes (\ref{massless spinor modes dS_d odd}) on $\varphi$  (\ref{S^(d-1)_metric}) is of the form $\propto e^{i \,(m_1 + \tfrac{1}{2}) \, \varphi}$ \citep{Letsios:2020twa}. The quantum number $m_1$ can be negative, and thus, there is no need to introduce a chirality label on $S^1$.

    The spinor spherical harmonics on $S^{d-1}$, $\tilde{\psi}_{\pm \ell,\vec{m}}(\bm{\theta_{d-1}})$, have dimension  $2^{(d-1)/2}$, and they satisfy the eigenvalue  equation (\ref{spinor sphr harm on S^(d-1)}). They are also normalised as in eq. (\ref{normlzn_S(d-1) harmonics spinor}). Now, since $d$ is odd, the set  $\{\tilde{\psi}_{+\ell, \vec{m}}(\bm{\theta_{d-1}}) \}$ (with fixed $\ell$ and all possible values of $\vec{m}$) forms a $so(d)$ representation with highest weight $(\ell+\tfrac{1}{2},\tfrac{1}{2},...,\tfrac{1}{2})$, while the set $\{\tilde{\psi}_{-\ell, \vec{m}}(\bm{\theta_{d-1}}) \}$ forms the same $so(d)$ representation \citep{Homma:2020has, Letsios:partI, Camporesi:1995fb}. The spinor spherical harmonics  $\tilde{\psi}_{+\ell, \vec{m}}(\bm{\theta_{d-1}})$ and $\tilde{\psi}_{-\ell, \vec{m}}(\bm{\theta_{d-1}})$ are related to each other as \citep{Camporesi:1995fb, Letsios:2020twa}
    \begin{align}\label{relating tilde(psi)- with tilde(psi)+}
    i\,   \tilde{\psi}_{+\ell, \vec{m}}(\bm{\theta_{d-1}})=\gamma^0 \,   \tilde{\psi}_{-\ell, \vec{m}}(\bm{\theta_{d-1}}),
    \end{align}
    (see appendix \ref{Appendix: spinor conventions}).

	As in the case with $d$ even, the Bunch-Davies modes  (\ref{massless spinor modes dS_d odd}) obey the positive-frequency condition (\ref{pos free behaviour spinor}).
Moreover, they are normalised with respect to the $so(d,1)$-invariant and conserved Dirac inner product (\ref{Dirac inner product on dSd}), as \citep{Letsios:2020twa}
	\begin{align}\label{Dirac norms dS_d d odd}
		& \braket{\Psi_{ \ell, \vec{m}} |   \Psi_{ \ell', \vec{m}'} }_{Dirac} = ~\delta_{\ell \ell'}  \delta_{\vec{m} \vec{m}'}~.
	\end{align}
	
	\subsection{UIRs of $so(d,1)$ formed by the spinor modes}

	Let us review how the massless spinor Bunch-Davies modes on dS$_d$ ($d \geq 2$) furnish UIRs of $so(d,1)$ following \citep{Letsios:2020twa}.
	  The spinorial Lie derivative $\mathbb{L}_{\xi}$ \citep{derivees}
       with respect to any dS Killing vector $\xi$ (\ref{Killing equation dSD}),
       \begin{align}\label{Lie_Lorentz}
 \mathbb{L}_{{\xi}}{\Psi} =~&  \xi^{\nu} \nabla_{\nu} {\Psi}
 + \frac{1}{4} ~( \nabla_{\kappa} \xi_{\lambda}  )~\gamma^{\kappa \lambda}    {\Psi},~~~~\gamma^{\kappa \lambda} = \frac{1}{2}\gamma^\kappa \gamma^{\lambda} - (\kappa \leftrightarrow \lambda )~,
\end{align}
is a symmetry of the field equation (\ref{EOM massless spinor dS_d}). To be specific, $\mathbb{L}_\xi$
        maps  positive (negative) frequency Bunch-Davies modes into other positive (negative) frequency Bunch-Davies modes, as shown in \citep{Letsios:2020twa}. The $so(d,1)$ Lie brackets between the  Killing vectors of dS$_d$ are preserved by the spinorial Lie derivatives, $[\mathbb{L}_{\xi} , \mathbb{L}_{\xi'}] = \mathbb{L}_{[\xi,\xi' ]} $, and the spinorial  Lie derivatives generate a $so(d,1)$-representation on the space of positive-frequency modes. Below we will present some useful transformation formulae of the Bunch-Davies modes under $so(d,1)$.

       \paragraph{{$\bm{d}$ even.}}   The infinitesimal dS boost $\xi_{(0\,d)}$ (\ref{dS boost}) acts on the modes (\ref{massless spinor modes dS_d even negative}), (\ref{massless spinor modes dS_d even positive}) as \citep{Letsios:2020twa}
	\begin{align}\label{J_(0d) acting on modes spinors}
		\hat{J}_{0\,\,d} \Psi_{\sigma \ell, \vec{m}} \equiv  \mathbb{L}_{\xi_{(0d)}}  \Psi_{\sigma \ell ,\vec{m}}=&-\frac{i}{2} \sqrt{(\ell-m_{d-2}+1)(\ell+m_{d-2}+d-
        1) } ~\Psi_{\sigma(\ell+1),\vec{m}}\nonumber\\
        &-\frac{i}{2} \sqrt{{(\ell-m_{d-2})(\ell+m_{d-2}+d-2)} } ~ ~\Psi_{\sigma(\ell-1),\vec{m}}.
	\end{align}
	 The infinitesimal rotation $\xi_{(2\,1)}$ (\ref{so(2) rotation Kil vec}) acts as
	\begin{align}\label{so(2) rotation acting on modes spinor}
		\hat{J}_{2\,1} \Psi_{\sigma \ell, \vec{m}} \equiv \mathbb{L}_{\xi_{(21)}}  \Psi_{\sigma \ell ,\vec{m}}=\frac{\partial}{\partial \varphi}\Psi_{\sigma \ell ,\vec{m}} = i\,(m_{1} + \tfrac{1}{2})~\Psi_{\sigma \ell, \vec{m}}.
	\end{align}
In particular, the action of any $so(d)$ generator $\hat{J}_{\tilde{A}\,\, \tilde{B}}$ ($\tilde{A}, \tilde{B}=1,...,d$) on the modes is determined from the representation-theoretic properties of the spinor spherical harmonics on $S^{d-1}$ \citep{Camporesi:1995fb, Homma:2020has}. The action of the rest of the  $so(d,1)$ boosts  can be found using the commutator $[\hat{J}_{0\,\,d}~,~ \hat{J}_{d\,\,\tilde{A}}] = \hat{J}_{0\,\, \tilde{A}}$. Thus, the transformation properties of the Bunch-Davies modes (\ref{massless spinor modes dS_d even negative}), (\ref{massless spinor modes dS_d even positive}) under any $so(d,1)$ transformation are known. Note that the value of the chirality label $\sigma \in \{ +, -\}$ remains fixed under any $so(d,1)$ transformation, which means that the modes form a direct sum of two irreducible $so(d,1)$-modules of fixed chirality \citep{Letsios:2020twa}.%

    The  $so(d,1)$-module furnished by  $\{\Psi_{\sigma \ell,\vec{m}} \}$ with fixed chirality  $\sigma \in \{ +, -\}$, and with all allowed values of $\ell=0,1,...$ and $\vec{m}$ in (\ref{collective quant numbers spinor EVEN d}), is promoted to a UIR of $so(d,1)$ by equipping the module with the Dirac inner product (\ref{Dirac inner product on dSd}). In particular, the norm (\ref{Dirac norms dS_d})  is positive and the $so(d,1)$ generators, $\mathbb{L}_{\xi}$, are anti-hermitian \citep{Letsios:2020twa},
	\begin{align}
\braket{\mathbb{L}_{\xi}\Psi^{(1)}|\Psi^{(2)}}_{Dirac}+ \braket{\Psi^{(1)}|\mathbb{L}_{\xi}\Psi^{(2)}}_{Dirac}=0~,
	\end{align}
    for any Killing vector $\xi$ of dS$_d$. To be specific, we have a direct sum of UIRs furnished by the two sets of chiral modes $\{\Psi_{- \ell,\vec{m}} \}$ and $\{\Psi_{+ \ell,\vec{m}} \}$.
This is identified with a direct sum of two discrete series UIRs  of $so(d,1)$ with opposite chirality (the scaling dimension is $\Delta_{so(d,1)} = \tfrac{d-1}{2}$ and the spin $s= \tfrac{1}{2}$ for each of these UIRs). For more details, see  \citep{Letsios:2020twa} and section 7 of \citep{Letsios:partI}.%
\footnote{For the $d=4$ case see also the last paragraph in section 4.2 of \citep{Lindsay:2025chz}.} %

\paragraph{The $\bm{d=2}$ case.} In the $d=2$ case, the Bunch-Davies modes (\ref{massless spinor modes dS_d even negative}), (\ref{massless spinor modes dS_d even positive}) on dS$_2$ have only one angular momentum quantum number $\ell \geq 0$ with $\ell +\tfrac{1}{2} \equiv \sigma (m_{1} + \tfrac{1}{2})$, where $\sigma=+$ for $m_1 =0,1,...$ and $\sigma =-$  for $m_1 = - 1, - 2 ,...~$. As in the cases with even $d > 2$ discussed above, the modes split into two families with opposite chirality
\begin{align}\label{massless spinor modes dS_2 negative}
   \Psi_{-\ell}(t, \varphi) =\frac{1} {\sqrt{2}} ~\frac{\left(\tan{(\frac{x(t)}{2})} \right)^{\ell}}{\cos (\frac{x(t)}{2})} ~\begin{pmatrix} \frac{1}{\sqrt{2 \pi}}~e^{-i\,\left(\ell + \tfrac{1}{2}\right)\varphi}
 \\ 0\end{pmatrix},
 \end{align}
 \begin{align}\label{massless spinor modes dS_2  positive}
   \Psi_{+\ell}(t, \varphi) =\frac{1} {\sqrt{2}} ~\frac{\left(\tan{(\frac{x(t)}{2})}\right)^{\ell}}{\cos(\frac{x(t)}{2}) }~\begin{pmatrix} 0
 \\  \frac{1}{\sqrt{2 \pi}}~e^{i\,\left(\ell + \tfrac{1}{2}\right)\varphi}\end{pmatrix}.
 \end{align}
The $so(2,1)$ transformations of the modes are given by (\ref{so(2) rotation acting on modes spinor}) and (\ref{J_(0d) acting on modes spinors}) (with $m_{d-2}=0$).
In particular, we have a direct sum of two $so(2,1)$ UIRs in the discrete series with $\Delta_{so(2,1)}= \frac{1}{2}$ and opposite chirality furnished by the two sets of chiral modes $\{\Psi_{- \ell} \}$ and $\{\Psi_{+ \ell} \}$. For more details see \citep{Letsios:2025pqo, Letsios:2020twa}.

	  \paragraph{{$\bm{d}$ odd.}} The explicit expression for the transformation of the modes $\Psi_{\ell, \vec{m}}$ (\ref{massless spinor modes dS_d odd}) under the dS boost $\hat{J}_{0\,d}$ is found from the expression for $d$ even in eq. (\ref{J_(0d) acting on modes spinors}) by making the following replacements \citep{Letsios:2020twa}: $\Psi_{\sigma \ell, \vec{m}} \to$ $\Psi_{\ell, \vec{m}}$ and $\Psi_{\sigma (\ell\pm 1), \vec{m}} \to$ $\Psi_{\ell \pm 1, \vec{m}}$. Similarly, the expression for the transformation  $\hat{J}_{21}\Psi_{\ell, \vec{m}}$ is found by making the replacement $\Psi_{\sigma \ell, \vec{m}} \to$ $\Psi_{\ell, \vec{m}}$ in eq. (\ref{so(2) rotation acting on modes spinor}). The transformation of the modes (\ref{massless spinor modes dS_d odd}) under the remaining $so(d,1)$ generators can be determined as explained in the case with $d$ even.

        The $so(d,1)$-module furnished by  $\{\Psi_{ \ell,\vec{m}} \}$  (with all allowed values of $\ell$ and $\vec{m}$ in (\ref{collective quant numbers spinor ODD d})) is promoted to a UIR of $so(d,1)$ by equipping the module with the Dirac inner product (\ref{Dirac inner product on dSd}). Unlike in the case with $d$ even, this module is irreducible, i.e. it does not split into a direct sum of fixed-chirality modules. Also, as in the case with $d$ even, the Dirac norm (\ref{Dirac norms dS_d d odd})  is positive and the $so(d,1)$ generators, $\mathbb{L}_{\xi}$, are anti-hermitian \citep{Letsios:2020twa}.
The UIR is identified with a principal series UIR of $so(d,1)$ -- the scaling dimension is $\Delta_{so(d,1)} = \tfrac{d-1}{2}$ and the spin $s= \tfrac{1}{2}$ -- see  \citep{Letsios:2020twa} and section 7 of \citep{Letsios:partI}.

	  \subsection{A realisation of the Di singleton of $so(d,2)$ on dS$_d$}\label{subsec: AdS Di singleton using spinors on dS_d}
       
       The massless Dirac equation (\ref{EOM massless spinor dS_d}) on dS$_d$ is well-known to be invariant under the algebra of conformal isometries, $so(d,2)$, for all $d \geq 2$. Here, we show that the module furnished by the massless spinor Bunch-Davies modes of positive frequency on dS$_d$ gives a realisation of the Di singleton UIR of $so(d,2)$ (see the passage below eq. (\ref{def: AdS singletons as UIRs})).

       \paragraph{$\bm{so(d,2)}$ symmetry transformations  for all $\bm{d \geq 2}$.} The generators of $so(d,2)$, and the way they act on the massless spinor on dS$_d$, are given below (for $d \geq 2$):
	\begin{itemize}
		\item   Spinorial Lie derivatives (\ref{Lie_Lorentz}) with respect to Killing vectors (\ref{Killing equation dSD}) 
		\begin{align}\label{def: so(d,1)<so(d,2) transformation on spinor}
			\hat{J}_{A\,B} \Psi \equiv \mathbb{L}_{\xi_{(AB)}}\Psi ,~~~~A,B=0,1,...,d,
		\end{align}
		\item  Infinitesimal  conformal transformations generated by genuine conformal Killing vectors (\ref{V=nabla phi})%
        \footnote{See \citep{Cruz:2026odf} for a recent discussion.}
		\begin{align}\label{def: genuine conf <so(d,2) transformation on spinor}
			\hat{J}_{-1\,A} \Psi \equiv V_{(A)}^\rho~ \nabla_\rho\Psi + \frac{d-1}{2} \frac{\nabla_{\rho}V^{\rho}_{(A)}}{d} \Psi,~~~~A=0,1,...,d.
		\end{align}
	\end{itemize}
    The generators  above obey the $so(d,2)$ commutation relations (\ref{abstract so(d,2) com relnts}).

\paragraph{{Di$^{\pm}_{so(d,2)}$ UIR formed by the modes for $\bm{d}$ even (spinor singleton of $\bm{so(d,2)}$).}}  The $so(d,2)$-module furnished by the set of positive-frequency modes $\Psi_{-\ell,\vec{m}}$ (\ref{massless spinor modes dS_d even negative}) (chirality $-$) and  $\Psi_{+\ell,\vec{m}}$ (\ref{massless spinor modes dS_d even positive}) (chirality $+$) is determined by the action of the $so(d,2)$ generators,  (\ref{def: so(d,1)<so(d,2) transformation on spinor}) and (\ref{def: genuine conf <so(d,2) transformation on spinor}), on the modes. The action of the $so(d,1)$ generators (\ref{def: so(d,1)<so(d,2) transformation on spinor}) is known from the analysis in the previous subsection. We thus have to study the action of genuine conformal transformations (\ref{def: genuine conf <so(d,2) transformation on spinor}). As in the scalar case in section \ref{subsec: AdS Rac singleton using scalars on dS_d}, it is sufficient to study the transformation properties of the modes under $\hat{J}_{-1\,\,0}$ -- the rest of the genuine conformal transformations can be found  using  $[\hat{J}_{-1\,\,0},\hat{J}_{0\,\,\tilde{A}}] = -\hat{J}_{-1\,\, \tilde{A}}$ ($\tilde{A}=1,...,d$).
	We can readily find how the generator $\hat{J}_{-10}$ acts on the modes $\Psi_{\pm \ell, \vec{m}}$ by direct calculation, 
	\begin{align}\label{J_(-10) acting on modes spinor even d}
		\hat{J}_{-1\,\,0}\, \Psi_{\pm \ell,\vec{m}} =~ i \left(\ell+\frac{d-1}{2} \right)~ \Psi_{\pm \ell,\vec{m}},
	\end{align}
    i.e., the modes $\Psi_{\pm \ell,\vec{m}}$ are eigenfunctions of $\hat{J}_{-1\,0}$.
We observe that the two sets of modes, $\{\Psi_{+ \ell,\vec{m}}\}$ and  $\{\Psi_{- \ell,\vec{m}}\}$, do not mix under $\hat{J}_{-1\,0}$. Also, the two sets of modes do not mix under $so(d,1)$, as discussed earlier. Thus, it is easy to understand that they do not mix under any $so(d,2)$ transformation. This means that we have a direct sum of two irreducible $so(d,2)$-modules of opposite chirality. Moreover, it is easy to show that the $so(d,2)$-module furnished by $\{\Psi_{+ \ell,\vec{m}}\}$ is a lowest-weight module, and so is the $so(d,2)$-module furnished by $\{\Psi_{- \ell,\vec{m}}\}$.

    To proceed, we equip the $so(d,2)$-module furnished by the modes with the Dirac inner product (\ref{Dirac inner product on dSd}).
	Each of the generators  of $so(d,2)$, $\hat{J}_{AB}$ (\ref{def: so(d,1)<so(d,2) transformation on spinor}) and $\hat{J}_{-1A}$ (\ref{def: genuine conf <so(d,2) transformation on spinor}), is anti-hermitian with respect to the Dirac inner product. Also, since the Dirac norm is positive, the two sets of modes, $\{\Psi_{+ \ell,\vec{m}}\}$ and  $\{\Psi_{- \ell,\vec{m}}\}$, form a direct sum of two lowest-weight UIRs of $so(d,2)$ with opposite chirality. The scaling dimensions for each of these $so(d,2)$-UIRs is $\Delta = \tfrac{d-1}{2}$. In particular, this correspond to the direct sum of spinor AdS singleton UIRs: $\text{Di}_{so(d,2)}^+ \oplus \text{Di}_{so(d,2)}^-$ (see the passage below eq. (\ref{def: AdS singletons as UIRs})) \citep{AngelopoulosLaoues1999, FlatoFronsdal1978}.

\paragraph{{Di$_{so(d,2)}$ UIR formed by the modes for $\bm{d}$ odd (spinor singleton of $\bm{so(d,2)}$).}} As in the case with $d$ even above, the $so(d,2)$-module furnished by the positive-frequency modes $\Psi_{\ell,\vec{m}}$ (\ref{massless spinor modes dS_d odd}) is determined by the action of the $so(d,2)$-generators,  (\ref{def: so(d,1)<so(d,2) transformation on spinor}) and (\ref{def: genuine conf <so(d,2) transformation on spinor}), on the modes. The transformation of the modes under $so(d,1)$  (\ref{def: so(d,1)<so(d,2) transformation on spinor}) is known from the analysis in the previous subsection. What is left to do is to study the transformation of the modes under the genuine conformal generators (\ref{def: genuine conf <so(d,2) transformation on spinor}).
After a straightforward calculation, we find 
	\begin{align}\label{J_(-10) acting on modes spinor odd d}
		\hat{J}_{-1\,\,0}\, \Psi_{ \ell,\vec{m}} =~ i \left(\ell+\frac{d-1}{2} \right)~ \Psi_{ \ell,\vec{m}}.
	\end{align}
The transformation of the modes under the remaining genuine conformal generators $\hat{J}_{-1\,\, \tilde{A}}$   ($\tilde{A}=1,...,d$) can be found  using  $[\hat{J}_{-1\,\,0},\hat{J}_{0\,\,\tilde{A}}] = -\hat{J}_{-1\,\, \tilde{A}}$. We thus know how all $so(d,2)$-generators act on the module furnished by  $\{\Psi_{ \ell,\vec{m}}\}$. It easy to show that this is a lowest-weight $so(d,2)$-module.

 Let us now equip the $so(d,2)$-module furnished by the modes with the Dirac inner product (\ref{Dirac inner product on dSd}).
	All $so(d,2)$-generators ($\hat{J}_{AB}$ (\ref{def: so(d,1)<so(d,2) transformation on spinor}) and $\hat{J}_{-1A}$ (\ref{def: genuine conf <so(d,2) transformation on spinor})) are anti-hermitian, and the Dirac norm (\ref{Dirac norms dS_d d odd}) is positive. Thus, the set of positive-frequency Bunch-Davies modes, $\{\Psi_{ \ell,\vec{m}}\}$, forms a spin-$\tfrac{1}{2}$ lowest-weight UIR of $so(d,2)$ with scaling dimension  $\Delta = \tfrac{d-1}{2}$. This corresponds to the  spinor AdS singleton UIR, $\text{Di}_{so(d,2)}$ (see the passage below eq. (\ref{def: AdS singletons as UIRs})) \citep{AngelopoulosLaoues1999, FlatoFronsdal1978}.


    \paragraph{Character of the Di module of $\bm{so(d,2)}$ (for all $ \bm{d \geq 3}$).} The character of the spinor singleton module of $so(d,2)$, $\mathcal{D}_{so(d,2)}^{\text{Di}}$ (which is irreducible for $d$ odd, and a direct sum of two irreducible modules for $d$ even -- see (\ref{def: AdS singletons as UIRs})),  is known \citep{Dolan2006, FlatoFronsdal1978}: 
\begin{align}\label{Di character so(d,2)}
    \chi_{so(d,2)}^{\text{Di}}(e^{i\,T},x_1,...,x_{[d/2]}) =& (e^{i\,T})^{(d-1)/2 }~\left( 1 - e^{i\,T}  \right) ~ \chi_{so(d)}^{\mathbb{Y}_{1/2}}(x_1,...,x_{[d/2]})~\nonumber\\
    &\times P_{d}(e^{i\,T},x_1,...,x_{[d/2]})  ~,
    \end{align}
where $P_{d}$ is given in eq. (\ref{def: useful function P'_d so(d,2)}).  For $d$ odd, the character $\chi_{so(d)}^{\mathbb{Y}_{1/2}}(x_1,...,x_{(d-1)/2})$ corresponds to the $so(d)$ representation with highest weight $(\tfrac{1}{2},...,\tfrac{1}{2})$.   For $d$ even, the character $\chi_{so(d)}^{\mathbb{Y}_{1/2}}(x_1,...,x_{d/2}) = \chi_{so(d)}^{\mathbb{Y}^+_{1/2}}(x_1,...,x_{d/2}) + \chi_{so(d)}^{\mathbb{Y}^-_{1/2}}(x_1,...,x_{d/2})$ corresponds to the direct sum of two $so(d)$ representations with highest weights $(\tfrac{1}{2},...,\tfrac{1}{2})$ and  $(\tfrac{1}{2},...,\tfrac{1}{2},-\tfrac{1}{2})$ -- see appendix \ref{app:reps of so(d)}.

As in the case of the $so(d,2)$ Rac realised in terms of scalar Bunch-Davies modes on dS$_d$ (section \ref{subsec: AdS Rac singleton using scalars on dS_d}), the Di character (\ref{Di character so(d,2)}) can be expressed in terms of the massless spinor Bunch-Davies modes on dS$_d$  [eqs. (\ref{massless spinor modes dS_d even negative}), (\ref{massless spinor modes dS_d even positive}) for $d$ even, and eq. (\ref{massless spinor modes dS_d odd}) for $d$ odd]  -- below we focus on all $d \geq 3$. To be specific, using the Dirac inner product (\ref{Dirac inner product on dSd}) to compute the trace in (\ref{def: character SO(d,2)}), we have
\begin{align}
	\underline{d~\text{even}}:~~	&\chi_{so(d,2)}^{\text{Di}}(e^{i\,T},x_1,...,x_{d/2})    \nonumber\\
    &= \sum_{\sigma \in  \{ + , -\} }~\sum_{\ell=0}^{\infty}\sum_{\vec{m}} ~~ ~\langle{\Psi_{\sigma \ell, \vec{m}} | ~e^{ \hat{J}_{-1\,\,0}\,T}~\prod_{j=1}^{{d}/{2}}x_j^{~i\,\hat{J}_{2j-1\,\,\,2j}} ~ \Psi_{\sigma \ell ,\vec{m}}} \rangle_{Dirac}~   \nonumber \\
    &=\sum_{\sigma \in  \{ + , -\} }~\sum_{\ell=0}^{\infty}\sum_{\vec{m}} ~~ e^{ i\left(\ell + \tfrac{d-1}{2} \right)\,T}~\langle{\Psi_{\sigma \ell, \vec{m}} | ~\prod_{j=1}^{{d}/{2}}x_j^{~i\,\hat{J}_{2j-1\,\,\,2j}} ~ \Psi_{\sigma \ell ,\vec{m}}} \rangle_{Dirac}~ \label{computing Di character so(d,2) using Dirac in prod EVEN d},
    \end{align}
    \begin{align}
    	\underline{d~\text{odd}}:~~	&\chi_{so(d,2)}^{\text{Di}}(e^{i\,T},x_1,...,x_{(d-1)/2})    
        \nonumber\\
    &= \sum_{\ell=0}^{\infty}\sum_{\vec{m}} ~~ ~\langle{\Psi_{\ell, \vec{m}} | ~e^{ \hat{J}_{-1\,\,0}\,T}~\prod_{j=1}^{(d-1)/{2}}x_j^{~i\,\hat{J}_{2j-1\,\,\,2j}} ~ \Psi_{ \ell ,\vec{m}}} \rangle_{Dirac}~   \nonumber \\&=~\sum_{\ell=0}^{\infty}\sum_{\vec{m}} ~~ e^{ i\left(\ell + \tfrac{d-1}{2} \right)\,T}~\langle{\Psi_{ \ell, \vec{m}} | ~\prod_{j=1}^{(d-1)/{2}}x_j^{~i\,\hat{J}_{2j-1\,\,\,2j}} ~ \Psi_{ \ell ,\vec{m}}} \rangle_{Dirac} \label{computing Di character so(d,2) using Dirac in prod ODD d}~.
	\end{align}
In order for the series in  (\ref{computing Di character so(d,2) using Dirac in prod EVEN d}), (\ref{computing Di character so(d,2) using Dirac in prod ODD d}) to converge, we replace $T$  with $T+ i \epsilon $ ($\epsilon >0$), and we let $\epsilon \to 0^+$ once the sum has been computed.
As a consistency check, for $d=3$ we readily find in this manner
	\begin{align}
		\chi_{so(3,2)}^{\text{Di}}(e^{i\,T},x_1) & =\sum_{\ell=0}^{\infty}\sum_{m_1=-\ell-1}^{\ell} \braket{\Psi_{\ell,m_1} |  e^{ \hat{J}_{-1\,\,0}~T}~e^{-\hat{J}_{1\,\,2}~ w} ~ \Psi_{\ell, m_1} }_{Dirac}\nonumber\\
		&= \sum_{\ell=0}^{\infty} e^{i  (\ell+1)\,T} ~~\frac{-e^{i (-\ell-1/2)w } + e^{i\,(\ell+3/2)\,w}}{e^{iw}-1} \nonumber \\
		&=\frac{e^{iT}~\big((x_1)^{1/2}+(x_1)^{-1/2}\big)}{(1-e^{i T}\,(x_1)^{-1})(1-e^{ i T}\,x_1)}\nonumber\\
       &=\frac{e^{iT}}{(1-e^{i T}\,(x_1)^{-1})~(1-e^{ i T}\,x_1)}\times \frac{x_1-(x_1)^{-1}}{(x_1)^{1/2}-(x_1)^{-1/2}},~~\text{where}~~x_1 \equiv e^{i w}~, \label{Di character so(3,2)}
	\end{align}
    in agreement with (\ref{Di character so(d,2)}).
	\subsection{The spinor dS singleton} \label{subsec: spinor dS singleton}

    In this subsection, we define the spinor dS singleton, i.e. the spinor singleton module of $so(d+1,1)$. We give an explicit construction using the positive-frequency Bunch-Davies modes of the massless Dirac equation (\ref{EOM massless spinor dS_d}) on dS$_d$. Let us first explain how the generators of $so(d+1,1)$ act on the massless spinor field on dS$_d$.

    \paragraph{$\bm{so(d+1,1)}$ symmetry transformations  (any $\bm{d \geq 2}$).}
	Working as in the scalar dS singleton case in section \ref{subsec: scalar dS singleton},  we find that the massless Dirac equation (\ref{EOM massless spinor dS_d})  on dS$_d$ enjoys invariance under $so(d+1,1)$. The   generators of $so(d+1,1)$ act on the massless spinor field on dS$_d$ as follows: 
	\begin{itemize}
		\item   Spinorial Lie derivatives with respect to Killing vectors of dS$_{d}$ (\ref{Killing equation dSD})
		\begin{align} \label{def: so(d,1)<so(d+1,1) transformation on spinor}
		\hat{\mathcal{J}}_{AB} \Psi \equiv  \mathbb{L}_{\xi_{(AB)}} \Psi,~~~~A,B=0,1,...,d~,
		\end{align}
        generating the dS isometry algebra $so(d,1)$ (see (\ref{Lie_Lorentz})). 
		
		\item Analytically continued conformal transformations  generated by genuine conformal Killing vectors (\ref{V=nabla phi})
		\begin{align}\label{def: genuine conf <so(d+1,1) transformation on spinor}
			\hat{\mathcal{J}}_{d+1\,\, A} \Psi \equiv i\,\Big(V^{\rho}_{(A)} \nabla_{\rho}\Psi + \frac{d-1}{2} \frac{\nabla_{\rho}V^{\rho}_{(A)}}{d} \Psi \Big),~~~~A=0,1,...,d.
		\end{align}
	\end{itemize}
 The generators above satisfy the $so(d+1,1)$ commutation relations (\ref{abstract so(d+1,1) com relnts}). Thus, we have a $so(d+1,1)$-module furnished by the solutions of the massless Dirac equation (\ref{EOM massless spinor dS_d}) on dS$_d$.  In the case with $d$ even, the two sets of positive-frequency modes $ \{ \Psi_{+\ell, \vec{m}} \}$ and $ \{ \Psi_{-\ell, \vec{m}} \}$ furnish a direct sum of two (infinite-dimensional) non-unitarisable, irreducible  lowest-weight modules of $so(d+1,1)$. Below we identify this direct sum as the direct sum of  two spinor dS singleton modules with opposite chirality, denoted by $\mathcal{D}^{\text{dS-Di}\,+}_{so(d+1,1)}$ $\oplus \,\mathcal{D}^{\text{dS-Di}\,-}_{so(d+1,1)} \equiv \mathcal{D}^{\text{dS-Di}}_{so(d+1,1)}$ (even $d \geq 2$).  In the case with $d$ odd, the set of positive-frequency modes $ \{ \Psi_{\ell, \vec{m}} \}$ furnishes an (infinite-dimensional) non-unitarisable, irreducible lowest-weight module of $so(d+1,1)$. Below we identify this module as the spinor dS singleton, denoted by $\mathcal{D}^{\text{dS-Di}}_{so(d+1,1)}$ (odd $d \geq 3$).


   \subsubsection{Defining the spinor singleton modules of \texorpdfstring{$\bm{so(d+1,1)}$, $\bm{\mathcal{D}^{\text{dS-Di}~+}_{so(d+1,1)}}$ and $\bm{\mathcal{D}^{\text{dS-Di}~-}_{so(d+1,1)}}$}{.}, for \texorpdfstring{$\bm{d}$}{.} even}

    The structure of the $so(d+1,1)$-module furnished by the Bunch-Davies modes $\{ \Psi_{\pm \ell, \vec{m}} \}$ (\ref{massless spinor modes dS_d even negative}), (\ref{massless spinor modes dS_d even positive})  can be determined by the action of the $so(d+1,1)$-generators on the modes. In fact, the spinor singleton $so(d,2)$-module that we discussed in section \ref{subsec: AdS Di singleton using spinors on dS_d} is furnished by the same set of modes. Thus, as in the scalar case in section \ref{subsec: scalar dS singleton}, we can readily construct the spinor singleton $so(d+1,1)$-module of interest upon analytically continuing the $so(d,2)$-generators $\hat{J}_{-1\,A}$ ($A=0,1,...,d$) (\ref{def: genuine conf <so(d,2) transformation on spinor}), i.e. upon introducing a factor of $i$ as in (\ref{def: genuine conf <so(d+1,1) transformation on spinor}). Let us present some useful transformation formulae of the spinor modes under $so(d+1,1)$:
\begin{align}\label{calligraphic J_(0d) acting on modes spinor EVEN d}
	\hat{\mathcal{J}}_{0\,\,d} \Psi_{\pm \ell, \vec{m}} =\hat{{J}}_{0\,\,d} \Psi_{\pm \ell, \vec{m}}=&-\frac{i}{2} \sqrt{(\ell-m_{d-2}+1)(\ell+m_{d-2}+d-
        1) } ~\Psi_{\pm(\ell+1),\vec{m}}\nonumber\\
        &-\frac{i}{2} \sqrt{{(\ell-m_{d-2})(\ell+m_{d-2}+d-2)} } ~ ~\Psi_{\pm(\ell-1),\vec{m}}~,
	\end{align}
	\begin{align}\label{calligraphic so(2) rotation acting on modes spinor EVEN d}
		\hat{\mathcal{J}}_{2\,1} \Psi_{\pm \ell, \vec{m}}=\hat{J}_{2\,1} \Psi_{\pm \ell, \vec{m}}  = i\,(m_{1} + \tfrac{1}{2})~\Psi_{\pm \ell, \vec{m}},
	\end{align}
\begin{align}\label{calligraphic J_(d+1,d) acting on modes spinor EVEN d}
		\hat{\mathcal{J}}_{d+1\, \,d} \,\Psi_{\pm \ell, \vec{m}} =&-\frac{i}{2} \sqrt{(\ell-m_{d-2}+1)(\ell+m_{d-2}+d-
        1) } ~\Psi_{\pm(\ell+1),\vec{m}}\nonumber\\
        &+\frac{i}{2} \sqrt{{(\ell-m_{d-2})(\ell+m_{d-2}+d-2)} } ~ ~\Psi_{\pm(\ell-1),\vec{m}}~,
	\end{align}
	\begin{align}\label{calligr J_(0,d+1) acting on modes spinor}
		&\hat{\mathcal{J}}_{0\,\,d+1} \Psi_{\pm\ell, \vec{m}} =  -i\,\hat{{J}}_{-1\,\,0} \Psi_{\pm\ell, \vec{m}}=\left(\ell+\frac{d-1}{2} \right)~ \Psi_{\pm \ell,\vec{m}}.
	\end{align}
The transformation properties of the modes under the $so(d)$ generators $\hat{\mathcal{J}}_{\tilde{A} \,\, \tilde{B}}$ ($\tilde{A}, \tilde{B}=1,...,d$) are determined from the known $so(d)$-representation-theoretic properties of the spinor spherical harmonics on $S^{d-1}$ \citep{Homma:2020has, Camporesi:1990wm}. The action of the rest of the $so(d+1,1)$ generators on the modes can be determined using the commutation relations of $so(d+1,1)$ (\ref{abstract so(d+1,1) com relnts}).

The two sets of positive-frequency modes, $ \{ \Psi_{+\ell, \vec{m}} \}$ and $ \{ \Psi_{-\ell, \vec{m}} \}$ (with all allowed values of $\ell$ and $\vec{m}$ in (\ref{collective quant numbers spinor EVEN d})), do not mix under any $so(d+1,1)$ transformation. Thus, they form a direct sum of two $so(d+1,1)$-modules of opposite chirality.
    We call the irreducible, infinite-dimensional $so(d+1,1)$-module furnished by the positive-chirality modes $ \{ \Psi_{+\ell, \vec{m}} \}$ ``\textit{positive-chirality spinor singleton module of} $so(d+1,1)$'' or ``\textit{positive-chirality spinor dS singleton}''. We denote it by $\mathcal{D}^{\text{dS-Di}~+}_{so(d+1,1)}$. Similarly,   we call the irreducible, infinite-dimensional $so(d+1,1)$-module furnished by the negative-chirality modes $ \{ \Psi_{-\ell, \vec{m}} \}$ ``\textit{negative-chirality spinor singleton module of} $so(d+1,1)$'' or ``\textit{negative-chirality spinor dS singleton}''. We denote it by $\mathcal{D}^{\text{dS-Di}~-}_{so(d+1,1)}$.
    The module $\mathcal{D}^{\text{dS-Di}~+}_{so(d+1,1)}$ is a non-unitarisable, irreducible lowest-weight module, and so is $\mathcal{D}^{\text{dS-Di}~-}_{so(d+1,1)}$. The non-unitarisability of these modules agrees with the group-theoretic literature as these modules do not correspond to any of the known unitarisable irreducible $so(d+1,1)$-modules \citep{ottoson, schwarz}.  In fact, the non-unitarisability of these modules follows directly from our construction. Since the generator $\hat{\mathcal J}_{0\,\,d+1}$ possesses non-zero real eigenvalues, it cannot be anti-Hermitian with respect to any positive-definite inner product on the module. 
    
    We denote the direct sum  of the two spinor singleton modules by $\mathcal{D}^{\text{dS-Di}~}_{so(d+1,1)} = \mathcal{D}^{\text{dS-Di}~+}_{so(d+1,1)} \oplus \mathcal{D}^{\text{dS-Di}~-}_{so(d+1,1)}$.

\paragraph{Lowest weight.} The fact that $\mathcal{D}^{\text{dS-Di}~\pm}_{so(d+1,1)}$ is a lowest-weight module can be demonstrated as follows. The lowest-weight states in $\mathcal{D}^{\text{dS-Di}~+}_{so(d+1,1)}$ ($\mathcal{D}^{\text{dS-Di}~-}_{so(d+1,1)}$) correspond to the set of positive-chirality (negative-chirality) mode solutions with $\ell=0$. Letting $\ell =0$ in (\ref{collective quant numbers spinor EVEN d}), we find that the lower angular momentum quantum numbers become $m_{d-2}=m_{d-3}=...=m_2  =0$. This choice of angular momentum quantum numbers determines a collection of lowest-weight states (lowest-weight multiplet) determined by the chirality labels $\sigma_{d-3} \in \{ +,-\}$, $\sigma_{d-5} \in \{ +,-\},...,$ $\sigma_{3} \in \{ +,-\}$ and $m_1 \in \{-1,0 \}$ in (\ref{collective quant numbers spinor EVEN d}). For convenience, let us denote the collective quantum numbers (\ref{collective quant numbers spinor EVEN d}) that correspond to the lowest-weight states by $\vec{m}_0$, 
\begin{align}
 &  \vec{m}_0 \equiv \Big(0,~(\sigma_{d-3},\, 0),~0,...,~(\sigma_3,\, 0),~0,~m_{1}\Big). 
\end{align}
Then, the lowest-weight states (lowest-weight multiplet) of $\mathcal{D}^{\text{dS-Di}~-}_{so(d+1,1)}$ correspond to the negative-chirality modes (\ref{massless spinor modes dS_d even negative}) with $\ell =m_{d-2}=..=m_3=m_2=0$,
\begin{align}\label{massless spinor modes l=0 neg}
		\Psi_{- 0 ,\, \vec{m}_0}(t,\bm{\theta_{d-1}})  =\frac{2 ^{(2-d)/2}} {\sqrt{2}} ~\frac{1}{\left(\cos (\frac{x(t)}{2}) \right)^{d-1}}~\begin{pmatrix} \tilde{\psi}_{-0, \vec{m}_0}(\bm{\theta_{d-1}})
 \\ 0\end{pmatrix}.
	\end{align}
The set of lowest-weight states  of $\mathcal{D}^{\text{dS-Di}~-}_{so(d+1,1)}$  forms the representation of $so(d)$ labelled by the highest-weight vector $(\tfrac{1}{2},\tfrac{1}{2},...,\tfrac{1}{2}, - \tfrac{1}{2})$ -- this is the $so(d)$ representation formed by the spinor spherical harmonics  $\tilde{\psi}_{-0, \vec{m}_0}(\bm{\theta_{d-1}})$ on $S^{d-1}$.

Similarly, the lowest-weight states (lowest-weight multiplet) of $\mathcal{D}^{\text{dS-Di}~+}_{so(d+1,1)}$ correspond to the positive-chirality modes (\ref{massless spinor modes dS_d even positive}) with $\ell =m_{d-2}=..=m_3=m_2=0$,
\begin{align}\label{massless spinor modes l=0 pos}
		\Psi_{+ 0 ,\, \vec{m}_0}(t,\bm{\theta_{d-1}})  =\frac{2 ^{(2-d)/2}} {\sqrt{2}} ~\frac{1}{\left(\cos(\frac{x(t)}{2}) \right)^{d-1}}~\begin{pmatrix} 0
 \\  \tilde{\psi}_{+0, \vec{m}_0}(\bm{\theta_{d-1}})\end{pmatrix}.
	\end{align}
The set of lowest-weight states of $\mathcal{D}^{\text{dS-Di}~+}_{so(d+1,1)}$  forms the representation of $so(d)$ labelled by the highest-weight vector $(\tfrac{1}{2},\tfrac{1}{2},...,  \tfrac{1}{2})$  -- this is the $so(d)$ representation formed by the spinor spherical harmonics  $\tilde{\psi}_{+0, \vec{m}_0}(\bm{\theta_{d-1}})$ on $S^{d-1}$.

Now, as in the scalar case, consider the lowering operators
\begin{align}\label{def: lower op so(d+1,1) spinor}
    \hat{\mathcal{K}}_{\tilde{A}} \equiv \hat{\mathcal{J}}_{0\,\,\tilde{A}} -\hat{\mathcal{J}}_{d+1\,\,\tilde{A}},~~~~\tilde{A}=1,...,d~.
\end{align}
From eqs. (\ref{calligraphic J_(0d) acting on modes spinor EVEN d}) and (\ref{calligraphic J_(d+1,d) acting on modes spinor EVEN d}) , we find for the lowering operator $\hat{\mathcal{K}}_d$:
\begin{align}
    \hat{\mathcal{K}}_d \Psi_{\pm \ell, \vec{m}}=-{i} \sqrt{{(\ell-m_{d-2})(\ell+m_{d-2}+d-2)} } ~ ~\Psi_{\pm(\ell-1),\vec{m}}.
\end{align}
 It follows from this equation that all lowest-weight states $\Psi_{\pm 0, \,\vec{m}_0}$ (i.e. any state in the lowest-weight multiplet)  are annihilated by $ \hat{\mathcal{K}}_d$,
\begin{align}
    \hat{\mathcal{K}}_d ~\Psi_{\pm 0, \,\vec{m}_0}=0.
\end{align}
Then, using the commutation relation $[\hat{\mathcal{J}}_{\tilde{A}\,\,\,d}~,~\hat{\mathcal{K}}_d ] = \hat{\mathcal{K}}_{\tilde{A}}$ (with $\tilde{A}=1,...,d-1$)
we have
\begin{align}
    \hat{\mathcal{K}}_{\tilde{A}}\Psi_{\pm 0, \,\vec{m}_0} =-\hat{\mathcal{K}}_d ~\big(\hat{\mathcal{J}}_{\tilde{A}\,\,\,d}\Psi_{\pm 0, \,\vec{m}_0}\big).
\end{align}
The $so(d)$ generators $\hat{\mathcal{J}}_{\tilde{C} \, \tilde{B}}$ ($\tilde{C} , \tilde{B} = 1,...,d$) transform the lowest-weight states $\Psi_{\pm 0, \,\vec{m}_0}$ among themselves (by preserving their chirality).
Thus, $\hat{\mathcal{J}}_{\tilde{A}\,\,\,d}\Psi_{\pm 0, \,\vec{m}_0}$ can be expressed as a linear combination of lowest-weight states, as
\begin{align}
\hat{\mathcal{J}}_{\tilde{A}\,\,\,d}\Psi_{\pm 0, \,\vec{m}_0} = \mathbb{L}_{\xi_{(\tilde{A}\,d)}} \Psi_{\pm 0, \,\vec{m}_0} = \sum_{\vec{m}_0'}A_{\vec{m}_0\,,\,\vec{m}_0'}~ \Psi_{\pm 0, \,\vec{m}_0'}.
\end{align}
  Using this expression, we find that all states in the lowest-weight multiplet are annihilated by all lowering operators
\begin{align}
\hat{\mathcal{K}}_{\tilde{A}}\Psi_{\pm 0, \,\vec{m}_0}=0,~~~\tilde{A}=1,...,d.
    \end{align}

\paragraph{The $\bm{d=2}$ case.} For $d=2$, each chiral lowest-weight multiplet consists of a single state: $\Psi_{+0}$  for $\mathcal{D}^{\text{dS-Di}~+}_{so(3,1)}$ and $\Psi_{-0}$ for $\mathcal{D}^{\text{dS-Di}~-}_{so(3,1)}$ -- see eqs. (\ref{massless spinor modes dS_2  positive}) and (\ref{massless spinor modes dS_2 negative}), respectively. The arguments presented above apply also to the $d=2$ case (provided that we let $m_{d-2}=0$ in the transformation formulae).

	\paragraph{Equipping $\mathcal{D}^{\text{dS-Di}\,\pm}_{so(d+1,1)}$ with the Dirac inner product (\ref{Dirac inner product on dSd}).} Although the Dirac norm is positive for the modes $\{\Psi_{\pm \ell, \vec{m}}\}$, the $so(d+1,1)$ representation furnished by them is non-unitary because -- as is evident from our construction -- not all $so(d+1,1)$ generators are anti-hermitian. 
	In particular, all $so(d,1)$ generators $\hat{\mathcal{J}}_{AB}$ ($A,B=0,1,...,d$) are anti-hermitian, but the generators $\hat{\mathcal{J}}_{d+1\,A}$ (\ref{def: genuine conf <so(d+1,1) transformation on spinor}) are hermitian.  The non-unitary, irreducible lowest-weight representation thus constructed is the positive/negative-chirality spinor  singleton of $so(d+1,1)$, $\text{Di}^{\pm }_{\,so(d+1,1)}$, and it corresponds to the following pair:
\begin{align}\label{def: dS Di (module, Dirac) even d pos/neg}
    \text{Di}^{\pm}_{\,so(d+1,1)}=(\mathcal{D}_{so(d+1,1)}^{\text{dS-Di}~\pm}~,~\braket{\cdot | \cdot}_{Dirac}). 
\end{align}
    We denote the direct sum $\text{Di}^{+}_{\,so(d+1,1)} \oplus \text{Di}^{-}_{\,so(d+1,1)}$ by $\text{Di}_{\,so(d+1,1)}$.
	
	   \subsubsection{Defining the spinor singleton module of \texorpdfstring{$\bm{so(d+1,1)}$, $\bm{\mathcal{D}^{\text{dS-Di}~}_{so(d+1,1)}}$, for $\bm{d}$ odd}{.}}

    As in the case with $d$ even, the structure of the $so(d+1,1)$-module ($d$ odd) furnished by the Bunch-Davies modes $\{ \Psi_{ \ell, \vec{m}} \}$ (\ref{massless spinor modes dS_d odd}) is determined by the action of the $so(d+1,1)$-generators (\ref{def: so(d,1)<so(d+1,1) transformation on spinor})  and (\ref{def: genuine conf <so(d+1,1) transformation on spinor}). Let us present some useful transformation formulae of the modes under $so(d+1,1)$ (odd $d \geq 3$):
\begin{align}\label{calligraphic J_(0d) acting on modes spinor ODD d}
	\hat{\mathcal{J}}_{0\,\,d} \Psi_{ \ell, \vec{m}} =\hat{{J}}_{0\,\,d} \Psi_{ \ell, \vec{m}}=&-\frac{i}{2} \sqrt{(\ell-m_{d-2}+1)(\ell+m_{d-2}+d-
        1) } ~\Psi_{(\ell+1),\vec{m}}\nonumber\\
        &-\frac{i}{2} \sqrt{{(\ell-m_{d-2})(\ell+m_{d-2}+d-2)} } ~ ~\Psi_{(\ell-1),\vec{m}}~,
	\end{align}
\begin{align}\label{calligraphic so(2) rotation acting on modes spinor ODD d}
		\hat{\mathcal{J}}_{2\,1} \Psi_{ \ell, \vec{m}}=\hat{J}_{2\,1} \Psi_{\ell, \vec{m}}  = i\,(m_{1} + \tfrac{1}{2})~\Psi_{ \ell, \vec{m}},
	\end{align}
\begin{align}\label{calligraphic J_(d+1,d) acting on modes spinor ODD d}
		\hat{\mathcal{J}}_{d+1\, \,d} \,\Psi_{ \ell, \vec{m}} =&-\frac{i}{2} \sqrt{(\ell-m_{d-2}+1)(\ell+m_{d-2}+d-
        1) } ~\Psi_{(\ell+1),\vec{m}}\nonumber\\
        &+\frac{i}{2} \sqrt{{(\ell-m_{d-2})(\ell+m_{d-2}+d-2)} } ~ ~\Psi_{(\ell-1),\vec{m}}~,
	\end{align}
	\begin{align}\label{calligr J_(0,d+1) acting on modes spinor ODD D}
		&\hat{\mathcal{J}}_{0\,\,d+1} \Psi_{\ell, \vec{m}} =  -i\,\hat{{J}}_{-1\,\,0} \Psi_{\ell, \vec{m}}=\left(\ell+\frac{d-1}{2} \right)~ \Psi_{ \ell,\vec{m}}.
	\end{align}

The  set of positive-frequency modes on dS$_d$ ($d$ odd), $ \{ \Psi_{\ell, \vec{m}} \}$ (\ref{massless spinor modes dS_d odd}), furnishes an irreducible, infinite-dimensional $so(d+1,1)$-module. We call this module ``\textit{spinor singleton module of} $so(d+1,1)$'' or ``\textit{ spinor dS singleton}'', and  we denote it by $\mathcal{D}^{\text{dS-Di}}_{so(d+1,1)}$. 
    As in the even-dimensional case, the module $\mathcal{D}^{\text{dS-Di}~}_{so(d+1,1)}$ is a  non-unitarisable, irreducible lowest-weight module.

\paragraph{Lowest weight.} The fact that the spinor dS singleton  $\mathcal{D}^{\text{dS-Di}~}_{so(d+1,1)}$ for odd $d$ is a lowest-weight $so(d+1,1)$-module can be demonstrated as in the even-dimensional case. The lowest-weight states of $\mathcal{D}^{\text{dS-Di}}_{so(d+1,1)}$  correspond to the set of modes (\ref{massless spinor modes dS_d odd}) with $\ell=m_{d-2}=m_{d-3}=...=m_2  =0$ in (\ref{collective quant numbers spinor ODD d}). In particular, we have a set of lowest-weight states (lowest-weight multiplet) determined by the chirality labels $\sigma_{d-2} \in \{ +,-\}$, $\sigma_{d-4} \in \{ +,-\},...,$ $\sigma_{3} \in \{ +,-\}$ and $m_1 \in \{-1,0 \}$ in (\ref{collective quant numbers spinor ODD d}). As in the even-dimensional case, we denote the collective quantum numbers of the lowest-weight multiplet by
\begin{align}
 &  \vec{m}_0 \equiv \Big((\sigma_{d-2},\, 0),~0,...,~(\sigma_3,\, 0),~0,~m_{1}\Big). 
\end{align}
The lowest-weight states (i.e. states in the lowest-weight multiplet) of $\mathcal{D}^{\text{dS-Di}}_{so(d+1,1)}$ correspond to the modes $\Psi_{ 0 ,\, \vec{m}_0}(t,\bm{\theta_{d-1}})$.
The set of lowest-weight states $\{\Psi_{ 0 ,\, \vec{m}_0}(t,\bm{\theta_{d-1}})\}$ (i.e. modes with all allowed values of $\vec{m}_0$)  forms a representation of $so(d)$ with highest-weight vector $(\tfrac{1}{2},\tfrac{1}{2},...,\tfrac{1}{2})$. This is the $so(d)$ representation formed by the spinor spherical harmonics  $\tilde{\psi}_{-0, \vec{m}_0}(\bm{\theta_{d-1}})$ on $S^{d-1}$. Since $d$ is odd, an isomorphic $so(d)$ representation is furnished by the spinor spherical harmonics  $\tilde{\psi}_{+0, \vec{m}_0}(\bm{\theta_{d-1}})$.

Working as in the case with $d$ even, we find that all lowest-weight states are annihilated by all lowering operators $ \hat{\mathcal{K}}_{\tilde{A}}$ (\ref{def: lower op so(d+1,1) spinor}).

	\paragraph{Equipping $\mathcal{D}^{\text{dS-Di}}_{so(d+1,1)}$ with the Dirac inner product (\ref{Dirac inner product on dSd}) ($d$ odd).} As in the even-dimensional case, the Dirac norm is positive for all modes $\{\Psi_{ \ell, \vec{m}}\}$. However, the $so(d+1,1)$ representation furnished by them is non-unitary because, although the $so(d,1)$ generators $\hat{\mathcal{J}}_{AB}$ ($A,B=0,1,...,d$) are anti-hermitian, the generators $\hat{\mathcal{J}}_{d+1\,A}$ (\ref{def: genuine conf <so(d+1,1) transformation on spinor}) are hermitian.  This non-unitary, irreducible lowest-weight representation  is the spinor  singleton of $so(d+1,1)$, $\text{Di}^{ }_{\,so(d+1,1)}$ (odd $d \geq 3$). It corresponds to the following pair:
\begin{align}\label{def: dS Di (module, Dirac) ODD d}
    \text{Di}_{\,so(d+1,1)}=(\mathcal{D}_{so(d+1,1)}^{\text{dS-Di}}~,~\braket{\cdot | \cdot}_{Dirac}). 
\end{align}
	%


    
	\subsubsection{The \texorpdfstring{$so(d+1,1)$}{.}-character of the spinor dS singleton}
     Here, we  compute the character of the spinor singleton module of ${so(d+1,1)}$ using our mode construction and the Dirac inner product (\ref{Dirac inner product on dSd}) for all $d \geq 3$. [Our dS Flato-Fronsdal theorem (see sections \ref{sec: main results technical} and \ref{sec: dS Flato-Fronsdal theorem}) covers the spinor dS singleton only for $d=3$.]
Note that below we refer to the characters of the module $\mathcal{D}_{so(d+1,1)}^{\text{dS-Di}}$; this is irreducible for $d$ odd, while for even $d$, it is isomorphic to the direct sum of two irreducible modules with opposite chirality. 


Using our mode realisation of the spinor dS singleton module $\mathcal{D}_{so(d+1,1)}^{\text{dS-Di}}$, we can write the character (\ref{def: character}) using the Bunch-Davies modes and the Dirac inner product, as
    \begin{align}
\underline{d~\text{even}}:~~	&\chi_{so(d+1,1)}^{\text{dS-Di}}(e^{\mathcal{T}},x_1,...,x_{d/2})    \nonumber\\
    &= \sum_{\sigma \in  \{ + , -\} }~\sum_{\ell=0}^{\infty}\sum_{\vec{m}} ~~ ~\langle{\Psi_{\sigma \ell, \vec{m}} | ~e^{\mathcal{T} \,\hat{\mathcal{J}}_{0\,\,d+1}\,}~\prod_{j=1}^{{d}/{2}}x_j^{~i\,\hat{J}_{2j-1\,\,\,2j}} ~ \Psi_{\sigma \ell ,\vec{m}}} \rangle_{Dirac}~   \nonumber \\
    &=\sum_{\sigma \in  \{ + , -\} }~\sum_{\ell=0}^{\infty}\sum_{\vec{m}} ~~ e^{ \left(\ell + \tfrac{d-1}{2} \right)\,\mathcal{T}}~\langle{\Psi_{\sigma \ell, \vec{m}} | ~\prod_{j=1}^{{d}/{2}}x_j^{~i\,\hat{J}_{2j-1\,\,\,2j}} ~ \Psi_{\sigma \ell ,\vec{m}}} \rangle_{Dirac}~ \label{computing Di character so(d+1,1) using Dirac in prod EVEN d},
    \end{align}
    \begin{align}
    	\underline{d~\text{odd}}:~~	&\chi_{so(d+1,1)}^{\text{dS-Di}}(e^{\mathcal{T}},x_1,...,x_{(d-1)/2})    
        \nonumber\\
    &= \sum_{\ell=0}^{\infty}\sum_{\vec{m}} ~~ ~\langle{\Psi_{\ell, \vec{m}} | ~e^{\mathcal{T}\, \hat{\mathcal{J}}_{0\,d+1}\,}~\prod_{j=1}^{(d-1)/{2}}x_j^{~i\,\hat{J}_{2j-1\,\,\,2j}} ~ \Psi_{ \ell ,\vec{m}}} \rangle_{Dirac}~   \nonumber \\&=~\sum_{\ell=0}^{\infty}\sum_{\vec{m}} ~~ e^{ \left(\ell + \tfrac{d-1}{2} \right)\,\mathcal{T}}~\langle{\Psi_{ \ell, \vec{m}} | ~\prod_{j=1}^{(d-1)/{2}}x_j^{~i\,\hat{J}_{2j-1\,\,\,2j}} ~ \Psi_{ \ell ,\vec{m}}} \rangle_{Dirac} \label{computing Di character so(d+1,1) using Dirac in prod ODD d}~.
	\end{align}
 We have $x_j \in U(1)$ and we let $\mathcal{T} <0$ for the $\ell$-sum to converge. As in the case of the character of the scalar dS singleton in (\ref{computing Rac character so(d+1,1) using KG}), although the Dirac inner product (\ref{Dirac inner product on dSd}) is not invariant under the full ${so}(d+1,1)$, the operator $e^{\mathcal{T}~\hat{\mathcal{J}}_{0~d+1}}~\prod_j~x_j^{~i\,\hat{\mathcal{J}}_{2j-1~\,2j}}$  appearing in the trace in eqs. (\ref{computing Di character so(d+1,1) using Dirac in prod EVEN d}), (\ref{computing Di character so(d+1,1) using Dirac in prod ODD d}) is trace class for $\mathcal{T}<0$. Once the summation over $\ell$ in the trace has been performed, the resulting expression can be analytically continued to $\mathcal{T}>0$.
    Thus, for $\mathcal{T}>0$, the character expressions in (\ref{computing Di character so(d+1,1) using Dirac in prod EVEN d}), (\ref{computing Di character so(d+1,1) using Dirac in prod ODD d}), as well as the closed-form expressions that we give below, are understood in the sense of analytic continuation; they do not correspond to convergent Hilbert-space traces.

    \paragraph{The $\bm{d=3}$ case.} As in the case of the  scalar dS singleton, for $d=3$ and $\mathcal{T}<0$ the trace in (\ref{computing Di character so(d+1,1) using Dirac in prod ODD d}) can be readily computed.
   We find
    \begin{align}\label{Di character so(4,1)}
		\chi_{so(4,1)}^{\text{dS-Di}}(e^\mathcal{T},x_1)  
		&=\frac{e^{\mathcal{T}}}{(1-e^{\mathcal{T}}\,(x_1)^{-1})(1-e^{ \mathcal{ T}}\,x_1)}\times \frac{x_1-(x_1)^{-1}}{(x_1)^{1/2}-(x_1)^{-1/2}}~.
	\end{align}
    Now we can analytically continue this expression to $\mathcal{T}>0$.
    Akin to the scalar dS singleton character (\ref{Rac character so(4,1)}), we have the symmetry $\chi_{so(4,1)}^{\text{dS-Di}}(e^\mathcal{T},x_1) =\chi_{so(4,1)}^{\text{dS-Di}}(e^{-\mathcal{T}},x_1)$, and thus
 \begin{align}\label{Di character so(4,1) INVERSION}
		\chi_{so(4,1)}^{\text{dS-Di}}(e^\mathcal{T},x_1)  
		&=\chi_{so(4,1)}^{\text{dS-Di}}(e^{-\mathcal{T}},x_1) =\chi_{so(4,1)}^{\text{dS-Di}}(e^{-|\mathcal{T}|},x_1) = \chi_{so(4,1)}^{\text{dS-Di}}(e^{|\mathcal{T}|},x_1) . 
	\end{align}


   \paragraph{$\bm{d \geq 3}$.}   As in the case of the scalar dS singleton, the computation of the sum in (\ref{computing Di character so(d+1,1) using Dirac in prod EVEN d}), (\ref{computing Di character so(d+1,1) using Dirac in prod ODD d}) for $d \geq 4$ is tedious. However, akin to the scalar case, we can determine the closed-form expression for the character of the spinor singleton of $so(d+1,1)$ by analytically continuing the character  expression (\ref{Di character so(d,2)}) for the spinor singleton (Di) of $so(d,2)$ for all $d \geq 3$. In particular, we observe that by making the replacements
    \begin{align}
    & T \to i \,|\mathcal{T}|=- i\, \mathcal{T},~~~\hat{J}_{2j-1\,\,\,2j} \to\hat{\mathcal{J}}_{2j-1\,\,\,2j} ~~\text{with}~j=1,...,[d/2]~~\text{and}~~\mathcal{T}<0, 
    \end{align}
in eqs. (\ref{computing Di character so(d,2) using Dirac in prod EVEN d}) and (\ref{computing Di character so(d,2) using Dirac in prod ODD d}), we obtain the trace expressions for the dS spinor singleton in eqs.  (\ref{computing Di character so(d+1,1) using Dirac in prod EVEN d}) and (\ref{computing Di character so(d+1,1) using Dirac in prod ODD d}), respectively. Then, using the closed-form expression for the character of the $so(d,2)$ spinor singleton (\ref{Di character so(d,2)}), we find a closed-form expression for the trace in (\ref{computing Di character so(d+1,1) using Dirac in prod EVEN d}), (\ref{computing Di character so(d+1,1) using Dirac in prod ODD d}):
   \begin{align}\label{Di character so(d+1,1) zero-th try}
    \chi_{so(d+1,1)}^{\text{dS-Di}}(e^\mathcal{T},x_1,...,x_{[d/2]}) 
    =&  ~\chi_{so(d,2)}^{\text{Di}}(e^{i\,T},x_1,...,x_{[d/2]})\Big|_{T \to -i \,\mathcal{T}}~,~~~~\mathcal{T}<0,
\end{align}
for all $d \geq 3$. More specifically,
\begin{align}\label{Di character so(d+1,1) d>=3}
    \chi_{so(d+1,1)}^{\text{dS-Di}}(e^{\mathcal{T}},x_1,...,x_{[d/2]}) =& (e^{\mathcal{T}})^{(d-1)/2 }~\left( 1 - e^{\mathcal{T}}  \right) ~ \chi_{so(d)}^{\mathbb{Y}_{1/2}}(x_1,...,x_{[d/2]})~\nonumber\\
    &\times \mathcal{P}_{d}(e^{\mathcal{T}},x_1,...,x_{[d/2]})  ~,
    \end{align}
for all $d \geq 3$, where $\mathcal{P}_{d}$ is given in eq. (\ref{def: useful function P_d so(d+1,1)}) and $x_j \in U(1)$.  Recall that for $d$ odd, the character $\chi_{so(d)}^{\mathbb{Y}_{1/2}}(x_1,...,x_{(d-1)/2})$ corresponds to the $so(d)$ representation with highest weight $(\tfrac{1}{2},...,\tfrac{1}{2})$, whereas for $d$ even, 
$$\chi_{so(d)}^{\mathbb{Y}_{1/2}}(x_1,...,x_{d/2}) = \chi_{so(d)}^{\mathbb{Y}^+_{1/2}}(x_1,...,x_{d/2}) + \chi_{so(d)}^{\mathbb{Y}^-_{1/2}}(x_1,...,x_{d/2})$$
corresponds to the direct sum of two $so(d)$ representations: $(\tfrac{1}{2},...,\tfrac{1}{2})$ and  $(\tfrac{1}{2},...,\tfrac{1}{2},-\tfrac{1}{2})$. See appendix \ref{app:reps of so(d)} for more details on $so(d)$ representations. The expression (\ref{Di character so(d+1,1) d>=3}) can be analytically continued to $\mathcal{T}>0$.

	\section{dS Flato-Fronsdal theorem}\label{sec: dS Flato-Fronsdal theorem}
    In this section, we prove the dS Flato-Fronsdal theorem, i.e. the $so(d+1,1)$-character fusion identities for the dS singletons, for $d \geq 3$. Our proof covers the scalar dS singleton for all $d \geq 3$ and the spinor dS singleton for $d=3$.
    
    The dS Flato-Fronsdal theorem is stated in a compact form in eqs. (\ref{dS_4: 2Rac x Rac})-(\ref{dS_4: 2 Di x Rac}), (\ref{dS_d+1: 2Rac x Rac odd d+1}), (\ref{dS_d+1: Rac x Rac even d+1}) and (\ref{dS_d+1: Rac x Rac any d+1}). Below, we formulate these identities  explicitly in terms of ``static-patch characters'' of $so(d+1,1)$ and provide their proofs. Throughout this section, all $so(d+1,1)$-characters appearing in the fusion identities are understood to be ``static-patch characters''. Also,  we take $\mathcal{T} \neq 0$. For $d \geq 4$, the angular variables are kept generic wherever regularised infinite spin sums occur.
    
	\subsection{$d=3~$: Proof of eqs. (\ref{dS_4: 2Rac x Rac})-(\ref{dS_4: 2 Di x Rac}), and proof of eq. (\ref{dS_d+1: Rac x Rac any d+1}) with $d=3$}
    
Let us start with the $d=3$ case, for which the character fusion identities can be readily established by direct calculation (even by hand). 

\paragraph{Proof of eqs. (\ref{dS_4: 2Rac x Rac}), (\ref{dS_4: 2Di x Di}) and (\ref{dS_4: 2 Di x Rac}).} In terms of ``static-patch characters'' of $so(4,1)$, the dS Flato-Fronsdal theorems in eqs. (\ref{dS_4: 2Rac x Rac}), (\ref{dS_4: 2Di x Di}) and (\ref{dS_4: 2 Di x Rac}) read
    \begin{align}
 2~\Big(\chi^{\text{dS-Rac}}_{so(4,1)} (e^{-|\mathcal{T}|},x_1)\Big)^2+ \chi^{\text{CHS-path int}}_{so(4,1)}(e^{-|\mathcal{T}|},x_1)&=  \sum_{s=0,1,2,...} \chi_{so(4,1)}^{(s+1,s)}(e^{-|\mathcal{T}|},x_1)~,\label{dS_4: CHAR 2Rac x Rac}    \\
    2~\Big(\chi^{\text{dS-Di}}_{so(4,1)} (e^{-|\mathcal{T}|},x_1)\Big)^2+ \widetilde{\chi}^{\text{CHS-path int}}_{so(4,1)}(e^{-|\mathcal{T}|},x_1)&=  \sum_{s=0,1,2,...} \chi_{so(4,1)}^{(s+1,s)}(e^{-|\mathcal{T}|},x_1), \label{dS_4: CHAR 2Di x Di}  
    \end{align}
    and
    \begin{align}
     2~\chi^{\text{dS-Di}}_{so(4,1)} (e^{-|\mathcal{T}|},x_1)~\chi^{\text{dS-Rac}}_{so(4,1)} (e^{-|\mathcal{T}|},x_1)&=  \sum_{s=\tfrac{1}{2}, \tfrac{3}{2},...} \chi_{so(4,1)}^{(s+1,s)}(e^{-|\mathcal{T}|},x_1),~ \label{dS_4: CHAR 2 Di x Rac}
\end{align}
respectively. Each of the characters in these equations is invariant under $\mathcal{T} \to - \mathcal{T}$, and hence there is no loss of generality in expressing them as functions of $e^{-|\mathcal{T}|}$ (rather than $e^{\pm \mathcal{T}}$). The characters of the dS singleton modules, $\chi^{\text{dS-Rac}}_{so(4,1)} (e^{-|\mathcal{T}|},x_1)$ and $\chi^{\text{dS-Di}}_{so(4,1)} (e^{-|\mathcal{T}|},x_1)$, are given by eqs. (\ref{Rac character so(4,1)}) and (\ref{Di character so(4,1)}), respectively. The ``path-integral characters'' ${\chi}^{\text{CHS-path int}}_{so(4,1)}(e^{-|\mathcal{T}|},x_1)$  and $\widetilde{\chi}^{\text{CHS-path int}}_{so(4,1)}(e^{-|\mathcal{T}|},x_1)$ are given by eqs. (\ref{char so(4,1)module CHS PATH-INT Delta=1}) and (\ref{char so(4,1)module CHS PATH-INT Delta=2}), respectively. The characters $\chi_{so(4,1)}^{(s+1,s)}(e^{-|\mathcal{T}|},x_1)$ ($s=0,\tfrac{1}{2},1,\tfrac{3}{2},...$) of the unitarisable $so(4,1)$-modules of interest are given by eqs. (\ref{char so(4,1)module (1,0)}), (\ref{char so(4,1)module (3/2,1/2)}) and (\ref{char so(4,1)module (s+1,s) gauge}).

Using the explicit expressions of the aforementioned characters, one can establish (\ref{dS_4: CHAR 2Rac x Rac})-(\ref{dS_4: CHAR 2 Di x Rac}) by direct calculation. 
The spin sum in each of these equations converges absolutely for $\mathcal{T} \neq0 $, so that no regularisation is required. This can be readily verified by direct calculation. 
To illustrate the calculation, let us evaluate the sum on the right-hand side of (\ref{dS_4: CHAR 2Rac x Rac}), which coincides with that  on the right-hand side of (\ref{dS_4: CHAR 2Di x Di}). We  find
\begin{align}
 & \sum_{s=0,1,2,...} \chi_{so(4,1)}^{(s+1,s)}(e^{-|\mathcal{T}|},x_1)\nonumber\\
 &= \Bigg( \Big(e^{-|\mathcal{T}|} + (e^{-|\mathcal{T}|})^2\Big)\, + \sum_{s=1,2,...} 2~\Big( ~(e^{-|\mathcal{T}|})^{s+1}~\chi_{so(3)}^{\mathbb{Y}_s}(x_1)~-(e^{-|\mathcal{T}|})^{s+2}~\chi_{so(3)}^{\mathbb{Y}_{s-1}}(x_1)~ \Big)~\Bigg)\nonumber\\
 &~~~~\times \mathcal{P}_{3}(e^{ - |\mathcal{T}|},x_1),
\end{align}
    where the $so(3)$-characters $\chi_{so(3)}^{\mathbb{Y}_j}(x_1)$ are given by (\ref{char so(3) spin-j}). Since $|e^{-|\mathcal{T}|}|<1$ for $\mathcal{T} \neq 0$ (and recalling that $|x_1|=1$), the spin sum can be evaluated explicitly, yielding
    \begin{align}
\sum_{s=0,1,2,...} \chi_{so(4,1)}^{(s+1,s)}(e^{-|\mathcal{T}|},x_1) = \frac{z ~\big(~x_1+z^2 ~x_1 + z ~(1+ 4 x_1 + (x_1)^2)~\big)}{x_1}~ (\mathcal{P}_2 (z,x_1))^2,
\end{align}
where $z= e^{-|\mathcal{T}|}$.
A straightforward rearranging of the terms on the right-hand side gives
 \begin{align}
& \frac{z ~\big(x_1+z^2 ~x_1 + z ~(1+ 4 x_1 + (x_1)^2)\big)}{x_1}~ (\mathcal{P}_2 (z,x_1))^2 \nonumber\\
=&  ~2~\Big(\chi^{\text{dS-Rac}}_{so(4,1)} (z,x_1)\Big)^2+ \chi^{\text{CHS-path int}}_{so(4,1)}(z,x_1)\\
 =& ~2~\Big(\chi^{\text{dS-Di}}_{so(4,1)} (z,x_1)\Big)^2+ \widetilde{\chi}^{\text{CHS-path int}}_{so(4,1)}(z,x_1)~,
\end{align}
where $z= e^{-|\mathcal{T}|}$.
This completes the proof of eqs. (\ref{dS_4: CHAR 2Rac x Rac}) and (\ref{dS_4: CHAR 2Di x Di}). Eq. (\ref{dS_4: CHAR 2 Di x Rac})  can be proved in a similar manner. \textbf{End of proof of eqs. (\ref{dS_4: 2Rac x Rac}), (\ref{dS_4: 2Di x Di}) and (\ref{dS_4: 2 Di x Rac}).} }
\\
\\
\paragraph{Proof of eq. (\ref{dS_d+1: Rac x Rac any d+1}) with $\bm{d=3}$.} In terms of ``static-patch characters'' of $so(4,1)$, the dS Flato-Fronsdal theorem in eq. (\ref{dS_d+1: Rac x Rac any d+1}) (with $d=3$) reads
\begin{align}
 \Big(\chi^{\text{dS-Rac}}_{so(4,1)} (e^{-|\mathcal{T}|},x_1)\Big)^2+ \chi^{\text{off-shell CHS}}_{so(4,1)}(e^{-|\mathcal{T}|},x_1)&=  \sum_{s=0,1,2,...} \chi_{so(4,1)}^{(s+1,s)}(e^{-|\mathcal{T}|},x_1)~,\label{dS_4: CHAR Rac x Rac + off-shell CHS}    
\end{align}
where the total character $\chi^{\text{off-shell CHS}}_{so(4,1)}(e^{-|\mathcal{T}|},x_1)$ of off-shell conformal higher-spin gravity in 3 dimensions is given by eqs. (\ref{char so(4,1)module offshell CHS total CLOSED-FORM}), (\ref{char so(4,1)module offshell CHS total INVERSION}). Each of the characters in eq. (\ref{dS_4: CHAR Rac x Rac + off-shell CHS}) is invariant under $\mathcal{T} \to - \mathcal{T}$, and hence there is no loss of generality in expressing them as functions of $e^{-|\mathcal{T}|}$ (rather than $e^{\pm \mathcal{T}}$).

Consider the left-hand side of eq. (\ref{dS_4: CHAR Rac x Rac + off-shell CHS}), which is the equation we want to prove, and note that the right-hand of this equation coincides with the right-hand side of eq. (\ref{dS_4: CHAR 2Rac x Rac}). By using the following relation (which is readily shown by direct calculation)
\begin{align}
    \chi^{\text{off-shell CHS}}_{so(4,1)}(e^{-|\mathcal{T}|},x_1) =   \Big(\chi^{\text{dS-Rac}}_{so(4,1)} (e^{-|\mathcal{T}|},x_1)\Big)^2 +  \chi^{\text{CHS-path int}}_{so(4,1)}(e^{-|\mathcal{T}|},x_1),
\end{align}
we re-express the left-hand side of (\ref{dS_4: CHAR Rac x Rac + off-shell CHS}) as
\begin{align}
 & \Big(\chi^{\text{dS-Rac}}_{so(4,1)} (e^{-|\mathcal{T}|},x_1)\Big)^2+ \chi^{\text{off-shell CHS}}_{so(4,1)}(e^{-|\mathcal{T}|},x_1) \nonumber\\
 &~~=  2~ \Big(\chi^{\text{dS-Rac}}_{so(4,1)} (e^{-|\mathcal{T}|},x_1)\Big)^2 +  \chi^{\text{CHS-path int}}_{so(4,1)}(e^{-|\mathcal{T}|},x_1),
\end{align}
i.e. the left-hand side of (\ref{dS_4: CHAR Rac x Rac + off-shell CHS}) is equal to the left-hand side of (\ref{dS_4: CHAR 2Rac x Rac}). It immediately follows from eq. (\ref{dS_4: CHAR 2Rac x Rac}) (which has already been proved) that eq. (\ref{dS_4: CHAR Rac x Rac + off-shell CHS}) is true. \textbf{End of proof of eq. (\ref{dS_d+1: Rac x Rac any d+1}) with $\bm{d=3}$.}

   \subsection{$d \geq 4~$: Proof of eqs. (\ref{dS_d+1: 2Rac x Rac odd d+1}), (\ref{dS_d+1: Rac x Rac even d+1}) and (\ref{dS_d+1: Rac x Rac any d+1}) }

 Let us first prove the dS Flato-Fronsdal theorem in eq. (\ref{dS_d+1: Rac x Rac any d+1}), which is relevant to all $d \geq 4$.  Once eq. (\ref{dS_d+1: Rac x Rac any d+1}) has been proved, the validity of the dS Flato-Fronsdal theorem in eqs. (\ref{dS_d+1: 2Rac x Rac odd d+1}) and (\ref{dS_d+1: Rac x Rac even d+1}) will follow easily.

\paragraph{Proof of eq. (\ref{dS_d+1: Rac x Rac any d+1}) with $d \geq 4$. }
     In terms of ``static-patch characters'', the dS Flato-Fronsdal theorem in eq. (\ref{dS_d+1: Rac x Rac any d+1}) (with $d \geq 4$) reads
 \begin{align}
 &\Big(\chi^{\text{dS-Rac}}_{so(d+1,1)} (e^{-|\mathcal{T}|},x_1,...,x_{[d/2]})\Big)^2+ \chi^{\text{off-shell CHS}}_{so(d+1,1)}(e^{-|\mathcal{T}|},x_1,...,x_{[d/2]})\nonumber\\
 &~~~=  \sum_{s=0,1,2,...} \chi_{so(d+1,1)}^{(d+s-2,s)}(e^{-|\mathcal{T}|},x_1,...,x_{[d/2]})~,~~~~~d \geq 4.\label{dS_d+1: CHAR Rac x Rac + off-shell CHS}    
\end{align}
The character of the scalar singleton module of $so(d+1,1)$, $\chi^{\text{dS-Rac}}_{so(d+1,1)}$, is given by eqs. (\ref{FINAL Rac character so(d+1,1) odd d}), (\ref{FINAL Rac character so(d+1,1) even d}). The square of the character, $(\chi^{\text{dS-Rac}}_{so(d+1,1)})^2$, is invariant under $\mathcal{T} \to -\mathcal{T}$ for all $d \geq 3$, and hence there is no loss of generality in expressing it as a function of $e^{-|\mathcal{T}|}$ (rather than $e^{\pm \mathcal{T}}$), as in (\ref{inversion property of dS Rac^2}).

The $so(d+1,1)$-character of off-shell conformal higher-spin gravity in $d \geq 4$ dimensions, ${\chi}^{\text{off-shell CHS}}_{so(d+1,1)}$, is understood in terms of an infinite sum over spins ($s=0,1,...$) of individual off-shell Fradkin-Tseytlin characters ${\chi}^{\text{off-shell FT} \,| \,(2-s,s)}_{so(d+1,1)}$, as shown in eq. (\ref{char so(d+1,1)module offshell CHS total}), where the regularisation prescription in (\ref{char so(d+1,1)module offshell CHS total REGULRISED}) is understood. The character ${\chi}^{\text{off-shell CHS}}_{so(d+1,1)}$ is invariant under $\mathcal{T} \to - \mathcal{T}$ [see eq. (\ref{char so(d+1,1)module offshell CHS total INVERSION}), as well as the passage above this equation]. We thus express ${\chi}^{\text{off-shell CHS}}_{so(d+1,1)}$ as a function of $e^{-|\mathcal{T}|}$ (rather than $e^{\pm \mathcal{T}}$) without loss of generality.

The characters $\chi_{so(d+1,1)}^{(d-2,0)}$  and $\chi_{so(d+1,1)}^{(d+s-2,s)}$ ($s=1,2,...$) 
of the unitarisable irreducible $so(d+1,1)$-modules of interest are given by eqs. (\ref{char so(d+1,1)module (d-2,0)}) and (\ref{char so(d+1,1)module (d+s-2,s)}), respectively.
These characters are expressed as functions of $e^{-|\mathcal{T}|}$ (rather than $e^{\pm \mathcal{T}}$) because they are invariant under $\mathcal{T} \to - \mathcal{T}$.

Although eq. (\ref{dS_d+1: CHAR Rac x Rac + off-shell CHS}) can be proved by direct calculation, here we will prove it using a more indirect route (which will however turn out to be easier in terms of calculations). Let us start from the standard AdS Flato-Fronsdal theorem for the scalar AdS singleton of $so(d,2)$ ($d \geq 4$) \citep{AngelopoulosLaoues1999, Vasiliev2004}. This is formulated in terms of $so(d,2)$-characters (\ref{def: character SO(d,2)}) as follows \citep{Dolan2006}:
  \begin{align}
 &\Big(\chi^{\text{Rac}}_{so(d,2)} (q,x_1,...,x_{[d/2]})\Big)^2=  \sum_{s=0,1,2,...} \chi_{so(d,2)}^{(d+s-2,s)}(q,x_1,...,x_{[d/2]}),~~~~~~|q|<1~,\label{AdS_d+1: CHAR Rac x Rac}    
\end{align}
where we let $|q|<1$ for the spin sum on the right-hand side to converge. The character expression $\chi^{\text{Rac}}_{so(d,2)} (q,x_1,...,x_{[d/2]})$ is given by the AdS singleton character (\ref{Rac character so(d,2)}) with $e^{i\,T}$ replaced by $q$. The character expressions $\chi_{so(d,2)}^{(d+s-2,s)}(q,x_1,...,x_{[d/2]})$ ($s=0,1,...$) are given by the $so(d,2)$-characters in eqs. (\ref{char so(d,2)module (d-2,0)}), (\ref{char so(d,2)module (d+s-2,s) gauge}) with $e^{i \,T}$ replaced by $q$. Now let us parametrise $q$ as 
\begin{align}
    q = e^{-|\mathcal{T}|},~~~\mathcal{T} \neq  0,
\end{align}
 and let us substitute it into eq. (\ref{AdS_d+1: CHAR Rac x Rac})  [this choice of $q$ lies inside the region of convergence of the spin sum in (\ref{AdS_d+1: CHAR Rac x Rac}) since $0<q<1$],
\begin{align}
 &\Big(\chi^{\text{Rac}}_{so(d,2)} (e^{-|\mathcal{T}|},x_1,...,x_{[d/2]})\Big)^2=  \sum_{s=0,1,2,...} \chi_{so(d,2)}^{(d+s-2,s)}(e^{-|\mathcal{T}|},x_1,...,x_{[d/2]})~ .
\end{align}
Let us conveniently re-express this equation as follows:
\begin{align}\label{almost there 1}
&\Big(\chi^{\text{Rac}}_{so(d,2)} (e^{ i\,T},x_1,...,x_{[d/2]})\Big)^2\Big|_{T \to i \,|\mathcal{T}|}=  \sum_{s=0,1,2,...} \Bigg(\chi_{so(d,2)}^{(d+s-2,s)}(e^{i\,T},x_1,...,x_{[d/2]})\bigg|_{T \to i \,| \mathcal{T}|} \Bigg)~~.
\end{align}
This form emphasises that the characters on both sides of the equation are analytically continued versions of the original characters of lowest-weight $so(d,2)$-modules obtained through the trace formula (\ref{def: character SO(d,2)}). 
Now, applying the character equality (\ref{anal cont (AdS Rac)^2 so(d,2) -> so(d+1,1)}) to the left-hand side of (\ref{almost there 1}), we find
\begin{align}\label{almost there 2}
&\Big(\chi^{\text{dS-Rac}}_{so(d+1,1)} (e^{ -|\mathcal{T}|},x_1,...,x_{[d/2]})\Big)^2=  \sum_{s=0,1,2,...} \Bigg(\chi_{so(d,2)}^{(d+s-2,s)}(e^{i\,T},x_1,...,x_{[d/2]})\bigg|_{T \to i \, |\mathcal{T}|} \Bigg)~ , 
\end{align}
where we observe the appearance of the square of scalar dS singleton character on the left-hand side.
Then, using the analytic continuation relation (\ref{anal cont of so(d,2) char (d+s-2,s) gauge + off-shell FT any d}) on the right-hand side of (\ref{almost there 2}), we find 
\begin{align}\label{almost there 3}
&\Big(\chi^{\text{dS-Rac}}_{so(d+1,1)} (e^{ -|\mathcal{T}|},x_1,...,x_{[d/2]})\Big)^2\nonumber\\
&=  \sum_{s=0,1,2,...} \Bigg(\chi_{so(d+1,1)}^{(d+s-2,s)}(e^{ - |\mathcal{T}|}, x_1,...,x_{[d/2]})-\,\chi_{so(d+1,1)}^{\text{off-shell FT}\,|\,(2-s,s)}(e^{-|\mathcal{T}|}, x_1,...,x_{[d/2]}) \Bigg)~ .
\end{align}
%
Although the sum over spins on the right-hand side converges
absolutely for $\mathcal{T}\neq 0$, the two contributions to
this sum need not be separately convergent. Nevertheless,
by introducing the same regularisation factor $e^{-\epsilon s}$
in both contributions, as in eqs. (\ref{char so(d+1,1)module offshell CHS total})-(\ref{char so(d+1,1)module offshell CHS total REGULRISED}), we may split the sum in (\ref{almost there 3}) into two individual sums,
\begin{align*}
&\Big(\chi^{\text{dS-Rac}}_{so(d+1,1)} (e^{ -|\mathcal{T}|},x_1,...,x_{[d/2]})\Big)^2\nonumber\\
&= \lim_{\epsilon \to 0^+}  \sum_{s=0,1,2,...} e^{-\epsilon s}\chi_{so(d+1,1)}^{(d+s-2,s)}(e^{ - |\mathcal{T}|}, x_1,...,x_{[d/2]})~\nonumber\\
&~~~~~~-~\lim_{\epsilon \to 0^+}\sum_{s=0,1,2,...} e^{-\epsilon s}\,\chi_{so(d+1,1)}^{\text{off-shell FT}\,|\,(2-s,s)}(e^{-|\mathcal{T}|}, x_1,...,x_{[d/2]}) ~ .
\end{align*}
To justify this splitting, note that the regulated sum of
off-shell Fradkin--Tseytlin characters $\sum_{s} e^{-\epsilon s}\,\chi_{so(d+1,1)}^{\text{off-shell FT}\,|\,(2-s,s)}$ converges absolutely
for any $\epsilon>0$ -- see section \ref{subsec:collection of characters so(d+1,1)}.
The absolute convergence of the regulated sum 
$\sum_{s} e^{-\epsilon s}\chi_{so(d+1,1)}^{(d+s-2,s)}$ for any $\epsilon>0$ then follows
from eq. (\ref{anal cont of so(d,2) char (d+s-2,s) gauge + off-shell FT any d}) and the absolute convergence of the sum
of the corresponding $so(d,2)$-characters.
Furthermore, the existence of the limit $\epsilon\to 0^+$
for each of the two regulated sums, for generic angular
variables, follows from eq. (\ref{anal cont of so(d,2) char (d+s-2,s) gauge + off-shell FT any d}) and the regularisation
analysis in section \ref{subsec:collection of characters so(d+1,1)}.
Moreover, since the sum of the differences in eq. (\ref{almost there 3}) converges absolutely even without a regulator, the dominated convergence theorem ensures that the introduction and subsequent removal of the common regulator does not alter its value.

 Note that we take the limit $\epsilon\to 0^+$ once the two individual regulated sums have
been computed, while keeping the angular variables generic. We thus have%
\footnote{Although the formulation (\ref{almost there 3}) has the advantage that the sum over spins converges without the need for regularisation, for the purposes of a possible module-theoretic interpretation of our character fusion identities it is more convenient to express the identity as an equality between sums of characters, rather than in terms of differences of characters.} %
%
\begin{align}\label{almost there 4}
&\Big(\chi^{\text{dS-Rac}}_{so(d+1,1)} (e^{ -|\mathcal{T}|},x_1,...,x_{[d/2]})\Big)^2 + \sum_{s=0,1,2,...} \,\chi_{so(d+1,1)}^{\text{off-shell FT}\,|\,(2-s,s)}(e^{-|\mathcal{T}|}, x_1,...,x_{[d/2]}) \nonumber \\
&=  \sum_{s=0,1,2,...} \chi_{so(d+1,1)}^{(d+s-2,s)}(e^{ - |\mathcal{T}|}, x_1,...,x_{[d/2]})~ .
\end{align}
Here and below, the two individual spin sums are understood in the regularised sense specified above.
Then, using the inversion property of the total sum of off-shell Fradkin-Tseytlin characters (\ref{superman off-shell}), we find
\begin{align}\label{almost there 5 (final)}
&\Big(\chi^{\text{dS-Rac}}_{so(d+1,1)} (e^{ -|\mathcal{T}|},x_1,...,x_{[d/2]})\Big)^2 + \sum_{s=0,1,2,...} \,\chi_{so(d+1,1)}^{\text{off-shell FT}\,|\,(2-s,s)}(e^{-\mathcal{T}}, x_1,...,x_{[d/2]}) \nonumber \\
&=  \sum_{s=0,1,2,...} \chi_{so(d+1,1)}^{(d+s-2,s)}(e^{ - |\mathcal{T}|}, x_1,...,x_{[d/2]})~ .
\end{align}
Finally, using the definition of the total character of off-shell conformal higher-spin gravity (\ref{char so(d+1,1)module offshell CHS total}) (regularised as in (\ref{char so(d+1,1)module offshell CHS total REGULRISED})), as well as its inversion property (\ref{char so(d+1,1)module offshell CHS total INVERSION}), we arrive at our desired equation (\ref{dS_d+1: CHAR Rac x Rac + off-shell CHS}). \textbf{End of proof of eq. (\ref{dS_d+1: Rac x Rac any d+1}) with $\bm{d \geq 4}$.}
\\
\\
 \paragraph{Proof of eq. (\ref{dS_d+1: Rac x Rac even d+1}).}  In terms of ``static-patch characters'', the dS Flato-Fronsdal theorem in eq. (\ref{dS_d+1: Rac x Rac even d+1}), which is relevant to all odd $d \geq 5$, reads
 \begin{align}\label{dS_d+1: CHAR Rac x Rac even d+1}
 &\Big(\chi^{\text{dS-Rac}}_{so(d+1,1)} (e^{-|\mathcal{T}|},x_1,...,x_{(d-1)/2})\Big)^2+ \chi^{\text{off-shell CHS}}_{so(d+1,1)}(e^{-|\mathcal{T}|},x_1,...,x_{(d-1)/2})\nonumber\\
 &~~~=  \sum_{s=0,1,2,...} \chi_{so(d+1,1)}^{(d+s-2,s)}(e^{-|\mathcal{T}|},x_1,...,x_{(d-1)/2})~,~~~~\text{odd}~~d \geq 5.  
\end{align}
 This corresponds to a special case of eq.  (\ref{dS_d+1: CHAR Rac x Rac + off-shell CHS}).  We have thus already proved eq. (\ref{dS_d+1: CHAR Rac x Rac even d+1})  since  eq. (\ref{dS_d+1: CHAR Rac x Rac + off-shell CHS}) has been shown to be true. \textbf{End of proof of eq. (\ref{dS_d+1: Rac x Rac even d+1}).} 
 \\
 \\
\paragraph{Proof of eq. (\ref{dS_d+1: 2Rac x Rac odd d+1}).} In terms of ``static-patch characters'', the dS Flato-Fronsdal theorem in eq. (\ref{dS_d+1: 2Rac x Rac odd d+1}), which is relevant to all even $d \geq 4$, reads
 \begin{align}\label{dS_d+1: CHAR 2Rac x Rac + onshell odd d+1}
 &2\,\Big(\chi^{\text{dS-Rac}}_{so(d+1,1)} (e^{-|\mathcal{T}|},x_1,...,x_{d/2})\Big)^2+ \chi^{\text{on-shell CHS}}_{so(d+1,1)}(e^{-|\mathcal{T}|},x_1,...,x_{d/2})\nonumber\\
 &~~~=  \sum_{s=0,1,2,...} \chi_{so(d+1,1)}^{(d+s-2,s)}(e^{-|\mathcal{T}|},x_1,...,x_{d/2})~,~~~~\text{even}~~d \geq 4. 
\end{align}
 The character of the scalar singleton module of $so(d+1,1)$, $\chi^{\text{dS-Rac}}_{so(d+1,1)}$, is given by eq. (\ref{FINAL Rac character so(d+1,1) even d}), and its square $(\chi^{\text{dS-Rac}}_{so(d+1,1)})^2$ is invariant under $\mathcal{T} \to -\mathcal{T}$. Thus, there is no loss of generality in expressing it as a function of $e^{-|\mathcal{T}|}$, as in (\ref{inversion property of dS Rac^2}).

The $so(d+1,1)$-character of on-shell conformal higher-spin gravity in even $d \geq 4$ dimensions, ${\chi}^{\text{on-shell CHS}}_{so(d+1,1)}$, is understood in terms of an infinite sum over spins ($s=0,1,...$) of individual on-shell Fradkin-Tseytlin characters ${\chi}^{\text{on-shell FT} \,| \,(2-s,s)}_{so(d+1,1)}$ -- see  eq. (\ref{char so(d+1,1)module ON-shell CHS total}), where the regularisation prescription in (\ref{char so(d+1,1)module ON-SHELL CHS total REGULRISED}) is understood. The character ${\chi}^{\text{on-shell CHS}}_{so(d+1,1)}$ is invariant under $\mathcal{T} \to - \mathcal{T}$. We can thus express ${\chi}^{\text{on-shell CHS}}_{so(d+1,1)}$ as a function of $e^{-|\mathcal{T}|}$  without loss of generality -- see eq. (\ref{char so(d+1,1)module ON-SHELL CHS total INVERSION}), as well as the discussions above this equation.

The characters $\chi_{so(d+1,1)}^{(d-2,0)}$  and $\chi_{so(d+1,1)}^{(d+s-2,s)}$ ($s=1,2,...$) 
of the unitarisable irreducible $so(d+1,1)$-modules of interest are given by eqs. (\ref{char so(d+1,1)module (d-2,0)}) and (\ref{char so(d+1,1)module (d+s-2,s)}), respectively.
These characters are expressed as functions of $e^{-|\mathcal{T}|}$ (rather than $e^{\pm \mathcal{T}}$) because they are invariant under $\mathcal{T} \to - \mathcal{T}$.

Note that the right-hand side of eq. (\ref{dS_d+1: CHAR 2Rac x Rac + onshell odd d+1}) -- i.e. the right-hand side of the equation we want to prove -- coincides with the right-hand side of (\ref{dS_d+1: CHAR Rac x Rac + off-shell CHS}) for even $d \geq 4$.
Now consider the left-hand side of eq. (\ref{dS_d+1: CHAR 2Rac x Rac + onshell odd d+1}). We will show that it coincides with the left-hand side of (\ref{dS_d+1: CHAR Rac x Rac + off-shell CHS}) for even $d \geq 4$.  First, let  us re-express the left-hand side of eq. (\ref{dS_d+1: CHAR 2Rac x Rac + onshell odd d+1}) as
 \begin{align} \label{oulala}
 &2\,\Big(\chi^{\text{dS-Rac}}_{so(d+1,1)} (e^{-|\mathcal{T}|},x_1,...,x_{d/2})\Big)^2+ \chi^{\text{on-shell CHS}}_{so(d+1,1)}(e^{-|\mathcal{T}|},x_1,...,x_{d/2}) \nonumber \\
 &=2\,\Big(\chi^{\text{dS-Rac}}_{so(d+1,1)} (e^{-|\mathcal{T}|},x_1,...,x_{d/2})\Big)^2+ \chi^{\text{off-shell CHS}}_{so(d+1,1)}(e^{-|\mathcal{T}|},x_1,...,x_{d/2})\nonumber\\
 &~~~~~~~~~~~~-\sum_{s=0,1,2,...} \chi_{so(d,2)}^{(d+s-2,s)}(e^{-|\mathcal{T}|},x_1,...,x_{d/2}), 
\end{align}
with the use of eq. (\ref{tsi mourlis}), which relates the (total) $so(d+1,1)$-characters of on-shell and off-shell conformal higher-spin gravity. The sum in (\ref{oulala}) is readily found from the standard AdS Flato-Fronsdal theorem in terms of $so(d,2)$-characters (\ref{AdS_d+1: CHAR Rac x Rac}) with $q = e^{- |\mathcal{T}|}$. Thus, eq. (\ref{oulala}) is equivalently, and conveniently, expressed as
 \begin{align} \label{oulala 2}
 &2\,\Big(\chi^{\text{dS-Rac}}_{so(d+1,1)} (e^{-|\mathcal{T}|},x_1,...,x_{d/2})\Big)^2+ \chi^{\text{on-shell CHS}}_{so(d+1,1)}(e^{-|\mathcal{T}|},x_1,...,x_{d/2}) \nonumber \\
 &=2\,\Big(\chi^{\text{dS-Rac}}_{so(d+1,1)} (e^{-|\mathcal{T}|},x_1,...,x_{d/2})\Big)^2+ \chi^{\text{off-shell CHS}}_{so(d+1,1)}(e^{-|\mathcal{T}|},x_1,...,x_{d/2})\nonumber\\
 &~~~~~~~~~~~~ -\Big(\chi^{\text{Rac}}_{so(d,2)} (e^{i \, T},x_1,...,x_{d/2})\Big)^2~\Big|_{T \to \, i |\mathcal{T}|}. 
 \end{align}
Then, using the relation (\ref{anal cont (AdS Rac)^2 so(d,2) -> so(d+1,1)}) between the characters of the scalar dS singleton and the scalar AdS singleton, we find
\begin{align} \label{oulala 2}
 &2\,\Big(\chi^{\text{dS-Rac}}_{so(d+1,1)} (e^{-|\mathcal{T}|},x_1,...,x_{d/2})\Big)^2+ \chi^{\text{on-shell CHS}}_{so(d+1,1)}(e^{-|\mathcal{T}|},x_1,...,x_{d/2}) \nonumber \\
 &=\Big(\chi^{\text{dS-Rac}}_{so(d+1,1)} (e^{-|\mathcal{T}|},x_1,...,x_{d/2})\Big)^2+ \chi^{\text{off-shell CHS}}_{so(d+1,1)}(e^{-|\mathcal{T}|},x_1,...,x_{d/2}).
 \end{align}
We have thus shown that the left-hand side of eq. (\ref{dS_d+1: CHAR 2Rac x Rac + onshell odd d+1}) coincides with the left-hand side of (\ref{dS_d+1: CHAR Rac x Rac + off-shell CHS}) for even $d \geq 4$. Since the right-hand sides of these equations are identical, and since (\ref{dS_d+1: CHAR Rac x Rac + off-shell CHS}) has already been proved, we conclude that  eq. (\ref{dS_d+1: CHAR 2Rac x Rac + onshell odd d+1}) is true for all even $d \geq 4$. \textbf{End of proof of eq. (\ref{dS_d+1: 2Rac x Rac odd d+1}).} 


	\section{Outlook and reflections on the interplay between quantum de Sitter space and mathematics}\label{sec: outlook}

   \subsection{Open questions and future directions}
   
   \paragraph{Physical viewpoint.} Our identification of the dS singleton modules, together with the dS Flato–Fronsdal theorem, paves the way for many interesting future investigations. For example, the dS Flato-Fronsdal theorem for the scalar dS singleton [eqs. (\ref{dS_d+1: 2Rac x Rac odd d+1}), (\ref{dS_d+1: Rac x Rac any d+1})]  suggests that the existing microscopic descriptions of higher-spin gravity on dS$_4$  \citep{Anninos:2017eib, metamorphosis, Anninos:2011ui, David:2020ptn, Lang:2026inn} can be generalised to higher-spin gravity on dS$_{d+1}$ with $d+1 \geq 5$.  In particular, our character fusion identities indicate that the observed microscopic description of the Euclidean path integral of minimal type-A higher-spin gravity on $S^4$ \citep{metamorphosis} in terms of an underlying Euclidean  path integral of the $Sp(N)$ model on $S^3$ can be generalised to higher dimensions.
   Moreover, we expect that the results of \citep{metamorphosis} can also be generalised to type-B higher-spin gravity \citep{Lang:2026inn} on $S^4$.

   Of course, in order to test the aforementioned proposals, a detailed analysis of the sphere path integrals, akin to that in \citep{metamorphosis}, is required. The main reason is that the one-loop Euclidean path integral receives contributions not only from the “bulk characters” (to which our character fusion identities are directly applicable) but also from non-trivial edge terms. The latter are central to establishing the equality of the bulk and microscopic Euclidean path integrals. Indeed, the edge contributions are important in higher-spin gravity in both  dS \citep{metamorphosis} and AdS \citep{Sun:AdS}. We leave the path integral analysis for future work.

Another important question left open by the present paper concerns the precise role of the dS Flato-Fronsdal theorem in the various dS/CFT(-like) dualities mentioned in section \ref{subsec: intro relation to dS micro}.

\paragraph{Mathematical viewpoint.} From the viewpoint of the representation theory of $so(d+1,1)$, many interesting questions remain unanswered:
\begin{itemize}
    \item   In the case of the scalar singleton module of $so(d+1,1)$, it would be interesting to establish the dS Flato-Fronsdal theorem for $d+1 = 3$ and $d+1=2$ (these cases were not addressed in the present paper). These cases would be relevant to higher-spin gravity on dS$_3$ and dS$_2$, respectively. 
    These lower-dimensional cases have been investigated in the AdS context. For example, the AdS Flato-Fronsdal theorem for singleton modules of $so(2,2)$ has been discussed in, e.g.,  \citep{Basile:2018dzi} (section 4) and \citep{Vasiliev2004, AngelopoulosLaoues1999}. This case is relevant to higher-spin gravity on AdS$_3$, where the massless higher-spin gauge fields do not have local propagating degrees of freedom in the bulk but nevertheless possess propagating boundary modes. The AdS Flato-Fronsdal theorem for the singleton modules of $so(2,1)$ has been discussed in section 4 of \citep{Basile:2018dzi}, as well as in \citep{Alkalaev:2019xuv}. This case is relevant to higher-spin gravity on AdS$_2$. Since dS$_2$ and AdS$_2$ share the same isometry algebra ($so(2,1)$), it would be interesting to study the field-theoretic realisation of the Flato-Fronsdal theorem  from the perspective of dS$_2$.

    \item In the case of the spinor singleton module of ${so(d+1,1)}$, it would be interesting to establish the dS Flato-Fronsdal theorem for $d+1 \leq 3$, as well as for $d+1 \geq 5$. For details on the spinor AdS singletons, and the corresponding Flato-Fronsdal theorem for $so(d,2)$, see section 4 of \citep{Basile:2018dzi} for $d \in \{1,2 \}$, and refs. \citep{Vasiliev2004,  AngelopoulosLaoues1999, Dolan2006} for $d \geq 2$.
    
    \item Since the dS Flato-Fronsdal theorem presented in this paper is established only at the level of ``static-patch characters'' (\ref{def: character}) of $so(d+1,1)$, an important open question is whether, and in what sense, it can be formulated at the level of $so(d+1,1)$-modules. See also  section \ref{sec: main results non-technical}, as well as remark 3 in section \ref{sec: main results technical}.
\end{itemize}

\subsection{A short reflection on the interplay between quantum de Sitter space and mathematics}

It is interesting to observe how beautiful mathematical structures emerge in the study of the quantum aspects of dS space. An example is the appearance of Harish-Chandra characters in the study of one-loop sphere path integrals \citep{Anninos:2020hfj}. The results of the present paper provide another example. In this context, it is worth noting a difference between the AdS and dS cases. In the AdS case, the Flato–Fronsdal theorem \citep{FlatoFronsdal1978} was established more than two decades before the first proposals for higher-spin AdS/CFT dualities \citep{Sezgin-Sundel-holography, Klebanov-oN}. In the dS case, however, it was the existing proposals \citep{Anninos:2011ui, metamorphosis, Anninos:2017eib, Lang:2026inn} for microscopic descriptions of higher-spin gravity that motivated us to look for an analogous mathematical theorem. In this sense, while in the AdS case mathematics provided guidance for physics, in the dS case physics provided guidance for mathematics.

Another interesting theme concerning the quantum aspects of dS space that is worth reflecting on is the notion of unitarity. Indeed, the precise role of unitarity in this context is not fully understood. For example, here are two relevant open questions:
\begin{enumerate}

    \item What is the precise relation between representation-theoretic unitarity and unitary quantum-mechanical evolution in a theory of dS quantum gravity?

     \item What is the interplay between unitarity at the microscopic and macroscopic levels in a theory of dS quantum gravity?
\end{enumerate}
Let us reflect a bit on the first question. An interesting situation arises when placing quantum fields on a Euclidean dS$_{d+1}$ background, i.e. $S^{d+1}$. There, Harish-Chandra characters of UIRs of $so(d+1,1)$, rather than characters of the sphere isometry algebra $so(d+2)$, appear in the character formulation of the one-loop sphere path integral \citep{Anninos:2020hfj} (see also \citep{Baracco:2026ljd, metamorphosis, Maldacena:2024spf}). Although Lorentzian time evolution is not manifest in this Euclidean formulation, information about the unitary representations associated with the Lorentzian theory is nevertheless encoded in the sphere path integral through the Harish-Chandra characters.
Furthermore, in the context of higher-spin gravity on dS$_4$, a microscopic Hilbert space has been proposed in terms of degrees of freedom defined in three spatial dimensions, in the absence of a Lorentzian time coordinate \citep{Anninos:2017eib}. Nevertheless, the correlators of quantum fields in the Lorentzian bulk QFT description (which involves both UIRs of $so(4,1)$ and a notion of time evolution) can be perturbatively reconstructed using this microscopic description. It would be interesting to understand the precise relation between these two aspects of the bulk QFT description from the microscopic viewpoint.

As far as question 2 is concerned, the issue of unitarity  of the dS algebra representations furnished by the underlying  microscopic degrees of freedom in dS quantum gravity vs the representations furnished by particle states in the effective QFT description arises in an interesting way in the context of our findings. In particular, unlike the AdS singleton modules, the dS singleton modules are non-unitarisable. Nevertheless, characters of unitarisable modules appear on the right-hand sides of our character fusion identities. Although our results are established only at the level of characters, they invite us to wonder whether unitarity with respect to the dS group could be an emergent property of the physical degrees of freedom in a microscopic description of dS quantum gravity.
Given that higher-spin gravity can be viewed as a toy model for quantum gravity, we believe that this question might be worth investigating further.

Finally, the motivation for reflecting on question 2 also stems from the necessity to “gauge” the dS group, even in the context of perturbative quantum gravity on global dS spacetime \citep{Higuchi:1991tk,Higuchi:1991tm,Moncrief:1979bg} (see also \citep{Chandrasekaran:2022cip}). The mathematical origin of this requirement lies in the phenomenon of quantum linearisation instabilities \citep{Higuchi:1991tk,Higuchi:1991tm,Moncrief:1979bg}. The corresponding linearisation stability constraints require all physical states of perturbative quantum gravity on global dS spacetime to be invariant under the dS group, i.e. to transform in the trivial (unitary) representation of the connected dS group. Last, it is worth pointing out that in the one-loop sphere path integral of the graviton fluctuation on $S^{d+1}$ \citep{Anninos:2020hfj}, the rigid isometry group of $S^{d+1}$ ($so(d+2)$) is treated as a residual gauge group volume, and the path-integral needs to be divided by it. These observations provide another motivation for investigating the role of representation-theoretic unitarity at the various levels of description of dS quantum gravity.


\section*{Acknowledgements}
This work was supported by the MAESTRO grant no. 2024/54/A/ST2/00009 funded by the National Science Centre, Poland.
I am grateful to Dionysios Anninos for introducing me to dS higher-spin gravity, as well as for numerous explanations, long and inspiring discussions, encouragement and comments on the draft. I would also like to express my sincere thanks to Thomas Basile, Carlo Iazeolla, Per Sundell and Spyridon Afentoulidis-Almpanis for numerous long discussions. I am also grateful to Nicolas Boulanger, Atsushi Higuchi, Tomasz Robert Taylor, Evgeny Skvortsov, Xavier Bekaert, Chiara Baracco, Beatrix Mühlmann, Gizem Şengör, Euihun Joung, Mattia Serrani, Andrea Campoleoni, Dmitry Ponomarev, Zimo Sun, Stathis Vitouladitis and Spyros Letsios for discussions. Last but not least, special and heartfelt thanks to Spyros Letsios, Konstantinos Karvelas, Konstantinos Eleftheriou, Vaggelis Duende, Yanis Avramopoulos and Alexandra Kastranta for being patient listeners and good friends.  
	
	\appendix

    \section{Notation and conventions}\label{Appendix: spinor conventions}
 We use units in which the de Sitter radius is equal to 1. The metric tensor on dS$_d$ is denoted by $g^{(\text{dS})}_{\mu \nu}$. We denote points on $S^{d-1}$ (\ref{S^(d-1)_metric}) by $\bm{\theta_{d-1}} \equiv (\theta_{d-1},...,\theta_2, \varphi)$. Also, $d\bm{\theta_{d-1}}$ stands for $d \theta_{d-1} ~d \theta_{d-2}...~d\theta_2 ~d \varphi$.

The symbol $\overset{\text{char}}{\cong}$ denotes equality at the level of ``static-patch characters''. These are characters of 
group elements $g \in$ $SO(d+1,1)$%
\footnote{This should be understood as $Spin(d+1,1)$ in the case of spinorial representations. In the present paper, we discuss the dS Flato-Fronsdal theorem for the spinor dS singleton only for $d=3$.} %
that are obtained by exponentiating elements of the ``static-patch Cartan subalgebra'' -- see eqs. (\ref{def: group element expon Cartan}), (\ref{def: character}), (\ref{dS_4: 2Rac x Rac})-(\ref{dS_4: 2 Di x Rac}). 
In field realisations, we denote the operators representing abstract group elements $g$ by $\hat {g}$.

  When we refer to $so(d+1,1)$-modules  we do not assume the existence of an inner product. However, when we refer to (unitary or non-unitary) representations of $so(d+1,1)$ rather than $so(d+1,1)$-modules, we will often assume that these representations are ``inner-product representations'', i.e. they are equipped with an inner product, unless otherwise stated. With a given choice of inner product, we characterise representations as unitary or non-unitary. In other words, in this paper, a representation of $so(d+1,1)$ is a pair of a $so(d+1,1)$-module with a scalar product. Also,  we characterise $so(d+1,1)$-modules as (non-)unitarisable depending on whether they can(not) be equipped with a positive-definite, $so(d+1,1)$-invariant scalar product that promotes them to (non-)unitary $so(d+1,1)$-representations.

For the non-unitarisable lowest-weight modules considered in this paper (such as the scalar and spinor singleton modules of the dS algebra $so(d+1,1)$), we work at the level of Lie algebra representations and their Cartan character expressions. We do not assume that these representations exponentiate to representations of the full dS group.

\paragraph{Spinorial notation and conventions.} Here we give some details on our notation and conventions for spinors used in section \ref{sec: spinor}. We refer the reader to \citep{Letsios:2023awz, Letsios:partI} for more details.

Spinor indices are suppressed in this paper.
 The gamma matrices $\gamma^\nu$ appearing in the Dirac equation on dS$_d$ (\ref{EOM massless spinor dS_d}) are $2^{[d/2]} \times 2^{[d/2]}$ square (spinorial) matrices. The spacetime-dependent gamma matrices (gamma matrices in the coordinate basis), $\gamma^{\mu}(x)$, are related to the spacetime-independent flat-space gamma matrices, $\gamma^{a}$ ($a=0,1,...,d-1$), with the use of the vielbein in the standard way
    \begin{align}
        \gamma^{\mu}(x) = e^{\mu}\,_{a}(x) ~\gamma^{a}~.
    \end{align}
    The gamma matrices satisfy the Clifford algebra anti-commutation relations in $d$ dimensions
\begin{equation}\label{anticommutation_relations_gamma}
   \gamma^{a} \gamma^{b} +  \gamma^{b} \gamma^{a}  = 2 \eta^{ab} \mathbb{I}, ~~~~ a,b=0,1,...,d-1,
\end{equation}
where $\mathbb{I}$ is the spinorial identity matrix and $\eta^{a b}= diag(-1,1,...,1)$. The
 vielbein satisfies 
\begin{align}
    e_{\mu}\,^{a}(x) ~ e_{\nu}\,^{b}(x)~\eta_{ab}=g^{(\text{dS})}_{\mu \nu}(x)~, ~~e^{\mu}\,_{a}(x)~e_{\mu}\,^{b}(x)=\delta^{b}_{a},
\end{align}
where $g^{(\text{dS})}_{\mu \nu}$ is the metric tensor of dS$_d$.
The covariant derivative acts on a spinor $\Psi$ on dS$_d$ as 
  \begin{equation}
      \nabla_{\nu} \Psi = \partial_{\nu}  \Psi  + \frac{1}{4} \omega_{\nu bc}~ \gamma^{bc}  \Psi,
  \end{equation}
where $\omega_{\nu b c  }=\omega_{\nu [b c]  } =e_{\nu}{~}^{a}~\omega_{a b c  }$ is the spin connection, and $\gamma^{bc} = \gamma^{[b}  \gamma^{c]}$. Gamma matrices are covariantly constant, $\nabla_{\mu} \gamma^{a}=\tfrac{1}{4}\omega_{\mu b c} (\gamma^{bc} \gamma^{a} - \gamma^{a} \gamma^{bc} )+ \omega_{\mu}\hspace{0.1mm}^{a}\hspace{0.1mm}_{c} \gamma^{c}=0$. We also have
 \begin{equation}
      \partial_{\mu} e^{\rho}~_{b} + {\Gamma}^{\rho}_{\mu \sigma}e^{\sigma}\hspace{0.1mm}_{b} - \omega_{\mu}~^{c}~_{b}  \,e^{\rho}~_{c}=0.
  \end{equation}
We choose the following expressions for the vielbein on global dS$_{d}$ (\ref{global dSd_metric}):
\begin{equation}\label{vielbeins}
    e^{t}{~}_{0}(t,\bm{\theta_{d-1}})=1, ~~~~~  e^{\tilde{\mu}}{~}_{i}(t,\bm{\theta_{d-1}})=\frac{1}{\cosh{t}} ~\tilde{e}^{\tilde{\mu}}\,_{i}(\bm{\theta_{d-1}}) , ~~~i=1,...,d-1,
\end{equation}
 where $\tilde{e}^{\tilde{\mu}}{~}_{i}(\bm{\theta_{d-1}})$ are the vielbein fields on $S^{d-1}$, and $\tilde{\mu} \in \{ \theta_{d-1},...,\theta_{2},\varphi \}$ is a vector index on $S^{d-1}$ (\ref{S^(d-1)_metric}).


We use the representation of gamma matrices that is also used in \citep{Camporesi:1995fb, Letsios:partI}. In particular:
\paragraph{For $\bm{d}$ even,} the gamma matrices are $2^{d/2} \times 2^{d/2}$ square matrices. A convenient representation is
\begin{equation}\label{even_gammas}
 \gamma^{0}= i\begin{pmatrix}  
   0 & \bm{1} \\
   \bm{1} & 0
    \end{pmatrix} , \hspace{5mm}
    \gamma^{j}=\begin{pmatrix}  
   0 & i\widetilde{\gamma}^{j} \\
   -i\widetilde{ \gamma}^{j} & 0
    \end{pmatrix} ,~~
    ~ j=1,..., d-1,
     \end{equation} 
where, here, $\bm{1}$ is the   $2^{(d-2)/2} \times  2^{(d-2)/2}$ spinorial identity matrix. The lower-dimensional gamma matrices $\widetilde{\gamma}^{j}$ are $2^{(d-2)/2} \times  2^{(d-2)/2}$ square matrices and they satisfy the Euclidean Clifford algebra anti-commutation relations in $d-1$ dimensions
\begin{equation} \label{Euclidean_Clifford_relns}
     \widetilde{\gamma}^{i} \widetilde{\gamma}^{j} + \widetilde{\gamma}^{j} \widetilde{\gamma}^{i}= 2 \delta^{ij} \bm{1}, ~~i,j=1,...,d-1.
\end{equation}
We also have the extra ``chiral'' gamma matrix $\gamma_{*}$,
\begin{align}\label{chiral gamma}
    \gamma_{*}=\begin{pmatrix}
    \bm{1} & 0\\
    0      & -\bm{1}
    \end{pmatrix},
\end{align}
which anti-commutes with all other gamma matrices. 

\paragraph{For $\bm{d}$ odd,} the  gamma matrices are $2^{(d-1)/2} \times 2^{(d-1)/2}$ square matrices. A convenient representation is
\begin{equation}\label{odd_gammas}
   \gamma^{0}=i \begin{pmatrix}  
    \bm{1} & 0 \\
 0& -\bm{1} 
    \end{pmatrix} ,\hspace{7mm}
    \gamma^{j}= \widetilde{\gamma}^{j},\hspace{8mm}j=1,...,d-1,
\end{equation}
where $\bm{1}$ is the $2^{(d-3)/2} \times 2^{(d-3)/2}$ spinorial identity matrix, while the $\widetilde{\gamma}^{j}$'s are $2^{(d-1)/2}$-dimensional gamma matrices generating a Euclidean Clifford algebra in $d-1$ dimensions (see eq.~(\ref{Euclidean_Clifford_relns})). The matrix $\gamma^0$ anti-commutes with the $\tilde{\gamma}^j$'s, as well as with the Dirac operator on $S^{d-1}$ \citep{Camporesi:1995fb}. This explains eq. (\ref{relating tilde(psi)- with tilde(psi)+}), which is relevant for spinors on global dS$_d$ (\ref{global dSd_metric}) with $S^{d-1}$ spatial sections ($d$ odd).

\section{An independent derivation of the ``path-integral characters'' of conformal higher-spin gravity in 3 dimensions} \label{app: character of CHS gravity in 3D} 

\paragraph{Brief background on free conformal (gauge) fields in $d$ dimensions and a ``new'' kind of $so(d+1,1)$-modules.} The fields of the linearised spectrum of conformal higher-spin gravity, obeying local equations of motion in even $d \geq 4$ dimensions, are known as on-shell Fradkin-Tseytlin fields \citep{Fradkin:1985am}. The corresponding $so(d+1,1)$-modules are the non-unitarisable lowest-weight on-shell Fradkin-Tseytlin modules and they are irreducible \citep{Basile:2018eac, Beccaria:2014jxa}  -- see also eqs. (\ref{def: spectrum of non-minimal CHS in even d}) and  (\ref{char so(d+1,1)module ONshell FT spin s even d}) (for $d =4$ and $s \geq 1$, each on-shell Fradkin-Tseytlin module $\mathcal{D}^{\text{on-shell FT}}_{so(5,1)}(\Delta=2-s,s)$ is understood as a direct sum of two chiral irreducible $so(5,1)$-modules of opposite chirality). In odd $d$ dimensions, the corresponding equations of motion are non-local. 
The conformal fields in the linearised spectrum that do not obey their field equations, in any number of dimensions $d \geq 3$, are known as off-shell Fradkin-Tseytlin fields, and the corresponding $so(d+1,1)$-modules (which are lowest-weight, and non-unitarisable) are known as off-shell Fradkin-Tseytlin modules \citep{Basile:2018eac, Beccaria:2014jxa} (see also (\ref{def: spectrum of non-minimal CHS in odd d OFFSHELL}) and (\ref{char so(4,1)module offshell FT scalar}), (\ref{char so(4,1)module offshell FT spin s}), (\ref{char so(d+1,1)module offshell FT SCALAR ANY d}) and (\ref{char so(d+1,1)module offshell FT spin s ANY d})). The off-shell modules are defined for both even $d \geq 4$ and odd $d \geq 3$ --  they are reducible for even $d$ (except for the off-shell Fradkin–Tseytlin scalar for $d=4$) and irreducible for odd $d$. For more details see e.g. \citep{Basile:2018eac, Beccaria:2014jxa} and appendix \ref{App: Fr-Ts modules as so(d+1,1)}. 
However, as we show in this appendix, there is yet another kind of $so(d+1,1)$-modules associated with the linearised spectrum of conformal higher-spin gravity in odd $d \geq 3$ dimensions.  As we explain below, this statement is proved for $d=3$ in this appendix, while for odd $d\geq 5$ it is still a conjecture, but there are indications supporting this conjecture. To be precise, what is new in this appendix is the association of certain non-unitarisable $so(4,1)$-modules with conformal higher-spin gravity in $3$ dimensions, as well as the explicit construction of these modules using mode functions of shift-symmetric scalar fields on dS$_3$.

The ``new'' $so(d+1,1)$-modules are non-unitarisable, and they are \textbf{not} lowest-weight modules. Also, they do \textbf{not} correspond to the familiar off-shell Fradkin-Tseytlin $so(d+1,1)$-modules, as one might expect, which are thought to be the standard modules associated with  the linearised spectrum of conformal higher-spin gravity in odd $d \geq 3$ dimensions \citep{Beccaria:2014jxa, Basile:2018eac}. Our understanding of these ``new'' modules is currently not complete  -- as we mentioned earlier, their existence for odd $d\geq 5$ is currently at a conjectural level, while their existence for $d=3$ is proved in the present appendix for the first time. The existence of such modules is motivated from physics, namely from the study of one-loop sphere path integrals. In particular, the motivation stems from the recently discovered relation of one-loop sphere path integrals with $so(d+1,1)$-characters \citep{Anninos:2020hfj}. We call these characters ``path-integral characters'' in the present paper, to emphasise that they were found using path-integral methods, see e.g. \citep{Anninos:2020hfj, metamorphosis}.%
\footnote{The ``path-integral character'' obtained from the $S^{d+1}$ path-integral of a free massive or massless field coincides with known unitarisable Harish-Chandra characters of $so(d+1,1)$ \citep{Anninos:2020hfj, Baracco:2026ljd, Anninos:2025mje, metamorphosis, Letsios:2026ypo}. The ``path-integral character'' of a conformal gauge field in even $d \geq 4$ dimensions also agrees with known $so(d+1,1)$-characters, i.e. characters of on-shell Fradkin-Tseytlin fields in $d$ dimensions. It is thus interesting that for odd $d \geq 3$ the ``path-integral characters'' associated with conformal gauge fields in odd $d \geq 3$ dimensions do not agree with the $so(d+1,1)$-characters off-shell Fradkin-Tseytlin fields in $d$ dimensions. The present appendix attempts to understand this issue.} %
In particular, the sphere path-integral analysis of \citep{Anninos:2020hfj, metamorphosis} gave rise to ``path-integral characters'' that are associated with the fields in the linearised spectrum of conformal higher-spin gravity on $S^d$. These characters are given by eqs. (\ref{char so(4,1)module CHS PATH-INT Delta=1}), (\ref{char so(4,1)module CHS PATH-INT Delta=2}), (\ref{char so(d+1,1)module spin-s CHS PATH-INT even d}), (\ref{char so(d+1,1)module spin-s CHS PATH-INT odd d}) and (\ref{char so(d+1,1)module TOTAL CHS PATH-INT all d}). These character expressions do \textbf{not} correspond to known $so(d+1,1)$-characters for odd $d \geq 3$. 
To be precise, they do not correspond to $so(d+1,1)$-characters that are conventionally associated with conformal gauge fields in the mathematical physics literature \citep{Basile:2018eac, Beccaria:2014jxa}. This raises the question of whether we can identify underlying $so(d+1,1)$-modules which can be used to derive these ``path-integral characters'' independently using the standard trace formula (\ref{def: character}). In the present appendix, we succeed in determining the underlying modules for $d=3$   -- see also the discussion in the passage below (\ref{char so(d+1,1)module PATH-INT CHS total INVERSION}).%
\footnote{We focus on odd $d \geq 3$ (rather than on all $d \geq 3$), because this seems to be a special case. Indeed, in even $d \geq   4$ dimensions, the ``path-integral characters'' (\ref{char so(d+1,1)module spin-s CHS PATH-INT even d}) of $so(d+1,1)$ associated with conformal fields in $d$ dimensions coincide with on-shell Fradkin-Tseytlin characters of known $so(d+1,1)$-modules.}

\paragraph{Main results of this appendix.} In the present appendix, we construct two non-unitarisable, irreducible $so(4,1)$-modules, ${\mathcal{D}}^{\text{CHS-path int}}_{so(4,1)}$  and $\widetilde{\mathcal{D}}^{\text{CHS-path int}}_{so(4,1)}$ [see eqs. (\ref{dS_4: 2Rac x Rac}) and (\ref{dS_4: 2Di x Di}), respectively] that are associated with conformal higher-spin gravity in 3 dimensions, and do \textbf{not} coincide with the familiar off-shell Fradkin-Tseytlin modules of $so(4,1)$ \citep{Basile:2018eac, Beccaria:2014jxa}. [Our construction also applies to the case of $so(3,2)$-modules (by a suitable change of reality conditions of the generators), and the modules constructed this way do \textbf{not} coincide with the familiar off-shell Fradkin-Tseytlin modules of $so(3,2)$ \citep{Basile:2018eac, Beccaria:2014jxa}.]
 In particular, we provide an explicit construction of the two $so(4,1)$-modules in terms of mode solutions of a tower of infinitely many shift-symmetric scalar fields with ascending values for their mass parameters on dS$_3$. [To be precise, ${\mathcal{D}}^{\text{CHS-path int}}_{so(4,1)}$ corresponds to an infinite tower of shift-symmetric scalar fields, while $\widetilde{\mathcal{D}}^{\text{CHS-path int}}_{so(4,1)}$ corresponds to the same tower plus a massive scalar field.] We show that the characters of these $so(4,1)$-modules are given by the ``path-integral characters'' (\ref{char so(4,1)module CHS PATH-INT Delta=1}) and (\ref{char so(4,1)module CHS PATH-INT Delta=2}) associated with conformal higher-spin gravity in 3 dimensions.  We call these characters ``path-integral characters'' because they appear in the one-loop sphere path integral of linearised conformal higher-spin gravity on $S^3$ (see next paragraph). Thus, with slight abuse of terminology, we may call the corresponding modules -- the characters of which coincide with (\ref{char so(4,1)module CHS PATH-INT Delta=1}) and (\ref{char so(4,1)module CHS PATH-INT Delta=2}) --  ``path-integral $so(4,1)$-modules of linearised conformal higher-spin gravity in three dimensions''.

\paragraph{Extracting ``path-integral'' characters for conformal higher-spin gravity on $S^3$ from the one-loop sphere path integral.} Let us first explain how the ``path-integral characters'' (\ref{char so(4,1)module CHS PATH-INT Delta=1}) and (\ref{char so(4,1)module CHS PATH-INT Delta=2}) appear in the study of sphere path integrals of conformal higher-spin gravity on $S^3$.
Our starting point is the effective action for the  induced non-local interacting conformal higher-spin theory on $S^3$ (Euclidean continuation of dS$_3$), which involves conformal gauge fields of all even spins $s=0,2,...~$ -- this was recently studied in \citep{metamorphosis} (see also section 2.1 of \citep{Basile:2018eac} and references therein). This effective action is obtained by first considering the theory of real conformally coupled scalars of the $Sp(N)$ model coupled to higher-spin currents on $S^3$, and then, integrating out the scalar fields. In the large $N$ expansion, ref. \citep{metamorphosis} determined the linearised version of the (non-local) conformal higher-spin gravity on $S^3$ which includes fields of all even spins $s=0,2,...~$. Working similarly with the CFT of $N$ complex conformally coupled scalars  with reversed statistics coupled to higher-spin currents on $S^3$, one can arrive at an induced interacting (non-local) conformal higher-spin theory on $S^3$ which includes conformal gauge fields of all spins $s=0,1,2,...~$ -- this is very briefly described in the outlook of \citep{Botshekananfard:2026cez}.  In the linearised spectrum,  the conformal higher-spin gauge fields  carry no propagating degrees of freedom for $s \geq 1$. As a consequence, the one-loop $S^3$ path integral of these linearised $s \geq 1$ fields gives a vanishing character contribution \citep{Anninos:2020hfj, metamorphosis}. However, unlike the $s \geq 1$ fields, the $s=0$ field in the  linearised conformal higher-spin multiplet has a one-loop $S^3$ path integral which can be expressed as a character integral transform  \citep{metamorphosis}; the character appearing in this integral transform is the character $\chi_{so(4,1)}^{\text{CHS-path int}}$ (\ref{char so(4,1)module CHS PATH-INT Delta=1}) [with $x_1=1$] of the module $\mathcal{D}^{\text{CHS-path int}}_{so(4,1)}$ in (\ref{dS_4: 2Rac x Rac}). If one works similarly with the CFT of $N$ complex massless fermions with reversed statistics on $S^3$ coupled to higher-spin currents, one can again arrive at a linearised conformal higher-spin spectrum with spins $s=0,1,2,...$ on $S^3$. Again, only the scalar field in the linearised spectrum has a one-loop $S^3$ path integral that can be expressed as a non-trivial character integral transform \citep{metamorphosis} -- the character in this case is $\widetilde{\chi}_{so(4,1)}^{\text{CHS-path int}}$ (\ref{char so(4,1)module CHS PATH-INT Delta=2}) [with $x_1=1$] which corresponds to the module $\widetilde{\mathcal{D}}^{\text{CHS-path-int}}_{so(4,1)}$ in (\ref{dS_4: 2Di x Di}).

\paragraph{Defining the modules $\mathcal{D}_{so(4,1)}^{\text{CHS-path int}}$ and $\widetilde{\mathcal{D}}_{so(4,1)}^{\text{CHS-path int}}$.}

The discussions in the previous paragraph explained how the ``path-integral characters'' $\chi_{so(4,1)}^{\text{CHS-path int}}$ (\ref{char so(4,1)module CHS PATH-INT Delta=1}) and $\widetilde{\chi}_{so(4,1)}^{\text{CHS-path int}}$ (\ref{char so(4,1)module CHS PATH-INT Delta=2}) of conformal higher-spin gravity in 3 dimensions appear in the context of sphere path integrals (for more details on the path-integral analysis see \citep{metamorphosis}). However, we have not hitherto provided an explicit construction of the modules $\mathcal{D}_{so(4,1)}^{\text{CHS-path int}}$ and $\widetilde{\mathcal{D}}^{\text{CHS-path int}}_{so(4,1)}$, which, in turn, can be used to compute the corresponding characters (\ref{char so(4,1)module CHS PATH-INT Delta=1}) and (\ref{char so(4,1)module CHS PATH-INT Delta=2}) using the standard trace formula (\ref{def: character}). Such a construction would verify that eqs. (\ref{char so(4,1)module CHS PATH-INT Delta=1}) and (\ref{char so(4,1)module CHS PATH-INT Delta=2}) give characters of $so(4,1)$ and not simply rational functions of $e^{-|\mathcal{T}|}$ and $x_1$. Below we provide such a construction for the modules $\mathcal{D}^{\text{CHS-path int}}_{so(4,1)}$ and $\widetilde{\mathcal{D}}^{\text{CHS-path int}}_{so(4,1)}$ in terms of mode solutions of scalar fields on dS$_3$, and we show that their characters are the ones found independently from the sphere path integral analysis in \citep{metamorphosis}. 


\subsection{A tower of scalar fields on dS$_3$}

Consider scalar fields $\phi^{(n)}$ on dS$_3$ that satisfy the following field equations
(see, e.g., \citep{Higuchi:1986wu}):
\begin{align}\label{EOM tachyons dS_3}
    \Box \phi^{(n)} = -n\,(n+2)\,\phi^{(n)},~~n=-1,0,1,...~.
\end{align}
The cases with $n=1,2,...$ are also known as shift-symmetric or ``tachyonic'' scalars \citep{dS_tachyons_Epstein_long} (because of their negative (mass parameter)$^2$), while the $n=0$ case is the massless minimally coupled scalar -- see also \citep{Guillito+Vas}. The $n=-1$ case corresponds to a massive scalar field. For later convenience, note that using the genuine conformal Killing vectors (\ref{V=nabla phi}) of dS$_3$, one can construct first-order differential operators that act on a solution $\phi^{(n)}$ and produce a new solution with raised/lowered $n$ by one unit. In particular, we have 
\citep{Guillito+Vas}
\begin{align}
    T^{\uparrow}_{(A)}~\phi^{(n)} &=\Bigg(V^{\rho}_{(A)}\partial_\rho +(2+n)~\frac{\nabla_{\rho}V^\rho_{(A)}}{3}\Bigg) \phi^{(n)} ,\label{raise n on dS_3}\\
    T^{\downarrow}_{(A)} \phi^{(n)} &= \Bigg(V^{\rho}_{(A)}\partial_\rho -n~\frac{\nabla_{\rho}V^\rho_{(A)}}{3}\Bigg) \phi^{(n)},~~~~A=0,1,2,3~,\label{lower n on dS_3}
\end{align}
with
\begin{align}
  &  \Box ~ T^{\uparrow}_{(A)}\phi^{(n)} = -n'\,(n'+2)\, ~T^{\uparrow}_{(A)}\phi^{(n)},~~~~n'=n+1,~ \\
    &  \Box ~ T^{\downarrow}_{(A)}\phi^{(n)} = -n''\,(n''+2)\, ~T^{\downarrow}_{(A)}\phi^{(n)},~~~~n''=n-1~. \\
\end{align}
Note that we use opposite sign convention for the ``potential'' of the genuine conformal Killing vector in (\ref{V=nabla phi}) relative to the sign convention in ref. \citep{Guillito+Vas}. 

For each fixed $n  \geq -1$, the set of positive-frequency Bunch-Davies modes of (\ref{EOM tachyons dS_3}) on global dS$_3$ furnishes a principal series unitarisable, irreducible $so(3,1)$-module \citep{Higuchi_thesis, Penedones:2023uqc, Higuchi:1986wu} -- in the cases with $n \geq 0$, the UIR is formed upon quotienting with pure-gauge modes \citep{Higuchi:1986wu}. We will show that the direct sum of the $so(3,1)$-modules with $n = 0,1,...$ can be used to form the non-unitarisable, irreducible $so(4,1)$-module $\mathcal{D}^{\text{CHS-path int}}_{so(4,1)}$.   We will also show that the direct sum of the $so(3,1)$-modules with $n =-1, 0,1,...$ can be used to form the non-unitarisable, irreducible $so(4,1)$-module $\widetilde{\mathcal{D}}^{\text{CHS-path int}}_{so(4,1)}$.

\paragraph{The Bunch-Davies modes of (\ref{EOM tachyons dS_3}).} On global dS$_3$ (\ref{global dSd_metric}), the positive-frequency Bunch-Davies modes of  (\ref{EOM tachyons dS_3}) -- i.e. the mode solutions of eq. (\ref{EOM tachyons dS_3})   that are obtained by analytically continuing spherical harmonics on $S^3$ as in \citep{Higuchi:1986wu}, and satisfy the positive-frequency condition (\ref{pos free behaviour}) -- are given by \citep{Higuchi:1986wu}
\begin{align} \label{solution tachyons n=-1,0,...}
   \phi_{L\,M_1}^{(n)}(t, \bm{\theta_{2}}) =& ~c^{(n)}_{L }~  \left( \cosh{t}   \right)^{-1/2}~P^{-\left( L +1/2   \right)}_{n+1/2}(i\sinh{t})~{Y}_{L \,M_1}(\bm{\theta_2}) ,
\end{align}
where $P_{\nu}^{-\mu}$ is the associated Legendre function of the first kind and $c^{(n)}_{L}$ is a normalisation factor.
The functions $Y_{L \, {M}_1}(\bm{\theta_{2}})$  (where  $\bm{\theta_2} \equiv (\theta_2, \varphi) $ -- see (\ref{S^(d-1)_metric})) are the scalar spherical harmonics on $S^{2}$. They are eigenfunctions of the Laplace-Beltrami operator on $S^{2}$,
\begin{align}
    \widetilde{\Box}\, Y_{L\,{M}_1}(\bm{\theta_{2}}) = -L(L+1)~Y_{L\,{M}_1}(\bm{\theta_{2}})~,~~L \geq |M_1| \geq 0,
\end{align}
 and they are normalised with respect to the standard $so(3)$-invariant inner product on $S^{2}$ (\ref{normlzn_S2 harmonics scalar}). For the Bunch-Davies modes (\ref{solution tachyons n=-1,0,...}), we will use the Klein-Gordon inner product  (\ref{KG inner product on dSd}) which is time-independent and $so(3,1)$-invariant between any two modes with the same mass parameter \citep{Higuchi:1986wu}.

\paragraph{The  $\bm{n=-1}$ case.} For $n=-1$, the theory describes a massive scalar field.  The Klein-Gordon norm is positive for all modes (\ref{solution tachyons n=-1,0,...}),
\begin{align}\label{KG norms dS3}
		& \braket{\phi^{(-1)}_{L \,{M}_1} ~,~  \phi^{(-1)}_{L'\,{M}_1'} }_{KG\,|\,n=-1} = \delta_{LL'}  ~\delta_{{M}_1 \,{M}_1'},~~L \geq 0.
	\end{align}
Note that, for convenience, we use a slightly different notation for the Klein-Gordon inner product (\ref{KG inner product on dSd}) in this appendix.
 The normalisation factor in (\ref{solution tachyons n=-1,0,...}) is given by
\begin{align}
    c^{(-1)}_{L}= {\frac{\Gamma(L+1)~}{\sqrt{2}}},~~L \geq 0.
\end{align}
The set of positive-frequency Bunch-Davies modes (\ref{solution tachyons n=-1,0,...}), equipped with the Klein-Gordon inner product (\ref{KG inner product on dSd}), furnishes a principal series UIR of $so(3,1)$ labelled by $\Delta_{so(3,1)}=1$ and spin $s=0$ \citep{Higuchi:1986wu, Penedones:2023uqc, Higuchi_thesis}. The anti-hermitian $so(3,1)$-generators $\hat{\mathcal{J}}_{A\,B}$ ($A,B=0,1,2,3$) correspond to the Lie derivatives (\ref{def: so(d,1)<so(d+1,1) transformation on scalar}) with respect to the Killing vectors of dS$_3$.  We denote the corresponding principal series $so(3,1)$-module by $\mathcal{D}^{(1,0)}_{so(3,1)}$.

The $so(3,1)$-character $\chi^{(\Delta_{so(3,1)},s)}_{so(3,1)}(e^{- \mathcal{T}},x_1)$ (\ref{def: character}) of the principal series module $\mathcal{D}^{(1,0)}_{so(3,1)}$ is given by \citep{Penedones:2023uqc} 
\begin{align}
    \chi^{(1,0)}_{so(3,1)}(e^{- \mathcal{T}},x_1) = 2~e^{-\mathcal{T}}~ \mathcal{P}_2(e^{-\mathcal{T}},x_1) = \chi^{(1,0)}_{so(3,1)}(e^{- |\mathcal{T}|},x_1) .
\end{align}
In general, characters in the principal series of $so(3,1)$ have the form \citep{Penedones:2023uqc}
\begin{align}
    \chi^{(\Delta_{so(3,1)}\,,\,s)}_{so(3,1)}(e^{- \mathcal{T}},x_1) = \left( (e^{-\mathcal{T}})^{\Delta_{so(3,1)}} ~x_1^{s} ~+~(e^{-\mathcal{T}})^{2 - \Delta_{so(3,1)}} ~~x_1^{-s} \right)~ \mathcal{P}_2(e^{-\mathcal{T}},x_1),
\end{align}
and they are \textbf{not} invariant under $\mathcal{T} \to - \mathcal{T}$.  The cases with $\Delta_{so(3,1)} =1$ are special since the characters are  invariant under $\mathcal{T} \to - \mathcal{T}$ due to eq.  (\ref{INVERSION of useful function P_d}).

\paragraph{The  cases with $\bm{n\in \{0,1,2,...\}}$.} For each value of $n\in \{0,1,2,...\}$, the theories (\ref{EOM tachyons dS_3}) describe shift-symmetric scalar fields \citep{Bonifacio:2018zex, Higuchi:1986wu, dS_tachyons_Epstein_long}. For each of these theories with fixed $n$, the mode solutions (\ref{solution tachyons n=-1,0,...}) with $0 \leq L \leq n$ have zero Klein-Gordon norm,
\begin{align}\label{KG norms dS3}
		& \braket{\phi^{(n)}_{L \,{M}_1} ~,~   \phi^{(n)}_{L'\,{M}_1'} }_{KG~ | ~n} = 0,~~~0 \leq L \leq  n,~~\text{for}~~n=0,1,...~~,
	\end{align}
and they are also orthogonal to any other mode with $L \geq n+1$.
Moreover, the mode solutions (\ref{solution tachyons n=-1,0,...}) with $0 \leq L \leq n$ form an $so(3,1)$-invariant subspace of the solution space \citep{Higuchi:1986wu} (see also \citep{Guillito+Vas}). For these solutions in (\ref{solution tachyons n=-1,0,...}) we let
\begin{align}
    c^{(n)}_L=1,~~~~ 0\leq L \leq n,~~\text{for}~~n=0,1,...~.
\end{align}
These zero-norm modes can be viewed as ``pure-gauge modes'', and they can be consistently identified with zero in the solution space \citep{Higuchi:1986wu}. The physical modes of the theory are the Bunch-Davies modes (\ref{solution tachyons n=-1,0,...}) with $L \geq n+1$ and they have positive norm \citep{Higuchi:1986wu} 
\begin{align}\label{KG norms dS3}
		& \braket{\phi^{(n)}_{L \,{M}_1} ~,~   \phi^{(n)}_{L'\,{M}_1'} }_{KG~|~n} = \delta_{LL'}  ~\delta_{{M}_1 \,{M}_1'},~~~L \geq n+1,~~\text{for}~~n=0,1,...~.
	\end{align}
The normalisation factors in (\ref{solution tachyons n=-1,0,...}) are given by
\begin{align}
    c^{(n)}_{L \,M_1}= \sqrt{\frac{\Gamma(L-n)~\Gamma(L+n+2)}{2}},~~~~L \geq n+1,~~\text{for}~~n=0,1,...~.
\end{align}
Note that these normalisation factors are not defined for $0\leq L \leq n $, i.e. pure-gauge modes are non-normalisable.
The vector space constructed from the quotient of the total%
\footnote{By ``total'' we mean the solution space consisting of all modes (\ref{solution tachyons n=-1,0,...}) with $L \geq 0$.} %
positive-frequency solution space
with the pure-gauge modes furnishes a spinning principal series UIR of $so(3,1)$ \citep{Higuchi_thesis, Penedones:2023uqc, Higuchi:1986wu}. This UIR is labelled by $\Delta_{so(3,1)}=1$ and spin $s = n+1 \geq 1$ \citep{Higuchi_thesis, Penedones:2023uqc}. The anti-hermitian $so(3,1)$-generators $\hat{\mathcal{J}}_{A\,B}$ ($A,B=0,1,2,3$) correspond to the Lie derivatives (\ref{def: so(d,1)<so(d+1,1) transformation on scalar}) with respect to the Killing vectors of dS$_3$.

\paragraph{Note.} Below we will work with the physical quotient space for the scalar theories with $n \in \{ 0,1,...\}$. That is, for each fixed $n \in \{ 0,1,...\}$, the following equivalence relation is understood for the mode solutions (\ref{solution tachyons n=-1,0,...}): for any two physical modes, $\phi^{(n)}_1$ and $\phi^{(n)}_2$, we have $\phi^{(n)}_1 \sim \phi^{(n)}_2$ if and only if $\phi^{(n)}_1 - \phi^{(n)}_2$ is a linear combination of pure-gauge modes.

We denote the corresponding principal series $so(3,1)$-module by $\mathcal{D}^{(1,s)}_{so(3,1)} \equiv \mathcal{D}^{(1,n+1)}_{so(3,1)}$.

The $so(3,1)$-character $\chi^{(\Delta_{so(3,1)},s)}_{so(3,1)}(e^{- \mathcal{T}},x_1)$ (\ref{def: character}) of the module $\mathcal{D}^{(1,s)}_{so(3,1)} \equiv \mathcal{D}^{(1,n+1)}_{so(3,1)}$ is given by \citep{Penedones:2023uqc} 
\begin{align}
 \chi^{(1,s)}_{so(3,1)}(e^{- \mathcal{T}},x_1) \equiv   \chi^{(1,n+1)}_{so(3,1)}(e^{- \mathcal{T}},x_1) &= e^{-\mathcal{T}}~\left(x_1^{n+1} + x_1^{-(n+1)}\right)~ \mathcal{P}_2(e^{-\mathcal{T}},x_1)\nonumber\\
 &=\chi^{(1,n+1)}_{so(3,1)}(e^{- |\mathcal{T}|},x_1).
\end{align}
%


\subsection{\texorpdfstring{$so(4,1)$}{.} symmetry acting on the scalar tower with \texorpdfstring{$n=0,1,...$}{.} and a mode realisation of \texorpdfstring{$\mathcal{D}_{so(4,1)}^{\text{CHS-path int}}$}{.}}

Consider the direct sum of principal series $so(3,1)$-modules $\bigoplus_{n=0,1,...} \mathcal{D}^{(1,n+1)}_{so(3,1)}$ furnished by the physical quotient of Bunch-Davies modes described above. We define  the module $\mathcal{D}_{so(4,1)}^{\text{CHS-path int}}$ in terms of this direct sum, as
\begin{align}
\mathcal{D}_{so(4,1)}^{\text{CHS-path int}}=\bigoplus_{n=0,1,...} \mathcal{D}^{(1,n+1)}_{so(3,1)}.
\end{align}
The right-hand side is the $so(3,1)$-module furnished by the direct sum of physical Bunch-Davies solution spaces of eq. (\ref{EOM tachyons dS_3}) with all $n=0,1,2,...~$. Recall that by `physical solution spaces' we refer to the set of physical modes quotiented with the pure-gauge modes. Below we will show that this direct-sum $so(3,1)$-module is also a $so(4,1)$-module, where the $so(4,1)$ generators that do not belong to $so(3,1)$ act on the modes by changing the value of $n$. We will then show that the character of this $so(4,1)$-module coincides with the ``path-integral character'' (\ref{char so(4,1)module CHS PATH-INT Delta=1}).

The direct sum of physical solution spaces of eq. (\ref{EOM tachyons dS_3}) with $n=0,1,...$  is a vector space containing vectors of the form
\begin{align}
    \underline{\phi} = \begin{pmatrix}
        \phi^{(n=0)}\\ \phi^{(n=1)} \\. \\.\\.
    \end{pmatrix}~.
\end{align}
We denote the $n^{\text{th}}$ component of a vector $\underline{\phi}$ by ${\underline{\phi}}|^{n}$. For example,  $\underline{\phi}|^{0}=\phi^{(0)}$, $\underline{\phi}|^{1}=\phi^{(1)}$, and so forth. Generators of $so(3,1)$ act on vectors as
\begin{align}
   \hat{\mathcal{J}}_{AB} ~\underline{\phi} = \begin{pmatrix}
      \hat{\mathcal{J}}_{AB}  ~\phi^{(n=0)}\\ \hat{\mathcal{J}}_{AB}~\phi^{(n=1)} \\. \\.\\.
    \end{pmatrix},~~~~~A,B=0,1,2,3.
\end{align}
However, as we will see below, the $so(4,1)$ generators $\hat{\mathcal{J}}_{4\,A}$ mix components with different values of $n$.

We will also adopt the notation $\underline{\phi^{(n)}_{L\,M_1}}$ for the vector whose all components are zero apart from the $n^\text{th}$ component, which is equal to  the mode solution ${\phi}^{(n)}_{L\,M_1}$, i.e. ${\underline{\phi^{(n)}_{L\,M_1}}}|^m =0$ for $m \neq n$ and ${\underline{\phi^{(n)}_{L\,M_1}}}|^n ={\phi}^{(n)}_{L\,M_1} $. 

For two vectors $\underline{\phi}$ and $\underline{\phi}'$,
define the ``total'' Klein-Gordon inner product in the direct sum of solution spaces
\begin{align}\label{KG inner product direct sum}
    \braket{\underline{\phi}\, ~,~   \underline{\phi} '}_{KG} \equiv \sum_{n=0}^{\infty}\langle~~\underline{\phi}|^{n} \,,\, \underline{\phi}'|^{n} ~~\rangle_{KG~|~n}=\sum_{n=0}^{\infty}\langle~~\phi^{(n)} \,,\, {\phi}^{'(n)} ~~\rangle_{KG~|~n}.
\end{align}

Let us now show that the direct sum of these solution spaces furnishes a $so(4,1)$-module. 
The generators of $so(4,1)$, which act on the set of scalar fields $\phi^{(n)}$ in eq. (\ref{EOM tachyons dS_3}) (with $n=0,1,...$) in the direct-sum vector space, are:
\begin{itemize}
		\item   Lie derivatives with respect to the Killing vectors (\ref{Killing equation dSD}) of dS$_{3}$
		\begin{align} 
\hat{\mathcal{J}}_{A\,\,B}~ \phi^{(n)} \equiv \pounds_{\xi_{(AB)}}\phi^{(n)} = \xi_{(AB)}^{\rho}\partial_{\rho}\phi^{(n)},~~~~A,B=0,1,2,3~,
		\end{align}
        generating the dS isometry algebra $so(3,1)$. 
		
		\item Analytically continued  conformal transformations generated by genuine conformal Killing vectors (\ref{V=nabla phi}) 
	\begin{align}
&\hat{\mathcal{J}}_{4\,\, A}~ \phi^{(n)} \equiv i\,\Big(V^{\rho}_{(A)} \partial_{\rho} +  \frac{\nabla_{\rho}V^{\rho}_{(A)}}{3}  \Big)\phi^{(n)} = ~\frac{i}{2}~\Big( T^{\uparrow}_{(A)}~ +~ T^{\downarrow}_{(A)}  \Big)~\phi^{(n)},~~n=1,2,...~,\\
&\hat{\mathcal{J}}_{4\,\, A}~ \phi^{(0)} \equiv \frac{i}{2}\,\Big(V^{\rho}_{(A)} \partial_{\rho} +  2\,\frac{\nabla_{\rho}V^{\rho}_{(A)}}{3}  \Big)\phi^{(0)} = ~\frac{i}{2}~ T^{\uparrow}_{(A)}~\phi^{(0)},
		\end{align}
        ($A=0,...,3$)
        where $T^{\uparrow}_{(A)}$ and $T^{\downarrow}_{(A)}$ are the raising and lowering operators in eqs. (\ref{raise n on dS_3}) and (\ref{lower n on dS_3}), respectively.
	\end{itemize}
These generators satisfy the $so(4,1)$ commutation relations (\ref{abstract so(d+1,1) com relnts}). Note that special care is needed when calculating the commutators $[\hat{\mathcal{J}}_{4\,B} \,, \,\hat{\mathcal{J}}_{4\,A}] \phi^{(0)}$ and $[\hat{\mathcal{J}}_{4\,B} \,,\, \hat{\mathcal{J}}_{4\,A}] \phi^{(1)}$  ($A=0,...,3$) because the analytically continued genuine conformal transformations act differently on $\phi^{(0)}$ than on the rest of the scalars $\phi^{(n)}$ with $ n \geq 1$.

Also note that the space of pure-gauge modes is invariant under not only the $so(3,1)$ generators \citep{Higuchi:1986wu}  but also under the analytically continued genuine conformal transformations; this follows from the action of the raising and lowering operators on the pure-gauge modes given in \citep{Guillito+Vas}. Thus, the action of the $so(4,1)$ generators is well defined on the physical quotient space.

The $so(4,1)$-module formed by the  aforementioned direct sum of $so(3,1)$-modules can be determined from the action of the generators on the modes. Using (\ref{dS dilation conf}) and (\ref{so(2) rotation Kil vec}), we find the following useful expressions \citep{Guillito+Vas}:
\begin{align}\label{cal J_{04} acting on shift sym scalar n >=1}
		{\hat{\mathcal{J}}_{0 \,4}} \,\phi^{(n)}_{L \,{M}_1}&=-\frac{i}{2}~\Big( T^{\uparrow}_{(0)}~ +~ T^{\downarrow}_{(0)}  \Big)~\phi^{(n)}_{L\,M_1}\nonumber\\
        =&\,{i}\, \Bigg( -\frac{i}{2}\sqrt{L(L+1)-(n+1)(n+2) } ~\phi^{(n+1)}_{L\,{M}_1}\nonumber\\
        &~~~~~~~-\frac{i}{2} \sqrt{L(L+1)-n(n+1) } ~ ~\phi^{(n-1)}_{L\,{M}_1}\Bigg),~~~L \geq n+1,~\text{for}~n \geq 1,
	\end{align}
    \begin{align}\label{cal J_{04} acting on shift sym scalar n=0}
		{\hat{\mathcal{J}}_{0 \,4}} \,\phi^{(n=0)}_{L \,{M}_1}&=-\frac{i}{2}~ T^{\uparrow}_{(0)}~ ~\phi^{(n=0)}_{L\,M_1}\nonumber\\
        =&\,{i}\, \times \left( -\frac{i}{2}\right)\times\sqrt{L(L+1)-2 } ~\phi^{(n=1)}_{L\,{M}_1},~~~~L \geq 1,
	\end{align}
	\begin{align}
		\hat{\mathcal{J}}_{2\,1} \phi^{(n)}_{L\,{M}_1} \equiv \frac{\partial}{\partial \varphi}\phi^{(n)}_{L\,{M}_1} = i\,M_{1}~\phi^{(n)}_{L\,M_1},~~~L \geq n+1.
	\end{align}
%

\paragraph{Calculating the $so(4,1)$-character.} Let us determine the ``static-patch character''
(\ref{def: character}) for this module using our mode construction,
\begin{align}
   \chi_{so(4,1)}^{\text{CHS-path int}}(e^{\mathcal{T}},x_1)&= \text{Tr}\left( e^{~\mathcal{T} \,\hat{\mathcal{J}}_{0\,4}}~~x_1^{-i\, \hat{\mathcal{J}}_{2\,\,1}} \right) \\
   &=\sum_{n=0}^{\infty} \sum_{L =n+1}^{\infty}\sum_{M_1=-L}^{L}~\langle~ \underline{\phi^{(n)}_{L\,M_1}}~,~  e^{~\mathcal{T} \,\hat{\mathcal{J}}_{0\,4}} ~x_1^{-i\, \hat{\mathcal{J}}_{2\,\,1}}~ \underline{\phi^{(n)}_{L\,M_1}} ~\rangle_{KG} \\
   &=\sum_{n=0}^{\infty} \sum_{L =n+1}^{\infty}\sum_{M_1=-L}^{L}~x_1^{M_1}~\langle~ \underline{\phi^{(n)}_{L\,M_1}}~,~  e^{~\mathcal{T} \,\hat{\mathcal{J}}_{0\,4}} ~~ \underline{\phi^{(n)}_{L\,M_1}} ~\rangle_{KG}  \\
    &=\sum_{n=0}^{\infty} \sum_{L =n+1}^{\infty}~\frac{-x^{-L}_1 + x_1^{L+1}}{x_1-1}~\langle~ \underline{\phi^{(n)}_{L\,M_1}}~,~  e^{~\mathcal{T} \,\hat{\mathcal{J}}_{0\,4}} ~~ \underline{\phi^{(n)}_{L\,M_1}} ~\rangle_{KG} ,\label{CHS character with so(3) content manifest}
\end{align}
where we have used the fact that boost matrix elements are independent of $M_1$ (see eqs. (\ref{cal J_{04} acting on shift sym scalar n >=1}) and (\ref{cal J_{04} acting on shift sym scalar n=0})). The trace is understood in a formal sense, and it will be regularised below. [Notice the appearance of the spin-$L$ $so(3)$-character (\ref{char so(3) spin-j}) in (\ref{CHS character with so(3) content manifest}).]

In order to proceed, we need to determine the diagonal group matrix elements, 
\begin{align}\label{boost matrix element dir sum needed for char}
    \langle~ \underline{\phi^{(n)}_{L\,M_1}}~,~  e^{~\mathcal{T} \,\hat{\mathcal{J}}_{0\,4}} ~~ \underline{\phi^{(n)}_{L\,M_1}} ~\rangle_{KG}&=\sum_{m=0}^{\infty}\langle~~\underline{\phi^{(n)}_{L\,M_1}}|^{m} \,~,~\big(e^{~\mathcal{T} \,\hat{\mathcal{J}}_{0\,4}} ~~  \underline{\phi^{(n)}_{L\,M_1}}\big)|^m ~~\rangle_{KG~|~m}\\
    &=\sum_{m=0}^{\infty}\langle~~\ \underline{\phi^{(n)}_{L\,M_1}}|^m \,~,\sum_{m'}\Big(e^{~\mathcal{T} \,\hat{\mathcal{J}}_{0\,4}}\Big)^{m\,m'} ~~  \underline{\phi^{(n)}_{L\,M_1}}|^{m'} ~~\rangle_{KG~|~m}
    \\ &=\sum_{m=0}^{\infty}\langle~~\delta^{nm}~ \phi^{(n)}_{L\,M_1} \,~,\sum_{m'}\Big(e^{~\mathcal{T} \,\hat{\mathcal{J}}_{0\,4}}\Big)^{m\,m'} ~\delta^{nm'}~  {\phi^{(n)}_{L\,M_1}} ~~\rangle_{KG~|~m}\\
&=\langle~~ \phi^{(n)}_{L\,M_1} \,~,\Big(e^{~\mathcal{T} \,\hat{\mathcal{J}}_{0\,4}}\Big)^{n\,n} ~~  {\phi^{(n)}_{L\,M_1}} ~~\rangle_{KG~|~n}.
\end{align}
There is no sum over $n$ in this equation, while $(e^{\mathcal {T}\,\hat{\mathcal{J}}_{0\,4}})^{mm'}$ denotes the block of the operator $e^{\mathcal {T}\,\hat{\mathcal{J}}_{0\,4}}$ that maps the $m'$-th component of a vector in the direct-sum vector space to its $m$-th component.

Interestingly, for each fixed value of $L$, the non-zero matrix elements of the operator $-i \,\hat{\mathcal{J}}_{0\,4}$ (see (\ref{cal J_{04} acting on shift sym scalar n >=1}), (\ref{cal J_{04} acting on shift sym scalar n=0})), 
\begin{align}\label{matrix elements in the direct sum}
 & \langle \underline{\phi^{(n)}_{L\,M_1}}~,~  -i \,\hat{\mathcal{J}}_{0\,4} \, \underline{\phi^{(n+1)}_{L\,M_1}} \rangle_{KG}= ~-\frac{i}{2}\sqrt{L(L+1)-(n+1)(n+2) },~~~n=0,...,L-2~, \nonumber   \\
  & \langle \underline{\phi^{(n)}_{L\,M_1}}~,~  -i \,\hat{\mathcal{J}}_{0\,4} \, \underline{\phi^{(n-1)}_{L\,M_1}} \rangle_{KG}= ~-\frac{i}{2}\sqrt{L(L+1)-n(n+1) },~~~~~n =  1,...,L-1~,
\end{align}
are independent of $M_1$, and coincide with the matrix elements of a $su(2) \cong so(3)$ generator acting on a finite-dimensional $so(3)$ representation with quadratic Casimir  eigenvalue $L(L+1)$. To be specific, consider the three anti-hermitian generators of an $so(3)$ representation $K_{a\,b}=-K_{b\,a}$ ($a,b=1,2,3$) acting on an auxiliary Hilbert space, spanned by states $|L,k \rangle$ (with fixed $L$ and $k=-L,...,-1,0,1,...,L$). The generators of $so(3)$ act on states as follows
\begin{align}
    K_{2\,1}|L,k \rangle &= i\,k \,|L,k \rangle ,\\
     K_{3\,2} |L, k \rangle & =  -\frac{i}{2}\sqrt{L(L+1)-k(k+1) } ~|L,k+1 \rangle \nonumber\\
     & ~~~~-\frac{i}{2}\sqrt{L(L+1)-(k-1)\,k } ~|L,k-1 \rangle,\label{su(2) auxialiary generator} \\
     K_{3\,2} |L, -k \rangle & =  -\frac{i}{2}\sqrt{L(L+1)-(k-1)k } ~|L,-(k-1) \rangle \nonumber\\
     & ~~~~-\frac{i}{2}\sqrt{L(L+1)-k(k+1) } ~|L,-(k+1) \rangle,\label{su(2) auxialiary generator -k}
     \end{align}
     \begin{align}
    \Bigg( -(K_{2\,1})^2 &- (K_{3\,2})^2 - (K_{3\,1})^2  \Bigg)|L,k \rangle  =L (L+1)|L,k \rangle.
\end{align}
For convenience, let us introduce the new set of states
\begin{align}
|L,k \rangle_{-} \equiv  \frac{1}{\sqrt{2}}  \left( |L,k \rangle - |L,-k \rangle   \right),~~\text{with}~~k=1,2,...,L~,
\end{align}
and we observe that $K_{3\,2}$ acts on them as
\begin{align}
K_{3\,2} |L, k \rangle_{-} & =  -\frac{i}{2}\sqrt{L(L+1)-(k-1)k } ~|L,k-1 \rangle_{-} \nonumber\\
     & ~~~~-\frac{i}{2}\sqrt{L(L+1)-k(k+1) } ~|L,k+1 \rangle_{-},~~~k=1,2,...~~.\label{su(2) auxialiary generator new basis}
\end{align}
Note that $|L,0 \rangle_- = 0$ by definition. Thus, the operator $K_{3\,2}$ can only raise $k$ when acting on $|L, k=1 \rangle_{-}$.

Now, consider the non-zero matrix elements of $K_{32}$
\begin{align}
 & \,_{-}\langle L,k|K_{32}|    L,k+1 \rangle_{-}= ~-\frac{i}{2}\sqrt{L(L+1)-k\,(k+1) }, ~~~~k=1,2,...,L-1~, \nonumber  \\
  & \,_{-}\langle L,k|K_{32}|    L,k-1 \rangle_{-}= ~-\frac{i}{2}\sqrt{L(L+1)-(k-1)\,k },~~~k=2,...,L~.
\end{align}
We notice that if we replace $k$ with  $n+1$ in these matrix elements, we obtain the matrix elements (\ref{matrix elements in the direct sum}). In particular, upon making the identification $k =n+1$, the generator $- i \hat{\mathcal{J}}_{0\,4}$ acts on the mode solutions $\phi^{(n)}_{L\,M_1}$ with fixed $L$ (and $n=0,1,...,L-1$) in the same way the generator $K_{3\,2}$ acts on the states $|L,k \rangle_{-}$.

Now, let us determine the diagonal group matrix elements $\,_{-}\langle L,k | e^{K_{3\,2}~u} |L, k \rangle_{-} $.
Given the known Wigner's small $d$-matrices for $SO(3)$ (see, e.g. \citep{Edmonds:1957}),
\begin{align}
 &  \langle L,k' | e^{K_{3\,2}~u} |L, k \rangle = e^{i \frac{\pi}{2}(k'-k)}~d_{k',k}^{L}(u),
\end{align}
\begin{align}
   \langle L,k | e^{K_{3\,2}~u} |L, k \rangle & = d_{k,k}^{L}(u)=d_{-k,-k}^{L}(u)=\langle L,-k | e^{K_{3\,2}~u} |L, -k \rangle\nonumber\\
 &=\big(\cos \frac{u}{2}\big)^{2\,k}~P_{L-k}^{(0,2k)}(\cos{u}),
\end{align}
\begin{align}
   \langle L,-k | e^{K_{3\,2}~u} |L, k \rangle & = (-1)^k\,d_{-k,k}^{L}(u)=(-1)^k\,d_{k,-k}^{L}(u)=\langle L,k | e^{K_{3\,2}~u} |L, -k \rangle\nonumber\\
 &=(-1)^k~\big(\sin \frac{u}{2}\big)^{2\,k}~P_{L-k}^{(2k,0)}(\cos{u}),
\end{align}
we find
\begin{align}\label{group element compact}
   \,_{-}\langle L,k | e^{K_{3\,2}~u} |L, k \rangle_{-} ~=&~ \langle L,k | e^{K_{3\,2}~u} |L, k \rangle - \langle L,-k | e^{K_{3\,2}~u} |L, k \rangle  \nonumber\\
   =&\big(\cos \frac{u}{2}\big)^{2\,k}~P_{L-k}^{(0,2k)}(\cos{u})-(-1)^k~\big(\sin \frac{u}{2}\big)^{2\,k}~P_{L-k}^{(2k,0)}(\cos{u})~,
\end{align}
where $P_{\nu}^{(\alpha, \beta)}(z)$ are the Jacobi polynomials.  
For each fixed $L$, we can now directly obtain the group matrix elements
$$ \langle \underline{\phi^{(n)}_{L\,M_1}}~,~  e^{-i~u~ \,\hat{\mathcal{J}}_{0\,4}} \, \underline{\phi^{(n)}_{L\,M_1}} \rangle_{KG}$$
by making the identification $k=n+1$ (with $n=0,1,...,L-1$) in  (\ref{group element compact}), as
\begin{align}
   & \langle \underline{\phi^{(n)}_{L\,M_1}}~,~  e^{-i~u~ \,\hat{\mathcal{J}}_{0\,4}} \, \underline{\phi^{(n)}_{L\,M_1}} \rangle_{KG} \nonumber\\
   = &~~\big(\cos \frac{u}{2}\big)^{2\,(n+1)}~P_{L-(n+1)}^{(0,2n+2)}(\cos{u})-(-1)^{n+1}~\big(\sin \frac{u}{2}\big)^{2\,(n+1)}~P_{L-(n+1)}^{(2n+2,0)}(\cos{u})~.
\end{align}
Then, the finite boost matrix element (\ref{boost matrix element dir sum needed for char}) that is needed for our $so(4,1)$-character calculation is found by analytically continuing $u \to i \,\mathcal{T} $ (with $\mathcal{T} \in \mathbb{R}$), as
\begin{align}
    &\langle \underline{\phi^{(n)}_{L\,M_1}}~,~  e^{~\mathcal{T} \,\hat{\mathcal{J}}_{0\,4}} \, \underline{\phi^{(n)}_{L\,M_1}} \rangle_{KG}  \nonumber\\
   =&~~\bigg(\cosh \frac{\mathcal{T}}{2}\bigg)^{2\,(n+1)}~P_{L-(n+1)}^{(0,2n+2)}(\cosh{\mathcal{T}})-~\bigg(\,\sinh \frac{\mathcal{T}}{2}\bigg)^{2\,(n+1)}~P_{L-(n+1)}^{(2n+2,0)}(\cosh{\mathcal{T}})~.
\end{align}

We can now proceed with the computation of the character. We re-express the trace
\begin{align}
   \chi_{so(4,1)}^{\text{CHS-path int}}(e^{\mathcal{T}},x_1)
    &=\sum_{n=0}^{\infty} \sum_{L =n+1}^{\infty}~\frac{-x^{-L}_1 + x_1^{L+1}}{x_1-1}~\langle~ \underline{\phi^{(n)}_{L\,M_1}}~,~  e^{~\mathcal{T} \,\hat{\mathcal{J}}_{0\,4}} ~~ \underline{\phi^{(n)}_{L\,M_1}} ~\rangle_{KG} ,
\end{align}
in a regulated form, as
\begin{align*}
   \chi_{r;so(4,1)}^{\text{CHS-path int}}(e^{\mathcal{T}},x_1)
    &=\sum_{n=0}^{\infty} \sum_{L =n+1}^{\infty}~r^L~\frac{-x^{-L}_1 + x_1^{L+1}}{x_1-1}~\langle~ \underline{\phi^{(n)}_{L\,M_1}}~,~  e^{~\mathcal{T} \,\hat{\mathcal{J}}_{0\,4}} ~~ \underline{\phi^{(n)}_{L\,M_1}} ~\rangle_{KG} ,
\end{align*}
which gives
\begin{align}
   \chi_{r;so(4,1)}^{\text{CHS-path int}}(e^{\mathcal{T}},x_1)
    =&\sum_{n=0}^{\infty} \Bigg(\sum_{L =n+1}^{\infty}~r^L~\frac{-x^{-L}_1 + x_1^{L+1}}{x_1-1}~ \big(\cosh \frac{\mathcal{T}}{2}\big)^{2n+2}~P_{L-(n+1)}^{(0,2n+2)}(\cosh{\mathcal{T}}) \nonumber\\
    -& \sum_{L =n+1}^{\infty}~r^L~\frac{-x^{-L}_1 + x_1^{L+1}}{x_1-1}~ \big(\sinh \frac{\mathcal{T}}{2}\big)^{2n+2}~P_{L-(n+1)}^{(2n+2,0)}(\cosh{\mathcal{T}}) ~\Bigg),
\end{align}
or equivalently
\begin{align}\label{path int char as series}
&   \chi_{r;so(4,1)}^{\text{CHS-path int}}(e^{\mathcal{T}},x_1) \nonumber\\
    =&\sum_{n=0}^{\infty}~\Bigg[\frac{\big(\cosh \frac{\mathcal{T}}{2}\big)^{2n+2}}{x_1-1}  \sum_{j =0}^{\infty}~\Big({-(r \,x^{-1}_1)^{n+1}\,(r\,x^{-1}_1)^{j} + (r\,x_1)^{n+1}~x_1~(r\,x_1)^{j}} \Big)~ ~P_{j}^{(0,2n+2)}(\cosh{\mathcal{T}}) \nonumber\\
    &~~-\frac{\big(\sinh \frac{\mathcal{T}}{2}\big)^{2n+2}}{x_1-1} \sum_{j =0}^{\infty}~\Bigg({-(r \,x^{-1}_1)^{n+1}\,(r\,x^{-1}_1)^{j} + (r\,x_1)^{n+1}~x_1~(r\,x_1)^{j}} \Bigg)~ ~P_{j}^{(2n+2,0)}(\cosh{\mathcal{T}}) ~\Bigg],
\end{align}
where $r$ is a regulator with $0<r<e^{-|\mathcal{T}|}$. In order to perform the summations over $j$ in eq. (\ref{path int char as series}), we make use of the following series (see eq. \href{https://dlmf.nist.gov/18.12.E1}{(18.12.1)} of \citep{NIST:DLMF}):
\begin{align}
    &\sum_{j=0}^{\infty}P_{j}^{(\alpha , \beta )}(\cosh{\mathcal{T}})~z^j =\frac{2^{\alpha + \beta  }}{R(z,\mathcal{T})~\left(R(z,\mathcal{T})+1-z\right)^\alpha~\left(R(z,\mathcal{T})+1+z\right)^\beta},        ~~~~~ \\
    &~~~~~~R(z,\mathcal{T})= \sqrt{z^2 - 2~z~\cosh{\mathcal{T}}+1 } = \sqrt{(z-e^{\mathcal{T}})(z-e^{-\mathcal{T}})}~~,~~~~~~|z|<e^{-|\mathcal{T}|}.
\end{align}
(Unlike in  eq. \href{https://dlmf.nist.gov/18.12.E1}{(18.12.1)} of \citep{NIST:DLMF}, the argument of the Jacobi polynomial is $\cosh\mathcal T$, rather than a number belonging to \([-1,1]\).)
Once the summations over $j$ have been performed, the remaining summations over $n$ are simply geometric series (which converge absolutely in the aforementioned domain of $r$). We thus find
\begin{align}
&   \chi_{r;so(4,1)}^{\text{CHS-path int}}(e^{\mathcal{T}},x_1) = \frac{
    e^{2\mathcal{T}} ~r~ x_1
    \left(1+x_1-r^2x_1+x_1^2-2~r~x_1~\cosh\mathcal{T}\right)
}{
    (e^{\mathcal{T}}r-x_1)
    (-r+e^{\mathcal{T}}~x_1)
    (e^{\mathcal{T}}-r~x_1)
    (-1+e^{\mathcal{T}}~r~x_1)
}.
\end{align}
We now analytically continue this expression to $r=1$, and we arrive at our final result
\begin{align}
 \chi_{so(4,1)}^{\text{CHS-path int}}(e^{\mathcal{T}},x_1) = \chi_{r;so(4,1)}^{\text{CHS-path int}}(e^{\mathcal{T}},x_1)\big|_{r=1} &= -\frac{
    e^{\mathcal{T}} 
}{   (1-e^{\mathcal{T}}x_1)
    (1-e^{\mathcal{T}}~~x_1^{-1})
}\\
&=-\frac{
    e^{-\mathcal{T}} 
}{   (1-e^{-\mathcal{T}}x_1)
    (1-e^{-\mathcal{T}}~~x_1^{-1})
} \\
&=\chi_{so(4,1)}^{\text{CHS-path int}}(e^{-|\mathcal{T}|},x_1),
\end{align}
in agreement with (\ref{char so(4,1)module CHS PATH-INT Delta=1}).

 Note that the same expression for the character $ \chi_{so(4,1)}^{\text{CHS-path int}}(e^{-|\mathcal{T}|},x_1)$ can be also obtained from the regularised sum of the individual $so(3,1)$-characters $\sum_{n=0}^{\infty} \chi^{(1,n+1)}_{so(3,1)}(e^{- |\mathcal{T}|},x_1)$.
 %


$${\textbf{Note on}~~\bm{so(3,2)}}$$
Upon removing the aforementioned factors of $i$ from the analytically continued genuine conformal transformations $\hat{\mathcal{J}}_{4\,A}$ ($A=0,...,3$), the algebra becomes $so(3,2)$. 
The tower of physical scalar mode functions (with $n=0,1,...$)  furnishes a UIR of $so(3,2)$ that is neither a lowest-weight nor a highest-weight representation. Unitarity is evident from the fact that all the $so(3,2)$-generators are anti-hermitian with respect to the positive-definite inner product (\ref{KG inner product direct sum}). The $so(3,2)$-character $\chi_{so(3,2)}(e^{i\,T},x_1)$ of this module can be found using the same steps we followed above; the result is 
\begin{align*}
 \chi_{so(3,2)}(e^{i\,T},x_1) = \lim_{r \to 1^-}\chi_{r;so(3,2)}(e^{i\,T},x_1)~=-\frac{
    e^{i\,T} 
}{   (1-e^{i\,T}x_1)
    (1-e^{i\,T}~~x_1^{-1})
}
\end{align*}
(understood as the limit of the regularised character $\chi_{r\,;\,so(3,2)}(e^{i\,T},x_1)$).
Unlike in the $so(4,1)$-character calculation above, where the regulated expression $\chi_{r;so(4,1)}^{\text{CHS-path int}}$ has to be analytically continued in $r$ before taking the limit $r\to1^-$, in the $so(3,2)$ case this limit can be taken directly, since the regulated trace converges absolutely for any $0<r<1$.
The overall minus sign in this $so(3,2)$-character expression does not contradict unitarity, since the character is obtained through regularisation and does not correspond to a convergent lowest-weight character expansion. 

Note that the restriction of this $so(3,2)$-module to $so(3)$ contains the spin-$L$  representation of $so(3)$ with \textbf{positive} multiplicity $L$. This can be understood from our mode construction since the spin-1 $so(3)$ representation appears once (i.e. the quantum number $L=1$ appears only in the $n=0$ sector), the spin-2 $so(3)$ representation appears twice (i.e. the quantum number $L=2$ appears only in the $n \in \{ 0,1\}$ sectors), and so forth. To sum up, the spin-$L$ $so(3)$ representation appears $L$ times (i.e. the quantum number $L$ appears only in the $n \in \{ 0,1,...,L-1\}$ sectors). Also, note that the aforementioned $so(3)$ representation content of this module
can be read off directly from eq.~(\ref{CHS character with so(3) content manifest}), by analytically continuing to
$so(3,2)$. The analytic continuation  is achieved by making the replacements $\mathcal{J}_{ 4 \, 0} \to  i\,J_{-1 \, 0}$ and $\mathcal{T} \to i \, T$ -- see section \ref{subsec: anal cont so(d,2) --> so(d+1,1)}. In particular, upon introducing the regulator $r$ with $0<r<1$, recalling the expression (\ref{char so(3) spin-j})  for the $so(3)$-characters, interchanging the order of the summations over
$n$ and $L$, and setting $T=0$, we obtain
\begin{equation}
\chi_{r;so(3,2)}(1,x_1)
=
\sum_{L=1}^{\infty}
r^L ~L~\,\chi^{\mathbb{Y}_L}_{so(3)}(x_1).
\end{equation}
Thus, the spin-$L$ representation of $so(3)$ appears
with multiplicity $L$.

This $so(3,2)$ representation appears to belong to the class of representations studied in \citep{Kobayashi:2003branching}. However, the explicit identification of this $so(3,2)$ UIR within this classification lies outside the scope of our present paper. 

Similar comments concerning $so(3,2)$ apply to the tower of physical scalar mode functions with $n=-1,0,\ldots$ discussed in the next subsection, provided that the Klein–Gordon inner product (\ref{KG inner product direct sum}) in the direct sum space is defined as
\begin{align*}
    \braket{\underline{\phi}\, ~,~   \underline{\phi} '}_{KG} =2~\langle~~\phi^{(-1)} \,,\, {\phi}^{'(-1)} ~~\rangle_{KG~|~n=-1}~+~\sum_{n=0}^{\infty}\langle~~\phi^{(n)} \,,\, {\phi}^{'(n)} ~~\rangle_{KG~|~n}.
\end{align*}
This definition ensures the anti-hermiticity of all $so(3,2)$ generators (see eqs. (\ref{cal J_{04} acting on shift sym scalar n >=0}) and (\ref{cal J_{04} acting on shift sym scalar n=-1})).
\subsection{\texorpdfstring{$so(4,1)$}{.} symmetry acting on the scalar tower with \texorpdfstring{$n=-1,0,1,...$}{.} and a mode realisation of \texorpdfstring{$\widetilde{\mathcal{D}}_{so(4,1)}^{\text{CHS-path int}}$}{.}}

The character of the module $\widetilde{\mathcal D}^{\text{CHS-path int}}_{so(4,1)}$ can be calculated in a similar manner. Let us discuss the calculation briefly.

\paragraph{Defining the module.} The $so(4,1)$-module $\widetilde{\mathcal D}^{\text{CHS-path int}}_{so(4,1)}$ is defined as the direct sum of physical solution spaces of eq. (\ref{EOM tachyons dS_3}) with $n=-1,0,1,...~$. Note that the lowering (\ref{lower n on dS_3}) and raising (\ref{raise n on dS_3}) operators coincide when acting on the mode solutions with $n=-1$, and both give rise to mode solutions belonging to the $n=0$ sector. This is explained by observing that the mode (\ref{solution tachyons n=-1,0,...}) labelled by $n$ is equal to the mode labelled by $-n-2$ because of the symmetry $P^{-\mu}_{\nu}=P^{-\mu}_{-\nu -1}$.

The generators of $so(4,1)$, which act on the set of scalar fields $\phi^{(n)}$ in eq. (\ref{EOM tachyons dS_3}) (with $n=-1,0,1,...$) in the direct-sum vector space, are:
\begin{itemize}
		\item   Lie derivatives with respect to the Killing vectors (\ref{Killing equation dSD}) of dS$_{3}$
		\begin{align} 
\hat{\mathcal{J}}_{A\,\,B}~ \phi^{(n)} \equiv \pounds_{\xi_{(AB)}}\phi^{(n)} = \xi_{(AB)}^{\rho}\partial_{\rho}\phi^{(n)},~~~~A,B=0,1,2,3~,
		\end{align}
     ($n=-1,0,1,...$)   generating the dS isometry algebra $so(3,1)$. 
		
		\item Analytically continued  conformal transformations generated by genuine conformal Killing vectors (\ref{V=nabla phi}) 
	\begin{align}
&\hat{\mathcal{J}}_{4\,\, A}~ \phi^{(n)} \equiv i\,\Big(V^{\rho}_{(A)} \partial_{\rho} +  \frac{\nabla_{\rho}V^{\rho}_{(A)}}{3}  \Big)\phi^{(n)} = ~\frac{i}{2}~\Big( T^{\uparrow}_{(A)}~ +~ T^{\downarrow}_{(A)}  \Big)~\phi^{(n)},~~n=0,1,...~,\\
&\hat{\mathcal{J}}_{4\,\, A}~ \phi^{(-1)} \equiv {i}\,\Big(V^{\rho}_{(A)} \partial_{\rho} +  \,\frac{\nabla_{\rho}V^{\rho}_{(A)}}{3}  \Big)\phi^{(-1)} = ~ i~T^{\uparrow}_{(A)}~\phi^{(-1)}=i~T^{\downarrow}_{(A)}~\phi^{(-1)},
		\end{align}
        ($A=0,...,3$).
	\end{itemize}
These generators satisfy the $so(4,1)$ commutation relations (\ref{abstract so(d+1,1) com relnts}).

Also note that there are no pure-gauge modes for $n=-1$. The space of pure-gauge modes for $n \geq 0$ is invariant under $so(4,1)$. Thus, the action of the $so(4,1)$  generators is well defined on the physical quotient space.

The $so(4,1)$-module formed by the  aforementioned direct sum of $so(3,1)$-modules can be determined from the action of the generators on the modes. We have the following useful expressions \citep{Guillito+Vas}:
\begin{align}\label{cal J_{04} acting on shift sym scalar n >=0}
		{\hat{\mathcal{J}}_{0 \,4}} \,\phi^{(n)}_{L \,{M}_1}&=-\frac{i}{2}~\Big( T^{\uparrow}_{(0)}~ +~ T^{\downarrow}_{(0)}  \Big)~\phi^{(n)}_{L\,M_1}\nonumber\\
        =&\,{i}\, \Bigg( -\frac{i}{2}\sqrt{L(L+1)-(n+1)(n+2) } ~\phi^{(n+1)}_{L\,{M}_1}\nonumber\\
        &~~~~~~~-\frac{i}{2} \sqrt{L(L+1)-n(n+1) } ~ ~\phi^{(n-1)}_{L\,{M}_1}\Bigg),~~~L \geq n+1,~\text{for}~n \geq 0,
	\end{align}
    \begin{align}\label{cal J_{04} acting on shift sym scalar n=-1}
		{\hat{\mathcal{J}}_{0 \,4}} \,\phi^{(n=-1)}_{L \,{M}_1}&=-{i}~ T^{\uparrow}_{(0)}~\phi^{(n=-1)}_{L\,M_1} = -{i}~ T^{\downarrow}_{(0)}~ ~ ~\phi^{(n=-1)}_{L\,M_1}\nonumber\\
        =&\,{i}\, \times \left( -{i}\right)\times\sqrt{L(L+1) } ~\phi^{(n=-2)}_{L\,{M}_1} \nonumber\\
        =&\,{i}\, \times \left( -{i}\right)\times\sqrt{L(L+1) } ~\phi^{(n=0)}_{L\,{M}_1},~~~~L \geq 0,
	\end{align}
	\begin{align}
		\hat{\mathcal{J}}_{2\,1} \phi^{(n)}_{L\,{M}_1} \equiv \frac{\partial}{\partial \varphi}\phi^{(n)}_{L\,{M}_1} = i\,M_{1}~\phi^{(n)}_{L\,M_1},~~~L \geq n+1,~~~n\geq -1.
	\end{align}
%


\paragraph{Character calculation.}
The character is formally expressed as a trace, as follows%
\begin{align} \widetilde{\chi}_{so(4,1)}^{\text{CHS-path int}}(e^{\mathcal{T}},x_1)&= \text{Tr}\left( e^{~\mathcal{T} \,\hat{\mathcal{J}}_{0\,4}}~~x_1^{-i\, \hat{\mathcal{J}}_{2\,\,1}} \right) \\
    &=\sum_{n=-1}^{\infty} \sum_{L =n+1}^{\infty}~\frac{-x^{-L}_1 + x_1^{L+1}}{x_1-1}~\langle~ \underline{\phi^{(n)}_{L\,M_1}}~,~  e^{~\mathcal{T} \,\hat{\mathcal{J}}_{0\,4}} ~~ \underline{\phi^{(n)}_{L\,M_1}} ~\rangle_{KG} .
\end{align}
In order to perform the calculation, it is again convenient to introduce an auxiliary Hilbert space carrying an $so(3)$-representation with quadratic Casimir eigenvalue $L(L+1)$ and states $| L,k\rangle$ ($k=-L,...,0,...,L$). However, now, instead of the states $|L,k\rangle_{-}$ that we used earlier, we introduce the new states
\begin{align}
&|L,k \rangle_{+} \equiv  \frac{1}{\sqrt{2}}  \left( |L,k \rangle + |L,-k \rangle   \right),~~\text{with}~~k=1,2,...,L,\\
&|L,0 \rangle_{+} \equiv |L,0 \rangle.
\end{align}
The generator $K_{3\,2}$ acts on them as
\begin{align}\label{su(2) auxialiary generator new basis |L,K>+}
K_{3\,2} |L, k \rangle_{+} & =  -\frac{i}{2}\sqrt{L(L+1)-(k-1)k } ~|L,k-1 \rangle_{+} \nonumber\\
     & ~~~~-\frac{i}{2}\sqrt{L(L+1)-k(k+1) } ~|L,k+1 \rangle_{+},~~~k=2,3,...,L~~, \\
     K_{3\,2} |L, 1 \rangle_{+} & =  -\frac{i}{2}\sqrt{L(L+1) } ~~~{\sqrt{2}}~|L,0 \rangle_{+} \nonumber\\
     & ~~~~~~-\frac{i}{2}\sqrt{L(L+1)-2 } ~|L,2 \rangle_{+}, \\
      ~K_{3\,2}~\Big({\sqrt{2}}~ |L, 0 \rangle_{+}\Big) & =  -{i}\sqrt{L(L+1) } ~~~~|L,1 \rangle_{+} ~~.
\end{align}
For each fixed value of $L$, the matrix representations of the operators $K_{32}$ and $-i\hat J_{0\,4}$ coincide upon making the identifications
 $k \to n+1$, as well as  $| L,k\rangle_{+} \to \phi^{(n)}_{L \,M_1}$ ($n=0,1,...,L-1$) and ${\sqrt{2}}~| L,0\rangle_{+} \to \phi^{(-1)}_{L \,M_1}$.
Note that the different normalisation of the auxiliary state ${\sqrt{2}}~| L,0\rangle_{+}$ does not affect the trace in the character calculation. This can be understood by considering the finite boost transformation of the $n=-1$ vectors $ \underline{\phi^{(-1)}_{L \,M_1}}$ (with fixed $L$)
\begin{align}
    e^{\mathcal{T}\, \hat{\mathcal{J}}_{0 \, 4}}~\underline{\phi^{(-1)}_{L \,M_1}} = \sum_{n=-1}^{L-1}a_n~~\underline{\phi^{(n)}_{L \,M_1}}.
\end{align}
According to our aforementioned identification, the auxiliary state ${\sqrt{2}}~| L,0\rangle_{+}$ transforms in the same way under $e^{i\,\mathcal{T}\,K_{32}\,}$,
\begin{align}
    e^{i\,\mathcal{T}\, K_{3 \, 2}}~\left({\sqrt{2}}~| L,0\rangle_{+} \right)=a_{-1}~{\sqrt{2}}~| L,0\rangle_{+} + \sum_{n=0}^{L-1}a_n~~ |L,n+1\rangle_{+},
\end{align}
which leads to
\begin{align}
 _{+}\,\langle L,0|   e^{i\,\mathcal{T}\, K_{3 \, 2}}~| L,0\rangle_{+}=a_{-1} =\langle~ \underline{\phi^{(-1)}_{L\,M_1}}~,~  e^{~\mathcal{T} \,\hat{\mathcal{J}}_{0\,4}} ~~ \underline{\phi^{(-1)}_{L\,M_1}} ~\rangle_{KG}~~.
\end{align}

 The remainder of the character calculation can be performed in a similar manner to that in the previous subsection, yielding
 \begin{align}
\widetilde{\chi}_{so(4,1)}^{\text{CHS-path int}}(e^{  \mathcal{T}},x_1)= \widetilde{\chi}_{so(4,1)}^{\text{CHS-path int}}(e^{-  \mathcal{T}},x_1)= & ~e^{-\mathcal{T}}~  \mathcal{P}_{2}(e^{ - \mathcal{T}},x_1)~\nonumber\\
=&~\widetilde{\chi}_{so(4,1)}^{\text{CHS-path int}}(e^{ -| \mathcal{T}|},x_1)  ,
\end{align}
 in agreement with eq. (\ref{char so(4,1)module CHS PATH-INT Delta=2}).

 Note that the same expression for the character $ \widetilde{\chi}_{so(4,1)}^{\text{CHS-path int}}(e^{-|\mathcal{T}|},x_1)$ can be also obtained from the regularised sum of the individual $so(3,1)$-characters $\sum_{n=-1}^{\infty} \chi^{(1,n+1)}_{so(3,1)}(e^{- |\mathcal{T}|},x_1)$.

\subsection{A version of the dS Flato-Fronsdal theorem that involves the ``path-integral characters'' of conformal higher-spin gravity for all $d \geq 3$}

Since  we do not currently know the structure of the $so(d+1,1)$-modules that underlie the ``path-integral characters'' (\ref{char so(d+1,1)module spin-s CHS PATH-INT odd d}) of conformal higher-spin gravity in odd $d \geq 5$ dimensions (as well as if such modules exist), we do not make use of the ``path-integral characters'' (\ref{char so(d+1,1)module TOTAL CHS PATH-INT all d}) of conformal higher-spin gravity in our formulation of the dS Flato-Fronsdal theorem for odd $d \geq 5$ in the main text. For even $d \geq 4$, we are allowed to make use of the ``path-integral characters'' (\ref{char so(d+1,1)module TOTAL CHS PATH-INT all d}) in our formulation of the dS Flato-Fronsdal theorem because, as mentioned earlier, the underlying modules coincide with known on-shell Fradkin-Tseytlin modules. 

Although it is not the primary focus of the present paper, we note in passing that one can readily obtain a version of the dS Flato-Fronsdal theorem  that holds for all $d \geq 3$, where the microscopic side of the theorem includes two times the square of the character of the scalar dS singleton plus the ``path-integral character'' (\ref{char so(d+1,1)module TOTAL CHS PATH-INT all d}) of conformal higher-spin gravity (i.e. we can generalise eq. (\ref{dS_4: 2Rac x Rac}) to all $d \geq 3$). This can be achieved by starting from eq. (\ref{dS_d+1: Rac x Rac any d+1}), and then making use of the following relation:
  \begin{align}
   & \sum_{s=0}^{\infty}\chi_{so(d+1,1)}^{\text{off-shell FT}\,|\,(2-s,s)}(e^{-\mathcal{T}}, x_1,...,x_{[d/2]})\nonumber\\
   &
   = \,\sum_{s=0}^{\infty}\chi_{so(d+1,1)}^{\text{CHS-path int}\,|\,(2-s,s)}(e^{-\mathcal{T}}, x_1,...,x_{[d/2]})~+\sum_{s=0}^{\infty}\Bigg(\chi_{so(d,2)}^{(d+s-2,s)}(e^{i\,T}, x_1,...,x_{[d/2]})\Big|_{T \to \, i\, \mathcal{T}} \Bigg).\label{equation very nice}
\end{align}
 Here, we let $\mathcal{T} >0$ for the computation of the summations over $s$, and we adopt the regularisation shown in (\ref{char so(d+1,1)module offshell CHS total REGULRISED}).
 Eq. (\ref{equation very nice}) can be derived by combining eqs. (\ref{char so(d+1,1)module spin-s CHS PATH-INT even d}), (\ref{char so(d+1,1)module spin-s CHS PATH-INT odd d})  with the expressions for the $so(d,2)$ characters in eqs.
(\ref{char so(d,2)module (d-2,0)}) and (\ref{char so(d,2)module (d+s-2,s) gauge}). The series 
\begin{align}\sum_{s=0}^{\infty}\Bigg(\chi_{so(d,2)}^{(d+s-2,s)}(e^{i\,T}, x_1,...,x_{[d/2]})\Big|_{T \to \, i ~\mathcal{T}} \Bigg) \label{so(d,2) Flato-Fronsdal theorem for Rac anal cont}
\end{align}
converges for $\mathcal{T} >0$  (both with and without regularisation), and moreover, a closed-form expression is known due to the standard $so(d,2)$ Flato-Fronsdal theorem for the scalar AdS singleton -- see e.g. eq. (\ref{AdS_d+1: CHAR Rac x Rac}) and refs. \citep{Basile:2018eac, Dolan2006}. In particular,  (\ref{so(d,2) Flato-Fronsdal theorem for Rac anal cont}) is equal to the square of the scalar AdS singleton character (\ref{Rac character so(d,2)}) (Rac of $so(d,2)$) with $T$ replaced by $i\,\mathcal{T}$. In fact, eq. (\ref{so(d,2) Flato-Fronsdal theorem for Rac anal cont}) is equal to the square of the character of the scalar dS singleton module of $so(d+1,1)$ (because of (\ref{anal cont (AdS Rac)^2 so(d,2) -> so(d+1,1)})). Once all summations over $s$ have been performed in eq. (\ref{equation very nice}), each of the terms in eq. (\ref{equation very nice}) can be analytically continued to $\mathcal{T}<0$, and moreover, each of the terms is invariant under $\mathcal{T} \to - \mathcal{T}$. To conclude, by following the aforementioned procedure, we can re-express the character fusion identity (\ref{dS_d+1: Rac x Rac any d+1}) in the form
\begin{align}
 2\left(\mathcal{D}^{\text{dS-Rac}}_{so(d+1,1)} \otimes  \mathcal{D}^{\text{dS-Rac}}_{so(d+1,1)} \right)&\oplus \mathcal{D}^{\text{CHS-path int}}_{so(d+1,1)}\overset{\text{char}}{\cong}  \bigoplus_{s=0,1,2,...} \mathcal{D}_{so(d+1,1)}\big(d+s-2,s  \big)  
\end{align}
for all $d \geq 3$. In this equation, for odd $d\geq5$, the notation for the module $\mathcal{D}^{\text{CHS-path int}}_{so(d+1,1)}$ is understood formally, at the level of the ``path-integral character'' expression, without assuming the existence of an underlying module. In particular, as we mentioned earlier, for odd $d \geq 5$ we do not currently know the structure of the $so(d+1,1)$-modules $\mathcal{D}^{\text{CHS-path int}}_{so(d+1,1)}$ that underlie the ``path-integral characters'' (\ref{char so(d+1,1)module spin-s CHS PATH-INT odd d}) of conformal higher-spin gravity, as well as if such modules exist.

\section{On-shell Fradkin-Tseytlin modules viewed as modules of $so(d+1,1)$ rather than $so(d,2)$}\label{App: Fr-Ts modules as so(d+1,1)}

In the present paper, the on-shell Fradkin-Tseytlin modules $\mathcal{D}^{\text{on-shell FT}}_{so(d+1,1)}(\Delta=2-s,s)$  ($s=0,1,2,...$) (\ref{def: spectrum of non-minimal CHS in even d}) are $so(d+1,1)$-modules with $d \in\{ 4,6,8,...\}$. For $s \geq 1$, they correspond to conformal higher-spin gauge fields in $d \in \{ 4,6,...~\}$ spacetime dimensions that satisfy their equations of motion, e.g. conformal higher-spin gauge fields on dS$_d$, AdS$_d$ or $\mathbb{R}^{d-1,1}$. For $s=0$, the module describes a conformal scalar field in $d \in \{ 6,8,...\}$ spacetime dimensions that satisfies its equations of motion, while for $d=4$ the scalar is auxiliary and we ignore it. The term ``off-shell Fradkin-Tseytlin module'' is often used to describe the module associated with a conformal higher-spin gauge field (or a conformal scalar) that does not obey its equations of motion. For more details see \citep{Basile:2018eac, Beccaria:2014jxa}, as well as the main text.

The standard approach is to view  the on-shell Fradkin-Tseytlin modules as $so(d,2)$-modules, see e.g. eq. (2.18) of \citep{Basile:2018eac}. In the present paper, we view them as $so(d+1,1)$-modules instead. Let us illustrate this with an example. Let us consider the case with $d=4$ and $s=1$, where the on-shell Fradkin-Tseytlin module $\mathcal{D}^{\text{on-shell FT}}_{so(5,1)}(\Delta=1,s=1)$ corresponds to the photon on $\mathbb{R}^{3,1}$, AdS$_4$ or dS$_4$, viewed as a conformal (Fradkin-Tseytlin) gauge field. For the sake of the discussion, we take this to be a photon on dS$_4$. Then, the standard approach would be to consider the photon single-particle Hilbert space as a module of the dS isometry algebra $so(4,1)$ which can be also extended to a module of the conformal algebra $so(4,2)$  \citep{Basile:2018eac}, rather than a $so(5,1)$-module.   Let us give some details on why the  photon single-particle Hilbert space can be viewed as a  $so(5,1)$-module. The following analysis can be straightforwardly generalised to all on-shell Fradkin-Tseytlin fields  with $s =0,1,...$ and for all $d=4,6,8,...~$, i.e. these fields can be viewed as either $so(d,2)$-modules ($\mathcal{D}^{\text{on-shell FT}}_{so(d,2)}(\Delta=2-s,s)$) or $so(d+1,1)$-modules ($\mathcal{D}^{\text{on-shell FT}}_{so(d+1,1)}(\Delta=2-s,s)$ (\ref{def: spectrum of non-minimal CHS in even d})).  

\paragraph{The on-shell Fradkin-Tseytlin spin-1 gauge field on dS$_4$ (photon) as a non-unitarisable $so(5,1)$-module.} First, we recall that the photon single-particle Hilbert space furnishes a unitarisable module of the dS$_4$ isometry algebra $so(4,1)$, namely $\mathcal{D}_{so(4,1)}(\Delta=2,s=1)$ (\ref{def: so(4,1)module (s+1,s) gauge}) \citep{Higuchi:1986wu, RiosFukelman:2023mgq}. This is the standard discrete series $so(4,1)$-module (\ref{def: so(4,1)module (s+1,s) gauge}) corresponding to the photon field on dS$_4$. (This module can be equipped with a $so(4,1)$-invariant and positive-definite inner product, leading to the unitary discrete series UIRs of $so(4,1)$, see e.g. \citep{RiosFukelman:2023mgq}). Let the ten generators of the dS$_4$ isometry algebra, $so(4,1)$, be $\{J_{AB}; A,B=0,1,...,4\}$ with $J_{AB}=-J_{BA}$. These generators form a $so(4,1)$-representation  by acting on $\mathcal{D}_{so(4,1)}(\Delta=2,s=1)$. As is well-known, the space of photon single-particle states enjoys conformal symmetry (due to the conformal invariance of Maxwell's equations on dS$_4$). This means that we can extend our original set of generators $\{J_{AB} \}$ by including five new generators  $J_{-1C}$ ($C=0,1,...,4$) which correspond to the infinitesimal conformal isometries of dS$_4$, and as a result, the algebra is enlarged from $so(4,1)$ to $so(4,2)$. The enlarged algebra $so(4,2)$, generated by fifteen generators $\{J_{AB} ,J_{-1C};~A,B,C=0,1,...,4\}$, is a symmetry algebra of the space of photon single-particle states. In particular, we have a unitarisable $so(4,2)$-module, corresponding to the unitarisable on-shell Fradkin-Tseytlin $so(4,2)$-module $\mathcal{D}^{\text{on-shell FT}}_{so(4,2)}(\Delta=1,s=1)$ \citep{Basile:2018zoy, Beccaria:2014jxa}.

The observation that is useful for the analysis of the present paper is that the same  space of photon single-particle states can be also identified with a $so(5,1)$-module, namely $\mathcal{D}^{\text{on-shell FT}}_{so(5,1)}(\Delta=1,s=1)$ . This is achieved by replacing the five conformal generators $J_{-1C}$ ($C=0,1,...,4$) with their ``analytically continued'' version $J_{-1\,C} \to -i \mathcal{J}_{5\,C}$, as well as by conveniently replacing $J_{AB} \to \mathcal{J}_{AB}$ ---- see section \ref{subsec: anal cont so(d,2) --> so(d+1,1)} for more details  concerning the analytic continuation from $so(d,2)$ to $so(d+1,1)$.
The new set of generators $\{\mathcal{J}_{A\,B} ,~\mathcal{J}_{5\,C};~A,B,C=0,1,...,4\}$  satisfies the $so(5,1)$ commutation relations. However, the factor of $-i$ that appeared in the analytic continuation formula has changed the hermiticity properties of the five conformal generators. In particular,  the initial generators $J_{-1\,C}$ ($C=0,1,...,4$) preserve the  $so(4,1)$-invariant discrete series inner product in the space of photon single-particle states. However, the generators   $\mathcal{J}_{5\,C}$ ($C=0,1,...,4$) do not preserve this inner product, rendering our $so(5,1)$ representation non-unitary. %

The method described in the previous paragraphs is essentially the same method we applied to the study of the $so(d+1,1)$-module (which appeared as an analytic continuation of the Rac module of $so(d,2)$) realised in the solution space of the conformally coupled scalar field on dS$_d$ in section \ref{subsec: scalar dS singleton}. Also, note that, although here we focus on the on-shell Fradkin–Tseytlin modules, the same procedure applies to the off-shell Fradkin–Tseytlin modules. (The change of real form described in section \ref{subsec: anal cont so(d,2) --> so(d+1,1)} does not depend on whether the field equations are imposed. In particular, the corresponding $so(d+1,1)$-characters are obtained from the $so(d,2)$-characters \citep{Beccaria:2014jxa, Basile:2018eac} by analytic continuation of their first argument.)



\section{Representations of $so(d)$}\label{app:reps of so(d)}

 A finite-dimensional irreducible representation of $so(d)$ (Lie algebra of $Spin(d)$), or in other words a UIR of $so(d)$, is specified by the highest weight of the representation, which we denote by
\begin{equation}\label{define_highest_weight_orthogonal}
    \vec{s}=(s_{1},s_{2},...,s_{[d/2]}),
\end{equation}
(see, e.g. \citep{Dobrev:1977qv, BARUT}) where
\begin{align}
 \label{highest_weight_so(2p)}   &s_{1} \geq s_{2} \geq ... \geq s_{(d-2)/2} \geq |s_{d/2}|,~~ \text{for}~d~\text{even},\\
  & s_{1} \geq s_{2} \geq ... \geq s_{(d-3)/2} \geq s_{(d-1)/2}\geq 0, ~~ \text{for}~d~\text{odd}. \label{highest_weight_so(2p+1)}
\end{align}
The labels $s_{j}$ ($j=1,...,[d/2]$) in eqs.~(\ref{highest_weight_so(2p)}) and (\ref{highest_weight_so(2p+1)}) are all integers or all half-odd integers.
In the case with $d$ even, the label $s_{d/2}$ can be negative, while the representation $(s_{1},..., s_{(d-2)/2},-s_{d/2})$ is  the `mirror image' of $(s_{1},..., s_{(d-2)/2},s_{d/2})$. For $d$ odd, any representation $\vec{s}$ is equivalent to its mirror image.

To each highest weight $\vec{s}$, one can conveniently associate a  Young diagram, $\mathbb{Y}_{\vec{s}}$, which has at most $[d/2]$ rows. The diagram encodes the symmetry properties of the corresponding tensor or tensor-spinor realisation of the representation $\vec{s}$ (see, e.g., \citep{Basile:2016aen} for a recent discussion in the context of dS representation theory). In the case of integer-spin representations, the first row has $s_1$ boxes, the second row has $s_2$ boxes,..., and the $[d/2]^{\text{th}}$ row has $|s_{[d/2]}|$ boxes. In the case of half-odd-integer-spin representations, the first row has $s_1-1/2$ boxes, the second row has $s_2-1/2$ boxes,..., and the $[d/2]^{\text{th}}$ row has $|s_{[d/2]}|-1/2$ boxes, while the diagram is understood to carry a spinor label too. Absent rows are understood to have zero length, i.e. no boxes at all. For $d$ even and $s_{d/2} \neq 0$, two mirror irreducible representations have the same Young diagram although they are inequivalent UIRs of $so(d)$. In this case, the sign of the last component $\pm = s_{d/2}/|s_{d/2}|$ will be used as an extra label in the Young diagrams to distinguish the two chiral UIRs of $so(d)$.

We denote the character of a finite-dimensional  irreducible representation of $so(d)$, $\vec{s}$, by $\chi_{so(d)}^{\mathbb{Y}_{\vec{s}}}$. The character of each irreducible representation can be computed from its highest weight using the Weyl character formula.

\paragraph{Special notation for integer-spin representations.} For integer-spin representations of $so(d)$, we adopt the following notation:
\begin{align}
& \bullet \mathbb{Y}_{s}~\text{is the one-row diagram corresponding to}~\vec{s}=(s,0,...,0),~s \in \mathbb{Z}_{\geq 0},\\
& \bullet \mathbb{Y}_{n,m}~\text{is the two-row diagram corresponding to}~\vec{s}=(n,m,0,...,0),\nonumber\\
&~~~~~~n,m \in \mathbb{Z}_{\geq 0},~n \geq m~~\text{and}~~d \geq 5,\nonumber\\
& \bullet \mathbb{Y}_{s,s,1^p}~\text{is a}~(p+2)\text{-row Young diagram. Each of the first two rows has length $s$,} \nonumber\\
&~~~\text{and each of its additional $p$ rows has length 1, corresponding to }\nonumber\\
&~~~\vec{s}=(s,s,\underset{p~\text{times}}{\underbrace{1,...,1}}, \underset{[d/2]-2-p~\text{times}}{\underbrace{0,...,0}}) \equiv (s,s,1^p),~~s,p \in \mathbb{Z}_{\geq 0}~~p\leq [d/2]-2~~\text{and}~~d \geq 5.
\end{align}
Note that, for even $d$ and $p=d/2-2$, the $so(d)$ representation associated with the Young diagram $\mathbb{Y}_{s,s,1^p}$ decomposes into two chiral irreducible $so(d)$-modules, whose highest weights differ by the sign of their last entry:
$$(s,s,\underset{d/2-2~\text{times}}{\underbrace{1,...,1,1}})~~~~\text{and}~~~(s,s,\underset{d/2-3~\text{times}}{\underbrace{1,...,1},-1})$$
The corresponding Young diagrams are denoted by  $\mathbb{Y}_{s,s,1^{d/2-2}}^+$ and $\mathbb{Y}_{s,s,1^{d/2-2}}^-$, respectively.
In this case, the character denoted by $\chi_{so(d)}^{\mathbb{Y}_{s,s, 1^{d/2-2}}}$ is equal to the sum of two characters  (corresponding to the direct sum of representations): $\chi_{so(d)}^{\mathbb{Y}_{s,s,1^{d/2-2}}} =\chi_{so(d)}^{\mathbb{Y}^{+}_{s,s,1^{d/2-2}}} + \chi_{so(d)}^{\mathbb{Y}^{-}_{s,s, 1^{d/2-2}}} $.

In the special case with $d=4$, we have:
\begin{align}
&\bullet \mathbb{Y}_{n,m}^{\pm}~\text{is the two-row diagram corresponding to}~\vec{s}=(n,\pm m),~n,m \in \mathbb{Z}_{> 0}~.
\end{align}
In this case, the character denoted by $\chi_{so(4)}^{\mathbb{Y}_{n,m}}$ is equal to the sum of two characters  (corresponding to the direct sum of representations): $\chi_{so(4)}^{\mathbb{Y}_{n,m}} =\chi_{so(4)}^{\mathbb{Y}^{+}_{n,m}} + \chi_{so(4)}^{\mathbb{Y}^{-}_{n,m}} $.

\paragraph{Special notation for half-odd-integer-spin representations.} For half-odd-integer-spin representations of $so(d)$, we adopt the following notation:
\begin{align}
& \bullet \mathbb{Y}_{s}~\text{is a spinorial diagram with}~s-\tfrac{1}{2}~\text{boxes in its first row corresponding to}~\vec{s}=(s,\tfrac{1}{2},...,\tfrac{1}{2}),\nonumber\\
&~\text{where}~s \in \mathbb{Z}_{\geq 0} +\tfrac{1}{2},~~d~\text{odd},\\
& \bullet \mathbb{Y}_{s}^{\pm}~\text{is a spinorial diagram with}~s-\tfrac{1}{2}~\text{boxes in its first row corresponding to}~\nonumber\\
&
\vec{s}=(s,\tfrac{1}{2},...,\tfrac{1}{2}, \pm \tfrac{1}{2}),~\text{where}~s \in \mathbb{Z}_{\geq 0} +\tfrac{1}{2},~~d~\text{even}.
\end{align}
In the latter case, the character denoted by $\chi_{so(d)}^{\mathbb{Y}_{s}}$ is equal to the sum of two characters of two irreducible (chiral) representations: $\chi_{so(d)}^{\mathbb{Y}_{s}} =\chi_{so(d)}^{\mathbb{Y}^{+}_{s}} + \chi_{so(d)}^{\mathbb{Y}^{-}_{s}} $.


	\section{The dS anti-singleton}\label{app:dS anti-singleton}
	
    In the case of singletons of $so(d,2)$, one can also define the so-called ``anti-singleton'' representations (see, e.g., \citep{Basile:2018dzi} for pedagogical discussions on AdS anti-singletons and AdS singletons). Below we define the scalar dS anti-singleton, i.e. the scalar anti-singleton module of $so(d+1,1)$. We show how it can be realised in terms of negative-frequency modes of the conformally coupled scalar on dS$_d$. One can also define the spinor anti-singleton module of $so(d+1,1)$; we do not give the relevant details here as this can be done in a way similar to the scalar case. Note also that both the scalar anti-singleton module of $so(d+1,1)$ and that of $so(d,2)$ can be realised in the space of negative-frequency modes of the conformally coupled scalar on dS$_d$. This can be readily understood by recalling our discussion in section \ref{subsec: scalar dS singleton}, where we explained that the corresponding scalar singleton modules of both algebras can be realised in the space of positive-frequency modes of the conformally coupled scalar on dS$_d$.   
    
    \paragraph{{Defining the scalar anti-singleton module of $\bm{so(d+1,1)}$, $\bm{\mathcal{D}^{\text{dS}-\overline{\text{Rac}}}_{so(d+1,1)}}$ ($\bm{d+1 \geq 4}$).}} This module is furnished by the negative-frequency Bunch-Davies modes of the conformally coupled scalar on dS$_d$, i.e. the complex conjugates of the positive-frequency modes (\ref{conf scalar modes 3D}). The structure of the $so(d+1,1)$-module furnished by the set of modes $\{ \Phi_{L \vec{M}}^* \}$ (\ref{conf scalar modes 3D}) can be determined by the action of the $so(d+1,1)$-generators on the modes. 
     Let us present some useful transformation formulae concerning the action of the generators on the modes:
    \begin{align}\label{calligraphic J_(0d) acting on modes COMPL CONJ}
		\hat{\mathcal{J}}_{0 \,d} \,\Phi_{L \vec{M}}^*=\hat{{J}}_{0 \,d} \,\Phi_{L \vec{M}}^* =&+\frac{i}{2} \sqrt{{(L+M_{d-2}+d-2)}{(L-M_{d-2}+1) }} ~\Phi_{L+1,\vec{M}}^{*}\nonumber\\
        &+\frac{i}{2} \sqrt{{(L+M_{d-2}+d-3)}{(L-M_{d-2}) }} ~ ~\Phi_{L-1,\vec{M}}^{*}~,
	\end{align}
	\begin{align}\label{calligraphic so(2) rotation acting on modes COMPL CONJ}
		\hat{\mathcal{J}}_{2\,1} \Phi_{L\vec{M}}^{*} \equiv \frac{\partial}{\partial \varphi}\Phi_{L\vec{M}}^* = -iM_{1}~\Phi_{L\vec{M}}^*~,
	\end{align}
\begin{align}\label{calligraphic J_(d+1,d) acting on modes COMPL CONJ}
		\hat{\mathcal{J}}_{d+1\, \,d} \,\Phi_{L \vec{M}}^*=-\left(\hat{\mathcal{J}}_{d+1\, \,d} \,\Phi_{L \vec{M}} \right)^* =&-\frac{i}{2} \sqrt{{(L+M_{d-2}+d-2)}{(L-M_{d-2}+1) }} ~\Phi_{L+1,\vec{M}}^*\nonumber\\
        &+\frac{i}{2} \sqrt{{(L+M_{d-2}+d-3)}{(L-M_{d-2}) }} ~ ~\Phi_{L-1,\vec{M}}^*~,
	\end{align}
	\begin{align}\label{calligr J_(0,d+1) acting on modes COMPL CNJ}
		&\hat{\mathcal{J}}_{0\,\,d+1} \Phi_{L \vec{M}}^* = -\left( \hat{\mathcal{J}}_{0\,\,d+1} \Phi_{L \vec{M}}\right)^*  = -\left(L+\frac{d-2}{2} \right)~ \Phi_{L\vec{M}}^*, ~~~~(\text{where}~~L=0,1,...)~.
	\end{align}
The action of the rest of the $so(d+1,1)$-generators on the modes can be found using standard methods.
As mentioned earlier, the action of the $so(d+1,1)$-generators on the negative-frequency Bunch-Davies modes $\{\Phi_{L\vec{M}}^*\}$ determines the structure of the module. 
    We call this irreducible infinite-dimensional $so(d+1,1)$-module ``\textit{scalar anti-singleton module of} $so(d+1,1)$'' or ``\textit{scalar dS anti-singleton}''. We denote it by $\mathcal{D}^{\text{dS-}\overline{\text{Rac}}}_{so(d+1,1)}$. This module is not unitarisable.

\paragraph{Highest weight.} Unlike the scalar singleton module of $so(d+1,1)$, the anti-singleton module is a highest-weight module. This can be understood as follows. The highest-weight state corresponds to the mode solution with $L=0$. That is
\begin{align}\label{conf scalar modes L=0 COMPL CONJ}
		\Phi_{0 \, \vec{0}}(t)^* =~\frac{1}{\sqrt{\text{vol}(S^{d-1})}} \frac{1}{\sqrt{d-2}}~(\cosh{t})^{-(d-2)/2}~\left(  \frac{1+ i \sinh{t}}{1-i \sinh{t}} \right)^{\frac{d-2}{4}}~,
	\end{align}
    and has no dependence on $\bm{\theta_{d-1}}$. Moreover, the mode $\Phi_{0~\vec{0}}(t)^*$ is annihilated by all $so(d)$ generators, 
\begin{align}
    \hat{\mathcal{J}}_{\tilde{A}\, \tilde{B}}\Phi_{0~\vec{0}}(t)^*  \equiv \pounds_{\xi_{(\tilde{A}  \tilde{B})}} \Phi_{0~\vec{0}}(t)^*=0~,
\end{align}
where $\xi_{(\tilde{A}  \tilde{B})}$ ($\tilde{A}, \tilde{B}=1,...,d$) are the Killing vectors of $S^{d-1}$.
To verify that $\Phi_{0 \,\vec{0}}(t)^*$ corresponds to a highest-weight state, consider the raising operators
\begin{align}\label{def: raising op so(d+1,1) scalar}
    \hat{\mathcal{P}}_{\tilde{A}} \equiv \hat{\mathcal{J}}_{0\,\tilde{A}} +\hat{\mathcal{J}}_{d+1\,\,\tilde{A}},~~~~\tilde{A}=1,...,d~.
\end{align}
[The lowering operators are given in eq. (\ref{def: lower op so(d+1,1) scalar}).]
Using eqs. (\ref{calligraphic J_(0d) acting on modes COMPL CONJ}) and (\ref{calligraphic J_(d+1,d) acting on modes COMPL CONJ}), we obtain an explicit expression for $\hat{\mathcal{P}}_d \Phi_{L \vec{M}}^*:$
\begin{align}
    \hat{\mathcal{P}}_d \Phi_{L \vec{M}}^*=\left(\hat{\mathcal{K}}_d \Phi_{L \vec{M}}\right)^*=+i~\sqrt{{(L+M_{d-2}+d-3)}{(L-M_{d-2}) }} ~ ~\Phi_{L-1,\vec{M}}^*,
\end{align}
  and, clearly, $\Phi_{0 \,\vec{0}}^*$ is annihilated
\begin{align}
    \hat{\mathcal{P}}_d \Phi_{0 \,\vec{0}}^*=0.
\end{align}
Then, using the commutation relation,
\begin{align}
    [\hat{\mathcal{J}}_{\tilde{A}\,\,\,d}~,~\hat{\mathcal{P}}_d ] = \hat{\mathcal{P}}_{\tilde{A}},~~~\text{with}~~\tilde{A}=1,...,d-1~,
\end{align}
we find that $\Phi_{0 \,\vec{0}}^*$ is annihilated by all raising operators $\hat{\mathcal{P}}_{\tilde{A}}$.

	\paragraph{Equipping $\mathcal{D}^{\text{dS-}\overline{\text{Rac}}}_{so(d+1,1)}$ with the negative of the Klein-Gordon inner product (\ref{KG inner product on dSd}).} Although the negative of the Klein-Gordon norm is positive definite for the modes $\{\Phi_{L \vec{M}}^*\}$, the $so(d+1,1)$ representation furnished by them is non-unitary, akin to the case of the scalar dS singleton. The reason is that the Klein-Gordon inner product is not preserved by all generators of $so(d+1,1)$
	[the $so(d,1)$ generators $\hat{\mathcal{J}}_{AB}$ ($A,B=0,1,...,d$) are anti-hermitian, but the generators $\hat{\mathcal{J}}_{d+1\,\,A}$ are hermitian]. Thus, the set of negative-frequency Bunch-Davies modes  $\{\Phi_{L \vec{M}}^*\}$ on global dS$_d$ forms an infinite-dimensional highest-weight non-unitary irreducible representation of $so(d+1,1)$, which restricts to a UIR of $so(d,1)$. This non-unitary $so(d+1,1)$-representation is the scalar anti-singleton of $so(d+1,1)$, $\overline{\text{Rac}}_{\,so(d+1,1)}$, and it corresponds to the following pair
\begin{align}\label{def: dS ANTI-rac (module, KG)}
    \overline{\text{Rac}}_{\,so(d+1,1)}=(\mathcal{D}_{so(d+1,1)}^{\text{dS-}\overline{\text{Rac}}}~,~-\braket{\cdot | \cdot}_{KG}). 
\end{align}
	

	\paragraph{Determining the character of $\mathcal{D}^{\text{dS-}\overline{\text{Rac}}}_{so(d+1,1)}$ ($ d \geq 3$).} Let us compute the character of $\mathcal{D}^{\text{dS-}\overline{\text{Rac}}}_{so(d+1,1)}$ in the same way we computed the character of $\mathcal{D}^{\text{dS-Rac}}_{so(d+1,1)}$ in section \ref{subsec: scalar dS singleton}. Using (\ref{def: character}), (\ref{KG inner product on dSd}) and (\ref{calligr J_(0,d+1) acting on modes COMPL CNJ}), we express the character as a sum
\begin{align}\label{computing Rac character so(d+1,1) using KG COMPL CONJ}
		\chi_{so(d+1,1)}^{\text{dS-}\overline{\text{Rac}}}(e^{\mathcal{T}},x_1 , ..., x_{[d/2]})
       &=-\sum_{L=0}^{\infty}\sum_{{M}_{d-2,...,M_1}} e^{ -\left(L + \tfrac{d-2}{2} \right)\,\mathcal{T}}\langle{\Phi_{L \vec{M}}^* | ~~\prod_{j=1}^{[{d}/{2}]}x_j^{~i\,\hat{\mathcal{J}}_{2j-1\,\,~2j}} ~ \Phi_{L\vec{M}}^*} \rangle_{KG}~ ,
	\end{align}
    where we let $\mathcal{T} >0$ for the $L$-sum to converge. [Although the Klein–Gordon inner product (\ref{KG inner product on dSd}) is not invariant under the full ${so}(d+1,1)$, the operator $e^{\mathcal{T}~\hat{\mathcal{J}}_{0~d+1}}~\prod_j~x_j^{~i\,\hat{\mathcal{J}}_{2j-1~~2j}}$  appearing in the trace in eq. (\ref{computing Rac character so(d+1,1) using KG COMPL CONJ}) is trace class for $\mathcal{T}>0$. This can be shown in the same way as in the case of the scalar dS singleton in (\ref{computing Rac character so(d+1,1) using KG}).]
    For $\mathcal{T}<0$, the character expression in (\ref{computing Rac character so(d+1,1) using KG COMPL CONJ}), as well as the closed-form expressions that we give below, are understood in the sense of analytic continuation since they are not convergent Hilbert-space traces.

    As in the scalar dS singleton case, the summations in (\ref{computing Rac character so(d+1,1) using KG COMPL CONJ}) can be readily computed  for $d=3$. We readily find
    \begin{align}
		\chi_{so(4,1)}^{\text{dS-}\overline{\text{Rac}}} (e^{\mathcal{T}} , x_1) 
		&=\frac{(e^{-\mathcal{T}})^{1/2}+(e^{-\mathcal{T}})^{3/2}}{(1-e^{-\mathcal{T}}\,x_1^{-1})(1-e^{-\mathcal{T}}\,x_1)}~,~~\mathcal{T}>0.
	\end{align}
    Below we let $\mathcal{T} \in \mathbb{R}$ (via analytic continuation) because the character expression is well-defined for all $\mathcal{T} \in \mathbb{R}$ (except for the singular combination of values $\mathcal{T}=0$ and $x_1=1$). We observe that the $so(4,1)$-character of the scalar dS anti-singleton is related to the  $so(4,1)$-character of the scalar dS singleton as 
\begin{align}
\chi_{so(4,1)}^{\text{dS-}\overline{\text{Rac}}} (e^{\mathcal{T}} , x_1) 
		&=\chi_{so(4,1)}^{\text{dS-Rac}} (e^{-\mathcal{T}} , x_1) ~,
	\end{align}
and since $\chi_{so(4,1)}^{\text{dS-Rac}} (e^{-\mathcal{T}} , x_1)$ is equal to $\chi_{so(4,1)}^{\text{dS-Rac}} \left((e^{-\mathcal{T}})^{-1} , x_1 \right)$, we have
\begin{align}
	\chi_{so(4,1)}^{\text{dS-}\overline{\text{Rac}}} (e^{\mathcal{T}} , x_1) 
		&=\chi_{so(4,1)}^{\text{dS-Rac}} (e^{\mathcal{T}} , x_1) ~.
	\end{align}
In fact, for all $d \geq 3$, we find
\begin{align}
\chi_{so(d+1,1)}^{\text{dS-}\overline{\text{Rac}}} (e^{\mathcal{T}} , x_1,...,x_{[d/2]}) 
		&=\chi_{so(d+1,1)}^{\text{dS-Rac}} (e^{-\mathcal{T}} , x_1,...,x_{[d/2]})\\
        &= (-1)^{d+1}~\chi_{so(d+1,1)}^{\text{dS-Rac}} (e^{\mathcal{T}} , x_1,...,x_{[d/2]}). \label{dS rac character related to dS anti-Rac}
	\end{align}
There is a similar relation between the $so(d,2)$-characters of the scalar AdS singleton and the scalar AdS anti-singleton -- see, e.g., \citep{Basile:2018dzi}.


    \providecommand{\href}[2]{#2}\begingroup\raggedright\endgroup
	
\end{document}